\documentclass[amssymb,nobibnotes,nofootinbib,aps,prd]{revtex4-2}

\usepackage{graphicx}
\usepackage{amssymb,amsfonts,amsmath,bm,xcolor,multirow,cases,empheq,hyperref}
\usepackage{mathrsfs}
\definecolor{darkergreen}{rgb}{0,0.5,0}

\usepackage{enumerate}
\usepackage{booktabs} 

\hypersetup{%
 setpagesize=false,
 bookmarksnumbered=true,%
 bookmarksopen=true,%
 colorlinks=true,%
 linkcolor=blue,%
 citecolor=red}

\usepackage{tikz}
\usetikzlibrary{positioning,fit}
\usetikzlibrary{calc,intersections,through,backgrounds}
\usetikzlibrary{calc,arrows,decorations.markings,shapes.arrows,patterns, decorations.pathmorphing}
\usetikzlibrary{positioning,matrix,arrows,decorations.pathmorphing,decorations.pathreplacing}
\usetikzlibrary{arrows,matrix,positioning,shapes,arrows}
\usetikzlibrary{shapes.geometric}
\usetikzlibrary{decorations.text}
\usetikzlibrary{arrows.meta}

\tikzset{
  ->-/.style={decoration={markings, mark=at position 0.5 with {\arrow{to}}},
              postaction={decorate}},}
\tikzset{
  -<-/.style={decoration={markings, mark=at position 0.5 with {\arrow{to reversed}}},
              postaction={decorate}},}
              
\tikzset{
  pics/torus/.style n args={3}{
    code = {
      \providecolor{pgffillcolor}{rgb}{1,1,1}
      \begin{scope}[
          yscale=cos(#3),
          outer torus/.style = {draw,line width/.expanded={\the\dimexpr2\pgflinewidth+#2*2},line join=round},
          inner torus/.style = {draw=pgffillcolor,line width={#2*2}}
        ]
        \draw[outer torus] circle(#1);\draw[inner torus] circle(#1);
        \draw[outer torus] (180:#1) arc (180:360:#1);\draw[inner torus,line cap=round] (180:#1) arc (180:360:#1);
      \end{scope}
    }
  }
}

\newcommand{\tikznode}[2]{\relax
    \ifmmode%
    \tikz[remember picture,baseline=(#1.base),inner sep=0pt] \node (#1) {$#2$};
    \else
    \tikz[remember picture,baseline=(#1.base),inner sep=0pt] \node (#1) {#2};%
    \fi
}

\newcommand{\dd}{{\rm d}}
\newcommand{\no}{\nonumber}

\newcommand{\cA}{\mathcal A}

\newcommand{\cH}{\mathcal H}
\newcommand{\cJ}{\mathcal J}
\newcommand{\cL}{\mathcal L}
\newcommand{\cM}{\mathcal M}
\newcommand{\cO}{\mathcal O}\newcommand{\cP}{\mathcal P}
\newcommand{\cQ}{\mathcal Q}

\newcommand{\cV}{\mathcal V}

\newcommand{\la}{\lambda}
\newcommand{\Tr}{{\rm Tr}}

\usepackage{xcolor}
\usepackage[normalem]{ulem}

\newcommand{\redsout}{%
  \bgroup
  \markoverwith{\textcolor{red}{\rule[0.5ex]{2pt}{0.8pt}}}%
  \ULon
}

\allowdisplaybreaks

\makeatletter
\let\auto@bib@innerbib\@empty
\makeatother

\begin{document}

\begin{flushright}
TTI-MATHPHYS-47\\
OU-HET-1335
\end{flushright}
\vspace*{0.5cm}

\title{
Monodromy matrices from rod data of five-dimensional vacuum black holes
}

\author{Jun-ichi Sakamoto$^{1}$ }
\email{jsakamoto@het.phys.sci.osaka-u.ac.jp}
\author{Shinya Tomizawa$^{2}$ }
\email{tomizawa@toyota-ti.ac.jp}
\affiliation{\vspace{3mm}$^{1}$Department of Physics, The University of Osaka\vspace{2mm}\\ Machikaneyama-Cho 1-1, Toyonaka, Japan 560-0043 \vspace{2mm}\\ $^{2}$Mathematical Physics Laboratory, Toyota Technological Institute\vspace{2mm}\\Hisakata 2-12-1, Tempaku-ku, Nagoya, Japan 468-8511\vspace{3mm}}

\begin{abstract}

We develop a systematic method for constructing the monodromy matrix of the Breitenlohner--Maison (BM) linear system directly from the geometric rod data of asymptotically flat, stationary and biaxisymmetric five-dimensional vacuum spacetimes. Our approach determines the monodromy matrix without requiring an explicit spacetime metric or solving the associated Riemann--Hilbert problem. By analyzing the BM linear system along the axes and horizons and its transport across rod endpoints, we derive a general formula expressing the monodromy matrix as an ordered product of nilpotent rank-one endpoint factors. These factors are determined by geometrically defined quantities, including rod vectors and lengths, horizon angular momenta and angular velocities, and gravitational fluxes. We further obtain a regular algebraic expression for singular reduction directions and establish an explicit congruence transformation relating our construction to the rational boundary data of Lucietti and Tomlinson. This relation demonstrates the equivalence of the two constructions under the stated analytic assumptions and explains the cancellation of auxiliary poles in the complete monodromy matrix. Applying our method to the Myers--Perry black hole and the singly rotating black ring, we reproduce their monodromy matrices and show how the monodromy symmetry imposes algebraic constraints on the rod data, while the absence of conical singularities requires an additional balance condition. Our results provide a direct bridge between the geometric rod description of five-dimensional black holes and the integrable Riemann--Hilbert formulation, under explicit endpoint-transport, normalization and analytic-continuation hypotheses.

\end{abstract}

\date{\today}

\maketitle

\section{Introduction}\label{sec:introduction}

The classification of stationary black hole solutions is a fundamental problem in general relativity. In four-dimensional vacuum gravity, the black hole uniqueness theorem establishes that an asymptotically flat, stationary black hole with a connected, regular horizon is described by the Kerr solution, characterized by its mass and angular momentum~\cite{Chrusciel:2012jk}.
In higher dimensions, however, such a simple uniqueness theorem does not hold. The existence of five-dimensional black rings with horizon topology $S^2\times S^1$, in addition to Myers--Perry black holes with spherical horizons, demonstrates that black holes cannot be uniquely specified by their mass and angular momenta~\cite{Emparan:2001wn,Myers:1986un}.
Significant progress has been made for stationary vacuum spacetimes admitting $D-3$ commuting axial Killing fields. For such spacetimes, the Einstein equations reduce to an integrable harmonic map on a two-dimensional orbit space. Asymptotic flatness is compatible with this symmetry assumption only for $D=4,5$. The orbit space can be identified with a half-plane in global Weyl--Papapetrou coordinates $(\rho,z)$, whose boundary is divided into intervals called rods. Each rod corresponds to either an axis or a horizon. The rod structure consists of the rod lengths and the vectors specifying the vanishing combinations of axial Killing fields.
Hollands and Yazadjiev established a uniqueness theorem stating that an asymptotically flat, stationary vacuum black hole with a nondegenerate horizon is uniquely determined, if it exists, by its rod structure and horizon angular momenta~\cite{Hollands:2007aj,Hollands:2008fm}.
However, this theorem does not guarantee the existence of regular solutions for arbitrary rod structures and angular momenta.

\medskip
In four dimensions, the existence problem for multiple black holes is particularly subtle. 
Although Weinstein established the existence of solutions that are regular away from the axes~\cite{Weinstein1990,Weinstein1992,Weinstein1994}, such solutions may possess conical singularities on finite axis rods.
For the two-black-hole case, Hennig and Neugebauer proved the nonexistence of regular equilibrium configurations by showing that the general solution is contained in the double-Kerr--NUT family and that the equilibrium conditions are incompatible with the area--angular momentum inequality~\cite{Neugebauer:2011qb}.
In five dimensions, the situation is more complicated because the possible horizon topologies include $S^3$, $S^2\times S^1$, and lens spaces $L(p,q)$.
Furthermore, finite axis rods may correspond to nontrivial two-cycles in the domain of outer communication.
Khuri, Weinstein, and Yamada established an existence and uniqueness result for admissible rod structures satisfying a compatibility condition~\cite{Khuri:2017xsc}.
Several regular five-dimensional solutions with nontrivial rod structures have been constructed, including black rings, black Saturns\footnote{Doubly spinning black Saturns have recently been
constructed in Ref.~\cite{Armas:2026syo}.}, and double-black-ring configurations~\cite{Elvang:2007rd,Iguchi:2007is,Izumi:2007qx,Elvang:2007hs}. 
These solutions were obtained using the Belinski--Zakharov (BZ) inverse scattering method~\cite{BZ2,BZ1}.
However, the existence of a regular vacuum black lens remains an open problem. Previous attempts to construct such solutions have produced singular geometries~\cite{Evslin:2008gx,Chen:2008fa,Tomizawa:2019acu}.
Since the BZ method generally involves guesswork and does not necessarily generate the most general solution with a prescribed rod structure, these results do not establish the nonexistence of regular black lenses.

\medskip

Lucietti and Tomlinson~\cite{Lucietti:2020ltw}, developed a systematic method for determining the general solution associated with a prescribed rod
structure. 
They explicitly integrate the BZ spectral equations along the axes and horizons and around infinity.
This allows them to determine the metric components and the associated Ernst or twist potentials on every rod as rational functions of $z$.
These functions are expressed in terms of geometrically defined parameters, including rod lengths, horizon angular momenta, horizon angular velocities, and gravitational fluxes, subject to nonlinear algebraic constraints.
The gravitational fluxes are associated with finite axis rods and are defined by integrals of closed differential forms constructed from the Killing fields.
They are related to the differences of the corresponding Ernst potentials across the rods. 
Additional regularity conditions, particularly the absence of conical singularities, impose further constraints on the parameters. 
Their method therefore provides a systematic approach to determining the moduli space of regular solutions and to ruling out regular solutions with prescribed rod structures, subject to the remaining smoothness problem at the axes.
As applications, they showed that the moduli spaces of regular solutions with the rod structures of the Kerr and Myers--Perry black holes and the doubly spinning black ring coincide with those of the known solutions.
In particular, they established that the Pomeransky--Sen'kov black ring is the most general regular solution with its rod structure.
Their method can be regarded as a higher-dimensional analogue of the constructive approaches developed by Varzugin and by Meinel and Neugebauer~\cite{Varzugin:1997ee,Neugebauer:2003qe,Varzugin:1998wf}.

\medskip

The main objective of this paper is to establish a direct relation between the geometric boundary data of five-dimensional stationary and biaxisymmetric vacuum spacetimes and the monodromy matrix appearing in the Breitenlohner--Maison (BM) formulation. For this class of spacetimes, the two-dimensional orbit space is a half-plane whose boundary consists of a sequence of axis and horizon rods. The rod structure encodes the locations of the rod endpoints, the directions of the degenerating Killing vectors, and the topology of the horizons. Together with additional geometric quantities, such as horizon angular momenta, angular velocities, and gravitational fluxes, these data characterize the boundary geometry. On the other hand, the BM formulation describes the dimensionally reduced Einstein equations through an auxiliary linear system associated with a Riemann--Hilbert problem. The central question addressed here is how to construct the corresponding monodromy matrix directly from the geometric rod data, without first obtaining an explicit solution for the spacetime metric. Establishing such a relation provides a systematic way to formulate the Riemann--Hilbert problem in terms of geometrically meaningful quantities. Related approaches based on twistor theory have investigated the relation between the patching matrix and the rod structure of higher-dimensional black holes~\cite{Metzner:2013tka,Tod:2013ska}.
To address this problem, we employ a dimensional reduction of five-dimensional vacuum Einstein gravity to a three-dimensional nonlinear sigma model. Following Ref.~\cite{Chakrabarty:2014ora}, we adopt a fixed Hopf reduction in which the scalar fields parametrize the coset space $SL(3,\mathbb R)/SO(2,1)$ on the asymptotic Lorentzian reduction patch. The corresponding coset matrix approaches a constant matrix $Y$ at spatial infinity. This choice is particularly useful because it provides a fixed global frame and an asymptotic normalization for the BM monodromy matrix. However, the chosen dimensional reduction may become singular on certain rods, even when the original five-dimensional spacetime is regular. To handle such situations, we also introduce a rational representation of the Killing block and consider its appropriate analytic continuation.

\medskip

The essential observation underlying our construction concerns the behavior of the BM linear system on the boundary of the orbit space. We show that, on each regular open rod where the chosen reduction is nonsingular, the normalized large-sheet solution of the BM linear system becomes independent of the coordinate $z$. Consequently, the nontrivial transport of the auxiliary solution is concentrated at the endpoints separating neighboring rods. This property allows us to describe the monodromy matrix through a finite sequence of matrices associated with the rod endpoints, rather than by solving the linear system throughout the two-dimensional orbit space. To determine these endpoint matrices, we first express the Killing vectors in the fixed Hopf basis. The kernel of the Killing Gram matrix determines the constant Kaluza--Klein connection on each regular rod. The difference between the connections on two adjacent rods then provides part of the data required for the transport across their common endpoint. The remaining information is contained in the endpoint values of the dual scalar potentials appearing in the coset matrix. Using the five-dimensional duality identities, we relate the differences of these scalar potentials to the gravitational fluxes on finite axis rods and to the angular momenta, angular velocities, and lengths of horizon rods. In this way, the quantities entering the BM linear system can be determined directly from the extended geometric rod data.

\medskip

Under the endpoint convergence hypothesis specified in Section~\ref{subsec:bmrod-derivation}, we integrate the BM linear system along contours connecting neighboring rods. In the limit where a contour shrinks toward a rod endpoint, the resulting transport matrix takes a particularly simple form. Its nontrivial part is determined by a nilpotent matrix of rank at most one. The nilpotency ensures that the corresponding transport matrix has unit determinant and that its inverse can be written explicitly. By successively connecting the solutions on neighboring rods and imposing the asymptotic normalization, we obtain the monodromy matrix as the ordered product
\begin{align}
 \cM(w)=\eta\,\mathsf T_1(w)\cdots\mathsf T_N(w)H_\infty\,,\qquad H_\infty=\eta Y\,.
 \label{eq:introduction-bm-product}
\end{align}
Here, the matrices $\mathsf T_i(w)$ are associated with the rod endpoints $z_i$, and their order follows the ordering of the endpoints along the $z$-axis. The explicit expressions for these matrices, including the determination of the common additive constants of the dual scalar potentials, are derived below. The construction also shows that the resulting monodromy matrix is rational in the spectral parameter $w$, with possible poles located at the rod endpoints.
An important issue arises when the chosen reduction direction becomes singular on a rod. In this case, the Kaluza--Klein connection used in the individual endpoint matrices may diverge, although the original five-dimensional geometry need not be singular. We show that this apparent difficulty can be resolved algebraically by combining the two endpoint contributions associated with each finite rod before taking the singular limit. The resulting expression contains no inverse powers of the parameter responsible for the singular reduction and therefore remains algebraically well defined. This provides a regular form of the monodromy matrix that is suitable for studying such degenerate reduction directions. Nevertheless, identifying this algebraic limit with the monodromy of a physical spacetime requires an admissible analytic continuation. In particular, the endpoint convergence and analytic-continuation hypotheses used in our derivation are not established for every regular five-dimensional spacetime. The construction should therefore be understood within the stated assumptions.

\medskip
The direct derivation from the BM linear system constitutes the principal result of this paper. After establishing this construction, we compare it with an independent method based on the boundary reconstruction developed by Lucietti and Tomlinson~\cite{Lucietti:2020ltw}. Their approach employs the Belinski--Zakharov spectral equations for the full Killing Gram matrix and determines the metric components and associated potentials on the axes and horizons as rational functions of $z$. In contrast, our construction starts directly from the BM linear system for the coset matrix and determines its monodromy from the extended rod data. Although the two linear systems are related to the integrability of the same Einstein equations, they involve different matrix variables and normalizations. It is therefore important to establish their relation explicitly rather than identify their auxiliary solutions or transfer matrices. We show that the rational left-axis matrix obtained in Ref.~\cite{Lucietti:2020ltw} is related to the symmetric BM monodromy matrix through an explicit congruence transformation. The transformation takes into account the fixed Hopf Killing basis, the dual scalar potentials, and their common additive gauge. Under the analytic assumptions required for the reference-axis substitution rule, the two constructions yield the same monodromy matrix in a common global frame and normalization. This agreement provides an independent consistency check of our direct BM derivation. It also clarifies the pole structure of the monodromy matrix. In particular, poles that may appear in intermediate rational expressions for the Killing block cancel in the complete monodromy matrix. Thus, the auxiliary poles introduced by the boundary reconstruction do not represent additional poles of the physical monodromy.
Throughout this analysis, it is important to distinguish the physical values of the dual scalar potentials at rod endpoints from values obtained by analytically continuing rational functions defined on a particular reference axis. The endpoint transport matrices are constructed using the physical endpoint values determined from the geometric rod data. By contrast, residue vectors extracted from the analytically continued reference-axis expression need not coincide with the physical twist potentials on other rods. Although these two descriptions lead to the same complete monodromy matrix, their intermediate quantities have different geometric interpretations. A further distinction concerns the regularity of the spacetime. The algebraic properties of the monodromy matrix, such as its symmetry, unit determinant, rational structure, and asymptotic normalization, impose necessary consistency conditions on the extended rod data. However, these conditions alone do not guarantee that the associated Riemann--Hilbert problem admits a canonical factorization or that the reconstructed spacetime is globally regular. Additional requirements, including regularity at rod endpoints, the absence of conical singularities, and the appropriate asymptotic conditions, must be examined separately. Thus, our construction provides the monodromy data associated with the prescribed geometric boundary data under the stated hypotheses, rather than a general existence theorem for regular five-dimensional black hole spacetimes.

\medskip

To illustrate the construction, we apply our formula to five-dimensional Minkowski spacetime, the doubly rotating Myers--Perry black hole, and the singly rotating black ring. For each example, we determine the monodromy matrix directly from the extended rod data and compare it with the result obtained from the known spacetime metric through the reference-axis substitution rule. The two methods give identical monodromy matrices. These examples also demonstrate how the symmetry of the monodromy matrix imposes algebraic relations among the rod parameters. In particular, for the black-ring solution, the algebraic constraints obtained from the monodromy matrix must be supplemented by an independent balance condition to remove the conical singularity on the finite axis rod. This illustrates the distinction between the algebraic consistency of monodromy data and the geometric regularity of the corresponding spacetime.

\medskip

The remainder of this paper is organized as follows. In Section~\ref{sec:review}, we review five-dimensional stationary vacuum gravity, the Hopf reduction, and the associated $SL(3,\mathbb R)/SO(2,1)$ coset formulation. We also establish the relations between the geometric rod potentials and the dual scalar fields entering the coset matrix. Section~\ref{sec:monodromy} introduces the BM linear system and discusses its spectral normalization, monodromy matrix, and reference-axis substitution rules. In Section~\ref{sec:direct-bm-rod-monodromy}, we derive the monodromy matrix directly from the extended rod data, including the endpoint transport, common scalar gauge, regular finite-rod expression, and pole and residue structure. Section~\ref{sec:lucietti-recovery} recovers the same monodromy matrix from the rational boundary construction of Ref.~\cite{Lucietti:2020ltw}. In Section~\ref{sec:examples}, we apply our method to Minkowski spacetime, the Myers--Perry black hole, and the singly rotating black ring. Finally, Section~\ref{sec:conclusion} summarizes our results and discusses the remaining questions. The appendices contain the detailed analyses of local rod regularity, potential identities, scalar gauge fixing, endpoint transport, and the explicit examples, including independent checks of the balance conditions and metric reconstruction.

\section{Review of five-dimensional gravity}
\label{sec:review}

This section reviews the geometric and field-theoretic ingredients needed to construct the monodromy matrix from rod data. We begin with five-dimensional vacuum Einstein gravity and its orbit-space formulation, and then introduce the Hopf reduction, the sigma-model variables, and the associated coset matrix. In the final subsection, we relate the rod-adapted Ernst and axial twist potentials to the dual scalar fields $\chi_2$ and $\chi_3$, thereby expressing the geometric boundary data in terms of the variables entering the Breitenlohner--Maison (BM) linear system.

\subsection{Orbit space of five-dimensional Einstein gravity with commuting three isometries}
\label{subsec:review-five-dimensional-gravity}

Five-dimensional vacuum Einstein gravity is governed by the action
\begin{align}
    S_5=\int \mathcal{L}_5 = \int R_5 \star_5 1\,.
\end{align}
We consider stationary, biaxisymmetric spacetimes admitting three mutually
commuting Killing vector fields,
\begin{align}
    \xi_0=k=\partial_t\,,\qquad \xi_i=m_i=\partial_{\phi^i}\,,
\end{align}
for $i=1,2$.  In terms of the Weyl--Papapetrou coordinates $(\rho,z)$ on the
two-dimensional orbit space, the metric takes the canonical form
\begin{align}
ds^2=g_{\mu\nu}\dd x^\mu\dd x^\nu
=g_{mn}(\rho,z)\,\dd x^m\dd x^n+e^{2\hat\nu(\rho,z)}(\dd\rho^2+\dd z^2)\,,
\label{eq:main-weyl-conventions}
\end{align}
where $m,n=0,1,2$, $(x^m)=(t,\phi^1,\phi^2)$, and the orientation is fixed by
\begin{align}
 \epsilon_{t\phi^1\phi^2\rho z}>0\,.
 \label{eq:five-dimensional-orientation}
\end{align}
The inner products of the Killing vector fields define the Gram matrix
\begin{align}
G_{mn}(\rho,z)=g(\xi_m,\xi_n)\,.
\end{align}
The Einstein equations imply that $\sqrt{-\det G}$ is a harmonic function on the orbit space~\cite{Harmark:2004rm}.
We choose this function as the Weyl--Papapetrou coordinate $\rho$, so that
\begin{align}
\det G_{mn}=-\rho^2\,.
\end{align}
We restrict throughout to an asymptotically flat domain of outer communication for which the orbit space is the upper half-plane $\rho\geq0$, with the boundary $\rho=0$ identified with the $z$-axis.

\medskip
The boundary of the orbit space, $\rho=0$, is partitioned by the points
$z_1<z_2<\dots<z_N$ into the intervals
\begin{align}
    (-\infty,z_1)\,,(z_1,z_2)\,, \dots,(z_N,\infty)\,,
\end{align}
with $z_0=-\infty$ and $z_{N+1}=+\infty$.  The open intervals $I_a=(z_{a-1},z_a)$ are referred to as rods, with the two semi-infinite rods denoted by $I_L=(-\infty,z_1)$ and $I_R=(z_N,\infty)$.  The length of
a finite rod is
\begin{align}
    l_a=z_a-z_{a-1}\,.
\end{align}
On each rod, the Gram matrix $G_{mn}(0,z)$ is degenerate, and the corresponding rod vector $v_a=(v_a^0,v_a^1,v_a^2)$ is defined by
\begin{align}
\sum_{n=0}^{2}G_{mn}(0,z)v_a^n=0\,.
\end{align}
As explained in Section~\ref{subsec:rod-conf}, the rod is classified as either an axis rod or a horizon rod.
The conditions for the metric to extend smoothly to the axes, horizons, and points where adjacent rods meet are given in Appendix~\ref{sec:rod}, including the conditions that exclude conical singularities on the axes.

\subsection{Sigma model description}
\label{sec:sigma-model}

We consider the reduction of five-dimensional vacuum gravity along one spacelike and one timelike Killing direction.  At spatial infinity $r\to \infty$, the metric approaches the standard five-dimensional Minkowski form,
\begin{align}
 ds_5^2
 &\simeq -dt^2+dr^2+r^2\left(
 d\theta^2+\sin^2\theta\,d\phi^2+\cos^2\theta\,d\psi^2
 \right)\,,
\end{align}
where $0\leq\theta\leq\pi/2$, while $\phi$ and $\psi$ are $2\pi$-periodic angular coordinates, $\phi\sim\phi+2\pi$ and $\psi\sim\psi+2\pi$.
We introduce the coordinates $\phi_+$ and $\phi_-$ by
\begin{align}
 \phi_+=\ell(\psi+\phi)\,,\qquad
 \phi_-=\psi-\phi\,,
 \label{eq:minkowski-hopf-coordinates}
\end{align}
where $\ell>0$ is an arbitrary length scale.  With $\phi=\phi^1$ and $\psi=\phi^2$, the associated Killing vector fields are
\begin{align}
 m_+&:=\partial_{\phi_+}=\frac{m_1+m_2}{2\ell}\,,\qquad
 m_-:=\partial_{\phi_-}=\frac{m_2-m_1}{2}\,.
 \label{eq:review-hopf-killing-directions}
\end{align}
We take the Kaluza--Klein ansatz to be
\begin{align}\label{KK-ansatz}
ds_5^2
&=
e^{\frac{1}{\sqrt{3}}\phi_1+\phi_2} ds_3^2
-e^{\frac{1}{\sqrt{3}}\phi_1-\phi_2}
\left( dt + A_{(1)}^2 \right)^2
+ e^{-\frac{2}{\sqrt{3}}\phi_1}
\left( d\phi_++ \chi_1 dt + A_{(1)}^1 \right)^2\,.
\end{align}
We first reduce along $\phi_+$ and then along $t$.  The corresponding field strengths are defined by
\begin{align}
\mathcal{F}_{(2)}^1 = dA_{(1)}^1 + A_{(1)}^2 \wedge d\chi_1\,,\qquad 
\mathcal{F}_{(2)}^2 = dA_{(1)}^2\,.\label{f-def-KK}
\end{align}
In three dimensions, these field strengths may be dualized to scalar fields $\chi_2$ and $\chi_3$ according to
\begin{align}
\begin{split}\label{dual-scalar0}
 e^{-\sqrt{3}\phi_1-\phi_2}\, \star_3 \mathcal{F}_{(2)}^1
&= d\chi_2\,,\\
- e^{-2\phi_2}\, \star_3 \mathcal{F}_{(2)}^2
&= d\chi_3 - \chi_1 d\chi_2\,.
\end{split}
\end{align}
The five scalar fields arising from the reduction, $\{\phi_1,\phi_2,\chi_1,\chi_2,\chi_3\}$, parametrize the symmetric coset space
\begin{align}
    \frac{SL(3,\mathbb{R})}{SO(2,1)}\,.
\end{align}
Thus, the dimensionally reduced theory is three-dimensional gravity coupled to an $SL(3,\mathbb{R})/SO(2,1)$ nonlinear sigma model. The above real scalar parametrization is valid on patches where the two-plane spanned by $k$ and $m_+$ is Lorentzian and the reduction is nonsingular.
The geometric interpretation of these dual scalars and their relation to the rod potentials are given in Section~\ref{subsec:rod-conf}; the reduction identities are derived in Appendix~\ref{sec:red-5d}.

\medskip

We define the generalized transpose ${}^\natural$ of the matrix by
\begin{align}
 A^\natural=\eta A^T\eta\,,\qquad
 \eta=\operatorname{diag}(1,-1,1)\,.
 \label{eq:review-generalized-transpose}
\end{align}
In the fundamental representation, let $E_{ij}$ denote the matrix with a unit entry in position $(i,j)$ and zeros elsewhere.  We choose the Cartan--Weyl generators as
\begin{align}
\begin{split}
 h_1&=\frac{1}{\sqrt{3}}\operatorname{diag}(1,-2,1)\,,\qquad
 h_2=\operatorname{diag}(1,0,-1)\,,\\
 e_1&=E_{23}\,,\qquad e_2=E_{12}\,,\qquad
 e_3=[e_2,e_1]=E_{13}\,,\qquad f_i=e_i^T\,.
 \end{split}
 \label{eq:review-lie-generators}
\end{align}
For a reduction along one timelike and one spacelike direction, the relevant involution on $\mathfrak{sl}(3,\mathbb R)$ is $\tau(x)=-x^\natural$, which acts on the generators as
\begin{align}
\begin{split}
 \tau(h_1)&=-h_1\,,\qquad \tau(h_2)=-h_2\,,\\
 \tau(e_1)&=f_1\,,\qquad \tau(e_2)=f_2\,,\qquad
 \tau(e_3)=-f_3\,.
 \end{split}
 \label{eq:review-lie-involution}
\end{align}
The corresponding $+1$ and $-1$ eigenspaces define the symmetric-space decomposition
\begin{align}
 \mathfrak g&=\mathfrak h\oplus\mathfrak p\,,\qquad
 \mathfrak g=\mathfrak{sl}(3,\mathbb R)\,,\qquad
 \mathfrak h=\mathfrak{so}(2,1)\,.
  \label{eq:z2-dec}
\end{align}
This decomposition defines a $\mathbb Z_2$-grading structure of $\mathfrak g$ under which the Lie bracket satisfies
\begin{align}
     [\mathfrak h,\mathfrak h]&\subset\mathfrak h\,,\qquad
 [\mathfrak h,\mathfrak p]\subset\mathfrak p\,,\qquad
 [\mathfrak p,\mathfrak p]\subset\mathfrak h\,.
\end{align}
The generators invariant under the involution, $k_i=e_i-e_i^\natural$, $i=1,2,3$, span $\mathfrak h$. We choose the coset representative
\begin{align}
V=
e^{\frac{1}{2}\phi_1 h_1}
e^{\frac{1}{2}\phi_2 h_2}
e^{\chi_1 e_1}
e^{\chi_2 e_2}
e^{\chi_3 e_3}\,.
\label{eq:V-para}
\end{align}
The corresponding coset matrix is defined by
\begin{align}
    M = V^\natural V\,.
\end{align}
By construction, the matrix $M$ satisfies
\begin{align}
    {\rm det}\,M=1\,,\qquad M^{\natural}=M\,.
\end{align}
In terms of the coset matrix, the three-dimensional action takes the form
\begin{align}
S_3
=\int 
R_3 \star_3 1
-\frac{1}{4}
\Tr\!\left(
\star_3(M^{-1}dM)\wedge(M^{-1}dM)
\right)\,.
\label{eq:review-three-dimensional-action}
\end{align}

\medskip

We further reduce the theory along $\phi_-$.  In Weyl--Papapetrou coordinates, the three-dimensional base metric takes the form
\begin{align}
     ds_3^2=e^{2\nu}(d\rho^2+dz^2)+\frac{\rho^2}{4\ell^2}d\phi^2_-\,,
\end{align}
where the factor $1/(4\ell^2)$ arises from the change of Killing basis from $(k,m_1,m_2)$ to $(m_+,k,m_-)$, and the conformal factor $e^{2\nu}$ depends only on $\rho$ and $z$.
The five-dimensional conformal factor is related to the three-dimensional one by 
\begin{align}
    e^{2\hat\nu}=e^{\phi_1/\sqrt3+\phi_2}e^{2\nu}\,.\label{5d-3d-conf}
\end{align}
The reduction along $\phi_-$ yields a two-dimensional gravitational system coupled to a coset sigma model:
\begin{align}\label{sym-action}
    S_2=\int \rho\,\biggl[R_2 \star_2 1
-\frac{1}{4}\Tr\!\left((M^{-1}dM)\wedge\star_2(M^{-1}dM)\right)\biggr]\,.
\end{align}
Let $\cJ=M^{-1}dM$ denote the left-invariant current, and write
\begin{align}
   \partial_\pm=\partial_z\pm i\partial_\rho\,,\qquad  
   \cJ_\pm=\cJ_z\pm i\cJ_\rho\,.
\end{align}
The equations of motion for the sigma model then take the form
\begin{align}\label{eom-coset}
    \partial_+(\rho \cJ_-)+\partial_-(\rho \cJ_+)=0\,.
\end{align}
The current also satisfies the Maurer--Cartan identity,
\begin{align}\label{flat-l}
    \partial_+\cJ_--\partial_-\cJ_++[\cJ_+,\cJ_-]=0\,.
\end{align}

\medskip

The conformal factor $e^{2\nu}$ is determined by the remaining Einstein equations. In the normalization of \eqref{eq:review-three-dimensional-action}, these reduce to the first-order constraints
\begin{align}
 \partial_\pm\ln e^{2\nu}
 =\mp\frac{i\rho}{4}\Tr\!\left(\cJ_\pm^2\right)\,.
 \label{eq:review-conformal-factor-equations}
\end{align}
The sigma-model equation \eqref{eom-coset} and the Maurer--Cartan identity \eqref{flat-l} ensure that the two constraints are compatible, $\partial_-\partial_+\ln e^{2\nu}=\partial_+\partial_-\ln e^{2\nu}$.

\medskip

Once the coset matrix $M(\rho,z)$ has been obtained by solving \eqref{eom-coset}, the right-hand sides of \eqref{eq:review-conformal-factor-equations} are known functions, and integrating these equations determines $\nu$ up to a constant of integration. This constant is fixed by the asymptotic normalization of the metric. The five-dimensional conformal factor $e^{2\hat\nu}$ then follows from \eqref{5d-3d-conf}.

\subsection{The constant asymptotic coset matrix}
\label{subsec:review-asymptotic-matrix}

Five-dimensional Minkowski spacetime is described by the metric
\begin{align}
 ds_5^2
 &=-dt^2+dr^2+r^2\left(
 d\theta^2+\sin^2\theta\,d\phi^2+\cos^2\theta\,d\psi^2
 \right)\,.
 \label{eq:minkowski-five-dimensional-metric}
\end{align}
In terms of the angular coordinates $\phi_+$ and $\phi_-$, the metric becomes
\begin{align}
 ds_5^2
 &=-dt^2+dr^2+r^2d\theta^2
 +\frac{r^2}{4\ell^2}
 \left(d\phi_++\ell\cos(2\theta)\,d\phi_-\right)^2
 +\frac{r^2}{4}\sin^2(2\theta)\,d\phi_-^2\,.
 \label{eq:minkowski-hopf-metric}
\end{align}
The corresponding Hopf reduction yields a coset matrix that approaches a constant matrix $Y$ at spatial infinity~\cite{Chakrabarty:2014ora}. Comparing \eqref{eq:minkowski-hopf-metric} with the Kaluza--Klein ansatz
\eqref{KK-ansatz}, we identify
\begin{align}
 \frac{\phi_1}{\sqrt{3}}&=\phi_2=\log\!\left(\frac{2\ell}{r}\right)\,,\qquad
 A_{(1)}^1=\ell\cos(2\theta)\,d\phi_-\,,\qquad
 A_{(1)}^2=0\,,\qquad
 \chi_1=0\,.
 \label{eq:minkowski-KK-fields}
\end{align}
With the orientation fixed by \eqref{eq:five-dimensional-orientation}, the Hodge duality relation \eqref{dual-scalar0} gives
\begin{align}
 d\chi_2=d\!\left(\frac{r^2}{4\ell^2}\right)\,,
 \qquad d\chi_3=0\,.
\end{align}
We choose the integration constants so that the dual scalar fields are given by
\begin{align}
 \chi_2=\frac{r^2}{4\ell^2}\,,\qquad
 \chi_3=0\,.
 \label{eq:minkowski-dual-scalars}
\end{align}
Substituting these expressions into the explicit coset matrix yields
\begin{align}
 M_{\rm Mink}(r)
 &=
 \begin{pmatrix}
 \dfrac{4\ell^2}{r^2} & 1 & 0\\
 -1 & 0 & 0\\
 0 & 0 & 1
 \end{pmatrix}
 =Y+\frac{4\ell^2}{r^2}E_{11}\,,
 \qquad
 E_{11}=\operatorname{diag}(1,0,0)\,.
 \label{eq:minkowski-coset-matrix}
\end{align}
It follows that the asymptotic coset matrix is
\begin{align}
 Y=
 \begin{pmatrix}
 0 & 1 & 0\\
 -1 & 0 & 0\\
 0 & 0 & 1
 \end{pmatrix}\,,
 \label{eq:minkowski-asymptotic-Y}
\end{align}
which, for $\eta=\operatorname{diag}(1,-1,1)$, satisfies
\begin{align}
 \det Y=1\,,\qquad
 Y^{\natural}=\eta Y^T\eta=Y\,.
 \label{eq:minkowski-asymptotic-Y-properties}
\end{align}
Throughout the following analysis, we work in this global frame, so that all asymptotically flat solutions satisfy $M\to Y$ at spatial infinity.

\subsection{Coset matrix in terms of the Killing block}
\label{subsec:review-killing-block-coset}

For later use, we rewrite the five-dimensional metric as
\begin{align}
ds_5^2
&=
e^{\frac{1}{\sqrt{3}}\phi_1+\phi_2} ds_3^2
-e^{\frac{1}{\sqrt{3}}\phi_1-\phi_2}\left( dt + A_{(1)}^2 \right)^2+ 
e^{-\frac{2}{\sqrt{3}}\phi_1}\left( d\phi_+ + \chi_1 dt + A_{(1)}^1 \right)^2\no\\
&=
E\,ds_3^2-Z\left(dt+A_{(1)}^2 \right)^2+X\left( d\phi_+ +\chi_1 dt+A_{(1)}^1 \right)^2\,,\label{KK-ansatz-compact}
\end{align}
where we have defined
\begin{align}
 E=e^{a+\phi_2}\,,\qquad X=e^{-2a}\,,\qquad Z=e^{a-\phi_2}\,,\qquad a=\frac{\phi_1}{\sqrt{3}}\,.
\end{align}

\medskip

In this parametrization, the coset matrix $M$ obtained from the representative \eqref{eq:V-para} takes the explicit form\footnote{
Our coset matrix $M$ differs from the symmetric matrix $M_{\rm Maison}$ used in Maison's formulation~\cite{Maison:1979kx} by a change of basis and field redefinitions. More precisely, the two matrices are related by
\begin{align*}
M=-\eta P M_{\rm Maison}P^T,
\qquad
P=\begin{pmatrix}
0&0&1\\
0&1&0\\
1&0&0
\end{pmatrix},
\end{align*}
after appropriate redefinitions of the scalar fields. Consequently, the matrix $H=\eta M$ is symmetric, as in Maison's formulation.
}
\begin{align}
    M=\left(
\begin{array}{ccc}
 e^{a+\phi_2} & \chi_2 e^{a+\phi_2} & \chi_3 e^{a+\phi_2} \\
 -\chi_2 e^{a+\phi_2} & e^{-2 a}-\chi_2^2 e^{a+\phi_2} & \chi_1 e^{-2 a}-e^{a+\phi_2 }\chi_2 \chi_3 \\
 \chi_3 e^{a+\phi_2} & e^{a+\phi_2 }\chi_2 \chi_3-\chi_1 e^{-2 a} & -e^{-2 a} \chi_1^2+e^{a-\phi_2}+e^{a+\phi_2} \chi_3^2 \\
\end{array}
\right)\,.
\end{align}
Multiplication by $\eta$ gives the symmetric matrix
\begin{align}
    H=\eta M\,,\qquad H^{T}=H\,.
\end{align}
Let $\tilde g$ denote the restriction of the five-dimensional metric $g$ to the two-dimensional subspace spanned by the Killing vectors $m_+$ and $k$. In the ordered basis $(X_1,X_2)=(m_+,k)$, its components are
\begin{align}
    \tilde{g}_{ij}=g(X_i,X_j)\,,
\end{align}
with matrix representation
\begin{align}
    \tilde g=\begin{pmatrix}
        X&X\chi_1\\
        X\chi_1&-Z+X \chi_1^2
    \end{pmatrix}\,.
\end{align}
We define the Kaluza--Klein determinant by
\begin{align}
    \Delta_{\rm KK}=-{\rm det}(\tilde{g})=XZ=E^{-1}\,.
\end{align}
The symmetric coset matrix can then be rewritten as
\begin{align}
    H=\frac{1}{\Delta_{\rm KK}}\left(
\begin{array}{ccc}
 1 & \chi_2  & \chi_3 \\
 \chi_2  & \chi_2 \chi_2-\Delta_{\rm KK} \tilde{g}_{11} & \chi_2 \chi_3-\Delta_{\rm KK}\tilde{g}_{12}\\
 \chi_3 & \chi_2 \chi_3-\Delta_{\rm KK} \tilde{g}_{21} &\chi_3 \chi_3-\Delta_{\rm KK} \tilde{g}_{22}\\
\end{array}
\right)\,.
\end{align}
Introducing the vector
\begin{align}
    Q=(1,\chi_2,\chi_3)^T\,, 
\end{align}
the matrix $H$ takes the compact form
\begin{align}
    H=\frac{QQ^{T}}{\Delta_{\rm KK}}-
    \begin{pmatrix}
        0&0\\
        0&\tilde{g}
    \end{pmatrix}\,.
\label{eq:review-killing-block-coset}
\end{align}
In this expression, points where $\Delta_{\rm KK}=0$ require special care and may need to be treated separately, even when the five-dimensional geometry remains smooth.

\subsection{Rod data and dual scalar potentials}
\label{subsec:rod-conf}

The coset matrix in \eqref{eq:review-killing-block-coset} depends on the dual scalar fields $\chi_2,\chi_3$. The geometric boundary data, however, are naturally expressed in terms of axis Ernst potentials $b_\mu^a$ and axial twist potentials $s_i$. This subsection relates these three sets of potentials. After fixing the rod-adapted bases and orientation, we derive the relations on axes and horizons and explain how their integrals determine the values of $\chi_2,\chi_3$ at each rod endpoint for use in constructing the monodromy matrix.

\subsubsection*{Rod vectors and adapted bases}

The intervals $I_a=(z_{a-1},z_a)$ and their rod vectors were introduced in Section~\ref{subsec:review-five-dimensional-gravity}. The two semi-infinite axes are $I_L=I_1$ and $I_R=I_{N+1}$, while the finite rods have $a=2,\ldots,N$. Their lengths $l_a=z_a-z_{a-1}$ are coordinate lengths in $z$. We use the fixed ordered Killing basis
\begin{align}
 E=(k,m_1,m_2)^T\,,\qquad
 k=\partial_t\,,\qquad m_i=\partial_{\phi^i}\,,
\end{align}
where $i=1,2$ and both angular coordinates have period $2\pi$.

\medskip

On an axis rod, the rod vector is the axial field
\begin{align}
 v_a=v_a^1m_1+v_a^2m_2\,.
\end{align}
Its circle orbit shrinks to zero size on the axis. We choose $(v_a^1,v_a^2)$ to be a primitive integer pair, meaning that
\begin{align}
 \gcd(v_a^1,v_a^2)=1\,.
\end{align}
This normalization removes multiple winding of the same circle and gives the angular parameter along a generic orbit of $v_a$ period $2\pi$. The axial basis is completed by an integral complementary field $u_a=u_a^1m_1+u_a^2m_2$ satisfying
\begin{align}
 A_a=
 \begin{pmatrix}
 u_a^1&u_a^2\\
 v_a^1&v_a^2
 \end{pmatrix}
 \in GL(2,\mathbb Z)\,.
\end{align}
Here $GL(2,\mathbb Z)$ denotes the integer matrices with determinant $\pm1$. Thus $(u_a,v_a)$ describes the same angular identifications as $(m_1,m_2)$. The complement $u_a$ is not unique, and its choice is part of the input data because the axis potentials below are defined in this adapted basis.

\medskip

On a horizon rod, the rod vector is the null generator,
\begin{align}
 v_a=\xi_a=k+\Omega_a^1m_1+\Omega_a^2m_2\,,
\end{align}
where the constant coefficients $\Omega_a^1,\Omega_a^2$ are the horizon angular velocities. Its normalization is fixed by setting the coefficient of $k$ to one. In both cases, the direction in the kernel of $G$ is placed last in the adapted basis:
\begin{align}
 \widetilde E=
 \begin{cases}
 (k,u_a,v_a)^T&\text{(axis)},\\
 (m_1,m_2,\xi_a)^T&\text{(horizon)}.
 \end{cases}
\end{align}

\medskip

The Gram matrix in the adapted basis is denoted by $\widetilde G$. Treating $E$ and $\widetilde E$ as columns of vector fields, we use the convention
\begin{align}
 E&=L_a\widetilde E\,,\qquad
 G=L_a\widetilde G L_a^T\,,\nonumber\\
 L_a&=
 \begin{cases}
 \operatorname{diag}(1,A_a^{-1})&\text{(axis)},\\[2pt]
 \begin{pmatrix}
 -\Omega_a^1&-\Omega_a^2&1\\
 1&0&0\\
 0&1&0
 \end{pmatrix}&\text{(horizon)}.
 \end{cases}
 \label{eq:rod-basis-convention}
\end{align}
Thus $L_a$ expresses the fixed fields in terms of the adapted ones. For the exterior axes, we choose
\begin{align}
 (u_L,v_L)=(m_1,m_2)\,,\qquad
 (u_R,v_R)=(m_2,m_1)\,.
\end{align}
The left adapted basis agrees with $E$, so $L_L=I_3$. The right adapted basis exchanges the axial fields, so $\det L_R=-1$.

\medskip

The orientation matters because the potential definitions involve a Hodge dual, which changes sign when the orientation is reversed. We keep the five-dimensional orientation $\epsilon_{t\phi^1\phi^2\rho z}>0$ fixed and denote its Hodge dual by $\star_5$. The operator $\widetilde\star_5$ instead declares the adapted basis to have positive orientation, with the order $(\rho,z)$ unchanged. Since $\det L_a=\pm1$, the two operators obey
\begin{align}
 \widetilde\star_5=(\det L_a)\star_5\,.
 \label{eq:rod-adapted-orientation}
\end{align}
In particular, $\widetilde\star_5=\star_5$ on the left exterior axis and $\widetilde\star_5=-\star_5$ on the right exterior axis. The horizon basis has $\det L_a=1$. Comparisons of potentials in different adapted bases therefore involve both the basis transformation and this orientation sign.

\subsubsection*{Twist potentials in different Killing bases}

All three sets of potentials below are defined by one-forms of the form $\star_5(X^\flat\wedge Y^\flat\wedge\dd Z^\flat)$, with the appropriate orientation and Killing fields. Here $X^\flat=g(X,\cdot)$ is the metric one-form associated with $X$, and $\iota_X$ denotes contraction with $X$. The defining one-forms are closed in vacuum, so the potentials exist locally up to additive constants. The assumed simply connected domain supplies global axial twist potentials $s_i$. Boundary values are written with the argument $z$, with $\rho=0$ understood.

\medskip

The axis Ernst potentials use the pair $(k,u_a)$ in an axis-adapted basis. With $(e_0,e_1)=(k,u_a)$, their definitions are
\begin{align}
 \dd b_\mu^a=\widetilde\star_5(e_0^\flat\wedge e_1^\flat\wedge\dd e_\mu^\flat)\,,
 \qquad \mu=0,1\,.
 \label{eq:five-dimensional-ernst-definition}
\end{align}
The index $\mu$ labels the two nondegenerating fields, while the superscript $a$ specifies the adapted basis and its gauge. Their differences along finite axes will encode gravitational fluxes.

\medskip

The axial twist potentials use the fixed pair $(m_1,m_2)$ and the fixed orientation:
\begin{align}
 \dd s_i=\star_5(m_1^\flat\wedge m_2^\flat\wedge\dd m_i^\flat)\,,
 \qquad i=1,2\,.
 \label{eq:twist-potential}
\end{align}
Their differences across horizon rods will encode angular momenta. The notation $s_i^a$ used below denotes the restriction of the same global potential $s_i$ to $I_a$.

\medskip

The dual scalars $\chi_2$ and $\chi_3$ in the coset matrix are defined with respect to the Killing fields $k$ and $m_+$, where $m_+=(m_1+m_2)/(2\ell)$. The three-dimensional duality relations \eqref{dual-scalar0} have the five-dimensional geometric form
\begin{align}
\begin{split}
 \dd\chi_2&=\star_5(k^\flat\wedge m_+^\flat\wedge\dd m_+^\flat)\,,\\
 \dd\chi_3&=\star_5(k^\flat\wedge m_+^\flat\wedge\dd k^\flat)\,.
 \end{split}
 \label{eq:main-hopf-coset-twists}
\end{align}
Thus $\chi_2$ and $\chi_3$ are the twist potentials associated with $m_+$ and $k$, respectively, in the sense of Maison~\cite{Maison:1979kx}; see also Eq.~(14) of Ref.~\cite{Tomizawa:2009ua}. Their derivation, including the orientation sign, is given in Appendix~\ref{sec:red-5d}. The scalar $\chi_1$ instead appears directly in the Killing block through $\tilde g_{+t}=X\chi_1$ and is not one of these two dual scalars.

\medskip

The fields $b_\mu^a$, $s_i$ and $(\chi_2,\chi_3)$ therefore describe twists with different choices of Killing fields. Their relations on each rod follow by expressing the Killing fields $k$ and $m_+$ in the basis adapted to that rod and taking the smooth boundary limit. We first compare the differentials of the twist potentials where the reduction along $k$ and $m_+$ is well defined. We then integrate the resulting relations along each rod.

\subsubsection*{Axis rods: Ernst potentials and dual scalars}

The left exterior axis gives the simplest example. Its adapted basis is $(k,m_1,m_2)$, and $m_2$ is the degenerating field. Substituting $m_+=(m_1+m_2)/(2\ell)$ into \eqref{eq:main-hopf-coset-twists} gives the boundary relations \eqref{eq:correct-left-axis-dual-scalars}. Their integrals are
\begin{align}
 \left.\chi_2\right|_{I_L}&=\frac{b_1^L-2z}{4\ell^2}+C_2\,,\qquad
 \left.\chi_3\right|_{I_L}=\frac{b_0^L}{2\ell}+C_3\,.
 \label{eq:rod-left-hopf-scalars}
\end{align}
The term proportional to $z$ comes from the derivative of the degenerating Killing one-form. Although $m_2$ vanishes on the axis, the smooth limit of $\star_5(k^\flat\wedge m_1^\flat\wedge\dd m_2^\flat)$ is $-2\dd z$, as shown in \eqref{eq:degenerate-axis-contribution}. Retaining this contribution is essential for the relation between $b_1^L$ and $\chi_2$.

\medskip

For a general axis rod, the same calculation uses the expansion
\begin{align}
\begin{split}
 \epsilon_a&=\det A_a=\pm1\,,\qquad
 \omega_a=v_a^2-v_a^1\,,\\
 m_+&=c_a u_a+d_a v_a\,,\qquad
 c_a=\frac{\omega_a}{2\ell\epsilon_a}\,,\qquad
 d_a=\frac{u_a^1-u_a^2}{2\ell\epsilon_a}\,.
 \end{split}
 \label{eq:bmrod-axis-expansion}
\end{align}
Here $c_a,d_a$ are scalar basis coefficients. Since $\widetilde\star_5=\epsilon_a\star_5$, the generalization of the degenerate-axis identity yields
\begin{align}
 \left.\widetilde\star_5(k^\flat\wedge u_a^\flat\wedge\dd v_a^\flat)\right|_{I_a}
 &=-2\dd z\,,\no\\*
 \left.\dd\chi_2\right|_{I_a}
 &=\epsilon_a c_a(c_a\dd b_1^a-2d_a\dd z)\,,\qquad
 \left.\dd\chi_3\right|_{I_a}=\epsilon_a c_a\dd b_0^a\,.
 \label{eq:bmrod-axis-twist-differentials}
\end{align}
For a finite rod, we denote the right endpoint value minus the left endpoint value by $\Delta b_\mu^a$ and $\Delta\chi_j^a$, with $j=2,3$. Integration gives
\begin{align}
 \Delta\chi_2^a&=\epsilon_a c_a(c_a\Delta b_1^a-2d_a l_a)\,,\qquad
 \Delta\chi_3^a=\epsilon_a c_a\Delta b_0^a\,.
 \label{eq:rod-axis-dual-scalar-jumps}
\end{align}
The dual-scalar differences therefore depend on the Ernst differences, the rod length and the adapted basis.

\medskip

The Ernst differences have a direct geometric interpretation. For a finite axis rod, the two-dimensional surface $C_a$ is formed by fibering the surviving $u_a$ circle over $I_a$. It may have a boundary on an adjacent horizon. Its orientation is $\dd\varphi_{u_a}\wedge\dd z$, where $u_a=\partial_{\varphi_{u_a}}$ and $\varphi_{u_a}$ has period $2\pi$. The gravitational flux is
\begin{align}
 \mathcal G_\mu[C_a]
 &=\frac{1}{2\pi}\int_{C_a}\widetilde\star_5(e_0^\flat\wedge\dd e_\mu^\flat)\,.
 \label{eq:gravitational-flux-definition}
\end{align}
The contraction identity $\iota_{u_a}\widetilde\star_5(e_0^\flat\wedge\dd e_\mu^\flat)=\dd b_\mu^a$ reduces this surface integral to an integral along the rod. The angular integral contributes $2\pi$, giving
\begin{align}
 \mathcal G_\mu[C_a]=b_\mu^a(z_a)-b_\mu^a(z_{a-1})=\Delta b_\mu^a\,.
 \label{eq:ernst-flux-relation}
\end{align}
Thus the fluxes can be supplied directly in \eqref{eq:rod-axis-dual-scalar-jumps}; the full functions $b_\mu^a(z)$ along the rod are not needed for this step.

\subsubsection*{Horizon rods: angular momenta and dual scalars}
\label{sec:Komar}

On a horizon rod, $k=\xi_a-\Omega_a^1m_1-\Omega_a^2m_2$ expresses the stationary field in the adapted basis. The axial twist potentials then provide the corresponding boundary data. A spatial cross section of the horizon is denoted by $H_a$ and is oriented by $\dd z\wedge\dd\phi^1\wedge\dd\phi^2$, with corotating angles. In units $G_5=1$, its Komar angular momenta are
\begin{align}
 J_i^a=\frac{1}{16\pi}\int_{H_a}\star_5\dd m_i^\flat\,,\qquad i=1,2\,.
 \label{eq:rod-komar-angular-momenta}
\end{align}
For $\alpha_i=\star_5\dd m_i^\flat$, the identity $\iota_X\star\omega=\star(\omega\wedge X^\flat)$ gives
\begin{align}
 \iota_{m_2}\iota_{m_1}\alpha_i=\dd s_i\,,\qquad
 \int_{H_a}\star_5\dd m_i^\flat=(2\pi)^2\int_{z_{a-1}}^{z_a}\dd s_i\,.
 \label{dm-int}
\end{align}
The two angular integrals contribute $(2\pi)^2$, so
\begin{align}
 J_i^a=\frac{\pi}{4}\bigl[s_i(z_a)-s_i(z_{a-1})\bigr]\,.
 \label{eq:komar-twist-jump}
\end{align}

\medskip

On an axis, $m_1,m_2$ are linearly dependent, so $m_1^\flat\wedge m_2^\flat=0$ and the pullbacks of $\dd s_i$ vanish. Each $s_i$ is constant on a connected axis rod, while its change across a horizon rod is $\Delta s_i^a=4J_i^a/\pi$. Here a ``jump'' is the difference between endpoint values, not a discontinuity. The vacuum Killing identity also gives $\dd\star_5\dd m_i^\flat=0$. Consequently, $J_i=\sum_aJ_i^a$ for the total angular momentum at infinity when the horizon components and infinity are the only boundaries of the integration region; the sum runs over the horizon rods.

\medskip

Restricting the identities \eqref{eq:main-hopf-coset-twists} to the horizon rod $I_a$, we obtain
\begin{align}
\begin{split}
 \left.\dd\chi_2\right|_{I_a}
 &=\frac{\omega_a}{4\ell^2}(\dd s_1^a+\dd s_2^a)\,,\\
 \left.\dd\chi_3\right|_{I_a}
 &=-\frac{\omega_a}{2\ell}
 \left(\Omega_a^1\dd s_1^a+\Omega_a^2\dd s_2^a+2\dd z\right)\,,
 \qquad \omega_a=\Omega_a^2-\Omega_a^1\,.
\end{split}
 \label{eq:bmrod-horizon-twist-differentials}
\end{align}
As on an axis, the differentiated degenerating field contributes a term proportional to $\dd z$. In this case it is the null generator: the smooth horizon limit gives $\left.\star_5(m_1^\flat\wedge m_2^\flat\wedge\dd\xi_a^\flat)\right|_{I_a}=-2\dd z$. The derivation is given in Appendix~\ref{subsec:ernst-horizon-identities}.

\medskip

Integration along the horizon yields
\begin{align}
\begin{split}
 \Delta\chi_2^a&=\frac{\omega_a}{4\ell^2}(\Delta s_1^a+\Delta s_2^a)\,,\\
 \Delta\chi_3^a&=-\frac{\omega_a}{2\ell}
 \left(\Omega_a^1\Delta s_1^a+\Omega_a^2\Delta s_2^a+2l_a\right)\,.
\end{split}
 \label{eq:rod-horizon-dual-scalar-jumps}
\end{align}
Together with \eqref{eq:komar-twist-jump}, these relations determine the dual-scalar differences from the horizon angular momenta, angular velocities and rod length.

\subsubsection*{Endpoint values and the common scalar gauge}

The geometric data on the two types of finite rods can now be written as
\begin{align}
\begin{split}
 \Delta b_\mu^a&=b_\mu^a(z_a)-b_\mu^a(z_{a-1})
 =\mathcal G_\mu[C_a]\,,\\
 \Delta s_i^a&=s_i(z_a)-s_i(z_{a-1})=\frac{4J_i^a}{\pi}\,.
\end{split}
 \label{eq:main-rod-potential-jumps}
\end{align}
The first line applies to an axis rod and the second to a horizon rod. All differences are taken in increasing $z$. Equations~\eqref{eq:rod-axis-dual-scalar-jumps} and \eqref{eq:rod-horizon-dual-scalar-jumps} convert these data into $\Delta\chi_2^a,\Delta\chi_3^a$.

\medskip

These differences leave one common pair of Hopf scalar constants. Exterior Ernst gauges may be specified by $\mathbf b^L\to0$ as $z\to-\infty$ and $\mathbf b^R\to0$ as $z\to+\infty$, where $\mathbf b^a=(b_0^a,b_1^a)^T$. The equation~\eqref{eq:rod-left-hopf-scalars} then expresses an initial dual-scalar value relative to those gauges. The normalized endpoint twists used below are instead obtained directly from the rod differences and the common gauge conditions, through \eqref{eq:bmrod-direct-initial-twist} and \eqref{eq:bmrod-endpoint-recursion}; no independently specified absolute Ernst endpoint values are required for that calculation.

\medskip

At $z_i$, these values form the vector $Q_i=(1,\chi_2(0,z_i),\chi_3(0,z_i))^T$ used to construct the monodromy matrix. The corresponding field $Q=(1,\chi_2,\chi_3)^T$ enters the coset matrix through \eqref{eq:review-killing-block-coset}. This supplies the link between the geometric rod potentials and the variables of the sigma model. The endpoint values are those of the physical boundary fields; evaluating a meromorphic continuation of a reference-axis function on another rod does not in general give these values.

\medskip

For the fixed choice of Killing fields $k$ and $m_+$, each of the potentials $\chi_2$ and $\chi_3$ has one integration constant common to all rods. The construction in Section~\ref{subsec:bmrod-endpoint-data} fixes them using the leading monodromy symmetry conditions in the prescribed asymptotic frame. This gauge choice is made after the endpoint differences have been assembled; independent shifts on successive rods would change their matching. The remaining symmetry and regularity conditions are treated separately in that construction and in Appendix~\ref{sec:rod}.

\section{Monodromy matrix}
\label{sec:monodromy}

This section reviews the Breitenlohner--Maison formulation and establishes the properties of the monodromy matrix needed in the subsequent construction. In Sec.~III~A, we introduce the BM linear system and the associated spectral curve. In Sec.~III~B, we specify the two sheets of the spectral curve and fix the normalization of the corresponding wave functions. In Sec.~III~C, we define the monodromy matrix, establish its coordinate independence and coset properties, and review its canonical Riemann--Hilbert factorization. In Sec.~III~D, we derive the substitution rules that relate the monodromy matrix to the coset matrix on the left and right semi-infinite axes. Finally, in Sec.~III~E, we discuss the large-$w$ asymptotic behavior of the monodromy matrix and its relation to the asymptotic data of the spacetime.

\subsection{Breitenlohner--Maison linear system}
\label{sec:integrable-structure}

We begin with a brief review of the Breitenlohner--Maison linear system, following Refs.~\cite{Breitenlohner:1986um,Katsimpouri:2012ky,Chakrabarty:2014ora}. The sigma model in \eqref{sym-action} remains classical integrable despite the coordinate-dependent prefactor $\rho$.  Here, classical integrability means that the equations of motion can be recast as the flatness condition of a one-parameter family of connections. To construct this Lax representation, we decompose the right-invariant current according to the $\mathbb{Z}_2$ grading of $\mathfrak{g}$ in \eqref{eq:z2-dec},
\begin{align}\label{rcurrent-ex}
    dVV^{-1}=P^{(0)}+P^{(1)}\,,
\end{align}
where the grade-one and grade-zero components are given by
\begin{align}
    P^{(1)}&=P^{(1)}_+dx^++P^{(1)}_-dx^-=\frac{1}{2}\left(dVV^{-1}+(dVV^{-1})^{\natural}\right)\in \mathfrak{p}\,,\\
    P^{(0)}&=P^{(0)}_+dx^++P^{(0)}_-dx^-=\frac{1}{2}\left(dVV^{-1}-(dVV^{-1})^{\natural}\right)\in \mathfrak{h}\,.
\end{align}
By construction, these components satisfy
$
\left(P^{(0)}\right)^\natural=-P^{(0)},\ 
\left(P^{(1)}\right)^\natural=P^{(1)}.
$
Here, we have introduced
\begin{align}
    x^{\pm}=\frac{1}{2}(z\mp i \rho)\,,\qquad \partial_{\pm}=\partial_z\pm i \partial_{\rho}\,.
\end{align}
In terms of $P^{(1)}$ and $P^{(0)}$, the Lax connection takes the form
\begin{align}\label{BM-lax}
    \cL_+&=P^{(0)}_{+}+\frac{1-i \la}{1+i\la}P^{(1)}_{+}\,,\qquad
    \cL_{-}=P^{(0)}_{-}+\frac{1+i \la}{1-i\la}P^{(1)}_{-}\,.
\end{align}
Although the Lax connection has the standard form for the symmetric coset sigma model, the explicit factor of $\rho$ in the equations of motion makes the spectral parameter $\la$ coordinate dependent.
Requiring the flatness condition
\begin{align}\label{flat-lax}
    \partial_+\cL_{-}-\partial_{-}\cL_{+}-[\cL_{+},\cL_{-}]=0\,,
\end{align}
to be equivalent to the equation of motion \eqref{eom-coset}, together with the Maurer--Cartan identity \eqref{flat-l}, determines the dependence of
$\la$ on $(\rho,z)$ through
\begin{align}\label{r-alg}
    \frac{1}{\la}-\la=\frac{2}{\rho}(w-z)\,.
\end{align}
Indeed, substituting the Lax connection \eqref{BM-lax} into the flatness condition and using the equation of motion together with the Maurer--Cartan identity, the remaining terms require
\begin{align}
 \partial_+\lambda
 &=\frac{i\lambda}{\rho}\,
 \frac{1-i\lambda}{1+i\lambda}\,,\qquad
 \partial_-\lambda
 =-\frac{i\lambda}{\rho}\,
 \frac{1+i\lambda}{1-i\lambda}\,.
\end{align}
These equations imply
\begin{align}
 \partial_\pm\left[
 z+\frac{\rho}{2}\left(\lambda^{-1}-\lambda\right)
 \right]=0\,.
\end{align}
Hence the quantity in brackets is independent of the orbit-space coordinates and can be identified with the constant spectral parameter $w\in\mathbb{C}$ . We therefore obtain
\begin{align}
 w=z+\frac{\rho}{2}\left(\lambda^{-1}-\lambda\right)\,,
\end{align}
which is equivalent to \eqref{r-alg}.
This quadratic relation defines two branches,
\begin{align}\label{rpm-alg}
    \la_{(\pm)}=\frac{1}{\rho}\left[(z-w)\pm \sqrt{(z-w)^2+\rho^2}\right]=-\frac{1}{\la_{(\mp)}}\,.
\end{align}

\medskip

The equation~\eqref{r-alg} naturally defines a genus-zero Riemann surface $\Sigma_{w_b}\subset\mathbb{C}^2$, realized as a two-sheeted cover of the $w$-plane with branch points at $w_b=z+i\rho$ and $\bar w_b=z-i\rho$:
\begin{align}
  y^2 = (w - w_{b})(w - \bar{w}_b)\,,\qquad (w, y) &\in \mathbb{C}^2\,. 
\end{align}
The square-root structure appearing in \eqref{rpm-alg} is conveniently
encoded in the function $\mu:\Sigma_{w_b}\to\mathbb{C}$ defined by
\begin{align}
  \mu(w, y) &= w - z + y\,.
\end{align}
We denote the two branches of the square root by $y_\pm(w)$ and define them by
\begin{align}
    y_{\pm}=\pm \sqrt{(w - w_{b})(w - \bar{w}_b)}=\pm \sqrt{(z-w)^2+\rho^2}\,.
\end{align}
The corresponding functions $\mu_{\pm}=\mu(w,y_{\pm})$ are
\begin{align}
    \mu_{\pm}=w-z\pm \sqrt{(z-w)^2+\rho^2}\,.
\end{align}
They obey
\begin{align}
  \mu_{+} \mu_{-} &= -\rho^2\,,
\end{align}
and are related to the two branches of the coordinate-dependent spectral
parameter by
\begin{align}
    \la_+=-\frac{\mu_-}{\rho}\,,\qquad \la_-=-\frac{\mu_+}{\rho}\,.
\end{align}

\medskip

The Lax connection \eqref{BM-lax} defines the Breitenlohner--Maison (BM) linear system
\begin{align}\label{bm-eq}
    \partial_{\pm}\Phi(\rho,z,w)=\cL_{\pm}\Phi(\rho,z,w)\,.
\end{align}
For complex $w$, the wave function $\Phi$ takes values in the complexified group.
All derivatives on the orbit space are taken at fixed $w$.
The compatibility condition of this linear system is precisely the flatness condition \eqref{flat-lax}.

\subsection{The two sheets and their normalization}
\label{subsec:review-spectral-sheets}

The two sheets are labeled by $(0)$ and $(\infty)$, in order to distinguish the sheet labels from the light-cone indices $+$ and $-$.  We define
\begin{align}
 \delta=w-z\,,
\end{align}
and choose locally the branch of the square root such that
\begin{align}
 \sqrt{\delta^2+\rho^2}\sim\delta
 \qquad (\rho\to0)\,.
\end{align}
The corresponding values of $\mu$ and $\lambda$ on the two sheets are
\begin{align}
\begin{split}
 \mu_{(0)}&=\delta-\sqrt{\delta^2+\rho^2}\,,\qquad
 \lambda_{(0)}=-\frac{\mu_{(0)}}{\rho}\,,\\
 \mu_{(\infty)}&=\delta+\sqrt{\delta^2+\rho^2}\,,\qquad
 \lambda_{(\infty)}=-\frac{\mu_{(\infty)}}{\rho}\,.
\end{split}
 \label{eq:zero-infinity-sheets}
\end{align}
For $\delta\neq0$, their behavior as $\rho\to0$ is
\begin{align}
\begin{split}
 \mu_{(0)}&=-\frac{\rho^2}{2\delta}
 +\frac{\rho^4}{8\delta^3}+\cO(\rho^6)\,,\qquad
 \lambda_{(0)}=\frac{\rho}{2\delta}
 -\frac{\rho^3}{8\delta^3}+\cO(\rho^5)\,,\\
 \mu_{(\infty)}&=2\delta+\frac{\rho^2}{2\delta}
 -\frac{\rho^4}{8\delta^3}+\cO(\rho^6)\,,\qquad
 \lambda_{(\infty)}=-\frac{2\delta}{\rho}
 -\frac{\rho}{2\delta}+\cO(\rho^3)\,.
\end{split}
 \label{eq:zero-infinity-sheet-expansions}
\end{align}
Thus, the $(0)$ sheet is characterized by $\lambda\to0$, whereas the $(\infty)$ sheet is characterized by $|\lambda|\to\infty$, as $\rho\to0$ with $w-z\neq0$ fixed.  The two sheet values are related by the involution
\begin{align}
 \lambda_{(\infty)}=-\frac{1}{\lambda_{(0)}}\,,
 \qquad
 \mu_{(\infty)}=-\frac{\rho^2}{\mu_{(0)}}\,.
 \label{eq:sheet-involution}
\end{align}
In a local region with real $w>z$, the above choice of square-root branch gives
\begin{align}
 \lambda_{(0)}=\lambda_+
 =-\frac{\mu_-}{\rho}\,,\qquad
 \lambda_{(\infty)}=\lambda_-
 =-\frac{\mu_+}{\rho}\,.
 \label{eq:crossed-sheet-labels}
\end{align}
The labels $+$ and $-$ refer to a local choice of the sign of the square root and are therefore interchanged when the opposite local branch is chosen.  By contrast, the labels $(0)$ and $(\infty)$ are defined by the limiting behavior of $\lambda$ and hence unambiguously distinguish the small-$\lambda$ and large-$\lambda$ sheets in a given boundary patch.

\medskip

Let
\begin{align}
 \Phi_{(0)}(w;x)
 &=\cV(\lambda_{(0)}(w;x),x)\,,\qquad
 \Phi_{(\infty)}(w;x)
 =\cV(\lambda_{(\infty)}(w;x),x)\,,
 \qquad x=(\rho,z)\,.
\end{align}
These are the two branches of the solution of the BM linear system,
\begin{align}
 d\Phi_{(s)}
 =\cL^{\rm sc}(\lambda_{(s)})\Phi_{(s)}\,,
 \qquad s\in\{0,\infty\}\,,
 \label{eq:bm-two-sheet-system}
\end{align}
where $\cL^{\rm sc}$ denotes the Lax connection with components $\cL_\pm$ given in \eqref{BM-lax}. The solution on the small-$\lambda$ sheet is normalized by
\begin{align}
 \cV(\lambda,x)
 =V(x)+\lambda\cV^{(1)}(x)+\cO(\lambda^2)\,.
 \label{eq:bm-zero-normalization}
\end{align}
At fixed $x$, this specifies the normalization at $\lambda=0$. To use this normalization in the boundary limit $\rho\to0$ with $w-z\neq0$ fixed, the expansion must in addition be uniform on the chosen reference-axis patch. Under this assumption it applies to the $(0)$ sheet. The corresponding description on the $(\infty)$ sheet is obtained by an expansion in $1/\lambda$, or equivalently by using the sheet involution $\lambda_{(\infty)}=-1/\lambda_{(0)}$.

\medskip

It is convenient to pass to the gauge-transformed wave functions
\begin{align}
 \Psi_{(s)}=V^\natural\Phi_{(s)}\,.
 \label{eq:psi-two-sheets}
\end{align}
This transformation brings the BM linear system into the Zakharov--Mikhailov form. Indeed, using
\begin{align}
 dM\,M^{-1}
 =2V^\natural P^{(1)}(V^\natural)^{-1}\,,
\end{align}
the gauge-transformed connection becomes
\begin{align}
 \cL^{\rm ZM}_\pm
 &=\partial_\pm V^\natural(V^\natural)^{-1}
   +V^\natural\cL^{\rm sc}_\pm(V^\natural)^{-1}\no\\
 &=\frac{\partial_\pm M\,M^{-1}}{1\pm i\lambda}\,.
 \label{eq:review-sc-zm-gauge}
\end{align}
Upon using $\lambda=-\mu/\rho$, the two branches of the wave function therefore satisfy
\begin{align}
\begin{split}
 \partial_z\Psi_{(s)}
 &=\cA_z(\mu_{(s)})\Psi_{(s)}\,,\qquad
 \cA_z(\mu)
 =\frac{\rho^2\,\partial_zM\,M^{-1}
 -\rho\mu\,\partial_\rho M\,M^{-1}}
 {\mu^2+\rho^2}\,,\\
 \partial_\rho\Psi_{(s)}
 &=\cA_\rho(\mu_{(s)})\Psi_{(s)}\,,\qquad
 \cA_\rho(\mu)
 =\frac{\rho^2\,\partial_\rho M\,M^{-1}
 +\rho\mu\,\partial_zM\,M^{-1}}
 {\mu^2+\rho^2}\,.
\end{split}
 \label{eq:coset-zm-two-sheet-system}
\end{align}
Since $P^{(0)}$ and $P^{(1)}$ take values in $\mathfrak{sl}(3,\mathbb R)$, both the BM and ZM connections are traceless.  It follows from Liouville's formula that
\begin{align}
 \det\Phi_{(s)}=f_{(s)}(w)\,,\qquad
 \det\Psi_{(s)}=f_{(s)}(w)\,,
 \label{eq:coset-wavefunction-determinants}
\end{align}
where $f_{(s)}(w)$ is independent of the orbit-space coordinates. An $SL(3)$ normalization may therefore be chosen such that $f_{(s)}(w)=1$. 
In particular, unlike the corresponding BZ wave function for the full Killing Gram matrix, whose determinant contains a factor of $\mu$ by \eqref{eq:lt-bz-wavefunction-determinant}, the BM wave functions have determinants \eqref{eq:coset-wavefunction-determinants} that depend only on $w$.

\subsection{Monodromy matrix and canonical factorization}
\label{subsec:review-monodromy}

The generalized transpose on the loop group is obtained by combining the finite-dimensional generalized transpose $\natural$ with the sheet-exchange involution of the spectral curve~\cite{Breitenlohner:1986um,Katsimpouri:2012ky,Chakrabarty:2014ora}.
For a loop-group-valued function $\cV(\lambda,x)$, we define
\begin{align}
 \cV^{\natural(\infty)}(\lambda,x)
 \coloneqq \cV^\natural(-1/\lambda,x)\,.
 \label{eq:loop-natural-definition}
\end{align}
The argument $-1/\lambda$ implements the exchange of the two sheets, $\lambda_{(0)}\leftrightarrow\lambda_{(\infty)}$, while $\natural$ acts on the finite-dimensional $SL(3)$ matrix.

\medskip

The monodromy matrix is defined by
\begin{align}
 \cM(w)
 &=\Phi_{(\infty)}(w;x)^\natural\Phi_{(0)}(w;x)\no\\
 &=\Psi_{(\infty)}(w;x)^\natural
 M(x)^{-1}\Psi_{(0)}(w;x)\,.
 \label{eq:coset-bm-monodromy-definition}
\end{align}
Equivalently, introducing the normalized factor
\begin{align}
 X(\lambda,x)
 =V(x)^{-1}\cV(\lambda,x)
 =M(x)^{-1}\Psi(\lambda,x)\,,\qquad
 X(0,x)=\mathbf{1}\,,
 \label{eq:normalized-factor}
\end{align}
the monodromy matrix may be expressed directly in terms of the two normalized factors.

\medskip

The Lax connection in \eqref{eq:bm-two-sheet-system} satisfies the sheet-exchange relation
\begin{align}
 \cL^{\rm sc}(\lambda_{(\infty)})^\natural
 =-\cL^{\rm sc}(\lambda_{(0)})\,.
 \label{eq:lax-sheet-natural-relation}
\end{align}
Using
$d\Phi_{(s)}=\cL^{\rm sc}(\lambda_{(s)})\Phi_{(s)}$, we therefore find
\begin{align}
 d\cM(w)
 &=
 d\Phi_{(\infty)}^\natural\,\Phi_{(0)}
 +\Phi_{(\infty)}^\natural\,d\Phi_{(0)}\no\\
 &=
 \Phi_{(\infty)}^\natural
 \left[
 \cL^{\rm sc}(\lambda_{(\infty)})^\natural
 +\cL^{\rm sc}(\lambda_{(0)})
 \right]\Phi_{(0)}
 =0\,.
 \label{eq:monodromy-coordinate-independence}
\end{align}
Thus, $\cM$ is independent of the orbit-space coordinates $x=(\rho,z)$ and depends only on the constant spectral parameter $w$.

\medskip

We further require $\Phi_{(0)}$ and $\Phi_{(\infty)}$ to be the two branches of a single normalized wave function on the spectral curve, with coincident limiting values at the branch points. Under this matching condition, evaluation at a branch point, where the two sheets meet, gives
\begin{align}
 \cM(w)^\natural=\cM(w)\,,\qquad
 \det\cM(w)=1\,.
 \label{eq:monodromy-coset-properties}
\end{align}
The determinant condition follows from the $SL(3)$ normalization of the wave functions.
We emphasize that the coordinate independence of $\cM$ alone does not imply the $\natural$-symmetry condition when the two solutions are normalized independently.

\medskip

Provided that a canonical Riemann--Hilbert factorization exists, the monodromy matrix admits the factorization
\begin{align}
 \cM\bigl(w(\lambda,x)\bigr)
 =X(-1/\lambda,x)^\natural M(x)X(\lambda,x)\,.
 \label{eq:coset-bm-canonical-factorization}
\end{align}
Here, the constant spectral parameter $w$ is related to the coordinate-dependent spectral parameter $\lambda$ by
\begin{align}
 w=z+\frac{\rho}{2}\left(\lambda^{-1}-\lambda\right)\,.
\end{align}
The two factors involving $X$ carry the dependence on $\lambda$, and we normalize $X$ by $X(0,x)=\mathbf{1}$. We assume that the monodromy matrix admits a canonical Riemann--Hilbert factorization at the chosen point $x$. Once the factorization is known, we can read off the coset matrix $M(x)$ as the factor that is independent of $\la$. The conditions $\det\cM=1$ and $\cM^\natural=\cM$ alone do not guarantee that such a factorization exists. A factorization that exists at one point may fail elsewhere in the orbit space, and the regularity of the reconstructed spacetime must be checked separately. For the factorization procedure, see Refs.~\cite{Katsimpouri:2012ky, Chakrabarty:2014ora}. For the precise analytic conditions and examples where the factorization fails, see Secs.~2--4 of Ref.~\cite{Camara:2024ham}.

\subsection{Substitution rule}
\label{subsec:reference-axis-substitution}

The factorization described above allows us to reconstruct the coset matrix from the monodromy matrix. Conversely, the values of the coset matrix on either semi-infinite axis determine the monodromy matrix through a relation known as the substitution rule \cite{Breitenlohner:1986um,Chakrabarty:2014ora}. Here we give only a brief outline of its derivation, taking the regular left semi-infinite axis as our reference axis. A more detailed discussion can be found in \cite{Breitenlohner:1986um,Chakrabarty:2014ora,Camara:2017hez}.

\medskip

We first derive the monodromy matrix from the regular left semi-infinite reference axis. We choose a semicircle of radius $R>0$ large enough to enclose all finite endpoints and finite rods, and use its left exterior interval as the reference axis. On $I_{\rm ref}=(-\infty,-R)\subset I_L$, the coset matrix is assumed to have the regular limit
\begin{align}
 M(\rho,z)=M_0(z)+\cO(\rho^2)\,,\qquad
 \det M_0(z)=1\,.
 \label{eq:reference-axis-regularity}
\end{align}
Here $M_L(z)=M_0(z)=V_0(z)^{\natural}V_0(z)$, with a finite coset representative $V_0(z)$. We assume the small-$\lambda$ normalization \eqref{eq:bm-zero-normalization} is uniform on this reference-axis patch. Away from $w=z$, the boundary equations derived below imply
\begin{align}
\begin{split}
 \Phi_{(0)}(w;0,z)&=V_0(z)C_{(0)}(w)\,,\\
 \Phi_{(\infty)}(w;0,z)&=
 \bigl(V_0(z)^{\natural}\bigr)^{-1}C_{(\infty)}(w)\,.
 \end{split}
 \label{eq:reference-axis-phi-solutions}
\end{align}
At fixed $w\ne z$, Eq.~\eqref{eq:bm-zero-normalization} gives $\Phi_{(0)}(w;0,z)=V_0(z)$ because $\lambda_{(0)}\to0$ as $\rho\to0$. Comparison with \eqref{eq:reference-axis-phi-solutions} then leads to $C_{(0)}(w)=\mathbf{1}$.

\medskip

For fixed $z\in I_{\rm ref}$ and $\rho>0$, the two branches $\Phi_{(0)}$ and $\Phi_{(\infty)}$ of the wave function agree at the branch point $w=z+i\rho$. As $\rho\to0$, this branch point approaches $w=z$. We assume that, for each branch, following the branch point to the axis gives the same finite limit as first taking $\rho\to0$ at fixed $w\ne z$ and then taking $w\to z$. 
Since the two branches agree at the branch point for every $\rho>0$, their limits on the axis also agree. Using \eqref{eq:reference-axis-phi-solutions} and $C_{(0)}(w)=\mathbf{1}$, we therefore obtain, at $w=z$,
\begin{align}
 V_0(w)=\bigl(V_0(w)^{\natural}\bigr)^{-1}
 C_{(\infty)}(w)\,.
\end{align}
Hence
\begin{align}
 C_{(\infty)}(w)=V_0(w)^{\natural}V_0(w)=M_0(w)=M_L(w)\,,
\end{align}
and \eqref{eq:coset-bm-monodromy-definition} yields the substitution rule \cite{Breitenlohner:1986um} (see also \cite{Chakrabarty:2014ora})
\begin{align}
 \cM(w)=M_L(z)\big|_{z=w}\,,
 \qquad w<-R\,.
 \label{eq:coset-substitution-rule}
\end{align}
The result is then analytically continued in $w$. If both sides can be extended meromorphically from the interval $w<-R$ to a common connected region of the complex $w$-plane, the identity theorem implies that they agree throughout that region.

\subsubsection*{The right semi-infinite axis}

The same monodromy matrix can be compared with the regular right exterior interval $z>R$ on $I_R$. Near $\rho=0$, we write
\begin{align}
 M(\rho,z)=M_R(z)+\cO(\rho^2)\,,\qquad
 \det M_R(z)=1\,,\qquad z>R\,,
 \label{eq:right-reference-axis-regularity}
\end{align}
and assume that $M_R$ is finite and invertible. For fixed real $w$ and fixed $\rho>0$, the two branches $\lambda_+$ and $\lambda_-$ defined in \eqref{rpm-alg} satisfy
\begin{align}
 z\to-\infty:&\qquad \lambda_+\to0\,,\quad
 |\lambda_-|\to\infty\,,\no\\
 z\to+\infty:&\qquad |\lambda_+|\to\infty\,,\quad
 \lambda_-\to0\,.
 \label{eq:global-sheet-exchange-at-infinity}
\end{align}
Thus $\lambda_+$ approaches zero as $z\to-\infty$, while $\lambda_-$ approaches zero as $z\to+\infty$.
To apply the same argument on $I_R$, we exchange the branches by setting $\lambda'=-1/\lambda$ and impose the normalization at $\lambda'=0$.

\medskip

The required renormalization follows from the canonical factorization \eqref{eq:coset-bm-canonical-factorization}. The coset matrix and monodromy matrix are assumed to approach the same constant matrix $Y$ at spatial infinity and spectral infinity, respectively,
\begin{align}
 M(x)\longrightarrow Y\,,\qquad
 \cM(w)\longrightarrow Y\,,\qquad
 Y^{\natural}=Y\,.
 \label{eq:right-axis-asymptotic-normalization}
\end{align}
We further assume that the factorized expression \eqref{eq:coset-bm-canonical-factorization} can be analytically continued to a neighborhood of $\lambda=\infty$ and that $X(\lambda,x)$ converges to an invertible matrix $X_\infty(x)$ as $\lambda\to\infty$. For fixed $x=(\rho,z)$ with $\rho>0$, $w$ tends to infinity as $\lambda\to0$. In this limit, Eq.~\eqref{eq:coset-bm-canonical-factorization} gives
\begin{align}
 X_{\infty}(x)=M(x)^{-1}Y\,.
 \label{eq:X-infinity-from-Y}
\end{align}
Since $w$ is unchanged under $\lambda'=-1/\lambda$, the factorized expression \eqref{eq:coset-bm-canonical-factorization} becomes
\begin{align}
 \cM\bigl(w(\lambda',x)\bigr)
 &=\cM\bigl(w(-1/\lambda',x)\bigr)\no\\
 &=X(\lambda',x)^\natural\,M(x)\,X(-1/\lambda',x)\,.
 \label{eq:fac-another}
\end{align}
As $\lambda'\to0$, the rightmost factor approaches $X_\infty(x)$. We therefore normalize it by defining
\begin{align}
 \widetilde X(\lambda',x)
 =X_{\infty}(x)^{-1}X(-1/\lambda',x)\,,\qquad
 \widetilde X(0,x)=\mathbf{1}\,.
 \label{eq:sheet-exchanged-normalized-factor}
\end{align}
The middle factor in \eqref{eq:fac-another} can be written as
\begin{align}
 \widetilde M(x)
 =X_{\infty}(x)^{\natural}M(x) X_{\infty}(x)
 =Y M(x)^{-1}Y\,,
 \label{eq:sheet-exchanged-coset-matrix}
\end{align}
where we used Eq.~\eqref{eq:X-infinity-from-Y}.
Under the same assumptions as on $I_L$, we apply the argument leading to Eq.~\eqref{eq:coset-substitution-rule} to $\widetilde M$ on $I_R$. Evaluating $\widetilde M$ at $\rho=0$ and $z=w$ gives
\begin{align}
 \cM(w)
 &=Y\left.M_R(z)^{-1}\right|_{z=w}Y\,,
 \qquad w>R\,,
\end{align}
or equivalently
\begin{align}
     \left.M_R(z)\right|_{z=w}
 &=Y\cM(w)^{-1}Y\,.
 \label{eq:coset-right-axis-substitution}
\end{align}
Both expressions are subsequently continued meromorphically in $w$.

\subsection{Asymptotic behaviour of monodromy matrix}
\label{subsec:review-asymptotic-flatness}

In Weyl--Papapetrou coordinates, the left semi-infinite axis is given by $\rho=0$ and $z=-r^2/2+\cO(1)$, so that spatial infinity along this axis corresponds to $z\to-\infty$.
The substitution rule \eqref{eq:coset-substitution-rule} identifies the monodromy matrix with the coset matrix restricted to the left reference axis, followed by meromorphic continuation in $w$.
Consequently, the large-$w$ behavior of the monodromy matrix is determined by the asymptotic expansion of the coset matrix along the reference axis.
For an asymptotically flat solution satisfying $M\to Y$ at spatial infinity, we write
\begin{align}
 \cM(w)=Y+\frac{\cQ}{w}+\cO(w^{-2})\,.
 \label{eq:coset-monodromy-large-w}
\end{align}
Here $\cQ$ denotes the coefficient of $1/w$ in the large-$w$ expansion of $\cM(w)$. The conditions $\cM^\natural=\cM$ and $\det\cM=1$ imply
\begin{align}
 \cQ^\natural=\cQ\,,\qquad
 \Tr\!\left(Y^{-1}\cQ\right)=0\,.
\end{align}
Since the substitution rule sets $w=z=-r^2/2$ on the left reference axis, $\cQ$ encodes the leading $r^{-2}$ correction to the coset matrix in this frame.

\medskip

The physical conserved charges are determined by the asymptotic expansion of the five-dimensional metric.
These asymptotic data are encoded in the coset matrix and hence, through the substitution rule, in the Laurent coefficients of the monodromy matrix. 
Certain components of $\cQ$ can therefore be related to the ADM mass and Komar angular momenta once the explicit reduction map and asymptotic normalization have been specified.
However, $\cQ$ itself should not be identified directly with a matrix of physical charges, since it also contains contributions associated with the choice of reduction frame and its normalization.

\medskip

This is already apparent for five-dimensional Minkowski spacetime. Applying the substitution rule \eqref{eq:coset-substitution-rule} to the coset matrix \eqref{eq:minkowski-coset-matrix} gives
\begin{align}
 \cM_{\rm Mink}(w)
 =Y-\frac{2\ell^2}{w}E_{11}\,.
 \label{eq:minkowski-monodromy-matrix}
\end{align}
Thus, even Minkowski spacetime has a nonvanishing first Laurent coefficient,
\begin{align}
 \cQ_{\rm Mink}=-2\ell^2E_{11}\,,
\end{align}
which depends explicitly on the arbitrary length scale $\ell$, whereas all ADM and Komar charges vanish.  This example shows that the physical charges cannot, in general, be read off directly from the individual components of $\cQ$ without first subtracting the background contribution and specifying the global reduction frame and normalization.

\section{General formula of monodromy matrix from the BM linear system}
\label{sec:direct-bm-rod-monodromy}

In this section, we construct the monodromy matrix directly from the extended rod data introduced in Section~\ref{subsec:rod-conf}. In Sec.~\ref{subsec:bmrod-endpoint-data}, we specify the required rod data and present a practical five-step procedure for constructing the monodromy matrix. 
In Sec.~\ref{subsec:bmrod-derivation}, we derive the resulting product formula directly from the BM linear system by analyzing the transport of the wave function across successive rod endpoints. 
In Sec.~\ref{subsec:bmrod-singular-charts}, we derive a regular form of the product formula that remains algebraically well defined when the chosen reduction direction becomes singular. 
In Sec.~\ref{subsec:bmrod-pole-structure}, we analyze the pole and residue structure of the resulting monodromy matrix and clarify the scope of the construction. 
Finally, in Sec.~\ref{subsec:bmrod-smarr}, we relate the large-$w$ asymptotics of the monodromy matrix to the ADM mass and derive the five-dimensional vacuum Smarr relation.

\subsection{Practical construction in five steps}
\label{subsec:bmrod-endpoint-data}

We first list the required data and present a practical five-step procedure for constructing the monodromy matrix. 
We then derive the resulting product formula from the BM linear system by relating the solutions on adjacent rods through the transport across their common endpoints.

\medskip

\begin{table}[htbp]
\centering
\small
\begin{tabular}{@{}p{0.23\linewidth}p{0.70\linewidth}@{}}
\hline
Object & Data to specify  \\
\hline
Rod configuration & Ordered endpoints $z_i$, rod types and components $(v_a^0,v_a^1,v_a^2)$  \\[2mm]
Axis bases & Integral complements $u_a$ with $\det(u_a,v_a)=\pm1$  \\[2mm]
Finite axes & $\Delta b_0^a,\Delta b_1^a$, or the corresponding fluxes $\mathcal G_\mu[C_a]$ \\[2mm]
Horizons & Angular velocities $\Omega_a^1,\Omega_a^2$ and differences $\Delta s_i^a=4J_i^a/\pi$ \\
\hline
\end{tabular}
\caption{Rod data required to compute the monodromy matrix. The finite rods are labeled by $a=2,\ldots,N$. The values of $\chi_2$ and $\chi_3$ at each rod endpoint are computed in Step~3.}
\label{tab:bmrod-input-data}
\end{table}

\medskip

The procedure below determines the endpoint values of the dual scalars $\chi_2$ and $\chi_3$ from the extended rod data and constructs the monodromy matrix without solving the boundary value problem for the spacetime metric. The relations derived in Section~\ref{subsec:rod-conf} determine the changes in these scalars across each finite rod in terms of the gravitational fluxes, angular momenta, angular velocities, and rod lengths. These increments are then used to determine the endpoint values in a common scalar gauge and to construct the endpoint transfer matrices whose ordered product yields the monodromy matrix. In Section~\ref{subsec:bmrod-derivation}, we derive this construction directly from the BM linear system by analyzing the transport of the wave function across successive rod endpoints and show how the common additive constants in $\chi_2$ and $\chi_3$ are fixed. The endpoint-transport argument and the fixing of the common scalar gauge are given in detail in Appendices~\ref{sec:bmrod-endpoint-transport-proof} and~\ref{subsec:bmrod-common-gauge-derivation}, respectively.

\subsubsection*{Step 1: Convert the rod directions}

For each of the $N+1$ rods, we express the corresponding rod vector in terms of the Killing vector fields $m_+$, $k$, and $m_-$ as
\begin{align}
 v_a
 &=v_a^0k+v_a^1m_1+v_a^2m_2\no\\
 &=\ell(v_a^1+v_a^2)m_+
   +v_a^0k
   +(v_a^2-v_a^1)m_-\,.
 \label{eq:rod-expansion}
\end{align}
We collect the components along the two reduction directions $(m_+,k)$ into the two-component vector $\mathbf r_a$ and denote the component along the remaining direction $m_-$ by $\omega_a$:
\begin{align}
 \mathbf r_a
 &=
 \begin{pmatrix}
  \ell(v_a^1+v_a^2)\\
  v_a^0
 \end{pmatrix}\,,
 \qquad
 \omega_a=v_a^2-v_a^1\,.
 \label{eq:bmrod-direction-data}
\end{align}
For an axis rod, $v_a^0=0$, whereas for a horizon rod,
\begin{align}
 (v_a^0,v_a^1,v_a^2)
 =(1,\Omega_a^1,\Omega_a^2)\,.
\end{align}
When $\omega_a\neq0$, the corresponding constant Kaluza--Klein vector is
\begin{align}
 \boldsymbol a_a
 &=-\frac{\mathbf r_a}{\omega_a}\,,
 \qquad
 \boldsymbol a_L=
 \begin{pmatrix}
  -\ell\\
  0
 \end{pmatrix}\,,
 \qquad
 \boldsymbol a_R=
 \begin{pmatrix}
  \ell\\
  0
 \end{pmatrix}\,.
 \label{eq:bmrod-constant-kk-data}
\end{align}
Here $\boldsymbol a=(a^+,a^t)^T$ denotes the two-component Kaluza--Klein vector associated with the reduction directions $(m_+,k)$, and $\boldsymbol a_a=\left.\boldsymbol a\right|_{I_a}$ is its constant value on the rod $I_a$. 

\medskip

The expression \eqref{eq:bmrod-constant-kk-data} for $\boldsymbol a_a$ applies only when $\omega_a\neq0$. If $\omega_a=0$ on a finite rod, $\boldsymbol a_a=-\mathbf r_a/\omega_a$ is not defined in this reduction chart. In that case, we retain the corresponding vector $\mathbf r_a$ and proceed with Steps~2--4, which do not require division by $\omega_a$. In Step~5, the monodromy matrix is then evaluated using the regular product formula \eqref{eq:bmrod-regular-main-product} instead of \eqref{eq:bmrod-main-product}. The exterior vectors $\boldsymbol a_L$ and $\boldsymbol a_R$ remain well defined.

\subsubsection*{Step 2: Differences in the twist potentials on finite rods}

For each finite rod $I_a$, $a=2,\ldots,N$, we compute the changes in the dual scalars $\chi_2$ and $\chi_3$ between its two endpoints.  We define the differences in the direction of increasing $z$ and combine \eqref{eq:rod-axis-dual-scalar-jumps} and \eqref{eq:rod-horizon-dual-scalar-jumps} into the compact form
\begin{align}
 \begin{pmatrix}
  \Delta\chi_2^a\\
  \Delta\chi_3^a
 \end{pmatrix}
 =\omega_a\mathbf d_a\,,
 \qquad
 \mathbf d_a=
 \begin{pmatrix}
  d_{2,a}\\
  d_{3,a}
 \end{pmatrix},
 \qquad
 \Delta\chi_j^a
 =\chi_j(0,z_a)-\chi_j(0,z_{a-1})\,.
 \label{eq:bmrod-dual-scalar-increment}
\end{align}
For the two types of finite rods, the vector $\mathbf d_a$ is given directly by
\begin{empheq}[left={\mathbf d_a=\empheqlbrace}]{align}
&
\begin{pmatrix}
\dfrac{c_a\Delta b_1^a-2d_a l_a}{2\ell}\\[2mm]
\dfrac{\Delta b_0^a}{2\ell}
\end{pmatrix},
\qquad
I_a\ \text{an axis rod},
\label{eq:bmrod-axis-increment}
\\[6mm]
&
\begin{pmatrix}
\dfrac{\Delta s_1^a+\Delta s_2^a}{4\ell^2}\\[2mm]
-\dfrac{\Omega_a^1\Delta s_1^a
+\Omega_a^2\Delta s_2^a+2l_a}{2\ell}
\end{pmatrix},
\qquad
I_a\ \text{a horizon rod}.
\label{eq:bmrod-horizon-increment}
\end{empheq}
These expressions remain well defined even when $\omega_a=0$. Here $l_a=z_a-z_{a-1}$ is the length of the rod $I_a$. For an axis rod, the coefficients $\epsilon_a$, $c_a$, and $d_a$ appearing above are defined by \eqref{eq:bmrod-axis-expansion} as
\begin{align}
 \epsilon_a&=\det A_a=\pm1\,,\qquad
 m_+=c_a u_a+d_a v_a\,,\qquad
 c_a=\frac{\omega_a}{2\ell\epsilon_a}\,,\qquad
 d_a=\frac{u_a^1-u_a^2}{2\ell\epsilon_a}\,.
 \label{eq:bmrod-axis-coefficients}
\end{align}
The quantities entering these expressions have a direct geometric interpretation. On a finite axis rod,
$
 \Delta b_\mu^a=\mathcal G_\mu[C_a]\,,
$
where $\mathcal G_\mu[C_a]$ is the corresponding gravitational flux.
On a horizon rod,
$
 \Delta s_i^a=4J_i^a/\pi\,,
$
where $J_i^a$ is the Komar angular momentum of that horizon component. Thus, the increments of the dual scalars required in the subsequent steps are determined entirely by the extended rod data.

\subsubsection*{Step 3. Endpoint potentials}

We now determine the values of the dual scalars at all rod endpoints. At each endpoint $z_i$, we collect these values into the vector
\begin{align}
 \boldsymbol\chi_i
 &=
 \begin{pmatrix}
  \chi_{2,i}\\
  \chi_{3,i}
 \end{pmatrix}
 =
 \begin{pmatrix}
  \chi_2(0,z_i)\\
  \chi_3(0,z_i)
 \end{pmatrix}\,.
 \label{eq:bmrod-endpoint-twists}
\end{align}
The increments obtained in Step~2 determine the endpoint values up to a common pair of integration constants in $\chi_2$ and $\chi_3$. As shown in Section~\ref{subsec:bmrod-derivation}, these constants are fixed by requiring the symmetric monodromy matrix $\mathcal H(w)=\eta\mathcal M(w)$ to be symmetric. In the resulting common scalar gauge, the values at the first endpoint $z_1$ are
\begin{align}
\begin{split}
 \chi_{2,1}
 &=-\sum_{a=2}^N
 \left(
 v_a^2d_{2,a}
 +\frac{v_a^0d_{3,a}}{4\ell}
 \right)\,,\\
 \chi_{3,1}
 &=-\sum_{a=2}^N v_a^2d_{3,a}\,.
\end{split}
 \label{eq:bmrod-direct-initial-twist}
\end{align}
The values at the remaining endpoints are then obtained recursively from
\begin{align}
 \boldsymbol\chi_a
 =\boldsymbol\chi_{a-1}+\omega_a\mathbf d_a\,,
 \qquad a=2,\ldots,N\,.
 \label{eq:bmrod-endpoint-recursion}
\end{align}
Thus, once the finite-rod data in Step~2 have been specified, all endpoint values of $\chi_2$ and $\chi_3$ are determined in the common scalar gauge. A detailed derivation of \eqref{eq:bmrod-direct-initial-twist} is given in Appendix~\ref{subsec:bmrod-common-gauge-derivation}. For $N=1$, the sums are empty and hence $\boldsymbol\chi_1=0$.

\subsubsection*{Step 4: Form the endpoint matrices and their ordered product}

We first consider the case in which $\omega_a\neq0$ on every rod.  At each endpoint $z_i$, we define
\begin{align}
 Q_i=
 \begin{pmatrix}
  1\\
  \boldsymbol\chi_i
 \end{pmatrix}\,,
 \qquad
 \Delta\boldsymbol a_i
 =\boldsymbol a_{i+1}-\boldsymbol a_i\,.
\label{eq:bmrod-endpoint-data}
\end{align}
Thus, $\Delta\boldsymbol a_i$ is the difference between the values of the Kaluza--Klein vector on the rods immediately to the right and left of $z_i$.  The endpoint vector $Q_i$ contains the physical values of the dual scalars at $z_i$ determined in Step~3; these values should not be confused with those obtained by evaluating a meromorphic continuation of the left-axis fields at an endpoint lying on another physical rod.

\medskip

For each endpoint $z_i$, $i=1,\ldots,N$, we define the transfer matrix
$\mathsf T_i(w)$ by
\begin{align}
 \mathsf T_i(w)
 &=\mathbf{1}_3-\frac{\mathsf N_i}{w-z_i}\,,\qquad
 \mathsf N_i
 =\ell Q_i
 \begin{pmatrix}
 -\boldsymbol\chi_i^T\Delta\boldsymbol a_i&
 \Delta\boldsymbol a_i^T
 \end{pmatrix}\,.
 \label{eq:bmrod-endpoint-matrices}
\end{align}
The row vector appearing in $\mathsf N_i$ annihilates $Q_i= (1,\boldsymbol\chi_i^T)^T$:
\begin{align}
 \begin{pmatrix}
 -\boldsymbol\chi_i^T\Delta\boldsymbol a_i&
 \Delta\boldsymbol a_i^T
 \end{pmatrix}
 Q_i=0\,.
\end{align}
It follows immediately that\footnote{Since $\mathsf N_i$ is a $3\times3$ matrix satisfying $\mathsf N_i^2=0$, its rank is at most one. To prove equality, it suffices to show that $\Delta\boldsymbol a_i\neq0$. Since $\mathsf N_i$ is a $3\times3$ matrix satisfying $\mathsf N_i^2=0$, its rank is at most one. To prove equality, it suffices to show that $\Delta\boldsymbol a_i\neq0$.
In the Hopf basis $(m_+,k,m_-)$, \eqref{eq:rod-expansion} and \eqref{eq:bmrod-direction-data} give $v_a=(\mathbf r_a^T,\omega_a)^{T}$. Using \eqref{eq:bmrod-constant-kk-data}, we obtain
\begin{align}
    \frac{v_a}{\omega_a}
=\begin{pmatrix}\mathbf r_a/\omega_a\\ 1\end{pmatrix}
=\begin{pmatrix}-\boldsymbol a_a\\ 1\end{pmatrix}\,,
\qquad a=i,i+1\,.
\end{align}
If $\Delta\boldsymbol a_i=0$, then $\boldsymbol a_i=\boldsymbol a_{i+1}$ would imply $v_i/\omega_i=v_{i+1}/\omega_{i+1}$. The adjacent rod vectors would therefore be proportional, contradicting their linear independence at $z_i$. Hence $\Delta\boldsymbol a_i\neq0$. This means that the image of $\mathsf N_i$ defined in \eqref{eq:bmrod-endpoint-matrices} is spanned by $Q_i$. As $Q_i\neq0$, we obtain $\operatorname{rank}\mathsf N_i=1$.}
\begin{align}
 \mathsf N_i^2=0\,,\qquad
 \operatorname{rank}\mathsf N_i=1\,,\qquad
 \det\mathsf T_i(w)=1\,.
 \label{eq:bmrod-nilpotency}
\end{align}
The monodromy matrix is then obtained as the ordered product
\begin{align}
 \cM(w)
 =\eta\,\mathsf T_1(w)\cdots\mathsf T_N(w)H_\infty\,,
 \label{eq:bmrod-main-product}
\end{align}
where the endpoint factors are ordered with increasing $i$, from left to right along the $z$-axis, and
\begin{align}
 \eta&=\operatorname{diag}(1,-1,1)\,,\qquad
 H_\infty=\eta Y=
 \begin{pmatrix}
 0&1&0\\
 1&0&0\\
 0&0&1
 \end{pmatrix}.
 \label{eq:bmrod-recipe-constants}
\end{align}
The ordering of the factors and the product formula \eqref{eq:bmrod-main-product} are derived directly from the BM linear system in Section~\ref{subsec:bmrod-derivation}. The remaining constraints on the rod data are imposed through the symmetry condition in Step~5.

\medskip

If $\omega_a=0$ on one or more finite rods, the individual quantities $\boldsymbol a_a$ and the corresponding endpoint matrices constructed from them are singular and should not be evaluated separately.  Instead, using the endpoint potentials obtained in Step~3, we form the regular combined factors $\mathsf B_L$, $\mathsf W_a$, and $\mathsf B_R$ introduced in Section~\ref{subsec:bmrod-singular-charts}, and compute the monodromy matrix from the regular product formula \eqref{eq:bmrod-regular-main-product}. The resulting matrix is then subject to the same consistency conditions imposed in Step~5, together with the continuation assumptions discussed in that subsection.

\subsubsection*{Step 5: Impose the remaining consistency conditions}

The symmetric monodromy matrix $\cH=\eta\cM$ must satisfy
\begin{align}
 \cH(w)^T=\cH(w)\,.
\end{align}
For the product constructed in Step~4, this condition becomes
\begin{align}
 \bigl[\mathsf T_1(w)\cdots\mathsf T_N(w)H_\infty\bigr]^T
 =
 \mathsf T_1(w)\cdots\mathsf T_N(w)H_\infty\,.
 \label{eq:bmrod-symmetry-condition}
\end{align}
This requirement imposes algebraic constraints on the extended rod data.
Once \eqref{eq:bmrod-symmetry-condition} is satisfied, the monodromy matrix
\eqref{eq:bmrod-main-product} obeys
\begin{align}
 \cM(w)^\natural=\cM(w)\,.
 \label{eq:bmrod-coset-properties}
\end{align}
The remaining algebraic conditions,
\begin{align}
 \det\cM(w)=1\,,\qquad
 \lim_{w\to\infty}\cM(w)=Y\,,
\end{align}
follow directly from $\det\mathsf T_i(w)=1$, $\mathsf T_i(w)\to\mathbf1_3$ as $w\to\infty$, and $H_\infty=\eta Y$.

\medskip

These conditions ensure that the resulting rational matrix has the required algebraic symmetry, unimodularity, and asymptotic normalization. 
For arbitrary input data, these conditions alone do not guarantee that the matrix admits a canonical Riemann–Hilbert factorization or that the reconstructed spacetime is globally regular. Both issues must be examined separately.

\subsection{Derivation from the BM linear system}
\label{subsec:bmrod-derivation}

The construction follows from three facts: $\widehat\Psi_{(\infty)}$ is constant in the interior of each regular rod, its values on either side of an endpoint are related by a single matrix factor, and the normalization on the two axis rods extending to infinity fixes the resulting matrix product. We explain this argument below. 

\medskip

The arguments on each rod and across each endpoint assume $\omega_a\ne0$. Section~\ref{subsec:bmrod-singular-charts} discusses choices of reduction directions for which this condition fails. We first take $\operatorname{Im}w\ne0$ and work in a fixed domain of the covering space associated with the spectral parameter, with contours that avoid the branch locus. We then extend the resulting rational identities by analytic continuation in $w$.

\subsubsection*{Two-component Kaluza–Klein vector on each rod}

We first derive the relation \eqref{eq:bmrod-constant-kk-data} used in Step~1, which expresses the two-component Kaluza--Klein vector $\boldsymbol a=(a^+,a^t)^T$ on each rod in terms of the components of the corresponding rod vector in the Hopf-adapted basis $(m_+,k,m_-)$.

\medskip

Let $G$ denote the Gram matrix of the Killing vector fields in the ordered basis $(k,m_1,m_2)$, with $\det G=-\rho^2$. The change of basis defined in \eqref{eq:review-hopf-killing-directions} gives
\begin{align}
 G^H=SGS^T,\qquad
 S=\begin{pmatrix}
 0&\dfrac{1}{2\ell}&\dfrac{1}{2\ell}\\
 1&0&0\\
 0&-\dfrac12&\dfrac12
 \end{pmatrix}.
\end{align}
Since $\det S=-1/(2\ell)$, it follows that
\begin{align}
 \det G^H=(\det S)^2\det G
 =-\frac{\rho^2}{4\ell^2}\,.
 \label{detGh}
\end{align}
We decompose $G^H$ with respect to the splitting $(m_+,k)\oplus(m_-)$ as
\begin{align}
 G^H=
 \begin{pmatrix}
 \widetilde g&\boldsymbol b\\
 \boldsymbol b^T&\gamma
 \end{pmatrix},
 \qquad
 \boldsymbol b=
 \begin{pmatrix}
 g(m_+,m_-)\\
 g(k,m_-)
 \end{pmatrix},
 \qquad
 \gamma=g(m_-,m_-)\,.
 \label{gh-block}
\end{align}
On a patch where $\Delta_{\rm KK}=-\det\widetilde g\ne0$, we define the two-component Kaluza--Klein vector by
\begin{align}
 \boldsymbol a=\widetilde g^{-1}\boldsymbol b\,.
\end{align}
Using the block determinant formula together with \eqref{detGh}, we find
\begin{align}
 \det G^H
 &=\det\widetilde g\,
 \left(\gamma-\boldsymbol b^T\widetilde g^{-1}\boldsymbol b\right)
 \nonumber\\
 &=-\Delta_{\rm KK}
 \left(\gamma-\boldsymbol a^T\widetilde g\boldsymbol a\right)
 =-\frac{\rho^2}{4\ell^2}\,.
\end{align}
It follows that
\begin{align}
 \gamma=\boldsymbol a^T\widetilde g\boldsymbol a
 +\frac{\rho^2}{4\ell^2\Delta_{\rm KK}}\,.
\end{align}
Substituting this expression together with $\boldsymbol b=\widetilde g\boldsymbol a$ into \eqref{gh-block}, we obtain
\begin{align}
 G^H=
 \begin{pmatrix}
 \widetilde g&\widetilde g\boldsymbol a\\
 \boldsymbol a^T\widetilde g&
 \boldsymbol a^T\widetilde g\boldsymbol a+
 \dfrac{\rho^2}{4\ell^2\Delta_{\rm KK}}
 \end{pmatrix}.
 \label{eq:bmrod-kk-block}
\end{align}

\medskip

On the rod $I_a$, the rod vector lies in the kernel of the Killing Gram matrix. In the Hopf-adapted basis, its components are $(\mathbf r_a,\omega_a)$, as defined in \eqref{eq:bmrod-direction-data}, and hence
\begin{align}
 G^H(0,z)
 \begin{pmatrix}
  \mathbf r_a\\
  \omega_a
 \end{pmatrix}
 =0\,,
 \qquad z\in I_a\,.
\end{align}
Using \eqref{eq:bmrod-kk-block}, the first two components of this kernel condition give
\begin{align}
 \left.
 \widetilde g\bigl(\mathbf r_a+\omega_a\boldsymbol a\bigr)
 \right|_{I_a}=0\,.
 \label{eq:bmrod-kk-kernel}
\end{align}
For $\omega_a\ne0$, the block $\widetilde g$ is nondegenerate in the interior of the rod, and therefore
\begin{align}
 \left.\boldsymbol a\right|_{I_a}
 =-\frac{\mathbf r_a}{\omega_a}\,,
\end{align}
which is precisely the relation used in Step~1.

\subsubsection*{BM linear system and rod-interior solutions}

We now analyze the BM linear system in the interior of each rod. For this purpose, it is convenient to work with the symmetric matrix $H=\eta M$ and to introduce the corresponding wave function and current,
\begin{align}
 \widehat\Psi=\eta\Psi\,,\qquad
 \mathsf J=\dd H\,H^{-1}\,.
 \label{eq:bmrod-symmetric-wavefunction}
\end{align}
With the Hodge-star convention
$\star_2\dd\rho=\dd z$ and $\star_2\dd z=-\dd\rho$, the BM linear system takes the form
\begin{align}
 \dd\widehat\Psi
 &=\cA\widehat\Psi\,,\qquad
 \cA=
 \frac{\rho^2\mathsf J-\mu\rho\star_2\mathsf J}
 {\mu^2+\rho^2}\,.
 \label{eq:bmrod-symmetric-connection}
\end{align}
The corresponding symmetric-frame monodromy matrix is
\begin{align}
 \cH(w)
 &=\eta\cM(w)
 =\widehat\Psi_{(\infty)}^T H^{-1}
 \widehat\Psi_{(0)}\,.
 \label{eq:bmrod-symmetric-monodromy}
\end{align}
Here, $(0)$ and $(\infty)$ denote the local small- and large-$\lambda$
branches defined in \eqref{eq:zero-infinity-sheets}.

\medskip

Consider an axis rod or a nondegenerate horizon rod $I_a$ on which
$\Delta_{\rm KK}(0,z)\ne0$. In the interior of the rod, smoothness of the spacetime metric implies that $H$ is smooth in $(\rho^2,z)$ as long as the reduction remains nonsingular, $\Delta_{\rm KK}(0,z)\ne0$. Consequently,
\begin{align}
 H(\rho,z)&=H_a(z)+\cO(\rho^2)\,,\qquad
 \partial_\rho H(\rho,z)=\cO(\rho)\,,
 \label{eq:rod-even-coset-expansion}
\end{align}
where $H_a(z)=H(0,z)$. A detailed justification of these boundary expansions for both axis and nondegenerate horizon rods is given in Appendix~\ref{subsec:rod-smoothness}.

\medskip

For fixed $w$ with $w-z\ne0$, combining
\eqref{eq:rod-even-coset-expansion} with
\eqref{eq:zero-infinity-sheet-expansions} gives, as $\rho\to0$,
\begin{align}
 \cA_{z,(\infty)}
 &=\cO(\rho^2)\,,\qquad
 \cA_{z,(0)}
 =\partial_zH_a\,H_a^{-1}+\cO(\rho^2)\,.
 \label{eq:bmrod-axis-connection-limits}
\end{align}
Thus, on the large-$\lambda$ sheet the limiting $z$-connection vanishes, whereas on the small-$\lambda$ sheet it reduces to the logarithmic derivative of $H_a$. Taking the limit $\rho\to0$ in the $z$-component of
\eqref{eq:bmrod-symmetric-connection} and integrating along the rod, we therefore obtain
\begin{align}
 \widehat\Psi_{(\infty)}(0,z;w)
 &=C_a(w)\,,\no\\
 \widehat\Psi_{(0)}(0,z;w)
 &=H_a(z)B_a(w)\,,
 \qquad z\in I_a\,,
 \label{eq:bmrod-interior-solutions}
\end{align}
where $C_a(w)$ and $B_a(w)$ are integration matrices independent of $z$.
Values at $\rho=0$ are understood throughout as limits from the orbit-space interior, $\rho>0$. In particular, the large-$\lambda$ solution is constant along each regular open rod; the nontrivial transport between such constants is therefore localized at the rod endpoints.

\medskip

Since the monodromy matrix $\cH(w)$ is independent of the orbit-space coordinates $(\rho,z)$, it may be evaluated on any regular open rod. Taking $\rho\to0$ at fixed $z\in I_a$ and $w\ne z$, and using
\eqref{eq:rod-even-coset-expansion} and
\eqref{eq:bmrod-interior-solutions}, we find
\begin{align}
 \cH(w)
 &=\lim_{\rho\to0}
 \left[
 \widehat\Psi_{(\infty)}(\rho,z;w)^T
 H(\rho,z)^{-1}
 \widehat\Psi_{(0)}(\rho,z;w)
 \right]\nonumber\\
 &=C_a(w)^T H_a(z)^{-1}H_a(z)B_a(w)\nonumber\\
 &=C_a(w)^T B_a(w)\,,
 \qquad a=1,\ldots,N+1\,.
 \label{eq:bmrod-rod-monodromy}
\end{align}
Thus, every rod yields the same coordinate-independent monodromy matrix, although the individual matrices $C_a$ and $B_a$ depend on the rod.

\medskip

On the left reference-axis patch in $I_1$, the normalization
\eqref{eq:bm-zero-normalization} gives
$\widehat\Psi_{(0)}(0,z;w)=H_1(z)$. Comparison with
\eqref{eq:bmrod-interior-solutions} therefore fixes
$B_1(w)=\mathbf1_3$, and hence
\begin{align}
 \cH(w)=C_1(w)^T\,.
 \label{eq:bmrod-left-monodromy-normalization}
\end{align}
As shown below in \eqref{eq:bmrod-right-normalization}, the corresponding constant on the rightmost rod is fixed by the asymptotic normalization to be $C_{N+1}(w)=H_\infty$. Once the relation between the constants $C_i$ and $C_{i+1}$ on adjacent rods is established, $C_1$, and hence the monodromy matrix, can therefore be determined recursively starting from $C_{N+1}=H_\infty$. We now derive the endpoint transport matrices that relate these adjacent rod constants.

\subsubsection*{Endpoint transport}

We consider an endpoint $z_i$ satisfying $\omega_i\omega_{i+1}\ne0$ and assume the endpoint regularity described in Appendix~\ref{subsec:rod-endpoint-fields}. Let $\gamma_{i,\varepsilon}$ be a family of contours shrinking to $z_i$ as $\varepsilon\to0$. Each contour is parametrized by $s\in[0,1]$ and runs from $(0,z_i-\varepsilon)\in I_i$ to $(0,z_i+\varepsilon)\in I_{i+1}$. The contours are chosen to lie in the region $\Delta_{\rm KK}\ne0$, where the connection and the block decomposition \eqref{eq:bmrod-kk-block} are well defined. The constant spectral parameter $w$ is held fixed along each contour. All estimates below are uniform for $w\in K_w$, where $K_w\subset\mathbb C\setminus\{z_i\}$ is a fixed compact set.

\medskip

We continue the BM solution along these contours on the same local large-$\lambda$ sheet, denoted by $(\infty)$. On this sheet, the wave function satisfies
\begin{align}
 \dd\widehat\Psi_{(\infty)}
 &=\cA_{(\infty)}\widehat\Psi_{(\infty)}\,,
 \label{eq:bmrod-endpoint-large-sheet-system}
\end{align}
where $\cA_{(\infty)}$ denotes the connection \eqref{eq:bmrod-symmetric-connection} evaluated at $\mu=\mu_{(\infty)}$. On this branch,
\begin{align}
 \mu_{(\infty)}=2(w-z)+\cO(\rho^2)
\end{align}
as $\rho\to0$, according to \eqref{eq:zero-infinity-sheet-expansions}. Integrating the linear system along $\gamma_{i,\varepsilon}$ gives
\begin{align}
 \widehat\Psi_{(\infty)}(\gamma_{i,\varepsilon}(s);w)
 &=\mathsf U_{i,\varepsilon}(s;w)
 \widehat\Psi_{(\infty)}(\gamma_{i,\varepsilon}(0);w)\,,
\end{align}
where the transport matrix is the path-ordered exponential
\begin{align}
 \mathsf U_{i,\varepsilon}(s;w)
 &=\cP\exp\!\left(
 \int_{\gamma_{i,\varepsilon}|_{[0,s]}}\cA_{(\infty)}
 \right),
 \qquad
 \mathsf U_{i,\varepsilon}(0;w)=\mathbf1_3\,.
 \label{eq:bmrod-contour-transport}
\end{align}
Here $\cP$ denotes path ordering, with matrices evaluated at larger values of the contour parameter placed to the left.

\medskip

The choice of contour depends on the types of the two adjacent rods, as detailed in Appendix~\ref{subsec:bmrod-endpoint-contours}.
\begin{itemize}
\item \textit{Axis--axis endpoints.}
We choose $\gamma_{i,\varepsilon}$ to be a real semicircle of radius $\varepsilon$ centered at $(0,z_i)$ in the half-plane $\rho\geq0$. The endpoint expansion \eqref{eq:rod-endpoint-determinant-leading} implies
\begin{align}
 \Delta_{\rm KK}\geq c_i\varepsilon
\end{align}
along the entire semicircle for sufficiently small $\varepsilon$.

\item \textit{Axis--horizon endpoints.}
This case requires additional care. Since $\Delta_{\rm KK}$ has opposite signs on the adjacent axis and horizon rods, every real contour connecting the two rods sufficiently close to the endpoint must cross $\Delta_{\rm KK}=0$. We therefore allow $\rho$ and $z$ to take complex values and assume, in addition, that $G^H$ and $\boldsymbol\chi$ admit the holomorphic extensions specified in Appendix~\ref{subsec:bmrod-endpoint-contours}. Choosing a fixed angular path along which the leading term of $\Delta_{\rm KK}$ does not vanish and scaling $(\rho,z-z_i)$ by $\varepsilon$, we obtain contours satisfying
\begin{align}
 |\Delta_{\rm KK}|\geq c_i\varepsilon
\end{align}
for sufficiently small $\varepsilon$.
\end{itemize}
In both cases, $c_i>0$ can be chosen independently of $s$ and $\varepsilon$. This quantitative lower bound on $|\Delta_{\rm KK}|$ controls the inverse matrices that enter the transport estimates.

\medskip

Although $\gamma_{i,\varepsilon}$ shrinks to a point as $\varepsilon\to0$, the connection $\cA_{(\infty)}$ can have a finite integrated contribution. To isolate the term that survives in this limit, we decompose $\rho\star_2\mathsf J$ using the Killing-block decomposition \eqref{eq:bmrod-kk-block} in the fixed basis $(m_+,k,m_-)$:
\begin{align}
 \rho\star_2\mathsf J
 &=-2\ell\mathsf X_\chi(\dd\boldsymbol a)
 +\rho\star_2\mathsf R\,,
\end{align}
where $\mathsf R$ is the remainder current defined in \eqref{eq:app-d-current-separation}, and
\begin{align}
 \mathsf X_\chi(\boldsymbol v)
 &=Q
 \begin{pmatrix}
 -\boldsymbol\chi^T\boldsymbol v&
 \boldsymbol v^T
 \end{pmatrix},
 \qquad
 Q=(1,\boldsymbol\chi^T)^T\,.
 \label{Xchi-def}
\end{align}
Substituting this decomposition into \eqref{eq:bmrod-symmetric-connection} yields
\begin{align}
 \cA_{(\infty)}
 &=\frac{\rho^2}{\mu^2+\rho^2}\mathsf J
 +\frac{2\ell\mu}{\mu^2+\rho^2}
 \mathsf X_\chi(\dd\boldsymbol a)
 -\frac{\mu\rho}{\mu^2+\rho^2}\star_2\mathsf R\,,
 \label{ainf-dec}
\end{align}
where $\mu=\mu_{(\infty)}$.

\medskip

In Appendix~\ref{sec:bmrod-endpoint-transport-proof}, we establish the following uniform bounds along $\gamma_{i,\varepsilon}$:
\begin{align}
\begin{split}
 \gamma_{i,\varepsilon}^*(\rho^2\mathsf J)
 &=\cO(\varepsilon)\,\dd s\,,\qquad
 \gamma_{i,\varepsilon}^*(\rho\star_2\mathsf R)
 =\cO(\varepsilon)\,\dd s\,,\\
 \boldsymbol\chi-\boldsymbol\chi_i
 &=\cO(\varepsilon)\,,\qquad
 \boldsymbol a,\ \dot{\boldsymbol a}
 =\cO(1)\,,
\end{split}
\end{align}
where
\begin{align}
 \dot{\boldsymbol a}(s)
 :=\frac{\dd}{\dd s}
 \boldsymbol a(\gamma_{i,\varepsilon}(s))\,.
\end{align}
Since $K_w$ is compact and does not contain $z_i$, there exists a constant $d_i>0$ such that
\begin{align}
 |w-z_i|\geq d_i
 \qquad\text{for all }w\in K_w\,.
\end{align}
Along $\gamma_{i,\varepsilon}$, we have $\rho=\cO(\varepsilon)$ and $z-z_i=\cO(\varepsilon)$, and hence
\begin{align}
 \mu_{(\infty)}
 =2(w-z_i)+\cO(\varepsilon)
\end{align}
uniformly for $w\in K_w$. It follows that, for sufficiently small $\varepsilon$, $|\mu_{(\infty)}|$ and hence $|\mu_{(\infty)}^2+\rho^2|$ are uniformly bounded away from zero on $K_w$. The first and third terms in \eqref{ainf-dec} therefore contribute only $\cO(\varepsilon)\,\dd s$ to the pullback of the connection along $\gamma_{i,\varepsilon}$.

\medskip

It remains to analyze the second term in \eqref{ainf-dec}. We define
\begin{align}
 \mathsf X_i(\boldsymbol v)
 &=Q_i
 \begin{pmatrix}
 -\boldsymbol\chi_i^T\boldsymbol v&
 \boldsymbol v^T
 \end{pmatrix},
 \label{eq:bmrod-endpoint-infinitesimal-matrix}
\end{align}
where $Q_i=(1,\boldsymbol\chi_i^T)^T$ is defined in \eqref{eq:bmrod-endpoint-data}. The row vector in this expression annihilates $Q_i$ for every $\boldsymbol v$. Consequently,
\begin{align}
 \mathsf X_i(\boldsymbol u)\mathsf X_i(\boldsymbol v)
 &=0
 \qquad
 \text{for all }\boldsymbol u,\boldsymbol v\,.
 \label{eq:bmrod-endpoint-pairwise-annihilation}
\end{align}
Moreover, uniformly along $\gamma_{i,\varepsilon}$,
\begin{align}
 \frac{2\ell\mu}{\mu^2+\rho^2}
 &=\frac{\ell}{w-z_i}+\cO(\varepsilon)\,,
 \qquad
 \mathsf X_\chi(\dot{\boldsymbol a})
 -\mathsf X_i(\dot{\boldsymbol a})
 =\cO(\varepsilon)\,.
 \label{eq:bmrod-leading-coefficient-errors}
\end{align}
The first relation follows from
\eqref{eq:zero-infinity-sheet-expansions} together with
$z-z_i=\cO(\varepsilon)$. The second follows from
$\boldsymbol\chi-\boldsymbol\chi_i=\cO(\varepsilon)$ and
$\dot{\boldsymbol a}=\cO(1)$, since $\mathsf X_\chi(\boldsymbol v)$ depends polynomially on $\boldsymbol\chi$ and linearly on $\boldsymbol v$.

\medskip

Combining these estimates with the bounds on $\gamma_{i,\varepsilon}^*(\rho^2\mathsf J)$ and $\gamma_{i,\varepsilon}^*(\rho\star_2\mathsf R)$ gives
\begin{align}
 \gamma_{i,\varepsilon}^*\cA_{(\infty)}
 &=\bigl(\mathsf A_0(s;w)+\cO(\varepsilon)\bigr)\,\dd s\,,
 \label{eq:app-d-leading-coefficient}\\
 \mathsf A_0(s;w)
 &:=\frac{\ell}{w-z_i}
 \mathsf X_i(\dot{\boldsymbol a}(s))\,.
\end{align}
By \eqref{eq:bmrod-endpoint-pairwise-annihilation},
\begin{align}
 \mathsf A_0(s_1;w)\mathsf A_0(s_2;w)=0
 \qquad\text{for all }s_1,s_2\,.
\end{align}
Hence the path-ordered exponential of the leading connection truncates after its linear term:
\begin{align}
 \mathsf U_{0,\varepsilon}(s;w)
 &=\mathbf1_3+\int_0^s\mathsf A_0(t;w)\,\dd t\nonumber\\
 &=\mathbf1_3+\frac{\ell}{w-z_i}
 \mathsf X_i\!\left(
 \boldsymbol a(\gamma_{i,\varepsilon}(s))
 -\boldsymbol a_i
 \right).
 \label{eq:app-d-leading-solution}
\end{align}
Here $\mathsf U_{0,\varepsilon}$ denotes the transport generated by the leading connection $\mathsf A_0$. The estimates above, together with the evolution estimate proved in Appendix~\ref{sec:bmrod-endpoint-transport-proof}, imply
\begin{align}
 \mathsf U_{i,\varepsilon}(s;w)
 -\mathsf U_{0,\varepsilon}(s;w)
 =\cO(\varepsilon)
\end{align}
uniformly for $s\in[0,1]$ and $w\in K_w$.

\medskip

At the two endpoints of the contour, $\boldsymbol a$ takes the rod values $\boldsymbol a_i$ and $\boldsymbol a_{i+1}$, respectively. Writing $\Delta\boldsymbol a_i=\boldsymbol a_{i+1}-\boldsymbol a_i$,
we obtain
\begin{align}
 \lim_{\varepsilon\to0}
 \mathsf U_{i,\varepsilon}(1;w)
 &=\mathbf1_3+
 \frac{\ell}{w-z_i}
 \mathsf X_i(\boldsymbol a_{i+1}-\boldsymbol a_i)\nonumber\\
 &=\mathbf1_3+\frac{\mathsf N_i}{w-z_i}\,,
 \label{eq:app-d-leading-final}
\end{align}
where $\mathsf N_i$ is written as
\begin{align}
 \mathsf N_i
 &=\ell\mathsf X_i(\Delta\boldsymbol a_i)\nonumber\\
 &=\ell Q_i
 \begin{pmatrix}
 -\boldsymbol\chi_i^T\Delta\boldsymbol a_i&
 \Delta\boldsymbol a_i^T
 \end{pmatrix}\no\\
 &=\ell
\begin{pmatrix}
-\boldsymbol\chi_i^T\Delta\boldsymbol a_i
& \Delta\boldsymbol a_i^T\\[2pt]
-(\boldsymbol\chi_i^T\Delta\boldsymbol a_i)\,\boldsymbol\chi_i
& \boldsymbol\chi_i\Delta\boldsymbol a_i^T
\end{pmatrix}\,.
\end{align}
We thus define the limiting endpoint transport matrix by
\begin{align}
 \mathsf U_i(w)
 &:=\lim_{\varepsilon\to0}
 \mathsf U_{i,\varepsilon}(1;w)
 =\mathbf1_3+\frac{\mathsf N_i}{w-z_i}\,.
 \label{eq:bmrod-limiting-transport}
\end{align}

\medskip

The limiting transport relates the constants associated with the two adjacent rods according to
\begin{align}
 C_{i+1}(w)
 &=\mathsf U_i(w)C_i(w)\,.
 \label{eq:bmrod-endpoint-transport}
\end{align}
Finally, since $\mathsf N_i^2=0$, the inverse transport matrix is
\begin{align}
 \mathsf U_i(w)^{-1}
 &=\mathbf1_3-\frac{\mathsf N_i}{w-z_i}
 =\mathsf T_i(w)\,.
\end{align}
Thus,
\begin{align}
 C_i(w)
 &=\mathsf T_i(w)C_{i+1}(w)\,,
 \label{eq:bmrod-endpoint-inverse-transport}
\end{align}
which is the inverse transport relation used in the ordered-product construction.

\subsubsection*{Normalization and the ordered product}

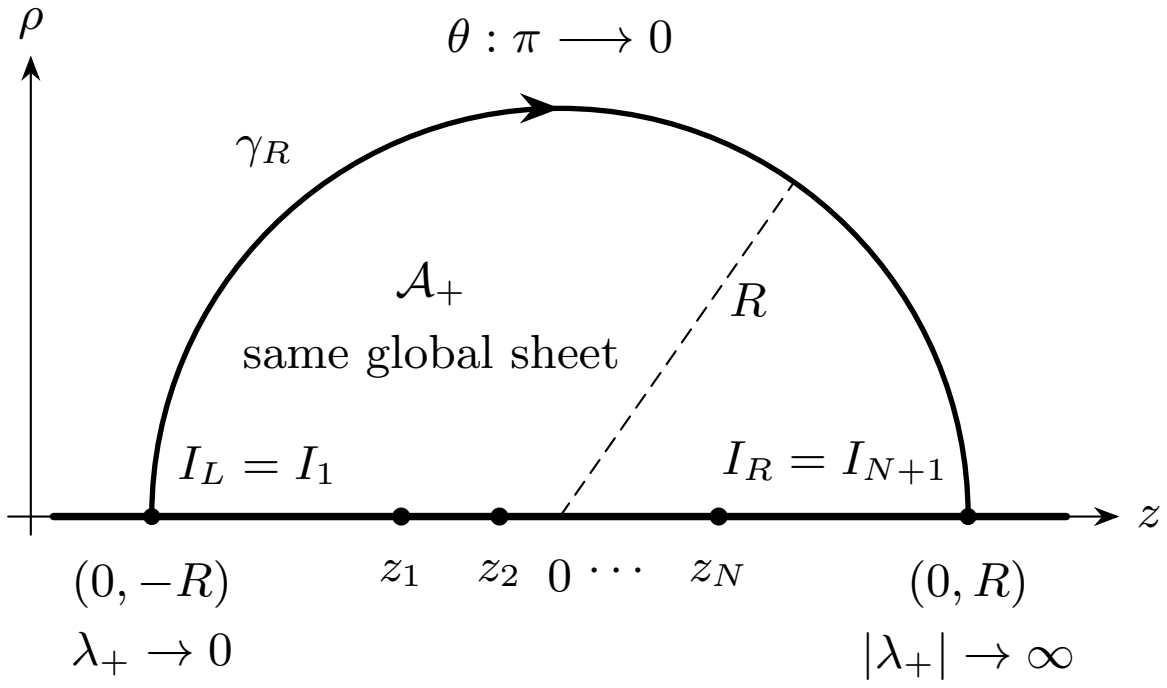
\begin{figure}
    \centering
    \begin{tikzpicture}[
    x=1cm, y=1cm,
    >=Stealth,
    font=\small,
    line cap=round,
    large contour/.style={
        line width=1pt,
        postaction={decorate},
        decoration={markings,
            mark=at position 0.5 with {\arrow{Stealth}}}
    }
]
\def\R{2.7}

\draw[->, thin] (-3.65,0) -- (3.7,0) node[right] {$z$};
\draw[->, thin] (-3.5,-0.12) -- (-3.5,3.05)
    node[above] {$\rho$};

\draw[line width=1.4pt] (-3.35,0) -- (3.35,0);
\node[above] at (-2.0,0.10) {$I_L=I_1$};
\node[above] at ( 1.82,0.10) {$I_R=I_{N+1}$};
\foreach \x/\lab in {-1.05/z_1,-0.40/z_2,1.05/z_N} {
    \fill (\x,0) circle[radius=1.7pt];
    \node[below=5pt] at (\x,0) {$\lab$};
}
\node[below=5pt] at (0.40,0) {$\cdots$};

\draw[large contour] (-\R,0)
    arc[start angle=180, end angle=0, radius=\R];
\node[above left] at (-1.65,2.20) {$\gamma_R$};
\node[above] at (0,2.96) {$\theta:\pi\longrightarrow 0$};
\node[align=center] at (-0.85,1.30)
    {$\mathcal A_+$\\[3pt]same global sheet};

\draw[densely dashed, thin] (0,0) -- (55:\R)
    node[pos=0.65, right, inner sep=3pt] {$R$};
\node[below=5pt] at (0,0) {$0$};

\fill (-\R,0) circle[radius=1.6pt];
\fill ( \R,0) circle[radius=1.6pt];
\node[below=5pt] at (-\R,0) {$(0,-R)$};
\node[below=5pt] at ( \R,0) {$(0,R)$};
\node[align=center, anchor=north] at (-\R,-0.65)
    {$\lambda_+\to0$};
\node[align=center, anchor=north] at (\R,-0.65)
    {$|\lambda_+|\to\infty$};
\end{tikzpicture}
    \caption{Normalization along a large upper semicircle enclosing all finite rod endpoints. The same global sheet has $\lambda_+\to0$ on the left exterior axis and $|\lambda_+|\to\infty$ on the right exterior axis.}
    \label{fig:bmrod-large-semicircle}
\end{figure}

\medskip

It remains to fix the integration constant $C_{N+1}(w)$ on the rightmost rod $I_{N+1}$. To do so, we continue the same global sheet from the left exterior axis to the right exterior axis along the large semicircle $\gamma_R$ shown in Fig.~\ref{fig:bmrod-large-semicircle}. As stated in \eqref{eq:global-sheet-exchange-at-infinity}, this sheet approaches the local small-$\lambda$ branch on the left, $\lambda\to0$, and the local large-$\lambda$ branch on the right, $|\lambda|\to\infty$.

\medskip

Let $\mathsf V_R(w)$ denote the transport matrix along $\gamma_R$. Matching to the left-axis normalization then gives
\begin{align}
 C_{N+1}(w)
 =\mathsf V_R(w)H_L(-R)\,.
 \label{eq:bmrod-large-semicircle-transport}
\end{align}
We assume that, in the fixed asymptotic frame and scalar gauge, the coset matrix satisfies the differentiable asymptotic conditions
\begin{align}
 H=H_\infty+\cO(R^{-1})\,,\qquad
 \partial_\rho H,\ \partial_zH=\cO(R^{-2})\,,
 \label{eq:bmrod-differentiable-asymptotics}
\end{align}
uniformly along the large semicircles, where
$R=(\rho^2+z^2)^{1/2}$.
For $w$ in a fixed compact subset of the spectral plane, the spectral coefficients multiplying $\mathsf J$ and $\star_2\mathsf J$ in \eqref{eq:bmrod-symmetric-connection} remain uniformly bounded along $\gamma_R$ for sufficiently large $R$. Since \eqref{eq:bmrod-differentiable-asymptotics} implies
\begin{align}
 \mathsf J=\dd H\,H^{-1}=\cO(R^{-2})\,,
\end{align}
the pullback of the BM connection to $\gamma_R$ is likewise $\cO(R^{-2})$. The length of $\gamma_R$ is $\pi R$, and hence
\begin{align}
 \int_{\gamma_R}\|\cA\|=\cO(R^{-1})\,.
\end{align}
It follows from the transport equation that
\begin{align}
 \mathsf V_R(w)
 =\mathbf1_3+\cO(R^{-1})\,.
 \label{eq:bmrod-large-semicircle-identity}
\end{align}
Taking $R\to\infty$ and using $H_L(-R)\to H_\infty$, we therefore obtain
\begin{align}
 C_{N+1}(w)
 &=\lim_{R\to\infty}
 \mathsf V_R(w)H_L(-R)
 =H_\infty\,.
 \label{eq:bmrod-right-normalization}
\end{align}
Thus, the asymptotic normalization fixes the integration constant on the rightmost rod uniquely.

\medskip

We can now propagate this normalization back across the successive rod endpoints. Applying the inverse transport relation
\eqref{eq:bmrod-endpoint-inverse-transport} successively for
$i=N,N-1,\ldots,1$, we find
\begin{align}
 C_1(w)
 =\mathsf T_1(w)\mathsf T_2(w)\cdots
 \mathsf T_N(w)H_\infty\,.
 \label{eq:bmrod-left-integration-constant}
\end{align}
The ordering is fixed by the direction of this recursion: although the transport is performed from the rightmost rod toward the left, each successive inverse transport matrix multiplies from the left, so that the factors $\mathsf T_i$ appear in increasing order of $i$ from left to right.
Finally, \eqref{eq:bmrod-left-monodromy-normalization} gives
$\cH(w)=C_1(w)^T$. The symmetry requirement
$\cH(w)^T=\cH(w)$ is therefore equivalent to
\begin{align}
 C_1(w)^T=C_1(w)\,.
\end{align}
Substituting \eqref{eq:bmrod-left-integration-constant} reproduces the symmetry condition \eqref{eq:bmrod-symmetry-condition}. For rod data satisfying this condition, $\cH(w)=C_1(w)$, and hence
\begin{align}
 \cM(w)
 =\eta\,\mathsf T_1(w)\cdots
 \mathsf T_N(w)H_\infty\,,
\end{align}
which is precisely the product formula \eqref{eq:bmrod-main-product}.

\subsubsection*{Origin of the common scalar gauge}

The geometric identities derived in Section~\ref{subsec:rod-conf} determine the differences of the dual scalars across the finite rods, but leave one common pair of additive constants in $\chi_2$ and $\chi_3$ unfixed. We therefore write the endpoint values as
\begin{align}
 \boldsymbol\chi_i
 =\bar{\boldsymbol\chi}_i+
 \begin{pmatrix}
 C_2\\
 C_3
 \end{pmatrix},
 \label{eq:bmrod-common-gauge}
\end{align}
where $\bar{\boldsymbol\chi}_1$ is obtained from
\eqref{eq:rod-left-hopf-scalars} by setting $C_2=C_3=0$, and the remaining $\bar{\boldsymbol\chi}_i$ are determined recursively from the finite-rod differences as in \eqref{eq:bmrod-endpoint-recursion}.

\medskip

For $\omega_a\ne0$ on every rod, the exterior values of the Kaluza--Klein vector imply
\begin{align}
 \sum_{i=1}^N\Delta a_i^+=2\ell\,,
 \qquad
 \sum_{i=1}^N\Delta a_i^t=0\,.
\end{align}
Expanding the symmetry condition
\eqref{eq:bmrod-symmetry-condition} at large $w$, two of its off-diagonal components at order $w^{-1}$ give
\begin{align}
\begin{split}
 \sum_{i=1}^N
 \left(
 2\chi_{2,i}\Delta a_i^+
 +\chi_{3,i}\Delta a_i^t
 \right)&=0\,,\\
 \sum_{i=1}^N
 \chi_{3,i}\Delta a_i^+&=0\,.
\end{split}
 \label{eq:bmrod-gauge-constraints}
\end{align}
These two equations uniquely fix the common additive constants $C_2$ and $C_3$. Substituting the endpoint recursion
\eqref{eq:bmrod-endpoint-recursion} into
\eqref{eq:bmrod-gauge-constraints} and summing by parts then yields the initial endpoint values
\eqref{eq:bmrod-direct-initial-twist}. The intermediate steps are given in Appendix~\ref{subsec:bmrod-common-gauge-derivation}.
An important consequence is that the resulting normalized endpoint twists depend only on the finite-rod data: the dependence on the reference values $\bar{\boldsymbol\chi}_1$ cancels. An independently chosen Ernst reference gauge fixes the numerical values of $C_2$ and $C_3$ relative to that convention, but does not change the normalized endpoint twists entering the monodromy construction. The remaining components of the symmetry condition do not fix the scalar gauge; instead, they impose algebraic constraints on the rod parameters.

\medskip
Finally, the resulting initial-twist formula
\eqref{eq:bmrod-direct-initial-twist} contains no inverse powers of $\omega_a$. It therefore remains algebraically well defined when $\omega_a=0$, although its interpretation in a singular reduction chart requires the continuation discussed in Section~\ref{subsec:bmrod-singular-charts}.

\subsection{A regular formula for singular reduction directions}
\label{subsec:bmrod-singular-charts}

The expression \eqref{eq:bmrod-constant-kk-data} for the Kaluza--Klein vector becomes singular when $\omega_a=0$. For an axis rod, this occurs when $v_a^1=v_a^2$, whereas for a horizon rod it occurs when $\Omega_a^1=\Omega_a^2$, including the static case. This singularity is a consequence of the fixed choice of Hopf reduction and does not, by itself, signal a singularity of the underlying rod geometry. We therefore seek a formulation in which the apparent inverse powers of $\omega_a$ cancel. The key observation is that the contributions from the two endpoints of a finite rod can be combined before taking the limit $\omega_a\to0$.

\medskip

For two-component vectors $\boldsymbol\chi$ and $\boldsymbol a$, define
\begin{align}
 n(\boldsymbol\chi,\boldsymbol a)
 &=
 \begin{pmatrix}
 1\\
 \boldsymbol\chi
 \end{pmatrix}
 \begin{pmatrix}
 -\boldsymbol\chi^T\boldsymbol a&
 \boldsymbol a^T
 \end{pmatrix}.
 \label{eq:bmrod-n-matrix}
\end{align}
For fixed $\boldsymbol\chi$, these matrices satisfy
\begin{align}
 n(\boldsymbol\chi,\boldsymbol a)\,
 n(\boldsymbol\chi,\boldsymbol b)=0
\end{align}
for arbitrary two-component vectors $\boldsymbol a$ and $\boldsymbol b$, since the row factor in the first matrix annihilates the column factor in the second. It follows that the endpoint transfer matrix $\mathsf T_i(w)$ can be factorized as
\begin{align}
 \mathsf T_i(w)
 &=
 \left(
 \mathbf{1}_3+
 \frac{\ell n(\boldsymbol\chi_i,\boldsymbol a_i)}
 {w-z_i}
 \right)
 \left(
 \mathbf{1}_3-
 \frac{\ell n(\boldsymbol\chi_i,\boldsymbol a_{i+1})}
 {w-z_i}
 \right).
 \label{eq:bmrod-factor-splitting}
\end{align}
This factorization assigns the two factors at each endpoint to the rods immediately to its left and right, respectively, and thereby allows the contributions associated with each finite rod to be grouped together.

\medskip

For each finite rod $I_a$, we define
\begin{align}
 f_a=\mathbf r_a^T\mathbf d_a
\end{align}
and
\begin{align}
 \sigma_a=
 \begin{cases}
 \dfrac{(v_a^1+v_a^2)\Delta b_1^a
       +2(u_a^1+u_a^2)l_a}{4\epsilon_a}\,,
       & I_a\text{ an axis rod}\,,\\[3mm]
 \dfrac{\Delta s_1^a-\Delta s_2^a}{4}\,,
       & I_a\text{ a horizon rod}\,.
 \end{cases}
 \label{eq:bmrod-sigma-data}
\end{align}
The definitions in Section~\ref{subsec:bmrod-endpoint-data} imply the identity
\begin{align}
 \ell f_a=-l_a+\omega_a\sigma_a\,.
 \label{eq:bmrod-cancellation-identity}
\end{align}
We further introduce
\begin{align}
 e&=
 \begin{pmatrix}
 1\\0\\0
 \end{pmatrix},
 \qquad
 D_a=
 \begin{pmatrix}
 0\\
 \mathbf d_a
 \end{pmatrix},
 \qquad
 p_{a,R}^T=
 \begin{pmatrix}
 -\boldsymbol\chi_a^T\mathbf r_a&
 \mathbf r_a^T
 \end{pmatrix}.
 \label{eq:bmrod-grouped-vectors}
\end{align}
The two endpoint factors associated with the finite rod $I_a$ can then be combined into the single matrix
\begin{align}
 \mathsf W_a(w)
 ={}&\mathbf{1}_3+
 \frac{\ell f_a}{w-z_{a-1}}Q_{a-1}e^T
 -\frac{\ell}{w-z_a}
 \left(
 D_a+
 \frac{\sigma_a}{w-z_{a-1}}Q_{a-1}
 \right)p_{a,R}^T\,.
 \label{eq:bmrod-regular-finite-factor}
\end{align}
For $\omega_a\ne0$, this matrix is identically equal to
\begin{align}
 \mathsf W_a(w)
 &=
 \left(
 \mathbf{1}_3-
 \frac{\ell n(\boldsymbol\chi_{a-1},\boldsymbol a_a)}
 {w-z_{a-1}}
 \right)
 \left(
 \mathbf{1}_3+
 \frac{\ell n(\boldsymbol\chi_a,\boldsymbol a_a)}
 {w-z_a}
 \right).
 \label{eq:bmrod-grouped-factor-identity}
\end{align}
In deriving \eqref{eq:bmrod-regular-finite-factor}, all inverse powers of $\omega_a$ cancel by virtue of
\eqref{eq:bmrod-cancellation-identity} and
\begin{align}
 \boldsymbol\chi_a-\boldsymbol\chi_{a-1}
 =\omega_a\mathbf d_a\,.
\end{align}
Consequently, \eqref{eq:bmrod-regular-finite-factor} remains algebraically well defined at $\omega_a=0$, even though the individual Kaluza--Klein vector
$\boldsymbol a_a=-\mathbf r_a/\omega_a$ and the separate endpoint factors in
\eqref{eq:bmrod-grouped-factor-identity} do not.
This distinction is important. When the reduction along $(m_+,k)$ becomes singular, the derivation based on an individual regular open rod, which assumes that $H$ remains finite in that reduction chart, no longer applies. The expression
\eqref{eq:bmrod-regular-finite-factor} should instead be regarded as the regular continuation of the combined finite-rod contribution. Its interpretation in terms of the BM linear system therefore requires the corresponding regular-continuation assumption.

\medskip

The factors associated with the two exterior axis rods remain regular and are given by
\begin{align}
 \mathsf B_L(w)
 &=\mathbf{1}_3+
 \frac{\ell n(\boldsymbol\chi_1,\boldsymbol a_L)}
 {w-z_1}\,,\qquad
 \mathsf B_R(w)
 =\mathbf{1}_3-
 \frac{\ell n(\boldsymbol\chi_N,\boldsymbol a_R)}
 {w-z_N}\,.
 \label{eq:bmrod-exterior-factors}
\end{align}
Regrouping the endpoint factors in
\eqref{eq:bmrod-main-product} by rods then gives the regular product formula
\begin{align}
 \cM(w)
 =\eta\,\mathsf B_L(w)
 \mathsf W_2(w)\cdots\mathsf W_N(w)
 \mathsf B_R(w)H_\infty\,.
 \label{eq:bmrod-regular-main-product}
\end{align}
An empty product over finite rods is understood to be $\mathbf{1}_3$.
When $\omega_a=0$, the endpoint recursion gives
$\boldsymbol\chi_a=\boldsymbol\chi_{a-1}$, but this does not imply
$\mathbf d_a=0$. The terms in
\eqref{eq:bmrod-regular-finite-factor} involving the rod length, angular momenta, and gravitational fluxes must therefore be retained. In particular, the equality of the twist potentials at the two endpoints of a static horizon does not imply
$\mathsf W_a(w)=\mathbf{1}_3$.
For an axis rod, an additional qualification is required. Since its primitive integral rod direction is discrete, varying $\omega_a$ continuously toward zero need not correspond to a continuous family of admissible rod structures. In such cases, \eqref{eq:bmrod-regular-finite-factor} provides an algebraic extension of the grouped factor to $\omega_a=0$, but the existence of a corresponding spacetime must be established independently. Finally, coincident rod endpoints and extremal limits are not covered by the above argument and require a separate analysis.

\subsection{Pole structure and the scope of the formula}
\label{subsec:bmrod-pole-structure}

Suppose first that the rod endpoints $z_i$ are distinct and that $\omega_a\ne0$ on every rod. In the ordered product \eqref{eq:bmrod-main-product}, the only factor that can have a pole at $w=z_i$ is $\mathsf T_i(w)$. Since each transfer matrix has only a simple pole, the monodromy matrix is a rational function with at most simple poles at the rod endpoints and can be written as
\begin{align}
 \cM(w)
 &=Y+\sum_{i=1}^N\frac{\mathcal A_i}{w-z_i}\,,
 \label{eq:bmrod-partial-fraction}\\
 \mathcal A_i
 &=
 -\eta
 \left[\prod_{j<i}\mathsf T_j(z_i)\right]
 \mathsf N_i
 \left[\prod_{j>i}\mathsf T_j(z_i)\right]
 H_\infty\,.
 \label{eq:bmrod-residue-product}
\end{align}
Here the products inherit the ordering of the factors in
\eqref{eq:bmrod-main-product}. Since all matrices multiplying
$\mathsf N_i$ from the left and right are invertible at $w=z_i$, multiplication by these matrices does not change its rank. Hence
\begin{align}
 \operatorname{rank}\mathcal A_i
 =\operatorname{rank}\mathsf N_i=1\,.
\end{align}
Thus every nonvanishing residue of the monodromy matrix is of rank one. The same rank bound persists under regular parameter limits of the full product, provided that the rod endpoints remain distinct and the limiting monodromy matrix is finite.

\medskip

We now summarize the scope of the construction. Section~\ref{subsec:bmrod-endpoint-data} gives a direct five-step procedure for constructing the monodromy matrix from the extended rod data, while the derivation above shows how the ordered product arises from the BM linear system. When the dimensional reduction along $(m_+,k)$ becomes singular, the individual endpoint factors are replaced by the regular grouped factors, and the monodromy matrix is computed from \eqref{eq:bmrod-regular-main-product} rather than \eqref{eq:bmrod-main-product}.
The construction combines several distinct ingredients. The five-dimensional duality identities determine the differences of the twist potentials across the finite rods, the BM linear system determines the transport between adjacent rods and hence the ordering of the endpoint factors, and the asymptotic normalization fixes the integration constant on the exterior rod. The symmetry condition \eqref{eq:bmrod-symmetry-condition} then imposes algebraic constraints on the extended rod data. Additional geometric conditions, such as regularity at the rod endpoints, asymptotic flatness, and balance, must be imposed separately where appropriate.
These algebraic and local conditions do not, by themselves, establish the existence or global regularity of a spacetime corresponding to arbitrary input rod data. Nor do they guarantee the existence of a canonical Riemann--Hilbert factorization of the resulting monodromy matrix. The construction should therefore be understood as producing the monodromy matrix associated with admissible extended rod data under the analytic and regularity assumptions stated above, rather than as an existence theorem for arbitrary algebraic input data.
In the next section, we compare this BM construction with an independent construction based on rational boundary data.

\subsection{ADM mass and the Smarr relation from the monodromy matrix}
\label{subsec:bmrod-smarr}

We now show that the large-$w$ expansion of the monodromy matrix reproduces the five-dimensional vacuum Smarr relation. The key quantity is the $(3,3)$ component of the first Laurent coefficient $\cQ$, which can be evaluated independently from the endpoint product and from the asymptotic metric.

\medskip

Expanding the product formula \eqref{eq:bmrod-main-product} at large $w$ gives
\begin{align}
 \cM(w)
 &=Y-\frac{1}{w}\eta
 \left(\sum_{i=1}^{N}\mathsf N_i\right)H_\infty
 +\cO(w^{-2})\,,
\end{align}
and hence
\begin{align}
 \cQ
 =-\eta
 \left(\sum_{i=1}^{N}\mathsf N_i\right)H_\infty\,.
\end{align}
For the matrices $\eta$ and $H_\infty$ defined above, the endpoint formula
\eqref{eq:bmrod-endpoint-matrices} then gives
\begin{align}
 \cQ_{33}
 &=-\sum_{i=1}^{N}(\mathsf N_i)_{33}
 =-\ell\sum_{i=1}^{N}
 \chi_{3,i}\Delta a_i^t\,.
 \label{eq:bmrod-smarr-endpoint-sum}
\end{align}

\medskip

Since the $t$-components of the Kaluza--Klein vector vanish on both exterior rods, $a_L^t=a_R^t=0$, discrete summation by parts yields
\begin{align}
 \sum_{i=1}^{N}\chi_{3,i}\Delta a_i^t
 &=-\sum_{a=2}^{N}
 a_a^t(\chi_{3,a}-\chi_{3,a-1})\nonumber\\
 &=\sum_{a=2}^{N}v_a^0d_{3,a}\,,
\end{align}
where we used
$a_a^t=-v_a^0/\omega_a$ and
$\chi_{3,a}-\chi_{3,a-1}=\omega_a d_{3,a}$.
For an axis rod $v_a^0=0$, whereas for a horizon rod $v_a^0=1$.
Thus, only the horizon rods contribute to
\eqref{eq:bmrod-smarr-endpoint-sum}. Using
\eqref{eq:bmrod-horizon-increment}, we obtain
\begin{align}
 \cQ_{33}
 =\sum_{a\in\mathscr H}
 \left(
 l_a+\frac12\sum_{j=1}^{2}
 \Omega_a^j\Delta s_j^a
 \right),
 \label{eq:bmrod-smarr-rod-sum}
\end{align}
where $\mathscr H$ denotes the set of horizon-rod indices.
For rods with $\omega_a=0$, the same expression follows directly from the large-$w$ expansion of the regular product
\eqref{eq:bmrod-regular-main-product}, without dividing by $\omega_a$.

\medskip

We next evaluate the same coefficient from the asymptotic metric. Along the left exterior axis, asymptotic flatness gives~\cite{Lucietti:2020ltw}
\begin{align}
 g_{tt}(0,z)
 =-1-\frac{4M_{\rm ADM}}{3\pi z}
 +\cO(z^{-2})\,.
\end{align}
The coset matrix \eqref{eq:review-killing-block-coset} satisfies
\begin{align}
 M_{33}
 =-g_{tt}+\frac{\chi_3^2}{\Delta_{\rm KK}}\,.
\end{align}
In the fixed asymptotic gauge,
$\chi_3=\cO(z^{-1})$ and
$\Delta_{\rm KK}=-z/(2\ell^2)+\cO(1)$, so that
\begin{align}
 \frac{\chi_3^2}{\Delta_{\rm KK}}
 =\cO(z^{-3})\,.
\end{align}
This term therefore does not contribute to the coefficient of $z^{-1}$.
Using the reference-axis substitution rule
\eqref{eq:coset-substitution-rule}, we find
\begin{align}
 \cM_{33}(w)
 &=1+\frac{4M_{\rm ADM}}{3\pi w}
 +\cO(w^{-2})\,,
 \qquad
 \cQ_{33}=\frac{4M_{\rm ADM}}{3\pi}\,.
 \label{eq:bmrod-smarr-mass}
\end{align}
Thus, in the chosen asymptotic frame, the $(3,3)$ component of the first Laurent coefficient of the monodromy matrix directly measures the ADM mass.

\medskip

Equating the two expressions
\eqref{eq:bmrod-smarr-rod-sum} and
\eqref{eq:bmrod-smarr-mass} for $\cQ_{33}$ gives
\begin{align}
 \frac{4M_{\rm ADM}}{3\pi}
 =\sum_{a\in\mathscr H}
 \left(
 l_a+\frac12\sum_{j=1}^{2}
 \Omega_a^j\Delta s_j^a
 \right).
\end{align}
Using the angular-momentum normalization and the relation between the horizon area and rod length,
\begin{align}
 \Delta s_j^a=\frac{4J_j^a}{\pi}\,,
 \qquad
 \kappa_a\mathcal A_a=4\pi^2l_a\,,
\end{align}
we obtain
\begin{align}
 \frac23M_{\rm ADM}
 =\sum_{a\in\mathscr H}
 \left(
 \frac{\kappa_a\mathcal A_a}{8\pi}
 +\sum_{j=1}^{2}\Omega_a^jJ_j^a
 \right),
 \label{eq:bmrod-smarr-relation}
\end{align}
which is precisely the five-dimensional vacuum Smarr relation.

\medskip

This derivation provides a consistency check on the monodromy construction and, at the same time, identifies $\cQ_{33}$ with the ADM mass in the chosen asymptotic frame. The nonvanishing Minkowski contribution to $\cQ$, which is proportional to $E_{11}$, does not enter the $(3,3)$ component. Moreover, the horizon contribution in \eqref{eq:bmrod-smarr-rod-sum} follows directly from the geometric duality relations of Section~\ref{subsec:rod-conf}; the Smarr relation is therefore recovered as a consequence of the monodromy construction rather than being assumed as an input.

\section{Recovery of the same formula from the results of Lucietti et~al.}
\label{sec:lucietti-recovery}

Our product formula for the monodromy matrix has been derived in the preceding section directly from the BM linear system, without reconstructing the boundary values of the full Killing Gram matrix. In this section, we show that, for admissible rod data arising from a spacetime satisfying the analytic and regularity assumptions stated above, the construction of Lucietti et~al.~\cite{Lucietti:2020ltw} leads to the same monodromy matrix. We first recall their finite transition-matrix construction of the rational boundary data on the left exterior axis. From these data, we obtain the coset matrix in the chosen Hopf frame by an explicit congruence transformation. We then apply the substitution rule~\eqref{eq:coset-substitution-rule} on the leftmost axis to recover our product formula~\eqref{eq:bmrod-main-product}. This provides an independent consistency check of the construction in Section~\ref{sec:direct-bm-rod-monodromy}; it does not constitute an existence result for a spacetime associated with arbitrary algebraic rod data satisfying the symmetry constraints.

\subsection{Rational boundary data from the extended rods}

Lucietti et~al.~\cite{Lucietti:2020ltw} formulate the boundary problem in terms of the Belinski--Zakharov (BZ) linear system for the full Killing Gram matrix $G$. This is distinct from the BM linear system \eqref{bm-eq} used above, whose dynamical variables are encoded in the coset matrix $M$. To keep the two constructions separate, we denote the BZ wave function by $\Psi_{\rm BZ}$.

\medskip

In our notation, the matrix $g$ and the constant spectral parameter $k$ of Ref.~\cite{Lucietti:2020ltw} correspond to $G$ and $w$, respectively. The BZ currents are
\begin{align}
 \mathsf U_G
 &=\rho\,\partial_\rho G\,G^{-1}\,,\qquad
 \mathsf V_G
 =\rho\,\partial_z G\,G^{-1}\,.
 \label{eq:lt-bz-currents}
\end{align}
Using the same spectral curve as in Section~\ref{sec:integrable-structure},
\begin{align}
 w&=z+\frac{\mu^2-\rho^2}{2\mu}\,,\qquad
 \mu=w-z\pm\sqrt{(w-z)^2+\rho^2}\,,
 \label{eq:lt-bz-spectral-parameter}
\end{align}
their linear system, Eqs.~(60)--(61) of Ref.~\cite{Lucietti:2020ltw}, takes the form
\begin{align}
 \partial_z\Psi_{\rm BZ}
 &=\frac{\rho\mathsf V_G-\mu\mathsf U_G}
 {\mu^2+\rho^2}\Psi_{\rm BZ}\,,\no\\
 \partial_\rho\Psi_{\rm BZ}
 &=\frac{\rho\mathsf U_G+\mu\mathsf V_G}
 {\mu^2+\rho^2}\Psi_{\rm BZ}\,.
 \label{eq:lt-bz-linear-system}
\end{align}
Here $\Psi_{\rm BZ}$ is an invertible $3\times3$ matrix in the interior of the orbit space, and both derivatives are taken at fixed $w$, including the induced coordinate dependence of $\mu$.

\medskip

The dependence on $\mu$ in \eqref{eq:lt-bz-linear-system} has the same rational form as in the gauge-transformed BM system
\eqref{eq:coset-zm-two-sheet-system}. The currents, however, are constructed from different dynamical matrices: $\det G=-\rho^2$, whereas $\det M=1$. In particular,
\begin{align}
 \operatorname{Tr}\mathsf U_G=2\,,\qquad
 \operatorname{Tr}\mathsf V_G=0\,,
\end{align}
and applying the Liouville's formula  ($\partial_a\log\det\Psi_{\rm BZ}=\operatorname{Tr}\partial_a\Psi_{\rm BZ} \Psi^{-1}_{\rm BZ} $ $(a=\rho,z)$) to (\ref{eq:lt-bz-linear-system}) therefore gives
\begin{align}
 \det\Psi_{\rm BZ}
 =\mu f_{\rm BZ}(w)\,,
 \label{eq:lt-bz-wavefunction-determinant}
\end{align}
where $f_{\rm BZ}(w)$ is independent of $(\rho,z)$ (Eq.~(66) in Ref.~\cite{Lucietti:2020ltw}). By contrast, the determinant of the BM wave function in
\eqref{eq:coset-wavefunction-determinants} contains no factor of $\mu$. 
Thus, although the BZ and BM linear systems share the same spectral curve, their auxiliary wave functions are different and cannot be directly identified. Instead, we relate the two formulations by reconstructing the boundary fields from the BZ system and expressing them in terms of the Hopf coset variables.
On the branch where $\mu\to 2(w-z)$ as $\rho\to 0$, taking the smooth limit of \eqref{eq:lt-bz-linear-system} on a rod $I_a$ yields
\begin{align}
 (z-w)\partial_z\Psi_{\rm BZ}^a(z,w)
 =\frac12\mathsf U_{G,a}(z)
 \Psi_{\rm BZ}^a(z,w)\,,
 \label{eq:lt-bz-rod-equation}
\end{align}
where $\Psi_{\rm BZ}^a$ and $\mathsf U_{G,a}$ denote the corresponding boundary limits on $I_a$, with $w\ne z$. This is Eq.~(92) of Ref.~\cite{Lucietti:2020ltw}.

\medskip

To describe the rod-adapted bases, let
\begin{align}
 E=(k,m_1,m_2)^T
\end{align}
denote the ordered column of Killing vector fields in the global basis. On an axis rod we use $\widetilde E_a=(k,u_a,v_a)^T$, whereas on a horizon rod we use $\widetilde E_a=(m_1,m_2,\xi_a)^T$. We adopt the convention
\begin{align}
 E=L_a\widetilde E_a\,,\qquad
 G=L_a\widetilde G_aL_a^T\,.
 \label{eq:general-basis-convention}
\end{align}
For $u_a=u_a^im_i$, $v_a=v_a^im_i$, and $\xi_a=k+\Omega_a^im_i$, the corresponding change-of-basis matrices are
\begin{align}
\begin{split}
 L_a^{\rm ax}
 &=\operatorname{diag}(1,A_a^{-1})\,,\qquad
 A_a=
 \begin{pmatrix}
 u_a^1&u_a^2\\
 v_a^1&v_a^2
 \end{pmatrix}
 \in GL(2,\mathbb Z)\,,\\
 L_a^{\rm H}
 &=
 \begin{pmatrix}
 -\Omega_a^1&-\Omega_a^2&1\\
 1&0&0\\
 0&1&0
 \end{pmatrix}\,.
\end{split}
 \label{eq:general-axis-change-of-basis}
\end{align}

\medskip

With these conventions, a fundamental matrix solution of \eqref{eq:lt-bz-rod-equation} (Eqs.~(98) and (100) in Ref.~\cite{Lucietti:2020ltw}), defined up to right multiplication by a matrix depending only on $w$, is
\begin{align}
 X_a(z,w)
 &=L_a
 \begin{pmatrix}
 -\mathbf1_2&\mathbf q_a(z)\\
 0&2(w-z)
 \end{pmatrix}
 L_a^{-1}\,,
 \label{eq:main-lt-local-data}
\end{align}
where
\begin{align}
     \mathbf q_a(z)
 &=
 \begin{cases}
 (b_0^a(z),b_1^a(z))^T\,,
 & I_a\text{ an axis rod}\,,\\
 (s_1^a(z),s_2^a(z))^T\,,
 & I_a\text{ a horizon rod}\,.
 \end{cases}
\end{align}
Only the endpoint values of these potentials enter the transition matrices. The transition across $z_i$ and the resulting left-axis matrix are
\begin{align}
 P_i(w)
 &=X_i(z_i,w)^{-1}X_{i+1}(z_i,w)\,,\no\\
 F_L(w)
 &=\eta
 P_N(w)^T\cdots P_1(w)^T\,.
 \label{eq:main-lt-transition-product}
\end{align}
Since
\begin{align}
 \det X_a(z,w)=2(w-z)\,,
\end{align}
each transition matrix $P_i(w)$ has unit determinant and at most a simple pole at its associated endpoint $w=z_i$.

\medskip

We emphasize that $P_i$ and $F_L$ arise from the BZ boundary construction of Ref.~\cite{Lucietti:2020ltw} and should not be identified with the BM endpoint transfer matrices $\mathsf T_i$ introduced in Section~\ref{subsec:bmrod-endpoint-data}. The boundary matrix $F_L$ satisfies
\begin{align}
 F_L(w)^T=F_L(w)\,,\qquad
 \det F_L(w)=-1\,.
 \label{eq:main-lt-symmetry}
\end{align}
The determinant condition follows directly from \eqref{eq:main-lt-transition-product} and $\det P_i=1$, while the symmetry condition follows from Proposition~1 of Ref.~\cite{Lucietti:2020ltw}, under the asymptotic flatness and matching conditions. When the rod data are treated as independent parameters, the latter condition becomes one of the algebraic moduli equations.

\medskip

Because each $P_i(w)$ has at most a simple pole at $w=z_i$ from \eqref{eq:main-lt-transition-product}, it is useful to introduce
\begin{align}
\begin{split}
 \mathcal P_L(w)
 &=\Delta_{\rm rod}(w)F_L(w)\,,\qquad
 \Delta_{\rm rod}(w)
 =\prod_{i=1}^N(w-z_i)\,,\\
 \mathcal P_L(w)
 &=
 \begin{pmatrix}
 \mathcal A_L(w)&\mathbf c_L(w)\\
 \mathbf c_L(w)^T&p_L(w)
 \end{pmatrix}\,.
\end{split}
 \label{eq:main-lt-polynomial-data}
\end{align}
Once the symmetry equations are imposed, $\mathcal P_L(w)$ is polynomial in $w$. From $\det F_L=-1$, it follows immediately that
\begin{align}
 \det\mathcal P_L(w)
 =-\Delta_{\rm rod}(w)^3\,.
 \label{eq:general-polynomial-axis-data-determinant}
\end{align}

\medskip

On the left exterior axis, $L_L=\mathbf1_3$. The boundary reconstruction relation of Ref.~\cite{Lucietti:2020ltw} then takes the form
\begin{align}
 \begin{pmatrix}
 h_L(z)&0\\
 0&0
 \end{pmatrix}
 =
 \begin{pmatrix}
 -\mathbf1_2&\mathbf b^L(z)\\
 0&0
 \end{pmatrix}
 F_L(z)\,,
 \qquad z<z_1\,.
 \label{gl-xl-fl}
\end{align}
Substituting the block decomposition of $F_L$ in \eqref{eq:main-lt-polynomial-data}, the upper-right block gives $\mathbf b^L=\mathbf c_L/p_L$, while the upper-left block determines $h_L$. We thus obtain
\begin{align}
\begin{split}
 \mathbf b^L(z)
 &=\frac{\mathbf c_L(z)}{p_L(z)}\,,\\
 h_L(z)
 &=-\frac{1}{\Delta_{\rm rod}(z)}
 \left[
 \mathcal A_L(z)
 -\frac{\mathbf c_L(z)\mathbf c_L(z)^T}{p_L(z)}
 \right].
\end{split}
 \label{eq:main-lt-schur-reconstruction}
\end{align}
The matrix in square brackets is the Schur complement of the scalar block $p_L$ in $\Delta_{\rm rod}F_L$. Using the standard determinant identity for a block matrix,
\begin{align*}
 \det
 \begin{pmatrix}
 A&B\\
 C&D
 \end{pmatrix}
 =\det D\,\det(A-BD^{-1}C)\,,
\end{align*}
for invertible $D$, together with $\det F_L=-1$, we find
\begin{align}
 \det h_L(z)=-\frac{\Delta_{\rm rod}(z)}{p_L(z)}\,,
 \qquad z<z_1\,.
\end{align}
Here $h_L$ denotes the $2\times2$ Killing block in the directions $(k,m_1)$. These reconstruction formulas hold wherever $p_L(z)\ne0$. The additional asymptotic and endpoint conditions required for the boundary reconstruction are summarized in Section~\ref{subsec:general-beta-from-rod-data}.

\subsection{Congruence to the monodromy matrix}

We now relate the rational boundary matrix $F_L$ of the preceding subsection to the monodromy matrix $\cM(w)$ in the fixed Hopf frame. Let
\begin{align}
 h=\det h_L\,,\qquad \mathbf b=\mathbf b^L\,.
\end{align}
The reconstruction formulas \eqref{eq:main-lt-schur-reconstruction} can then be inverted to express $F_L$ directly in terms of the left-axis fields:
\begin{align}
 F_L=
 \begin{pmatrix}
 -h_L-\dfrac{\mathbf b\mathbf b^T}{h}
 &-\dfrac{\mathbf b}{h}\\[2mm]
 -\dfrac{\mathbf b^T}{h}
 &-\dfrac{1}{h}
 \end{pmatrix}.
 \label{eq:bmrod-FL-block-form}
\end{align}
On the left exterior axis, $m_2$ vanishes. Since
\begin{align}
 m_+=\frac{m_1+m_2}{2\ell}\,,\qquad
 m_-=\frac{m_2-m_1}{2}\,,
\end{align}
the reduced Killing block in the directions $(m_+,k)$ is related to $h_L$, written in the directions $(k,m_1)$, by
\begin{align}
 \widetilde g_L
 &=C_\ell^T h_L C_\ell\,,\qquad
 C_\ell=
 \begin{pmatrix}
 0&1\\
 \dfrac{1}{2\ell}&0
 \end{pmatrix}.
 \label{eq:general-hopf-congruence}
\end{align}
Its determinant is
\begin{align}
 \det\widetilde g_L
 =-\frac{\Delta_{\rm rod}}{4\ell^2p_L}\,.
\end{align}
The corresponding dual potentials are fixed by the relations derived in Appendix~\ref{sec:red-5d},
\begin{align}
 \left.\chi_2\right|_{I_L}
 &=\frac{b_1^L-2z}{4\ell^2}+C_2\,,\qquad
 \left.\chi_3\right|_{I_L}
 =\frac{b_0^L}{2\ell}+C_3\,.
 \label{eq:b-chi-relation}
\end{align}
Here $C_2$ and $C_3$ are the integration constants given by \eqref{eq:bmrod-gauge-from-endpoints}.

\medskip

With this common scalar gauge, define the $w$-dependent congruence matrix
\begin{align}
 R_\ell(w)=
 \begin{pmatrix}
 0&0&2\ell\\
 0&\dfrac{1}{2\ell}&2\ell C_2-\dfrac{w}{\ell}\\
 1&0&2\ell C_3
 \end{pmatrix}\,,
 \qquad
 \det R_\ell=-1\,.
 \label{eq:bmrod-congruence-matrix}
\end{align}
Using \eqref{eq:general-hopf-congruence} and
\eqref{eq:b-chi-relation}, a direct calculation gives
\begin{align}
 R_\ell(w)F_L(w)R_\ell(w)^T
 &=
 \frac{Q_L(w)Q_L(w)^T}
 {\Delta_{{\rm KK},L}(w)}
 -
 \begin{pmatrix}
 0&0\\
 0&\widetilde g_L(w)
 \end{pmatrix}
 =H_L(w)\,,
 \label{eq:bmrod-FL-congruence}
\end{align}
where
\begin{align}
 Q_L(w)
 &=
 \begin{pmatrix}
 1\\[1mm]
 \dfrac{b_1^L(w)-2w}{4\ell^2}+C_2\\[2mm]
 \dfrac{b_0^L(w)}{2\ell}+C_3
 \end{pmatrix}\,,
 \qquad
 \Delta_{{\rm KK},L}(w)
 =-\frac{h(w)}{4\ell^2}\,.
 \label{eq:bmrod-left-branch-vector}
\end{align}
Thus, the rational boundary matrix $F_L$ is related by an explicit congruence transformation to the symmetric coset matrix $H_L$ on the left reference axis.

\medskip

Under the factorization and boundary-limit assumptions stated in
Section~\ref{sec:direct-bm-rod-monodromy}, the normalized reference-axis substitution rule gives
\begin{align}
 \cM(w)
 =\left.M_L(z)\right|_{z=w}
\end{align}
on the left exterior reference interval, as derived in
Section~\ref{subsec:reference-axis-substitution}. Since $H_L=\eta M_L$, the congruence relation
\eqref{eq:bmrod-FL-congruence} therefore yields
\begin{align}
 \cM(w)
 &=\eta R_\ell(w)F_L(w)R_\ell(w)^T\nonumber\\
 &=\frac{
 \eta R_\ell(w)\mathcal P_L(w)R_\ell(w)^T}
 {\Delta_{\rm rod}(w)}\,.
 \label{eq:bmrod-equivalence-formula}
\end{align}
The equality, initially obtained on the reference interval, extends throughout the connected domain of meromorphic continuation.
It follows that the construction of Lucietti et~al.~\cite{Lucietti:2020ltw} reproduces the monodromy matrix in precisely the same Hopf frame, common scalar gauge, and BM normalization as the direct endpoint construction of Section~\ref{sec:direct-bm-rod-monodromy}. In particular,
\begin{align}
 \eta\,\mathsf T_1(w)\cdots
 \mathsf T_N(w)H_\infty
 &=
 \eta R_\ell(w)F_L(w)R_\ell(w)^T\,.
 \label{eq:main-equality-of-constructions}
\end{align}
This identity is an equality of the complete monodromy matrices. It should not be interpreted as an identification of the individual BZ boundary transition matrices $P_i$ with the BM endpoint transfer matrices $\mathsf T_i$. The two sets of factors arise from different linear systems and different intermediate variables, even though their complete products encode the same normalized monodromy.

\medskip

Conversely, the relation can be inverted:
\begin{align}
 F_L^{\rm BM}(w)
 =R_\ell(w)^{-1}\eta\cM(w)R_\ell(w)^{-T}\,.
 \label{eq:bmrod-FL-from-monodromy}
\end{align}
Thus, once the monodromy matrix $\cM(w)$ has been obtained from the endpoint construction, the corresponding rational left-axis boundary matrix can be reconstructed directly, without separately solving the BZ boundary linear system for the full Killing Gram matrix $G$.

\subsubsection*{Direct comparison at a rod endpoint}

Equation~\eqref{eq:main-equality-of-constructions} provides two representations of the monodromy matrix. The left-hand side is obtained by solving the BM linear system on each rod and matching the solutions across adjacent rod endpoints, whereas the right-hand side is obtained by applying the reference-axis substitution rule to the coset matrix reconstructed from the BZ boundary data. Although these two constructions yield the same monodromy matrix, their equivalence is not manifest. We now establish this equivalence explicitly by comparing the two representations at each rod endpoint.

\medskip

Using the symmetry $F_L^T=F_L$, the expression for the left-axis boundary matrix in \eqref{eq:main-lt-transition-product} can be rewritten as
\begin{align}
 F_L(w)&=P_1(w)\cdots P_N(w)\eta\,,
\end{align}
Consequently, the equality of the two monodromy constructions in \eqref{eq:main-equality-of-constructions} is equivalent to
\begin{align}
 R_\ell P_1\cdots P_N\eta R_\ell^T
 &=\mathsf T_1\cdots\mathsf T_N H_\infty\,.
\end{align}
We assume that the rod endpoints are distinct and that $\omega_a\ne0$ on every rod, so that the individual BM transfer matrices~\eqref{eq:bmrod-endpoint-matrices} are well defined.

\medskip

To relate the BZ and BM transition matrices, we introduce a family of $3\times3$ matrices $D_a(w)$, one for each rod $I_a$. We choose the initial matrix on the left exterior rod to be
\begin{align}
 D_1(w)&=R_\ell(w)\,.
 \label{eq:bmrod-intertwiner-initial}
\end{align}
We then define the remaining matrices recursively by requiring
\begin{align}
 D_i(w)P_i(w)&=\mathsf T_i(w)D_{i+1}(w)\,,
 \qquad i=1,\ldots,N\,.
 \label{eq:bmrod-intertwiner-local}
\end{align}
Equivalently, for generic $w$, this gives the forward recursion
\begin{align}
 D_{i+1}(w)&=\mathsf T_i(w)^{-1}D_i(w)P_i(w).
\end{align}
Together with the initial condition, this recursion uniquely determines the family $\{D_a(w)\}$. Iterating the relation yields
\begin{align}
 D_1P_1\cdots P_N
 &=\mathsf T_1\cdots\mathsf T_ND_{N+1}\,.
\end{align}
Using the complete-matrix identity \eqref{eq:main-equality-of-constructions}, we obtain
\begin{align}
 D_{N+1}(w)&=H_\infty\bigl(\eta R_\ell(w)^T\bigr)^{-1}\,.
\end{align}
Since $R_\ell(w)$ is polynomial and has constant nonzero determinant, both $D_1(w)$ and $D_{N+1}(w)$ are polynomial matrices.

\medskip

Each of $P_i^{\pm1}(w)$ and $\mathsf T_i^{\pm1}(w)$ can have a finite pole only at $w=z_i$. Starting from the polynomial matrix $D_1(w)$, the forward recursion (277) shows that $D_a(w)$ is a rational matrix whose possible finite poles are restricted to $z_1,\ldots,z_{a-1}$. Similarly, starting from the polynomial matrix $D_{N+1}(w)$, the backward recursion
\begin{align}
 D_i(w)&=\mathsf T_i(w)D_{i+1}(w)P_i(w)^{-1}
\end{align}
shows that the possible finite poles of $D_a(w)$ are restricted to $z_a,\ldots,z_N$. Since these two sets are disjoint, $D_a(w)$ has no finite poles and must therefore be a polynomial matrix.

\medskip

To establish the degree bound, we examine the asymptotic behavior as $w\to\infty$. For $a\ge2$, starting from $D_1(w)=R_\ell(w)$ and iterating \eqref{eq:bmrod-intertwiner-local}, we obtain $D_2(w),\ldots,D_a(w)$. Substituting $P_i(w)=X_i(z_i,w)^{-1}X_{i+1}(z_i,w)$ yields
\begin{align}
 D_a(w)
 &=\bigl(\mathsf T_1(w)\cdots\mathsf T_{a-1}(w)\bigr)^{-1}
 R_\ell(w)X_1(z_1,w)^{-1}
 \nonumber\\
 &\quad\times
 \left[
 \prod_{j=2}^{a-1}
 \bigl(X_j(z_{j-1},w)X_j(z_j,w)^{-1}\bigr)
 \right]
 X_a(z_{a-1},w)\,,
\end{align}
where the factors in the bracket are ordered by increasing $j$.
Since the two factors associated with each rod involve the same constant basis transformation $L_j$, the triangular form of $X_j$ in \eqref{eq:main-lt-local-data} implies
\begin{align}
 X_j(z_{j-1},w)X_j(z_j,w)^{-1}
 &=\mathbf1_3+O(w^{-1})\,.
\end{align}
On the left exterior rod, $L_1=\mathbf1_3$, and the first two columns of $R_\ell(w)$ are constant, while its third column is linear in $w$. Consequently, $R_\ell(w)X_1(z_1,w)^{-1}$ remains bounded as $w\to\infty$. Furthermore, since each $\mathsf T_i(w)^{-1}=\mathbf1_3+O(w^{-1})$ and $X_a(z_{a-1},w)=O(w)$, it follows that $D_a(w)=O(w)$. Since $D_a(w)$ is polynomial, each of its entries must be of degree at most one. The same conclusion holds for the left exterior rod, where $D_1(w)=R_\ell(w)$.

\medskip

In addition to the polynomial degree bound, the intertwiners satisfy a determinant constraint and a residue relation at each rod endpoint.
The determinant identities $\det P_i=\det\mathsf T_i=1$ and $\det R_\ell=-1$ imply that $\det D_a(w)=-1$ for all $a$ and $w$. Since both $D_i(w)$ and $D_{i+1}(w)$ are polynomial matrices, they are regular at $w=z_i$. Taking the residue of \eqref{eq:bmrod-intertwiner-local} at $w=z_i$, we obtain
\begin{align}
 D_i(z_i)\operatorname*{Res}_{w=z_i}P_i(w)
 &=-\mathsf N_iD_{i+1}(z_i)\,.
 \label{eq:bmrod-intertwiner-residue}
\end{align}
In the explicit construction below, we derive two expressions for $D_a(w)$ on each finite rod $I_a$, using the data at its two endpoints, $z_{a-1}$ and $z_a$. Since both expressions describe the same intertwiner, they must agree identically as functions of $w$.

\medskip

We now construct the family of intertwiners $\{D_a(w)\}_{a=1}^{N+1}$ explicitly. To simplify the matching relation \eqref{eq:bmrod-intertwiner-local}, we introduce the matrices
\begin{align}
 B_{a,i}(w)=D_a(w)X_a(z_i,w)^{-1}\,,\qquad a=i,i+1\,.
\end{align}
Since $X_i(z_i,w)P_i(w)=X_{i+1}(z_i,w)$, as follows from \eqref{eq:main-lt-transition-product}, the matching relation \eqref{eq:bmrod-intertwiner-local} can be rewritten as
\begin{align}
 B_{i+1,i}(w)=\mathsf T_i(w)^{-1}B_{i,i}(w)\,.
 \label{eq:matching-BTB}
\end{align}
This relation allows us to determine the matrices $B_{a,i}(w)$ successively from the left-axis normalization. In particular, it provides a convenient way to track their residues at successive rod endpoints.
To evaluate $B_{a,i}(w)$ explicitly, we first derive a convenient expression for $X_a(z,w)^{-1}$ in terms of the rod vector $v_a$. In the original Killing basis $(k,m_1,m_2)$, the rod vector has components $v_a=(v_a^0,v_a^1,v_a^2)^T$, whereas in the rod-adapted Killing basis $\widetilde E_a$, its components are $e_3=(0,0,1)^T$. Since $\widetilde E_a=L_a^{-1}E$ by \eqref{eq:general-basis-convention}, these components satisfy $v_a^T=e_3^TL_a^{-1}$. The BZ solution \eqref{eq:main-lt-local-data} can therefore be rewritten as
\begin{align}
 X_a(z,w)
 &=-\mathbf1_3+
   \bigl[\widehat{\mathbf q}_a(z)+2(w-z)\mathbf e_a\bigr]v_a^T\,,
 \label{eq:bmrod-intertwiner-boundary-solution}
\end{align}
where we have introduced
\begin{align}
    \widehat{\mathbf q}_a(z)=L_a\binom{\mathbf q_a(z)}{1}\,,\qquad \mathbf e_a=L_ae_3\,.
\end{align}
The identities $v_a^T\mathbf e_a=v_a^T\widehat{\mathbf q}_a(z)=1$ then give
\begin{align}
 X_a(z,w)^{-1}
 &=-\mathbf1_3+
 \left[\mathbf e_a+\frac{\widehat{\mathbf q}_a(z)}{2(w-z)}\right]v_a^T\,,
 \qquad w\ne z\,.
\end{align}

\medskip

We first determine $B_{1,1}(w)$ from the left-axis normalization. To this end, we write the congruence matrix \eqref{eq:bmrod-congruence-matrix} in block-column form as
\begin{align}
    R_\ell(w)=\begin{pmatrix}
 0&0&2\ell\\
 0&\dfrac{1}{2\ell}&2\ell C_2-\dfrac{w}{\ell}\\
 1&0&2\ell C_3
 \end{pmatrix}=
 [\,U\ \ c(w)\,]\,,
 \label{R-block}
\end{align}
where $U$ denotes the matrix formed by the first two columns, and the third column $c(w)$ satisfies
\begin{align}
    c(w)=c(z_1)+(w-z_1)(0,-1/\ell,0)^T\,.
\end{align}
On the left exterior rod, $L_1=\mathbf1_3$ and $\mathbf q_1(z_1)=\mathbf b^L(z_1)$. The inverse of the triangular matrix $X_1(z_1,w)$ in \eqref{eq:main-lt-local-data} therefore gives
\begin{align}
 B_{1,1}(w)=R_\ell(w)X_1(z_1,w)^{-1}
 =\left[\,-U\ \ \frac{U\mathbf b^L(z_1)+c(w)}{2(w-z_1)}\,\right]\,.
\end{align}
The relation \eqref{eq:b-chi-relation}, together with \eqref{R-block}, implies
\begin{align}
 U\mathbf b^L(z_1)+c(z_1)=2\ell Q_1\,,
\end{align}
where $Q_1$ is defined in \eqref{eq:bmrod-endpoint-data}. Substituting this identity and the expression for $c(w)$ into the preceding formula for $B_{1,1}(w)$, we obtain
\begin{align}
 B_{1,1}(w)=K+\frac{\ell}{w-z_1}Q_1e_3^T\,,
 \qquad
 K=
 \begin{pmatrix}
  0&0&0\\
  0&-1/(2\ell)&-1/(2\ell)\\
  -1&0&0
 \end{pmatrix}\,.
\end{align}

\medskip

We next examine how the residue at $w=z_i$ changes across a rod endpoint under the matching relation \eqref{eq:matching-BTB}. Define the row vector $r_i^T=(-\boldsymbol\chi_i^T\Delta\boldsymbol a_i,\,\Delta\boldsymbol a_i^T)$. Since $r_i^TQ_i=0$, the inverse of the BM transfer matrix \eqref{eq:bmrod-endpoint-matrices} takes the form
\begin{align}
    \mathsf T_i^{-1}=\mathbf1_3+\frac{\ell Q_ir_i^T}{w-z_i}\,.
\end{align}
Motivated by the expression for $B_{1,1}(w)$, we assume inductively that $B_{i,i}(w)$ has the form
\begin{align}
    B_{i,i}=K+\frac{\ell Q_i\gamma_i^T}{w-z_i}\,,
\end{align}
where $\gamma_i^T$ is a row vector to be determined. Substituting this expression into the matching relation \eqref{eq:matching-BTB}, we obtain
\begin{align}
 B_{i+1,i}
 =\left(\mathbf1_3+\frac{\ell Q_ir_i^T}{w-z_i}\right)
  \left(K+\frac{\ell Q_i\gamma_i^T}{w-z_i}\right)
 =K+\frac{\ell Q_i}{w-z_i}\bigl(\gamma_i^T+r_i^TK\bigr)\,.
\end{align}
The potential double pole vanishes because $r_i^TQ_i=0$. We now relate the change $r_i^TK$ in the residue row vector to the rod vectors on either side of $z_i$. From \eqref{eq:bmrod-constant-kk-data}, we obtain
\begin{align}
 \frac{v_a^T}{\omega_a}
 &=\left(-a_a^t,\,
        -\frac{a_a^+}{2\ell}-\frac12,\,
        -\frac{a_a^+}{2\ell}+\frac12\right),\\
 \frac{v_{i+1}^T}{\omega_{i+1}}-\frac{v_i^T}{\omega_i}
 &=\left(-\Delta a_i^t,-\frac{\Delta a_i^+}{2\ell},
                       -\frac{\Delta a_i^+}{2\ell}\right)=r_i^TK\,.
\end{align}

\medskip

The initial condition for this recursion follows from the expression for $B_{1,1}(w)$:
\begin{align}
    \gamma_1^T=e_3^T=\frac{1}{\omega_1}v_1^T\,.
\end{align}
It follows by induction that if the incoming residue row vector is $v_i^T/\omega_i$, then the outgoing one is $v_{i+1}^T/\omega_{i+1}$. Furthermore, the identity $v_a^TX_a(z_i,w)=2(w-z_i)v_a^T$, which follows from \eqref{eq:bmrod-intertwiner-boundary-solution}, yields, for $a\in\{i,i+1\}$,
\begin{align}
 D_a(w)
 &=\left(K+\frac{\ell Q_i v_a^T}{(w-z_i)\omega_a}\right)X_a(z_i,w)
   =KX_a(z_i,w)+\frac{2\ell}{\omega_a}Q_i v_a^T\,.
 \label{eq:bmrod-intertwiner-explicit}
\end{align}
Thus, $D_a(w)$ is explicitly expressed as a polynomial matrix of degree at most one in $w$.

\medskip

For a finite rod $I_a$, the matching relation \eqref{eq:matching-BTB} at its left endpoint $z_{a-1}$ determines $B_{a,a-1}(w)$, from which \eqref{eq:bmrod-intertwiner-explicit} gives $D_a(w)$. To continue the recursion across the right endpoint $z_a$, we must show that the same matrix can also be expressed in terms of the data at $z_a$ as
\begin{align}
     D_a(w)=KX_a(z_a,w)+\frac{2\ell}{\omega_a}Q_av_a^T\,.
\end{align}
To verify this equality, we compare the two expressions using the differences between the endpoint data. Let $\Delta$ denote the value at $z_a$ minus that at $z_{a-1}$, and recall that $l_a=z_a-z_{a-1}$. The potential increments \eqref{eq:bmrod-axis-increment} and \eqref{eq:bmrod-horizon-increment} imply
\begin{align}
 \frac{2\ell}{\omega_a}(Q_a-Q_{a-1})
 &=2l_aK\mathbf e_a-K\Delta\widehat{\mathbf q}_a\,.
 \label{eq:bmrod-intertwiner-rod-increment}
\end{align}
The right-hand side can be evaluated explicitly using \eqref{eq:general-axis-change-of-basis}, yielding
\begin{align}
 2l_aK\mathbf e_a-K\Delta\widehat{\mathbf q}_a
 &=
 \begin{cases}
 \begin{pmatrix}
 0\\ c_a\Delta b_1^a-2d_al_a\\ \Delta b_0^a
 \end{pmatrix}, & I_a\text{ an axis rod}\,,\\[4mm]
 \begin{pmatrix}
 0\\ (\Delta s_1^a+\Delta s_2^a)/(2\ell)\\
 -\Omega_a^1\Delta s_1^a-\Omega_a^2\Delta s_2^a-2l_a
 \end{pmatrix}, & I_a\text{ a horizon rod}\,.
 \end{cases}
\end{align}
At fixed $w$, the difference between the first terms of the two expressions for $D_a(w)$ is $(K\Delta\widehat{\mathbf q}_a-2l_aK\mathbf e_a)v_a^T$. By \eqref{eq:bmrod-intertwiner-rod-increment}, this difference is exactly canceled by the difference between the second terms. Thus, the two expressions agree identically in $w$. Evaluating $D_a(w)$ at the right endpoint and multiplying by $X_a(z_a,w)^{-1}$, we obtain
\begin{align}
    B_{a,a}=K+\frac{\ell Q_a v_a^T}{\omega_a(w-z_a)}\,.
\end{align}
This provides the initial expression needed to continue the recursion across the next endpoint and completes the inductive construction starting from $D_1=R_\ell$. Consequently, the following relations hold at every rod endpoint:
\begin{align}
 \mathsf T_i B_{i+1,i}=B_{i,i}\,,\qquad
 D_iP_i=B_{i,i}X_{i+1}(z_i,w)=\mathsf T_iD_{i+1}\,.
\end{align}
These relations verify the local intertwining condition \eqref{eq:bmrod-intertwiner-local} explicitly in terms of the rod data and establish the consistency of the two constructions at each endpoint.

\subsection{Asymptotic and endpoint conditions}
\label{subsec:general-beta-from-rod-data}

The boundary reconstruction requires additional conditions on asymptotic flatness and regularity on the rods and at their endpoints. These conditions constrain the full rational boundary matrix $F_L(w)$, since its asymptotic expansion alone does not determine the locations of its finite poles. We begin with the asymptotic behavior of the Killing block $h_L(z)$ on the left exterior axis as $z\to-\infty$, given by Eq.~(203) of Ref.~\cite{Lucietti:2020ltw}:
\begin{align}
 h_L(z)=
 \begin{pmatrix}
 -1-\dfrac{4M_{\rm ADM}}{3\pi z}+\cO(z^{-2})
 &
 \dfrac{2J_1}{\pi z}+\cO(z^{-2})
 \\[2mm]
 \dfrac{2J_1}{\pi z}+\cO(z^{-2})
 &
 -2z+\cO(1)
 \end{pmatrix},
 \qquad z\to-\infty\,.
 \label{eq:general-left-axis-asymptotics}
\end{align}
The reconstruction formulas then imply $F_{L,vv}=-1/(2z)+\cO(z^{-2})$. Since $p_L=\Delta_{\rm rod}F_{L,vv}$, we obtain
\begin{align}
 p_L(z)
 &=-\frac12 z^{N-1}+\cO(z^{N-2})
 =-\frac12\prod_{A=1}^{N-1}(z-\beta_A)\,.
 \label{eq:general-p-polynomial-leading}
\end{align}
For $N=1$, this reduces to $p_L=-1/2$. The asymptotic gauge condition $\mathbf b^L\to0$ also implies $\deg c_{L,\mu}\leq N-2$, so that $\mathbf c_L=0$ when $N=1$. On the open left exterior axis, the Killing block $h_L$ must be finite, nondegenerate, and of Lorentzian signature. The reconstruction formula \eqref{eq:main-lt-schur-reconstruction} therefore requires (Theorem~4 of Ref.~\cite{Lucietti:2020ltw})
\begin{align}
 \frac{p_L(z)}{\Delta_{\rm rod}(z)}>0\,.
\end{align}
Thus, $p_L$ cannot vanish on the open left exterior axis. At the adjacent regular corner or nondegenerate horizon endpoint $z=z_1$, $\det h_L$ must have a simple zero. Using the reconstruction formula
\begin{align}
 \det h_L(z)
 =-\frac{\Delta_{\rm rod}(z)}{p_L(z)}\,,
\end{align}
we find that regularity requires $p_L(z_1)\ne0$. Moreover, the endpoint value of the reconstructed potential must agree with the prescribed rod data:
\begin{align}
 \mathbf b^L(z_1)
 =\frac{\mathbf c_L(z_1)}{p_L(z_1)}\,.
 \label{eq:general-left-endpoint-consistency}
\end{align}
This gives a consistency condition relating the rational boundary matrix to the prescribed endpoint data.

\medskip

The boundary data on any other rod can be obtained by transporting $F_L$ across the intervening rod endpoints. Following Eq.~(119) of Ref.~\cite{Lucietti:2020ltw}, we have
\begin{align}
 Z_a&=P_1\cdots P_{a-1}\,,\qquad
 F_a=Z_a^{-1}F_LZ_a^{-T}\,,\qquad
 \widetilde F_a=L_a^{-1}F_aL_a^{-T}\,.
 \label{eq:general-other-rod-data}
\end{align}
Here, the first congruence transformation transports the boundary matrix from the left exterior axis to the rod $I_a$, while the second expresses it in the rod-adapted Killing basis. Applying the Schur reconstruction to $\widetilde F_a$ then determines the corresponding nondegenerate Killing block and endpoint potentials. Both transformations are necessary to obtain the boundary data in the appropriate rod frame.

\medskip

The endpoint positions and axis rod vectors alone do not determine the polynomial $p_L$. The transition matrices $P_i$ also depend on the angular velocities and the endpoint values of the relevant potentials. In gauges where the potentials vanish at the initial endpoint of each finite rod, their jumps are given by
\begin{align}
 \Delta\mathbf b^a
 &=\boldsymbol{\mathcal G}[C_a]\,,\qquad
 \Delta s_i^a=\frac{4J_i^a}{\pi}\,.
\end{align}
The endpoint values on the exterior rods provide additional parameters, which must be consistent with the asymptotic gauge. The complete set of data must satisfy the symmetry condition $F_L^T=F_L$, the endpoint reconstruction conditions, the asymptotic normalization, and the signature conditions on each rod. For a smooth spacetime, the conical-regularity and corner conditions described in Appendix~\ref{sec:rod} must also be satisfied. In particular, the symmetry of $F_L$ alone does not guarantee the balance conditions or the global regularity of the reconstructed spacetime.

\subsection{Cancellation of auxiliary poles}

The congruence relation \eqref{eq:bmrod-equivalence-formula} also determines the pole structure of the monodromy matrix without requiring a separate analysis of the individual rational metric functions. Asymptotic flatness fixes
\begin{align}
 p_L(w)
 =-\frac12\prod_{A=1}^{N-1}(w-\beta_A)\,.
 \label{eq:main-lt-auxiliary-polynomial}
\end{align}
Through the Schur reconstruction \eqref{eq:main-lt-schur-reconstruction}, the roots $\beta_A$ may appear as poles of the reconstructed quantities $h_L$ and $\mathbf b^L$. These poles are, however, auxiliary from the viewpoint of the BM monodromy matrix. Indeed, $R_\ell(w)$ is polynomial in $w$ and has constant nonzero determinant, while \eqref{eq:bmrod-equivalence-formula} takes the form
\begin{align}
 \cM(w)
 =\frac{\eta R_\ell(w)\mathcal P_L(w)R_\ell(w)^T}
 {\Delta_{\rm rod}(w)}\,.
\end{align}
Thus the only possible finite poles of the complete monodromy matrix occur at the rod endpoints $w=z_i$; all denominators involving $p_L$, and hence all apparent poles at $w=\beta_A$, cancel in the complete expression.
For distinct rod endpoints, the residue at $w=z_i$ can equivalently be written as
\begin{align}
 \mathcal A_i
 =
 \frac{
 \eta R_\ell(z_i)\mathcal P_L(z_i)R_\ell(z_i)^T}
 {\Delta_{\rm rod}'(z_i)}\,.
 \label{eq:bmrod-residue-polynomial}
\end{align}
This expression agrees with the residue obtained directly from the BM endpoint product in
\eqref{eq:bmrod-residue-product}. In particular, if an auxiliary root $\beta_A$ coincides with a rod endpoint, it does not generate an additional monodromy pole. In such a limit, the complete rational expression must first be simplified before the coincident-root limit is taken.

\medskip

Once the boundary constraints of the preceding subsection are imposed, the auxiliary roots $\beta_A$ are determined by the scalar polynomial
\begin{align}
 p_L(w)=\Delta_{\rm rod}(w)(F_L(w))_{33}\,.
\end{align}
No separate classification of these roots as possible poles of the monodromy matrix is therefore required: the polynomial congruence \eqref{eq:bmrod-equivalence-formula} shows directly that all $p_L$-dependent denominators cancel from the complete monodromy matrix.

\medskip

Finally, the polynomial $p_L$ and its roots $\beta_A$ belong to the meromorphic reconstruction of the chosen left reference-axis branch. They should not be confused with physical data on the other rods. In particular, the physical Hopf twist potentials on successive rods are determined by the endpoint recursion \eqref{eq:bmrod-endpoint-recursion}; they must not be replaced by values obtained by meromorphically continuing the left-axis branch to those rods.

\section{Examples}\label{sec:examples}

We now apply the construction of Section~\ref{sec:direct-bm-rod-monodromy} to several explicit sets of extended rod data. We consider five-dimensional Minkowski spacetime, the doubly rotating Myers--Perry black hole, and the singly rotating Emparan-Reall black ring, and show that the resulting monodromy matrices coincide with those obtained independently from the corresponding spacetime solutions.

\subsection{Five-dimensional Minkowski spacetime}
For five-dimensional Minkowski spacetime, there is a single rod endpoint at $z_1=0$, separating the left exterior axis $I_L$, with rod vector $v_L=m_2$, from the right exterior axis $I_R$, with $v_R=m_1$. We choose the corresponding integral complements to be $u_L=m_1$ and $u_R=m_2$. The axis coefficients defined in \eqref{eq:bmrod-axis-coefficients} are therefore
\begin{align}
 \epsilon_L&=1\,,\qquad
 \epsilon_R=-1\,,\qquad
 \omega_L=1\,,\qquad
 \omega_R=-1\,,\qquad
 c_L=d_L=c_R=d_R=\frac{1}{2\ell}\,.
 \label{eq:example-flat-axis-coefficients}
\end{align}
There are no finite rods, so no finite-rod increments are present. The Kaluza--Klein vectors obtained from \eqref{eq:bmrod-constant-kk-data} are
\begin{align}
 \boldsymbol a_L
 &=\begin{pmatrix}-\ell\\0\end{pmatrix}\,,\qquad
 \boldsymbol a_R
 =\begin{pmatrix}\ell\\0\end{pmatrix}\,,
\end{align}
and hence
\begin{align}
 \Delta\boldsymbol a_1
 =\boldsymbol a_R-\boldsymbol a_L
 =\begin{pmatrix}
 2\ell\\
 0
 \end{pmatrix}.
\end{align}
Since $N=1$, the sums in the initial-twist formula \eqref{eq:bmrod-direct-initial-twist} are empty, and therefore
\begin{align}
 \chi_2(0,0)=\chi_3(0,0)=0\,.
\end{align}
Thus, the endpoint vector $Q_1$ defined in \eqref{eq:bmrod-endpoint-data} is
\begin{align}
 Q_1=
 \begin{pmatrix}
 1\\0\\0
 \end{pmatrix}.
\end{align}
Substituting these data into
\eqref{eq:bmrod-endpoint-matrices}, we obtain
\begin{align}
 \mathsf N_1
 &=2\ell^2
 \begin{pmatrix}
 0&1&0\\
 0&0&0\\
 0&0&0
 \end{pmatrix}\,,\qquad
 \mathsf T_1(w)
 =\mathbf{1}_3-\frac{\mathsf N_1}{w}
 =
 \begin{pmatrix}
 1&-\dfrac{2\ell^2}{w}&0\\
 0&1&0\\
 0&0&1
 \end{pmatrix}.
 \label{eq:bmrod-flat-factor}
\end{align}
Since there is only one endpoint, the ordered product \eqref{eq:bmrod-main-product} contains a single transfer matrix. We therefore find
\begin{align}
 \cM_{\rm Mink}(w)
 &=\eta\,\mathsf T_1(w)H_\infty\nonumber\\
 &=Y-\frac{2\ell^2}{w}E_{11}\,,
 \qquad
 E_{11}=\operatorname{diag}(1,0,0)\,.
 \label{eq:bmrod-flat-check}
\end{align}
This coincides exactly with the Minkowski monodromy matrix \eqref{eq:minkowski-monodromy-matrix}, obtained independently by applying the left-axis substitution rule \eqref{eq:coset-substitution-rule} to the explicit Minkowski coset matrix \eqref{eq:minkowski-coset-matrix}. Thus, even in the simplest one-endpoint example, the extended-rod construction reproduces the normalized BM monodromy matrix in the fixed Hopf frame.

\subsection{Doubly rotating Myers--Perry black hole}
\label{subsec:main-mp-two-spin}

We next consider the five-dimensional doubly rotating Myers--Perry black hole. In terms of the mass parameter $m$ and the two rotation parameters $a_1$ and $a_2$, the metric can be written as~\cite{Chakrabarty:2014ora}
\begin{align}
 ds_5^2={}&-\dd t^2
 +\frac{2m}{\Sigma_{\rm MP}}
 \left(
 \dd t-a_1\sin^2\theta\,\dd\phi^1
 -a_2\cos^2\theta\,\dd\phi^2
 \right)^2
 +\frac{\Sigma_{\rm MP}r^2}{D_{\rm MP}}\,\dd r^2
 +\Sigma_{\rm MP}\,\dd\theta^2\no\\
 &+(r^2+a_1^2)\sin^2\theta\,(\dd\phi^1)^2
 +(r^2+a_2^2)\cos^2\theta\,(\dd\phi^2)^2\,,
 \label{eq:main-mp-spacetime-metric}
\end{align}
where
\begin{align}
 \Sigma_{\rm MP}
 &=r^2+a_1^2\cos^2\theta+a_2^2\sin^2\theta\,,\qquad
 D_{\rm MP}
 =(r^2+a_1^2)(r^2+a_2^2)-2mr^2\,.
 \label{eq:main-mp-metric-functions}
\end{align}
The polar coordinate ranges over $0\leq\theta\leq\pi/2$, and both azimuthal coordinates $\phi^1$ and $\phi^2$ have period $2\pi$.
We restrict to the nonextremal black-hole branch
\begin{align}
 2m>(|a_1|+|a_2|)^2
\end{align}
and introduce
\begin{align}
 \alpha
 =\frac14
 \sqrt{
 \left[2m-(a_1+a_2)^2\right]
 \left[2m-(a_1-a_2)^2\right]
 }>0\,.
 \label{eq:main-mp-metric-alpha}
\end{align}
The outer horizon is located at $r=r_+$, where
\begin{align}
 r_+^2
 &=m-\frac{a_1^2+a_2^2}{2}+2\alpha\,,
\end{align}
and its angular velocities are
\begin{align}
 \Omega_i
 =\frac{a_i}{r_+^2+a_i^2}\,,
 \qquad i=1,2\,.
 \label{eq:main-mp-metric-horizon}
\end{align}
The corresponding Weyl--Papapetrou coordinates, chosen so that the horizon rod is centered at $z=0$, are
\begin{align}
 \rho
 &=\sqrt{D_{\rm MP}}\,\sin\theta\cos\theta\,,\qquad
 z
 =\frac{2r^2+a_1^2+a_2^2-2m}{4}\cos2\theta\,.
 \label{eq:main-mp-metric-weyl}
\end{align}
The boundary $\rho=0$ consists of three rods. The surface $\theta=\pi/2$ gives the left semi-infinite axis, on which $m_2$ vanishes, while $\theta=0$ gives the right semi-infinite axis, on which $m_1$ vanishes. The event horizon $r=r_+$ corresponds to the finite interval $-\alpha\leq z\leq\alpha\,.$ Thus the rod structure consists of the left $m_2$ axis, a finite horizon rod with generator
\begin{align}
 \xi=k+\Omega_1m_1+\Omega_2m_2\,,
\end{align}
and the right $m_1$ axis, with rod endpoints $z_1=-\alpha\,,\ z_2=\alpha\,.$ These data provide the starting point for applying the extended-rod construction.

\subsubsection*{Extended rod data}

We now construct the monodromy matrix directly from the extended rod data of the Myers--Perry solution. For comparison, the monodromy matrix of the Myers--Perry black hole in the $SO(4,4)$ BM formulation has previously been studied in Ref.~\cite{Sakamoto:2025sjq}. Here we instead apply the $SL(3,\mathbb R)$ construction developed above to the five-dimensional vacuum theory.
The rod structure consists of
\begin{align}
 I_L&=(-\infty,-\alpha)\,,\qquad
 I_H=(-\alpha,\alpha)\,,\qquad
 I_R=(\alpha,\infty)\,,
\end{align}
with $\alpha>0$, and the corresponding rod vectors are
\begin{align}
 v_L=m_2\,,\qquad
 v_H=k+\Omega_1m_1+\Omega_2m_2\,,\qquad
 v_R=m_1\,.
\end{align}
We choose the horizon-potential gauge
$s_i^H(-\alpha)=0$ and denote the corresponding horizon twist jumps by
\begin{align}
 \hat s_i:=\Delta s_i\,.
\end{align}
For later convenience, we introduce the combinations
\begin{align}
 \omega&=\Omega_2-\Omega_1\,,\qquad
 \sigma=\hat s_1+\hat s_2\,,\qquad
 S=4\alpha+\Omega_1\hat s_1+\Omega_2\hat s_2\,.
 \label{eq:main-mp-rod-combinations}
\end{align}
At this stage, $S$ is simply a convenient combination of the extended rod data; its relation to the ADM mass will emerge after imposing the symmetry condition $\cH(w)^T=\cH(w)$.
We first consider the generic case $\omega\ne0$, for which the Kaluza--Klein vector on the horizon rod is nonsingular in the chosen Hopf reduction. The normalized endpoint twists are then obtained directly from the Step~3 formulas.

\subsubsection*{Endpoint twists and the two transport matrices}

The rod directions determine the constant Kaluza--Klein vectors as
\begin{align}
 \boldsymbol a_L
 &=\begin{pmatrix}-\ell\\0\end{pmatrix},\qquad
 \boldsymbol a_H
 =-\frac{1}{\omega}
 \begin{pmatrix}
 \ell(\Omega_1+\Omega_2)\\
 1
 \end{pmatrix},\qquad
 \boldsymbol a_R
 =\begin{pmatrix}\ell\\0\end{pmatrix}.
\end{align}
Their jumps across the two rod endpoints are therefore
\begin{align}
 \Delta\boldsymbol a_1
 &=\boldsymbol a_H-\boldsymbol a_L
 =-\frac{1}{\omega}
 \begin{pmatrix}
 2\ell\Omega_1\\
 1
 \end{pmatrix},\qquad
 \Delta\boldsymbol a_2
 =\boldsymbol a_R-\boldsymbol a_H
 =\frac{1}{\omega}
 \begin{pmatrix}
 2\ell\Omega_2\\
 1
 \end{pmatrix}.
 \label{eq:main-mp-kk-vectors}
\end{align}
On the two exterior axes, the choices $(u_L,v_L)=(m_1,m_2)$ and $(u_R,v_R)=(m_2,m_1)$ give
\begin{align}
 (\epsilon_L,c_L,d_L)
 &=\left(
 1,\frac{1}{2\ell},\frac{1}{2\ell}
 \right),\qquad
 (\epsilon_R,c_R,d_R)
 =\left(
 -1,\frac{1}{2\ell},\frac{1}{2\ell}
 \right).
 \label{eq:example-mp-axis-coefficients}
\end{align}
There is no finite axis rod. The only finite rod is the horizon rod $I_H$, whose length is $l_H=2\alpha$ and whose twist jumps are $\Delta s_i^H=\hat s_i$. Substitution into \eqref{eq:bmrod-horizon-increment} gives
\begin{align}
 \mathbf d_H
 &=
 \begin{pmatrix}
 \dfrac{\hat s_1+\hat s_2}{4\ell^2}\\[1mm]
 -\dfrac{\Omega_1\hat s_1+\Omega_2\hat s_2+4\alpha}{2\ell}
 \end{pmatrix}
 =
 \begin{pmatrix}
 \dfrac{\sigma}{4\ell^2}\\[1mm]
 -\dfrac{S}{2\ell}
 \end{pmatrix},
 \no\\
 \Delta\boldsymbol\chi^H
 &=\omega\mathbf d_H
 =
 \begin{pmatrix}
 \dfrac{\omega\sigma}{4\ell^2}\\[1mm]
 -\dfrac{\omega S}{2\ell}
 \end{pmatrix}.
 \label{eq:example-mp-rod-increment}
\end{align}
We now apply the initial-twist formula \eqref{eq:bmrod-direct-initial-twist} together with the endpoint recursion \eqref{eq:bmrod-endpoint-recursion}. Writing $\boldsymbol\chi_i=(x_i,y_i)^T$, we obtain
\begin{align}
 Q_1
 &=
 \begin{pmatrix}
 1\\x_1\\y_1
 \end{pmatrix}
 =
 \begin{pmatrix}
 1\\[1mm]
 \dfrac{S-2\Omega_2\sigma}{8\ell^2}\\[1mm]
 \dfrac{\Omega_2S}{2\ell}
 \end{pmatrix},\qquad
 Q_2
 =
 \begin{pmatrix}
 1\\x_2\\y_2
 \end{pmatrix}
 =
 \begin{pmatrix}
 1\\[1mm]
 \dfrac{S-2\Omega_1\sigma}{8\ell^2}\\[1mm]
 \dfrac{\Omega_1S}{2\ell}
 \end{pmatrix}.
 \label{eq:main-mp-physical-endpoint-twists}
\end{align}
Thus, the endpoint values are determined entirely by the extended rod data before the remaining symmetry conditions are imposed.

\medskip

Using the endpoint formula \eqref{eq:bmrod-endpoint-matrices}, we find
\begin{align}
 \mathsf N_1&=\ell Q_1
 \begin{pmatrix}
 -\boldsymbol\chi_1^T\Delta\boldsymbol a_1&
 \Delta\boldsymbol a_1^T
 \end{pmatrix}=\frac{\ell}{\omega}
 \begin{pmatrix}1\\x_1\\y_1\end{pmatrix}
 (2\ell\Omega_1x_1+y_1,\,-2\ell\Omega_1,\,-1)\,,\\
 \mathsf N_2&=\ell Q_2
 \begin{pmatrix}
 -\boldsymbol\chi_2^T\Delta\boldsymbol a_2&
 \Delta\boldsymbol a_2^T
 \end{pmatrix}=\frac{\ell}{\omega}
 \begin{pmatrix}1\\x_2\\y_2\end{pmatrix}
 (-2\ell\Omega_2x_2-y_2,\,2\ell\Omega_2,\,1)\,,
\end{align}
It is convenient to introduce the row vectors
\begin{align}
 \mathbf p_1^T
 &=
 \frac{\ell}{\omega}
 \begin{pmatrix}
 2\ell\Omega_1x_1+y_1&
 -2\ell\Omega_1&
 -1
 \end{pmatrix},
 \no\\
 \mathbf p_2^T
 &=
 \frac{\ell}{\omega}
 \begin{pmatrix}
 -2\ell\Omega_2x_2-y_2&
 2\ell\Omega_2&
 1
 \end{pmatrix}.
 \label{eq:main-mp-endpoint-rows}
\end{align}
Then
\begin{align}
 \mathsf N_i=Q_i\mathbf p_i^T\,,
\end{align}
and the two transfer matrices take the compact form
\begin{align}
 \mathsf T_1(w)
 &=\mathbf1_3-\frac{Q_1\mathbf p_1^T}{w+\alpha}\,,\qquad
 \mathsf T_2(w)
 =\mathbf1_3-\frac{Q_2\mathbf p_2^T}{w-\alpha}\,.
 \label{eq:main-mp-explicit-endpoint-matrices}
\end{align}
By construction,
\begin{align}
 \mathbf p_i^TQ_i=0\,,
\end{align}
so that $\mathsf N_i^2=0$ and $\det\mathsf T_i=1$, in agreement with the general result \eqref{eq:bmrod-nilpotency}. The only nontrivial contraction required to multiply the two endpoint factors is
\begin{align}
 \mathbf p_1^TQ_2
 &=\frac12\left(S-\Omega_1\sigma\right),
 \no\\
 \mathsf N_1\mathsf N_2
 &=\frac{S-\Omega_1\sigma}{2}
 Q_1\mathbf p_2^T\,.
 \label{eq:main-mp-endpoint-contraction}
\end{align}
The symmetric-frame monodromy obtained from the ordered product is therefore
\begin{align}
 \cH(w)
 &=\mathsf T_1(w)\mathsf T_2(w)H_\infty\nonumber\\
 &=
 \left[
 \mathbf1_3
 -\frac{\mathsf N_1}{w+\alpha}
 -\frac{\mathsf N_2}{w-\alpha}
 +\frac{\mathsf N_1\mathsf N_2}{w^2-\alpha^2}
 \right]H_\infty\,.
 \label{eq:main-mp-bm-product}
\end{align}
Equivalently, since the two rod endpoints are distinct, this expression can be written in partial-fraction form as
\begin{align}
 \cH(w)
 =H_\infty
 +\frac{\mathsf R_-}{w+\alpha}
 +\frac{\mathsf R_+}{w-\alpha}\,,
\end{align}
with residues
\begin{align}
 \mathsf R_-
 &=
 -Q_1
 \left(
 \mathbf p_1^T
 +\frac{S-\Omega_1\sigma}{4\alpha}
 \mathbf p_2^T
 \right)H_\infty\,,
 \no\\
 \mathsf R_+
 &=
 \left(
 \frac{S-\Omega_1\sigma}{4\alpha}Q_1-Q_2
 \right)
 \mathbf p_2^TH_\infty\,.
 \label{eq:main-mp-unsymmetrized-residues}
\end{align}
At this stage, $\cH(w)$ is the candidate monodromy matrix determined by the extended rod data. The remaining symmetry condition $\cH(w)^T=\cH(w)$ will now impose the algebraic relations among $\alpha$, $\Omega_i$, and the horizon twist jumps required for the Myers--Perry solution.

\subsubsection*{Solving the symmetry condition in rod variables}

We now impose the symmetry condition $\cH(w)^T=\cH(w)$ directly on the product constructed above, without assuming the standard Myers--Perry parametrization. The independent components of the antisymmetric part can be written as
\begin{align}
 (w^2-\alpha^2)(\cH_{12}-\cH_{21})
 &=\frac{\hat s_2E_1-\hat s_1E_2}{4S}\,,\\
 (w^2-\alpha^2)(\cH_{13}-\cH_{31})
 &=\frac{\ell E_2}{2}\,,\\
 (w^2-\alpha^2)(\cH_{23}-\cH_{32})
 &=-\frac{w(E_1+E_2)}{4\ell}
 +\frac{-(4\alpha+2\Omega_2\hat s_2)E_1
 +(\Omega_1\hat s_1-\Omega_2\hat s_2)E_2}{16\ell}\,,
 \label{eq:main-mp-independent-symmetry-components}
\end{align}
where
\begin{align}
 E_i
 =\hat s_i-\Omega_iS(4\alpha+\Omega_i\hat s_i)\,,
 \qquad i=1,2\,.
 \label{eq:main-mp-symmetry-residuals}
\end{align}
The first expression is written for $S\ne0$, as is the case on the physical black-hole branch identified below. The $(1,3)$ component immediately gives $E_2=0$, while the coefficient of $w$ in the $(2,3)$ component then gives $E_1=0$. The symmetry condition therefore reduces to
\begin{align}
 \hat s_1
 &=\Omega_1S(4\alpha+\Omega_1\hat s_1)\,,\qquad
 \hat s_2
 =\Omega_2S(4\alpha+\Omega_2\hat s_2)\,.
 \label{eq:main-mp-rod-symmetry-equations}
\end{align}
These are the two moduli equations obtained directly from the ordered product of the BM transfer matrices, without reference to the standard Myers--Perry parameters.

\medskip

To solve these equations in terms of the rod variables, we introduce
\begin{align}
 \beta
 &=\alpha+\frac{\Omega_2\hat s_2}{2}\,,\qquad
 \gamma
 =\alpha+\frac{\Omega_1\hat s_1}{2}\,,\qquad
 S=2(\beta+\gamma)\,.
 \label{eq:main-mp-rod-beta-gamma}
\end{align}
Multiplying \eqref{eq:main-mp-rod-symmetry-equations} by $\hat s_i$ and using \eqref{eq:main-mp-rod-beta-gamma}, we obtain
\begin{align}
 \hat s_1^2
 &=S(\Omega_1\hat s_1)(4\alpha+\Omega_1\hat s_1)
 =4S(\gamma^2-\alpha^2)\,,\no\\
 \hat s_2^2
 &=S(\Omega_2\hat s_2)(4\alpha+\Omega_2\hat s_2)
 =4S(\beta^2-\alpha^2)\,.
 \label{eq:main-mp-squared-twist-jumps}
\end{align}
For the doubly rotating case considered here,
$\hat s_1\hat s_2\ne0$. Equation~\eqref{eq:main-mp-squared-twist-jumps} therefore excludes
$S=0$, $\beta=\pm\alpha$, and $\gamma=\pm\alpha$, but does not yet determine the sign of $S$.

\medskip

We next select the branch compatible with regular exterior axes and a smooth nondegenerate horizon. Under the reference-axis assumptions, the substitution rules \eqref{eq:coset-substitution-rule} and \eqref{eq:coset-right-axis-substitution} give
\begin{align}
 H_L(z)&=\cH(z)\,,\qquad
 H_R(z)=H_\infty\cH(z)^{-1}H_\infty\,,
 \qquad H_\infty=\eta Y\,.
\end{align}
Let $h_L$ and $h_R$ denote the Killing blocks in the ordered directions $(k,m_1)$ and $(k,m_2)$ on the left and right exterior axes, respectively. Block inversion of \eqref{eq:review-killing-block-coset}, together with the Hopf-basis transformation \eqref{eq:general-hopf-congruence}, gives
\begin{align}
 h_L(z)
 =\left.
 \frac{1}{\cH_{11}(w)}
 \begin{pmatrix}
  (\cH^{-1})_{22}(w)
   &-2\ell(\cH^{-1})_{23}(w)\\
  -2\ell(\cH^{-1})_{23}(w)
   &4\ell^2(\cH^{-1})_{33}(w)
 \end{pmatrix}
 \right|_{w=z}\,.
 \label{eq:main-mp-left-axis-from-monodromy}
\end{align}
The corresponding expression for $h_R$ is obtained by applying the same block reconstruction to $H_R$.

\medskip

Substituting the endpoint data \eqref{eq:main-mp-physical-endpoint-twists} and the contraction \eqref{eq:main-mp-endpoint-contraction} into the BM product \eqref{eq:main-mp-bm-product}, and using \eqref{eq:main-mp-rod-symmetry-equations} and \eqref{eq:main-mp-rod-beta-gamma}, we find
\begin{align}
 h_L(z)
 &=\frac{1}{\beta-z}
 \begin{pmatrix}
  z+\gamma&-\hat s_1/2\\
  -\hat s_1/2&
  2(z^2-\alpha^2)+S(\gamma-z)
 \end{pmatrix},
 \qquad z<-\alpha\,,\\
 h_R(z)
 &=\frac{1}{z+\gamma}
 \begin{pmatrix}
  \beta-z&-\hat s_2/2\\
  -\hat s_2/2&
  2(z^2-\alpha^2)+S(z+\beta)
 \end{pmatrix},
 \qquad z>\alpha\,.
 \label{eq:main-mp-axis-blocks}
\end{align}
No assumption on the signs of $S$, $\beta$, or $\gamma$ has been made at this stage. Using \eqref{eq:main-mp-squared-twist-jumps}, their determinants simplify to
\begin{align}
 \det h_L(z)
 &=-\frac{2(z^2-\alpha^2)}{\beta-z}\,,
 \qquad z<-\alpha\,,\\
 \det h_R(z)
 &=-\frac{2(z^2-\alpha^2)}{z+\gamma}\,,
 \qquad z>\alpha\,.
 \label{eq:main-mp-axis-determinants}
\end{align}
The regular-axis conditions \eqref{eq:rod-smooth-gram} require these blocks to remain smooth and Lorentzian throughout their respective open rods. Equation~\eqref{eq:main-mp-axis-determinants} therefore requires
\begin{align}
 \beta\geq-\alpha\,,\qquad
 \gamma\geq-\alpha\,.
\end{align}
The equality cases have already been excluded by
\eqref{eq:main-mp-squared-twist-jumps}, and hence
\begin{align}
 \beta+\alpha>0\,,\qquad
 \gamma+\alpha>0\,.
 \label{eq:main-mp-preliminary-branch}
\end{align}

\medskip

We can now determine the sign of $S$ from horizon regularity. At the left endpoint of the horizon rod, $m_2$ vanishes, whereas $m_1$ has strictly positive norm on the Riemannian horizon cross-section, as required by the horizon regularity conditions in Appendix~\ref{subsec:rod-smoothness}. Equation~\eqref{eq:main-mp-axis-blocks} gives
\begin{align}
 g(m_1,m_1)\big|_{z=-\alpha}
 =\frac{S(\gamma+\alpha)}{\beta+\alpha}>0\,.
 \label{eq:main-mp-endpoint-axial-norm}
\end{align}
Since both $\beta+\alpha$ and $\gamma+\alpha$ are positive, \eqref{eq:main-mp-endpoint-axial-norm} implies $S>0$. Equation~\eqref{eq:main-mp-squared-twist-jumps} then gives $|\beta|>\alpha$ and $|\gamma|>\alpha$. Combining these inequalities with $\beta,\gamma>-\alpha$ selects the physical branch
\begin{align}
 \beta>\alpha\,,\qquad
 \gamma>\alpha\,,\qquad
 S=2(\beta+\gamma)>0\,.
 \label{eq:main-mp-physical-branch}
\end{align}
Thus, the positivity of $S$ follows directly from the reconstructed boundary metric and the regularity of the exterior axes and horizon, without invoking either the positive-mass theorem or the Smarr relation.

\medskip

Finally, let
$
 \varepsilon_i=\operatorname{sgn}(\hat s_i)=\pm1\,.
$
On the physical branch \eqref{eq:main-mp-physical-branch}, the solution of \eqref{eq:main-mp-rod-symmetry-equations} is
\begin{align}
 \hat s_1
 &=2\varepsilon_1\sqrt{S(\gamma^2-\alpha^2)}\,,
 \qquad
 \Omega_1
 =\varepsilon_1
 \sqrt{\frac{\gamma-\alpha}{S(\gamma+\alpha)}}\,,\no\\
 \hat s_2
 &=2\varepsilon_2\sqrt{S(\beta^2-\alpha^2)}\,,
 \qquad
 \Omega_2
 =\varepsilon_2
 \sqrt{\frac{\beta-\alpha}{S(\beta+\alpha)}}\,.
 \label{eq:main-mp-rod-symmetry-solution}
\end{align}
Equivalently,
\begin{align}
 \hat s_1
 &=2S(\gamma+\alpha)\Omega_1\,,\qquad
 \hat s_2
 =2S(\beta+\alpha)\Omega_2\,.
\end{align}
Since both proportionality factors are strictly positive on the physical branch, $\Omega_i$ and $\hat s_i$ necessarily have the same sign.

\subsubsection*{Physical parametrization and the monodromy matrix}

We first extract the asymptotic charges directly from the boundary metric reconstructed from the monodromy matrix. Expanding \eqref{eq:main-mp-axis-blocks} at spatial infinity gives
\begin{align}
 (h_L)_{00}(z)
 &=-1-\frac{S}{2z}+\cO(z^{-2})\,,
 \qquad z\to-\infty\,,\\
 (h_L)_{01}(z)
 &=\frac{\hat s_1}{2z}+\cO(z^{-2})\,,
 \qquad z\to-\infty\,,\\
 (h_R)_{01}(z)
 &=-\frac{\hat s_2}{2z}+\cO(z^{-2})\,,
 \qquad z\to+\infty\,.
 \label{eq:main-mp-boundary-asymptotics}
\end{align}
Comparison with the ADM normalization
\eqref{eq:general-left-axis-asymptotics} and its right-axis counterpart, Eq.~(204) of Ref.~\cite{Lucietti:2020ltw}, identifies
\begin{align}
 M_{\rm ADM}
 &=\frac{3\pi S}{8}\,,\qquad
 J_i=\frac{\pi\hat s_i}{4}\,.
 \label{eq:main-mp-charges-from-monodromy}
\end{align}
The angular-momentum relation independently reproduces the twist-jump normalization
\eqref{eq:komar-twist-jump}. In particular, these identifications follow directly from the reconstructed asymptotic metric and do not assume the Smarr relation.

\medskip

Substituting \eqref{eq:main-mp-charges-from-monodromy} into the definition of $S$ in
\eqref{eq:main-mp-rod-combinations} gives
\begin{align}
 M_{\rm ADM}
 &=\frac{3\pi}{8}
 \left(
 4\alpha+\Omega_1\hat s_1+\Omega_2\hat s_2
 \right)\nonumber\\
 &=\frac{3\pi}{2}\alpha
 +\frac32
 \left(
 \Omega_1J_1+\Omega_2J_2
 \right).
 \label{eq:main-mp-rod-smarr}
\end{align}
This is the Smarr relation expressed in terms of the horizon rod length. The geometric horizon-area identity
\eqref{eq:rod-horizon-area}, applied to a horizon rod of length $2\alpha$, gives
\begin{align}
 \kappa\mathcal A_H=8\pi^2\alpha\,.
\end{align}
Equation~\eqref{eq:main-mp-rod-smarr} therefore becomes
\begin{align}
 \frac23M_{\rm ADM}
 =\frac{\kappa\mathcal A_H}{8\pi}
 +\Omega_1J_1+\Omega_2J_2\,,
 \label{eq:main-mp-smarr-from-monodromy}
\end{align}
which is the standard five-dimensional vacuum Smarr relation. Here the horizon-area identity follows from local horizon regularity and the Weyl normalization; the Smarr relation has not been used as an input.

\medskip

We next recover the standard mass and rotation parameters of the Myers--Perry metric \eqref{eq:main-mp-spacetime-metric} from the rod variables. Motivated by the asymptotic identifications
\eqref{eq:main-mp-charges-from-monodromy}, define
\begin{align}
 m&:=\frac{S}{2}
 =\frac{4M_{\rm ADM}}{3\pi}\,,\qquad
 a_i:=\frac{\hat s_i}{S}
 =\frac{3J_i}{2M_{\rm ADM}}\,,
 \no\\
 \hat s_i&=2ma_i\,,\qquad
 2m=4\alpha+\Omega_1\hat s_1+\Omega_2\hat s_2\,.
 \label{eq:main-mp-physical-data}
\end{align}
The symmetry equations
\eqref{eq:main-mp-rod-symmetry-equations}, together with
\eqref{eq:main-mp-rod-beta-gamma} and
\eqref{eq:main-mp-physical-data}, imply
\begin{align}
 \beta+\gamma&=m\,,\qquad
 \gamma^2-\alpha^2=\frac{ma_1^2}{2}\,,\qquad
 \beta^2-\alpha^2=\frac{ma_2^2}{2}\,.
 \label{eq:main-mp-solved-moduli-identities}
\end{align}
Subtracting the last two equations and using $\beta+\gamma=m$, we find
\begin{align}
 \gamma-\beta
 =\frac12(a_1^2-a_2^2)\,,
\end{align}
and hence
\begin{align}
 \beta
 &=\frac{2m-a_1^2+a_2^2}{4}\,,\qquad
 \gamma
 =\frac{2m+a_1^2-a_2^2}{4}\,.
 \label{eq:main-mp-moduli}
\end{align}
By using $\hat s_i=Sa_i$, the symmetry equations
\eqref{eq:main-mp-rod-symmetry-equations} further reduce to
\begin{align}
 a_1
 &=\Omega_1(4\alpha+\Omega_1\hat s_1)
 =2\Omega_1(\alpha+\gamma)\,,\\
 a_2
 &=\Omega_2(4\alpha+\Omega_2\hat s_2)
 =2\Omega_2(\alpha+\beta)\,.
\end{align}
Since $\alpha+\beta$ and $\alpha+\gamma$ are positive on the physical branch,
\begin{align}
 \Omega_1
 &=\frac{a_1}{2(\alpha+\gamma)}\,,\qquad
 \Omega_2
 =\frac{a_2}{2(\alpha+\beta)}\,.
 \label{eq:main-mp-angular-velocities-from-rods}
\end{align}
These are precisely the Myers--Perry horizon angular velocities, since
\begin{align}
 2(\alpha+\gamma)=r_+^2+a_1^2\,,\qquad
 2(\alpha+\beta)=r_+^2+a_2^2\,.
\end{align}
Finally, substituting \eqref{eq:main-mp-moduli} into
$\gamma^2-\alpha^2=ma_1^2/2$ gives
\begin{align}
 16\alpha^2
 &=16\gamma^2-8ma_1^2\nonumber\\
 &=
 \left[2m-(a_1+a_2)^2\right]
 \left[2m-(a_1-a_2)^2\right]>0\,.
 \label{eq:main-mp-alpha-from-rods}
\end{align}
The strict inequality follows from $\alpha>0$ on the nonextremal branch. Together with the physical branch selected above, this reproduces
\begin{align}
 2m>(|a_1|+|a_2|)^2\,.
\end{align}
Thus the standard nonextremal Myers--Perry parametrization is recovered entirely from the rod variables and the symmetry and regularity conditions. The endpoint vectors remain those of
\eqref{eq:main-mp-physical-endpoint-twists} in the common normalized scalar gauge.

\medskip

We now put the monodromy matrix into an explicit rank-one residue form. The $(1,1)$ components of the two residues follow directly from
\eqref{eq:main-mp-unsymmetrized-residues}:
\begin{align}
 (\mathsf R_-)_{11}
 &=-\frac{\ell^2(\alpha+\beta)}{\alpha}\,,\qquad
 (\mathsf R_+)_{11}
 =\frac{\ell^2(\beta-\alpha)}{\alpha}\,.
\end{align}
Since the symmetry conditions make each nonzero residue symmetric and of rank one, the remaining entries are determined by its normalized column direction. We choose
\begin{align}
 \mathbf u_-
 &=Q_1\,,\qquad
 \mathbf u_+
 =\frac{
 (S-\Omega_1\sigma)Q_1-4\alpha Q_2}
 {\omega\hat s_2}\,,
 \qquad
 \mathbf u_\pm=
 \begin{pmatrix}
 1\\c_\pm\\d_\pm
 \end{pmatrix},
\end{align}
where
\begin{align}
 c_\pm
 &=\frac{ma_1a_2}
 {4\ell^2(\pm\alpha-\beta)}
 \mp\frac{\alpha}{2\ell^2}
 +\frac{a_1^2-a_2^2}{8\ell^2}\,,\qquad
 d_\pm
 =-\frac{ma_2}
 {2\ell(\pm\alpha-\beta)}\,.
 \label{eq:main-mp-residue-vectors}
\end{align}
Substitution of \eqref{eq:main-mp-physical-data}--\eqref{eq:main-mp-moduli} gives these explicit expressions for $c_\pm$ and $d_\pm$; the intermediate algebra is presented in Appendix~\ref{sec:mp-comp}. The complete symmetric-frame monodromy matrix is therefore
\begin{align}
 \cH(w)
 &=H_\infty
 -\frac{\ell^2(\alpha+\beta)}{\alpha}
 \frac{\mathbf u_-\mathbf u_-^T}{w+\alpha}
 +\frac{\ell^2(\beta-\alpha)}{\alpha}
 \frac{\mathbf u_+\mathbf u_+^T}{w-\alpha}\,,\no\\
 \cM(w)&=\eta\cH(w)\,.
 \label{eq:main-mp-monodromy}
\end{align}
The matrix $\cH(w)$ is manifestly symmetric, and direct evaluation gives $\det\cH(w)=-1$. Both $\cH$ and $\cM$ have rank-one residues at $w=\pm\alpha$.
The monodromy matrix \eqref{eq:main-mp-monodromy}, constructed entirely from the extended rod data, agrees with the result obtained independently by applying the left-axis substitution rule \eqref{eq:coset-substitution-rule} to the explicit Myers--Perry metric \eqref{eq:main-mp-spacetime-metric}. The calculation in Appendix~\ref{sec:mp-comp}, culminating in \eqref{eq:appendix-mp-substitution-rod-equality}, establishes equality of the complete matrices in the same Hopf frame and common scalar gauge.

\medskip

The two residue columns have different geometric origins. The vector $\mathbf u_-=Q_1$ is the physical endpoint vector at $z=-\alpha$, whereas $\mathbf u_+$ is the normalized column direction of the residue at $w=\alpha$ obtained after the first endpoint factor has been transported through the ordered product. It should therefore not be identified with the physical endpoint vector $Q_2$ in \eqref{eq:main-mp-physical-endpoint-twists}.
When $\Omega_1=\Omega_2$, the individual endpoint factors written above become singular because the chosen Hopf reduction has $\omega=0$. The complete monodromy matrix, however, admits the regular continuation described by \eqref{eq:bmrod-regular-main-product}. The singly rotating limit is likewise most conveniently taken directly at the level of the residues in
\eqref{eq:main-mp-monodromy}. At fixed $m$ and $a_1$, as $a_2\to0$,
\begin{align}
 \alpha,\beta
 &\longrightarrow
 \alpha_0=\frac{2m-a_1^2}{4}>0\,,
\end{align}
and
\begin{align}
 \mathsf R_-
 &\longrightarrow
 -2\ell^2\mathbf u_0\mathbf u_0^T\,,
 \qquad
 \mathbf u_0=
 \begin{pmatrix}
 1\\
 m/(4\ell^2)\\
 0
 \end{pmatrix},\no\\
 \mathsf R_+
 &\longrightarrow
 m\mathbf v_0\mathbf v_0^T\,,
 \qquad
 \mathbf v_0=
 \begin{pmatrix}
 0\\
 -a_1/(2\ell)\\
 1
 \end{pmatrix}.
 \label{eq:main-mp-regular-single-spin-residues}
\end{align}
Here
$
 \beta-\alpha
 =\frac{ma_2^2}{2(\beta+\alpha)}
$
cancels the apparent divergence of $\mathbf u_+\mathbf u_+^T$. These finite residues therefore provide a regular singly rotating limit. Setting $a_1=0$ in the resulting expressions further gives the static limit.

\subsection{Singly rotating black ring}
\label{subsec:main-black-ring}

We next derive the monodromy matrix for the singly rotating Emparan--Reall black ring. 
The monodromy matrix of this solution was previously obtained in the $SO(4,4)$ BM linear system in Ref.~\cite{Sakamoto:2025xbq}. Here we derive it directly from the extended rod data within the $SL(3,\mathbb R)$ formulation.

\medskip

In angular coordinates with period $2\pi$, the metric can be written as~\cite{Emparan:2001wn}
\begin{align}
 ds_5^2={}&-\frac{F(v)}{F(u)}
 \left(dt-C_{\rm ER}R\sigma_{\rm ER}\frac{1+v}{F(v)}d\phi^1\right)^2
 \nonumber\\
 &+\frac{R^2F(u)}{(u-v)^2}
 \left[-\sigma_{\rm ER}^2\frac{G(v)}{F(v)}(d\phi^1)^2
       +\sigma_{\rm ER}^2\frac{G(u)}{F(u)}(d\phi^2)^2
       +\frac{du^2}{G(u)}-\frac{dv^2}{G(v)}\right],
 \label{eq:main-ring-explicit-metric}\\
 F(\xi)={}&1+\lambda_{\rm r}\xi,\qquad
 G(\xi)=(1-\xi^2)(1+\nu_{\rm r}\xi),\qquad
 \sigma_{\rm ER}=\frac{\sqrt{1-\lambda_{\rm r}}}{1-\nu_{\rm r}},
 \nonumber\\
 C_{\rm ER}={}&\varepsilon\sqrt{\frac{\lambda_{\rm r}
 (\lambda_{\rm r}-\nu_{\rm r})(1+\lambda_{\rm r})}
 {1-\lambda_{\rm r}}},\qquad \varepsilon=\pm1.
 \label{eq:main-ring-metric-functions}
\end{align}
Here $R>0$, $0<\nu_{\rm r}<\lambda_{\rm r}<1$, and $-1\leq u\leq1$, while the exterior region is described by $-1/\nu_{\rm r}<v\leq-1$. The event horizon is located at $v=-1/\nu_{\rm r}$. The axial Killing fields are $m_i=\partial_{\phi^i}$, and the factors $\sigma_{\rm ER}$ ensure regularity of both exterior axes when the angular coordinates are identified as $\phi^i\sim\phi^i+2\pi$. Regularity of the finite axis imposes the additional balance condition
\begin{align}
 \lambda_{\rm r}=\frac{2\nu_{\rm r}}{1+\nu_{\rm r}^2}\,.
\end{align}
For later comparison with the extended-rod construction, it is convenient to introduce the rod parameters
\begin{align}
\begin{split}
 \alpha&=\frac{R^2\nu_{\rm r}(1-\lambda_{\rm r})}
 {2(1-\nu_{\rm r})^2}\,,\qquad
 \delta=\frac{R^2(1-\lambda_{\rm r})}{2(1-\nu_{\rm r})^2}\,,\\
 m&=\frac{R^2\lambda_{\rm r}}{1-\nu_{\rm r}}\,,\qquad
 a=\frac{\varepsilon R}{1-\nu_{\rm r}}
 \sqrt{\frac{(\lambda_{\rm r}-\nu_{\rm r})(1+\lambda_{\rm r})}
 {\lambda_{\rm r}}}\,,\qquad
 \gamma=m-\alpha\,.
\end{split}
 \label{eq:main-ring-metric-parameter-map}
\end{align}
These relations imply the moduli relations \eqref{eq:main-ring-moduli}, but do not by themselves impose the balance condition. The direct left-axis calculation presented in Appendix~\ref{subsec:ring-left-substitution} provides an independent check of the monodromy matrix constructed below from the extended rod data.

\subsubsection*{Extended rod data}

We now apply the extended-rod construction to the singly rotating black-ring family. At this stage, we treat the rod moduli as independent data and impose no relations beyond those required by the rod structure. The constraints among them will instead be derived from the monodromy symmetry condition, after which the resulting parameters will be identified with those of the explicit metric in \eqref{eq:main-ring-metric-parameter-map}.
The four rods are
\begin{align}
 I_L&=(-\infty,-\alpha)\,,\qquad
 I_H=(-\alpha,\alpha)\,,\qquad
 I_D=(\alpha,\delta)\,,\qquad
 I_R=(\delta,\infty)\,,
 \qquad 0<\alpha<\delta\,.
\end{align}
Their corresponding rod vectors are
\begin{align}
 v_L&=m_2\,,\qquad
 \xi_H=k+\Omega m_1\,,\qquad
 v_D=m_2\,,\qquad
 v_R=m_1\,.
 \label{eq:main-ring-rods}
\end{align}
The horizon twist jumps are
$\Delta s_1=\hat s$ and $\Delta s_2=0$, and we first consider the rotating case $\Omega\ne0$.
We retain the Ernst-potential jump across the finite axis $I_D$ as an independent modulus. Choosing the reference gauge
$\mathbf b^D(\alpha)=0$, we write
\begin{align}
 \mathbf b^D(\alpha)&=0\,,\qquad
 \mathbf g_D
 =\mathbf b^D(\delta)-\mathbf b^D(\alpha)
 =\begin{pmatrix}
 g_0\\
 g_1
 \end{pmatrix},\qquad
 l_D=\delta-\alpha\,,\qquad
 S=4\alpha+\Omega\hat s\,.
 \label{eq:main-ring-unsolved-data}
\end{align}
Here $S$ is introduced simply as a convenient combination of the horizon rod data. In constructing the normalized endpoint twists, we keep the finite-axis data $\mathbf g_D$ unconstrained. As shown below, the monodromy symmetry condition will force the corresponding gravitational fluxes to vanish and will simultaneously determine the relation between $\Omega$ and $\hat s$.

\subsubsection*{Endpoint twists and the three transport matrices}

The rod directions determine the constant Kaluza--Klein vectors
\begin{align}
 \boldsymbol a_L&=\boldsymbol a_D=
 \begin{pmatrix}-\ell\\0\end{pmatrix}\,,\qquad
 \boldsymbol a_H=
 \begin{pmatrix}\ell\\\Omega^{-1}\end{pmatrix}\,,\qquad
 \boldsymbol a_R=
 \begin{pmatrix}\ell\\0\end{pmatrix}\,,
\end{align}
and hence their jumps across the three rod endpoints are
\begin{align}
 \Delta\boldsymbol a_1
 &=\boldsymbol a_H-\boldsymbol a_L
 =\begin{pmatrix}2\ell\\\Omega^{-1}\end{pmatrix}\,,\qquad
 \Delta\boldsymbol a_2
 =\boldsymbol a_D-\boldsymbol a_H
 =\begin{pmatrix}-2\ell\\-\Omega^{-1}\end{pmatrix}\,,\qquad
 \Delta\boldsymbol a_3
 =\boldsymbol a_R-\boldsymbol a_D
 =\begin{pmatrix}2\ell\\0\end{pmatrix}.
 \label{eq:main-ring-connection-jumps}
\end{align}
For the finite axis $I_3=I_D$, we choose $u_3=m_1$ and $v_3=m_2$. Together with the corresponding choices on the two exterior axes, \eqref{eq:bmrod-axis-coefficients} gives
\begin{align}
 \begin{array}{c|cc|cccc}
 I_a&u_a&v_a&\epsilon_a&\omega_a&c_a&d_a\\ \hline
 I_1=I_L&m_1&m_2&1&1&1/(2\ell)&1/(2\ell)\\
 I_3=I_D&m_1&m_2&1&1&1/(2\ell)&1/(2\ell)\\
 I_4=I_R&m_2&m_1&-1&-1&1/(2\ell)&1/(2\ell)
 \end{array}
 \label{eq:example-ring-axis-coefficients}
\end{align}
The finite axis has length $l_D=\delta-\alpha$ and Ernst-potential differences
$(\Delta b_0^D,\Delta b_1^D)=(g_0,g_1)$. Equation~\eqref{eq:bmrod-axis-increment} therefore gives
\begin{align}
 \mathbf d_D
 &=\begin{pmatrix}
 (g_1-2l_D)/(4\ell^2)\\
 g_0/(2\ell)
 \end{pmatrix}\,,\qquad
 \Delta\boldsymbol\chi^D
 =\mathbf d_D\,,
 \label{eq:example-ring-axis-increment}
\end{align}
where we used $\omega_D=1$.
On the horizon rod,
$l_H=2\alpha$,
$(\Omega_1,\Omega_2)=(\Omega,0)$, and
$(\Delta s_1^H,\Delta s_2^H)=(\hat s,0)$.
Equation~\eqref{eq:bmrod-horizon-increment} then gives
\begin{align}
 \mathbf d_H
 &=\begin{pmatrix}
 \hat s/(4\ell^2)\\
 -(\Omega\hat s+4\alpha)/(2\ell)
 \end{pmatrix}
 =\begin{pmatrix}
 \hat s/(4\ell^2)\\
 -S/(2\ell)
 \end{pmatrix}\,,\qquad
 \Delta\boldsymbol\chi^H
 =-\Omega\mathbf d_H
 =\begin{pmatrix}
 -\Omega\hat s/(4\ell^2)\\
 \Omega S/(2\ell)
 \end{pmatrix},
 \label{eq:example-ring-horizon-increment}
\end{align}
where $\omega_H=-\Omega$.
We keep $g_0$ and $g_1$ unconstrained at this stage and determine the normalized endpoint twists directly from Step~3. For later convenience, define
\begin{align}
 q_-&=\frac{4\delta+\Omega\hat s}{8\ell^2}\,,\qquad
 q_\delta=\frac{\Omega\hat s-4\alpha}{8\ell^2}\,.
 \label{eq:main-ring-rod-q-values}
\end{align}
Substituting the horizon and finite-axis increments into
\eqref{eq:bmrod-direct-initial-twist} and then applying the endpoint recursion
\eqref{eq:bmrod-endpoint-recursion}, we obtain the following endpoint vectors. Writing
$\boldsymbol\chi_i=(x_i,y_i)^T$, we have
\begin{align}
 Q_1
 &=\begin{pmatrix}1\\x_1\\y_1\end{pmatrix}
 =\begin{pmatrix}
 1\\
 q_--g_1/(4\ell^2)\\
 -g_0/(2\ell)
 \end{pmatrix}\,,\\
 Q_2
 &=\begin{pmatrix}1\\x_2\\y_2\end{pmatrix}
 =\begin{pmatrix}
 1\\
 q_--(g_1+\Omega\hat s)/(4\ell^2)\\
 (\Omega S-g_0)/(2\ell)
 \end{pmatrix}\,,\\
 Q_3
 &=\begin{pmatrix}1\\x_3\\y_3\end{pmatrix}
 =\begin{pmatrix}
 1\\
 -q_\delta\\
 \Omega S/(2\ell)
 \end{pmatrix}.
 \label{eq:main-ring-unsolved-endpoints}
\end{align}
Thus, all three endpoint twists are determined in the common scalar gauge, while the finite-axis data $g_0$ and $g_1$ remain independent moduli at this stage.

\medskip

Substituting these endpoint vectors and the jumps
$\Delta\boldsymbol a_i$ into
\eqref{eq:bmrod-endpoint-matrices} gives
\begin{align}
 \mathsf N_1
 &=Q_1\mathbf p_1^T\,,\qquad
 \mathbf p_1^T
 =(-2\ell^2x_1-\ell y_1/\Omega,\,
 2\ell^2,\,\ell/\Omega)\,,\no\\
 \mathsf N_2
 &=Q_2\mathbf p_2^T\,,\qquad
 \mathbf p_2^T
 =(2\ell^2x_2+\ell y_2/\Omega,\,
 -2\ell^2,\,-\ell/\Omega)\,,\no\\
 \mathsf N_3
 &=Q_3\mathbf p_3^T\,,\qquad
 \mathbf p_3^T
 =(-2\ell^2x_3,\,2\ell^2,\,0)\,.
\end{align}
The corresponding transfer matrices are
\begin{align}
 \mathsf T_1(w)
 &=\mathbf1_3-\frac{Q_1\mathbf p_1^T}{w+\alpha}\,,\qquad
 \mathsf T_2(w)
 =\mathbf1_3-\frac{Q_2\mathbf p_2^T}{w-\alpha}\,,\qquad
 \mathsf T_3(w)
 =\mathbf1_3-\frac{Q_3\mathbf p_3^T}{w-\delta}\,.
 \label{eq:main-ring-explicit-endpoint-matrices}
\end{align}
By construction, each row vector annihilates its corresponding endpoint vector,
\begin{align}
 \mathbf p_i^TQ_i=0\,,
\end{align}
and hence
$\mathsf N_i^2=0$ and $\det\mathsf T_i=1$.
To evaluate the ordered product, the required contractions reduce to
\begin{align}
 b&=l_D-\frac12\left(g_1+\frac{g_0}{\Omega}\right)\,,\qquad
 \mathbf p_1^TQ_2=2\alpha\,,\qquad
 \mathbf p_2^TQ_3=b\,,\qquad
 \mathbf p_1^TQ_3=2\alpha-b\,,\no\\
 \mathsf N_1\mathsf N_2
 &=2\alpha Q_1\mathbf p_2^T\,,\qquad
 \mathsf N_1\mathsf N_3
 =(2\alpha-b)Q_1\mathbf p_3^T\,,\qquad
 \mathsf N_2\mathsf N_3
 =bQ_2\mathbf p_3^T\,,\qquad
 \mathsf N_1\mathsf N_2\mathsf N_3
 =2\alpha bQ_1\mathbf p_3^T\,.
 \label{eq:main-ring-endpoint-contractions}
\end{align}
The ordered product therefore gives the symmetric-frame candidate monodromy
\begin{align}
 \cH(w)
 &=\mathsf T_1(w)\mathsf T_2(w)\mathsf T_3(w)H_\infty\nonumber\\
 &=H_\infty
 +\frac{\mathsf R_-}{w+\alpha}
 +\frac{\mathsf R_H}{w-\alpha}
 +\frac{\mathsf R_\delta}{w-\delta}\,,\no\\
 \cM(w)&=\eta\cH(w)\,.
 \label{eq:main-ring-bm-product}
\end{align}
Since the three rod endpoints $-\alpha$, $\alpha$, and $\delta$ are distinct, the condition $\cH(w)^T=\cH(w)$ is equivalent to requiring each of the three residue matrices $\mathsf R_-$, $\mathsf R_H$, and $\mathsf R_\delta$ to be symmetric separately.

\subsubsection*{Solving the symmetry condition in rod variables}

We now impose the symmetry condition on the three residues in \eqref{eq:main-ring-bm-product}. We begin with the residue at the left endpoint $w=-\alpha$:
\begin{align}
 \mathsf R_-
 &=-\mathsf N_1\mathsf T_2(-\alpha)
 \mathsf T_3(-\alpha)H_\infty\nonumber\\
 &=-Q_1\left(
 \mathbf p_1^T+\mathbf p_2^T
 +\frac{2\alpha}{\alpha+\delta}\mathbf p_3^T
 \right)H_\infty\nonumber
 =-\frac{4\ell^2\alpha}{\alpha+\delta}
 Q_1\mathbf u_-^T\,,
 \qquad
 \mathbf u_-=
 \begin{pmatrix}
 1\\q_-\\0
 \end{pmatrix}\,.
 \label{eq:main-ring-unsolved-left-residue}
\end{align}
Since the first components of both $Q_1$ and $\mathbf u_-$ are equal to one, this rank-one residue is symmetric if and only if
$Q_1=\mathbf u_-$. Equivalently, its independent antisymmetric components are
\begin{align}
 (\mathsf R_-)_{12}-(\mathsf R_-)_{21}
 &=-\frac{\alpha g_1}{\alpha+\delta}\,,\qquad
 (\mathsf R_-)_{13}-(\mathsf R_-)_{31}
 =-\frac{2\alpha\ell g_0}{\alpha+\delta}\,.
\end{align}
The symmetry condition therefore requires
\begin{align}
 g_0=g_1=0\,.
\end{align}
Thus both gravitational fluxes associated with the finite axis rod vanish:
\begin{align}
 \mathcal G_0[C_D]
 &=\Delta b_0^D=g_0=0\,,\qquad
 \mathcal G_1[C_D]
 =\Delta b_1^D=g_1=0\,.
 \label{eq:main-ring-vanishing-fluxes}
\end{align}
Their vanishing is therefore a consequence of the monodromy symmetry condition rather than an additional assumption or gauge choice.
With $g_0=g_1=0$, the finite-axis increment
\eqref{eq:example-ring-axis-increment} reduces to
\begin{align}
 \mathbf d_D
 =\Delta\boldsymbol\chi^D
 =\begin{pmatrix}
 -l_D/(2\ell^2)\\
 0
 \end{pmatrix}\,.
 \label{eq:example-ring-axis-increment-symmetric}
\end{align}
We also have $b=l_D$, and the endpoint vectors
\eqref{eq:main-ring-unsolved-endpoints} simplify to
\begin{align}
 Q_1
 &=\begin{pmatrix}1\\q_-\\0\end{pmatrix}\,,\qquad
 Q_2
 =\begin{pmatrix}
 1\\[1mm]
 q_--\Omega\hat s/(4\ell^2)\\[1mm]
 \Omega S/(2\ell)
 \end{pmatrix}\,,\qquad
 Q_3
 =\begin{pmatrix}
 1\\
 -q_\delta\\
 \Omega S/(2\ell)
 \end{pmatrix}.
 \label{eq:main-ring-physical-endpoints}
\end{align}
Notice that $\chi_2$ changes by
\begin{align}
 \Delta\chi_2^D=-\frac{l_D}{2\ell^2}
\end{align}
between $z=\alpha$ and $z=\delta$, even though both Ernst potentials have vanishing jumps across the finite axis. This contribution arises from the rod-length term in
\eqref{eq:bmrod-axis-increment}.

\medskip

We next consider the residue at the horizon endpoint $w=\alpha$. Using
\begin{align}
 \mathsf T_1(\alpha)Q_2&=Q_2-Q_1\,,\qquad
 \mathbf p_2^T\mathsf T_3(\alpha)
 =\mathbf p_2^T+\mathbf p_3^T\,,
\end{align}
we find
\begin{align}
 \mathsf R_H
 &=-\mathsf T_1(\alpha)\mathsf N_2
 \mathsf T_3(\alpha)H_\infty\nonumber
 =-(Q_2-Q_1)
 (\mathbf p_2^T+\mathbf p_3^T)H_\infty\nonumber\\
 &=
 \begin{pmatrix}
 0&0&0\\
 0&\Omega\hat s(S+2l_D)/(8\ell^2)&-\hat s/(4\ell)\\
 0&-\Omega S(S+2l_D)/(4\ell)&S/2
 \end{pmatrix}.
 \label{eq:main-ring-unsolved-horizon-residue}
\end{align}
Its only nontrivial symmetry condition is
\begin{align}
 (\mathsf R_H)_{23}-(\mathsf R_H)_{32}
 &=
 -\frac{
 \hat s-\Omega S\left[S+2(\delta-\alpha)\right]}
 {4\ell}
 =0\,.
 \label{eq:main-ring-rod-symmetry-equation}
\end{align}
Thus the horizon residue gives the remaining moduli equation
\begin{align}
 \hat s
 =\Omega S\left[S+2(\delta-\alpha)\right].
 \label{eq:main-ring-horizon-moduli-equation}
\end{align}
Finally, the residue at $w=\delta$ imposes no additional constraint. Indeed,
\begin{align}
 \mathsf T_1(\delta)\mathsf T_2(\delta)Q_3
 &=Q_3-Q_2+\frac{l_D}{\alpha+\delta}Q_1
 =\frac{l_D}{\alpha+\delta}\mathbf u_\delta\,,
 \qquad
 \mathbf u_\delta=
 \begin{pmatrix}
 1\\q_\delta\\0
 \end{pmatrix}\,,\no\\
 \mathbf p_3^TH_\infty
 &=2\ell^2\mathbf u_\delta^T\,,\qquad
 \mathsf R_\delta
 =-\frac{2\ell^2l_D}{\alpha+\delta}
 \mathbf u_\delta\mathbf u_\delta^T\,.
 \label{eq:main-ring-transported-corner-residue}
\end{align}
Hence $\mathsf R_\delta$ is manifestly symmetric. We conclude that all three residues are symmetric if and only if
\begin{align}
 \mathbf g_D=0\,,\qquad
 \hat s
 =\Omega S\left[S+2(\delta-\alpha)\right].
 \label{eq:main-ring-complete-symmetry-conditions}
\end{align}

\medskip

We now solve these conditions directly in terms of the rod variables, before introducing the standard physical parameters. Combining
\eqref{eq:main-ring-horizon-moduli-equation} with
\begin{align}
 S=4\alpha+\Omega\hat s
\end{align}
gives
\begin{align}
 \hat s^{\,2}
 &=S(S-4\alpha)
 \left[S+2(\delta-\alpha)\right]\,,\qquad
 \Omega^2
 =\frac{S-4\alpha}
 {S\left[S+2(\delta-\alpha)\right]}\,.
\end{align}
On the singly rotating black-ring branch
$S>4\alpha>0$, with $\delta>\alpha$, the two possible orientations of rotation are labeled by
$\varepsilon=\pm1$. The solution is therefore
\begin{align}
 \mathbf g_D&=0\,,\qquad
 \hat s
 =\varepsilon
 \sqrt{
 S(S-4\alpha)
 \left[S+2(\delta-\alpha)\right]
 }\,,\qquad
 \Omega
 =\varepsilon
 \sqrt{
 \frac{S-4\alpha}
 {S\left[S+2(\delta-\alpha)\right]}
 }\,.
 \label{eq:main-ring-rod-symmetry-solution}
\end{align}
Thus the symmetry-compatible extended rod data are parametrized by $(\alpha,\delta,S)$ together with the orientation $\varepsilon=\pm1$. The balance condition has not been imposed at this stage.

\subsubsection*{Physical parametrization and the monodromy matrix}

We now introduce the physical parametrization of the symmetry-compatible rod data. The solution \eqref{eq:main-ring-rod-symmetry-solution} suggests defining the parameters $m$ and $a$ appearing in \eqref{eq:main-ring-metric-parameter-map} by
\begin{align}
 m&=\frac{S}{2}\,,\qquad
 a=\frac{\hat s}{S}\,,\qquad
 \gamma=m-\alpha\,.
\end{align}
For a smooth balanced solution, the Smarr relation derived in Section~\ref{subsec:bmrod-smarr}, together with the twist-jump normalization, gives
\begin{align}
 m=\frac{4M_{\rm ADM}}{3\pi}\,,\qquad
 a=\frac{3J_1}{2M_{\rm ADM}}\,.
\end{align}
Before the balance condition is imposed, however, $m$ and $a$ should be regarded simply as parameters of the symmetry-compatible algebraic candidate. In terms of these variables, the solved rod relations become
\begin{align}
 \mathbf g_D&=0\,,\qquad
 2m=4\alpha+\Omega\hat s\,,\qquad
 \hat s=4m\Omega(\delta+\gamma)\,,\qquad
 \Omega=\frac{a}{2(\delta+\gamma)}\,,\qquad
 m^2a^2=2(\delta+\gamma)(\gamma^2-\alpha^2)\,.
 \label{eq:main-ring-moduli}
\end{align}
The residue coordinates accordingly reduce to
\begin{align}
 q_-&=\frac{2\delta+\gamma-\alpha}{4\ell^2}\,,\qquad
 q_\delta=\frac{\gamma-3\alpha}{4\ell^2}\,.
\end{align}

\medskip

By using the symmetry condition
\eqref{eq:main-ring-rod-symmetry-equation}, the horizon residue
\eqref{eq:main-ring-unsolved-horizon-residue} factorizes as
\begin{align}
 \mathsf R_H
 &=\frac S2
 \begin{pmatrix}
 0\\
 -\hat s/(2\ell S)\\
 1
 \end{pmatrix}
 \begin{pmatrix}
 0&-\hat s/(2\ell S)&1
 \end{pmatrix}
 =m\,\mathbf v_H\mathbf v_H^T\,,\qquad
 \mathbf v_H=
 \begin{pmatrix}
 0\\
 -a/(2\ell)\\
 1
 \end{pmatrix}.
\end{align}
Combining the three residues, we obtain the complete monodromy matrix
\begin{align}
 \cH(w)
 &=H_\infty
 -\frac{4\ell^2\alpha}{\alpha+\delta}
       \frac{\mathbf u_-\mathbf u_-^T}{w+\alpha}
 +\frac{m\,\mathbf v_H\mathbf v_H^T}{w-\alpha}
 -\frac{2\ell^2(\delta-\alpha)}{\alpha+\delta}
       \frac{\mathbf u_\delta\mathbf u_\delta^T}{w-\delta}\,,\no\\
 \cM(w)&=\eta\cH(w)\,.
 \label{eq:main-ring-monodromy}
\end{align}
All three residues are nonzero and of rank one. 
The symmetry$\cH(w)^T=\cH(w)$ is manifest in this representation, and direct evaluation gives
$\det\cH(w)=-1$.
The monodromy matrix \eqref{eq:main-ring-monodromy}, constructed entirely from the extended rod data, agrees with the result obtained independently by applying the left-axis substitution rule
\eqref{eq:coset-substitution-rule} to the explicit black-ring metric
\eqref{eq:main-ring-explicit-metric}. 
Appendix~\ref{subsec:ring-left-substitution} verifies the equality of all three residues and of the asymptotic matrix, thereby establishing the complete-matrix identity
\eqref{eq:app-ring-substitution-rod-equality} in the same Hopf frame and common scalar gauge.

\medskip

The balance condition is an additional geometric requirement and is not implied by the algebraic construction of the monodromy matrix. With 
$
 x=2m\Omega^2\,,
$
the reconstruction of the finite axis gives the conical constant
\begin{align}
 c_D^2
 =\frac{\delta-\alpha}{(\delta+\alpha)(1-x)}\,.
 \label{eq:main-ring-conical-constant}
\end{align}
Its derivation from the corner data is given in Appendix~\ref{subsec:ring-balance-from-rods}. Regularity of the finite axis requires $c_D=1$, which is equivalent to
\begin{align}
 x(\delta+\alpha)=2\alpha\,.
\end{align}
Imposing this condition, the balanced rod data can be parametrized as
\begin{align}
 \alpha&=\frac{m(1-x)}{2(2-x)}\,,\qquad
 \delta=\frac{m(1-x)}{2x}\,,\qquad
 0<x<1\,,\no\\
 \Omega&=\varepsilon\sqrt{\frac{x}{2m}}\,,\qquad
 \hat s=\varepsilon\frac{2\sqrt2\,m^{3/2}}
 {\sqrt{x}(2-x)}\,,\qquad
 \varepsilon=\operatorname{sgn}\Omega\,.
 \label{eq:main-ring-balanced-data}
\end{align}
These data determine the monodromy matrix of the balanced black ring through
\eqref{eq:main-ring-physical-endpoints}--\eqref{eq:main-ring-monodromy}, without using the explicit Emparan--Reall metric in its construction.

\section{Conclusion and discussion}\label{sec:conclusion}

In this paper, we have developed a systematic construction of the monodromy matrix of the Breitenlohner--Maison linear system directly from the extended rod data of asymptotically flat, stationary and biaxisymmetric five-dimensional vacuum spacetimes. The main point of the construction is that the monodromy can be determined without first obtaining an explicit spacetime metric or solving the associated Riemann--Hilbert problem. The geometric input consists of the ordered rod endpoints and rod vectors, together with the gravitational fluxes on finite axis rods and the angular momenta and angular velocities of horizon components. The five-dimensional duality relations convert these data into the differences of the dual scalar potentials entering the Hopf coset matrix, while the common additive constants are fixed by the asymptotic normalization and the symmetry of the monodromy.
The central result is the ordered-product formula \eqref{eq:bmrod-main-product}. Its origin can be seen directly from the BM linear system. On the interior of each regular rod for which the chosen dimensional reduction is nonsingular, the large-$\lambda$ branch of the normalized BM wave function becomes independent of $z$. The nontrivial transport is therefore localized at the rod endpoints. Under the endpoint regularity and continuation assumptions stated in Section~\ref{sec:direct-bm-rod-monodromy} and Appendix~\ref{sec:bmrod-endpoint-transport-proof}, the transport across each endpoint is represented by a matrix of the form
\begin{align}
 \mathsf T_i(w)=\mathbf1_3-\frac{\mathsf N_i}{w-z_i}\,,
 \qquad
 \mathsf N_i^2=0,\qquad
 \operatorname{rank}\mathsf N_i\leq1\,.
\end{align}
The ordering of these factors is fixed by the successive transport across the rod endpoints, while the normalization at spatial infinity fixes the remaining integration matrix. Consequently, for distinct endpoints the monodromy is a rational matrix whose finite poles occur only at the rod endpoints, and every nonvanishing residue has rank one. This gives a direct geometric interpretation of the pole structure of the BM monodromy in terms of the rod decomposition of the orbit-space boundary.

\medskip
A subtle point arises when the fixed Hopf reduction becomes singular on a rod. The individual Kaluza--Klein vectors and endpoint factors may then contain inverse powers of the reduction coefficient $\omega_a$, even though the underlying five-dimensional geometry is regular. We showed that the two endpoint contributions associated with a finite rod can instead be combined before taking the limit $\omega_a\to0$. The resulting factor \eqref{eq:bmrod-regular-finite-factor} is free of inverse powers of $\omega_a$ and provides the regular algebraic expression \eqref{eq:bmrod-regular-main-product}. This makes it possible, in particular, to take static or equal-angular-velocity limits without assigning a geometric singularity to what is merely a singularity of the chosen reduction chart. Its interpretation as a BM monodromy in such cases nevertheless requires the regular-continuation assumption stated in Section~\ref{subsec:bmrod-singular-charts}.

\medskip
We have also established the relation between this direct BM construction and the rational boundary construction of Lucietti and Tomlinson~\cite{Lucietti:2020ltw}. Although the two approaches start from different auxiliary linear systems and different dynamical matrices, their complete monodromies are related by the explicit polynomial congruence transformation \eqref{eq:bmrod-equivalence-formula}. Thus, for admissible spacetime data satisfying the analytic assumptions used in deriving the reference-axis substitution rule, the two constructions give the same monodromy matrix in the same Hopf frame, common scalar gauge and BM normalization. This relation also clarifies the role of the auxiliary roots $\beta_A$ appearing in the rational reconstruction of the Killing block. Although these roots can occur as apparent poles of individual reconstructed metric functions, all corresponding denominators cancel in the complete coset monodromy. The only possible finite poles of the latter are therefore the physical rod endpoints.

\medskip
The examples considered in Section~\ref{sec:examples} illustrate how the algebraic constraints encoded in the monodromy act on the extended rod data. For the doubly rotating Myers--Perry black hole, imposing the symmetry of the monodromy determines the relations among the horizon angular velocities, twist jumps and rod length, and the physical black-hole branch can then be selected from the regularity of the reconstructed boundary metric. The asymptotic expansion further identifies the mass and angular momenta without assuming the Smarr relation. More generally, the $(3,3)$ component of the first Laurent coefficient of the monodromy reproduces the five-dimensional vacuum Smarr relation, providing a direct link between the large-$w$ behavior of the monodromy and the physical charges.
For the singly rotating black ring, the symmetry equations provide an instructive separation between algebraic consistency and geometric regularity. Monodromy symmetry forces the gravitational fluxes on the finite axis to vanish and determines the relation among the remaining rod moduli, reproducing the algebraic family associated with the Emparan--Reall solution. However, it does not impose the absence of a conical singularity on the finite axis. The balance condition must be imposed separately through the reconstructed metric. Thus, even when the monodromy has the required symmetry, determinant and asymptotic properties, the corresponding rod data need not describe a globally regular spacetime. This distinction is important when the construction is applied to more complicated rod structures.

\medskip
Several questions remain open. First, the endpoint-transport argument at an axis--horizon corner presently requires an analytic continuation for which the reduction determinant remains quantitatively separated from zero along the shrinking contour. The sufficient holomorphic-extension assumption used in Appendix~\ref{sec:bmrod-endpoint-transport-proof} is stronger than ordinary smoothness of the five-dimensional spacetime. It would be desirable to determine whether the endpoint transport formula can be established under weaker assumptions directly from spacetime regularity. Similarly, the regular expression for singular reduction directions is presently an algebraic continuation of the grouped finite-rod factor; a more intrinsic formulation that does not rely on a particular reduction chart would clarify its geometric meaning. Coincident rod endpoints and extremal horizons also lie outside the present analysis and require a separate treatment. 
For related work on monodromy matrices with higher-order poles associated with extremal black holes in five-dimensional supergravity, see Ref.~\cite{Sakamoto:2026cyo}.
A further important problem is the relation between the algebraic rod constraints and the existence of a regular spacetime. The symmetry, unimodularity and asymptotic normalization of the monodromy are necessary consistency conditions, but they do not by themselves guarantee the existence of a canonical Riemann--Hilbert factorization with vanishing partial indices. Nor do they ensure the absence of conical, orbifold or other global singularities in the reconstructed geometry. Understanding which extended rod data lead to canonically factorizable monodromies and globally regular solutions would provide a more direct connection between the integrable formulation and the existence problem for higher-dimensional black holes.

\medskip
The present construction provides a useful starting point for this question because it translates the geometric boundary data into explicit rational monodromy data before the Riemann--Hilbert problem is solved. It can therefore be applied systematically to more complicated rod configurations, including configurations with several horizons and finite axis rods, as well as rod structures associated with black lenses. In such applications, the monodromy symmetry equations, canonical-factorization conditions and geometric regularity conditions play logically distinct roles. Determining how these conditions combine to restrict, or possibly exclude, regular solutions with prescribed rod structures is a natural direction for future work. In this sense, the ordered-product formula provides a direct bridge between the geometric rod description of five-dimensional black holes and their formulation as an integrable Riemann--Hilbert problem.

\section*{Acknowledgements}

J.S. was supported by the JSPS Grant-in-Aid for Transformative Research Areas (A) “Extreme Universe” No. 21H05190.
The authors acknowledge the use of OpenAI’s ChatGPT for assistance with computations, some discussions, and the writing and editing of the manuscript.

\appendix

\section{Local regularity of rods and their endpoints}
\label{sec:rod}

This appendix reviews the conditions under which the spacetime metric extends smoothly to axes, horizons, and their endpoints. We then derive the behavior of the metric coefficients, the twist potentials $\chi_2,\chi_3$, and the symmetric coset matrix $H(\rho,z)$ near these boundaries, and identify where the dimensional reduction becomes singular. The material is organized as follows.

\medskip

\begin{itemize}

\item \textit{Fields in the interiors of axis and horizon rods (Appendix~\ref{subsec:rod-smoothness}).}
We review the behavior of the metric and invariant scalar fields near axes and nondegenerate horizons.
Starting from a smooth vacuum metric expressed in coordinates that are regular at an axis or at the bifurcation surface of a horizon, we explain why the Killing block $\widetilde g$ and the dual potentials $\chi_2,\chi_3$ are smooth functions of $(\rho^2,z)$ up to the interior of each rod.
We then show how this smoothness leads to the expansion of $H$ and the behavior of $\partial_\rho H$ in \eqref{eq:rod-even-coset-expansion}.
These relations hold uniformly in $z$ on any closed finite interval contained in the interior of the rod, provided that $\Delta_{\rm KK}(0,z)\ne0$ throughout that interval.

\item \textit{Fields near rod endpoints (Appendix~\ref{subsec:rod-endpoint-fields}).}
Let $\widetilde g_i$ and $\boldsymbol\chi_i$ denote the values of $\widetilde g$ and $\boldsymbol\chi=(\chi_2,\chi_3)^T$ at the rod endpoint $(0,z_i)$:
\begin{align}
 \widetilde g_i
 &=\lim_{(\rho,z)\to(0,z_i)}\widetilde g\,,\qquad
 \boldsymbol\chi_i
 =\lim_{(\rho,z)\to(0,z_i)}\boldsymbol\chi\,.
 \label{endpoint_gchi}
\end{align}
Under the stated smoothness assumptions, we establish the estimates
\begin{align}
 \widetilde g-\widetilde g_i&=\cO(\varepsilon)\,,\qquad
 \boldsymbol\chi-\boldsymbol\chi_i=\cO(\varepsilon)
 \label{app-a:endpoint-goal}
\end{align}
as $\varepsilon\to0$, uniformly along semicircles of radius $\varepsilon$ centered at $(0,z_i)$ in the Weyl--Papapetrou orbit space.

\medskip

We also show that $G_i^H$, the value of the Killing block $G^H$ in \eqref{eq:bmrod-kk-block} at $(0,z_i)$, has rank one. If $\omega_i\omega_{i+1}\ne0$, its $2\times2$ block $\widetilde g_i$ also has rank one.

\item \textit{Conical and corner conditions (Appendix~\ref{subsec:rod-conical-corner}).}
We recall the conical regularity and axis-endpoint conditions given in Ref.~\cite[Sec.~2.2.1]{Lucietti:2020ltw} and review the condition on the rod vectors of adjacent axis rods that excludes orbifold singularities~\cite[Sec.~3, Proposition~1]{Hollands:2007aj}.

\item \textit{Nondegenerate horizons (Appendix~\ref{subsec:rod-horizons}).}
Under the smoothness assumptions stated in Appendix~\ref{subsec:rod-smoothness}, we present the relation between the surface gravity and the metric coefficients near the horizon, the metric induced on a spatial cross-section of the horizon, the endpoint regularity conditions, and the relation between the horizon area and the rod length~\cite[Sec.~2.2.2]{Lucietti:2020ltw}.

\item \textit{Zeros and sign of $\Delta_{\rm KK}$ (Appendix~\ref{subsec:rod-reduction-determinant}).}
We expand $\Delta_{\rm KK}$ near a rod endpoint and determine its sign on the adjacent rods. Assuming $\omega_i\omega_{i+1}\ne0$, we show that the entries of $\widetilde g^{-1}$ are $\cO(\varepsilon^{-1})$ along a real semicircle of radius $\varepsilon$ centered at an axis--axis endpoint. At an axis--horizon endpoint, we locate the zero of $\Delta_{\rm KK}$ on this semicircle and show that every real contour joining the adjacent rods through the region $\rho>0$ must pass through a point at which $\Delta_{\rm KK}=0$.

\end{itemize}

\subsection{Smooth fields in the interiors of axis and horizon rods}
\label{subsec:rod-smoothness}

This subsection reviews the smoothness properties of the fields used in deriving the BM solutions on individual rods in Section~\ref{subsec:bmrod-derivation}.
We assume that the vacuum metric is smooth in coordinates regular at an axis or at the bifurcation surface of a nondegenerate horizon.
The components of the Killing block $\widetilde g$ and the dual potentials $\chi_2,\chi_3$ are then smooth functions of $(\rho^2,z)$ up to the interior of each rod.
Wherever $\Delta_{\rm KK}(0,z)\ne0$, the expression \eqref{eq:review-killing-block-coset} implies that $H$ is also smooth in $(\rho^2,z)$ and hence satisfies
\begin{align}
 H(\rho,z)&=H_a(z)+\cO(\rho^2)\,,\qquad
 H_a(z)=H(0,z)\,,\\
 \partial_\rho H(\rho,z)&=\cO(\rho)\,,
\end{align}
as stated in \eqref{eq:rod-even-coset-expansion}.
At a horizon, the limits $\rho\to0$ are understood to be taken from the exterior.

\subsubsection*{Axis rod}

We assume that the spacetime metric admits a smooth vacuum extension across the axis.
At an interior point of an axis rod, $v_a=\partial_{\varphi_a}$ is the vanishing Killing field in the adapted basis $(k,u_a,v_a)$ of \eqref{eq:rod-basis-convention}, while $k$ and $u_a$ span a nondegenerate Lorentzian two-plane.
In this basis, $\det\widetilde G=-\rho^2$, and the standard form of the Killing matrix is~\cite[Sec.~2.2.1, Eq.~(20)]{Lucietti:2020ltw}
\begin{align}
 \widetilde G&=
 \begin{pmatrix}
 h_{\mu\nu}-\rho^2h^{-1}w_\mu w_\nu&\rho^2h^{-1}w_\mu\\
 \rho^2h^{-1}w_\nu&-\rho^2h^{-1}
 \end{pmatrix}\,,\qquad
 h=\det(h_{\mu\nu})<0\,,\qquad \mu,\nu=0,1\,.
 \label{eq:rod-smooth-gram}
\end{align}
We now show that $h_{\mu\nu}$ and $w_\mu$ are smooth functions of $(\rho^2,z)$ up to the axis.
The same argument applies to any smooth scalar invariant under $k,m_1,m_2$.
The construction follows the discussion in the published version of Ref.~\cite[Sec.~5, proof of Theorem~5, case~(1), discussion preceding Eq.~(101)]{Hollands:2008fm}; see also Ref.~\cite{Hollands:2007aj}.

\medskip

We begin at a point $p_0$ in the interior of the axis rod and choose a smooth spacelike hypersurface $\Sigma$ through $p_0$, transverse to $k$ and invariant under the axial symmetries.
The induced metric on $\Sigma$ is smooth and positive definite.
At $p_0$, the Killing field $v_a$ vanishes, whereas $u_a$ is nonzero and generates a circular orbit $\mathcal O$ through $p_0$.
Of the three spatial directions normal to $\mathcal O$, two span the two-plane on which the flow generated by $v_a$ acts as a rotation, while the third is tangent to the axis and normal to $\mathcal O$.
Choose an orthonormal frame $(e_X,e_Y,e_\zeta)$ at $p_0$ and transport it along a sufficiently small open segment of $\mathcal O$ by the flow generated by $u_a$.
We denote the orbit parameter by $\psi$ and the corresponding point of $\mathcal O$ by $p(\psi)$.
Only a local interval of $\psi$ is needed.

\medskip

We then define
\begin{align}
 \Phi(X,Y,\zeta,\psi)
 &=\exp^\Sigma_{p(\psi)}
 \bigl(
 Xe_X(\psi)+Ye_Y(\psi)+\zeta e_\zeta(\psi)
 \bigr)\,.
\end{align}
Here the exponential map follows the spatial geodesic with the indicated initial tangent vector from affine parameter $0$ to $1$.
At $X=Y=\zeta=0$, the three normal coordinate directions together with the direction tangent to $\mathcal O$ are linearly independent.
The inverse function theorem therefore implies that $\Phi$ defines a smooth local coordinate chart near $p_0$.
Extending this chart by the flow generated by $k$ gives smooth spacetime coordinates $(t,\psi,X,Y,\zeta)$, with
\begin{align}
 k=\partial_t\,,\qquad u_a=\partial_\psi\,.
\end{align}

\medskip

The circle action generated by $v_a$ fixes $\mathcal O$ and maps spatial geodesics to spatial geodesics.
Its action on the initial tangent vectors therefore determines its action on the coordinates $(X,Y,\zeta,\psi)$.
Because the axial action is effective and $v_a$ is a primitive generator with period $2\pi$, its action on the normal two-plane has unit weight: a higher integer winding would imply that a nontrivial element of the circle acts trivially in a neighborhood of $p_0$, contradicting effectiveness.
After choosing the orientation of the normal two-plane appropriately, the action is therefore
\begin{align}
 (X+iY,\zeta,\psi)
 &\longmapsto
 \bigl(e^{i\theta}(X+iY),\zeta,\psi\bigr)\,,
 \qquad
 v_a=-Y\partial_X+X\partial_Y\,.
\end{align}
The axis is given by $X=Y=0$.
Away from the axis, we introduce polar variables
\begin{align}
 X&=R\cos\varphi_a\,,\qquad
 Y=R\sin\varphi_a\,,\qquad
 s=R^2=X^2+Y^2\,.
\end{align}
Although $\varphi_a$ is undefined at $R=0$, the Cartesian coordinates $X,Y$ remain regular there.
We emphasize that the radial coordinate $R$ is defined independently of the Weyl--Papapetrou coordinate $\rho$.

\medskip

Let $F$ be a smooth scalar invariant under all three Killing fields.
It is then independent of $t$, $\psi$, and $\varphi_a$.
On the line $Y=0$, a rotation by $\pi$ maps $X$ to $-X$, so
$F(X,0,\zeta)$ is a smooth even function of $X$.
It can therefore be expressed as a smooth function of $X^2$, with smooth dependence on the parameter $\zeta$.
Rotational invariance then gives
\begin{align}
 F(X,Y,\zeta)
 &=\widehat F(s,\zeta)\,,
 \qquad
 s=X^2+Y^2\,,
 \label{eq:rod-axis-smooth-scalar}
\end{align}
where $\widehat F$ is smooth up to $s=0$.

\medskip

The relation between $s$ and $\rho$ follows from the Killing Gram matrix in the basis $(K_0,K_1,v_a)$, where $K_0=k$ and $K_1=u_a$.
Its components are smooth invariant scalars and hence smooth functions of $(s,\zeta)$.
The components involving $v_a$ vanish at $s=0$ and can therefore be written as $s$ times smooth functions.
Thus,
\begin{align}
 \widetilde G
 &=\begin{pmatrix}
 M_{\mu\nu}&s\beta_\mu\\
 s\beta_\nu&sc
 \end{pmatrix}\,,
\end{align}
where $M_{\mu\nu}$, $\beta_\mu$, and $c$ are smooth functions of $(s,\zeta)$.
Positive definiteness of the metric in the rotational two-plane gives
$c(0,\zeta)>0$.
On the axis, $M(0,\zeta)$ is the Gram matrix of $k$ and $u_a$; since this two-plane is Lorentzian,
$\det M(0,\zeta)<0$.
The determinant condition therefore yields
\begin{align}
 \rho^2&=-\det\widetilde G=s\,q(s,\zeta)\,,\\
 q(s,\zeta)&=-\det M\,
 \bigl(c-s\boldsymbol\beta^TM^{-1}\boldsymbol\beta\bigr)\,,\\
 q(0,\zeta)&=-c(0,\zeta)\det M(0,\zeta)>0\,,
\end{align}
where $\boldsymbol\beta=(\beta_0,\beta_1)^T$.
Consequently,
\begin{align}
 \rho=R\,a(s,\zeta)\,,\qquad a=\sqrt q\,,
\end{align}
for $R\geq0$, where $a$ is smooth and strictly positive near the axis.

\medskip

It remains to relate the coordinate $\zeta$ to the Weyl--Papapetrou coordinate $z$.
In the coordinates $(R,\zeta)$, the two-dimensional orbit-space metric takes the form
\begin{align}
 g_{\mathcal B}
 &=A(s,\zeta)\,\dd R^2
 +2R C(s,\zeta)\,\dd R\,\dd\zeta
 +B(s,\zeta)\,\dd\zeta^2\,,
\end{align}
where $A$, $B$, and $C$ are smooth functions of $(s,\zeta)$, with
$A(0,\zeta)>0$ and $B(0,\zeta)>0$.
To see the stated parity properties, restrict first to $Y=0$.
A rotation by $\pi$ maps $X$ to $-X$; the diagonal metric components are therefore even in $X$, whereas the mixed component is odd.
This gives precisely the displayed dependence on $R$ and $s=R^2$.

\medskip

The same smoothness is preserved when projecting orthogonally to the Killing directions.
Indeed,
\begin{align}
 g(v_a,\partial_\zeta)
 &=s\,b_\zeta(s,\zeta)\,,\qquad
 g(v_a,\partial_R)
 =Rs\,b_R(s,\zeta)\,,
\end{align}
with $b_\zeta$ and $b_R$ smooth.
Together with
$g(v_a,K_\mu)=s\beta_\mu$, these factors cancel the potentially singular $s^{-1}$ contribution from the inverse Killing Gram matrix.
The mixed term in $g_{\mathcal B}$ is retained because $R$ is not assumed to be the proper distance from the axis.

\medskip

The Weyl--Papapetrou coordinate $z$ is the harmonic conjugate of $\rho$ and satisfies
\begin{align}
 \dd z=\star_{\mathcal B}\dd\rho\,.
\end{align}
The determinant of $g_{\mathcal B}$ in the coordinates $(R,\zeta)$ is
\begin{align}
 D=AB-sC^2>0\,.
\end{align}
Since
\begin{align}
 \dd\rho
 &=(a+2s\partial_s a)\,\dd R
 +R\partial_\zeta a\,\dd\zeta\,,
\end{align}
the conjugacy relation gives
\begin{align}
 \dd z
 &=P(s,\zeta)\,\dd s+Q(s,\zeta)\,\dd\zeta\,,
\end{align}
where
\begin{align}
 P&=\frac{C(a+2s\partial_s a)-A\partial_\zeta a}
 {2\sqrt D}\,,\qquad
 Q=\frac{B(a+2s\partial_s a)-sC\partial_\zeta a}
 {\sqrt D}\,.
\end{align}
Both coefficients are smooth up to $s=0$.
The one-form on the right-hand side is closed for $s>0$, and its smooth extension implies that it remains closed at $s=0$.
It therefore admits a smooth local potential $Z(s,\zeta)$, with the additive constant chosen so that $Z=z$ for $s>0$.
On the axis,
\begin{align}
 \partial_\zeta Z(0,\zeta)
 &=a(0,\zeta)
 \sqrt{\frac{B(0,\zeta)}{A(0,\zeta)}}>0\,,
\end{align}
so $z$ provides a valid local coordinate along the interior of the axis rod.

\medskip

The map
\begin{align}
 (s,\zeta)
 \longmapsto
 (\rho^2,z)
 =\bigl(sq(s,\zeta),Z(s,\zeta)\bigr)
\end{align}
has nonzero Jacobian on the axis:
\begin{align}
 \left.
 \det\frac{\partial(\rho^2,z)}
 {\partial(s,\zeta)}
 \right|_{s=0}
 &=q(0,\zeta)\,
 \partial_\zeta Z(0,\zeta)\ne0\,.
\end{align}
After smoothly extending the functions to a neighborhood across $s=0$, the inverse function theorem gives smooth local inverse functions
\begin{align}
 s=S(\rho^2,z)\,,\qquad
 \zeta=T(\rho^2,z)
\end{align}
up to $\rho=0$.
Every smooth invariant scalar can therefore be written as
\begin{align}
 F(\rho,z)
 &=\widehat F\bigl(
 S(\rho^2,z),T(\rho^2,z)
 \bigr)\,,
\end{align}
which proves that it depends smoothly on $(\rho^2,z)$ up to the axis.

\medskip

The coefficients in \eqref{eq:rod-smooth-gram} can be recovered from the Killing Gram matrix as
\begin{align}
 h_{\mu\nu}
 &=M_{\mu\nu}
 -\frac{s\beta_\mu\beta_\nu}{c}\,,\qquad
 w_\mu=-\frac{\beta_\mu}{c}\,,\qquad
 h=-\frac{q}{c}<0\,.
\end{align}
Since $c$ remains positive near the axis, these quantities are smooth functions of $(s,\zeta)$ and hence of $(\rho^2,z)$.
This establishes the claimed regularity of the coefficients appearing in the standard axis form.

\medskip

The same conclusion holds for the dual potentials $\chi_2$ and $\chi_3$ defined in \eqref{eq:main-hopf-coset-twists}.
Their defining one-forms are smooth and invariant under the Killing symmetries, since they are constructed from the smooth metric and the commuting Killing fields.
In the exterior Weyl--Papapetrou chart, these one-forms have components only along $\dd\rho$ and $\dd z$ and therefore annihilate all three Killing fields.
The vacuum equations imply that they are closed, and smoothness extends these properties to the axis.
They consequently admit smooth local potentials that agree with the exterior potentials up to additive constants and are constant along the Killing flows.
Equation~\eqref{eq:rod-axis-smooth-scalar}, together with the smooth change of variables established above, then shows that $\chi_2$ and $\chi_3$ are smooth functions of $(\rho^2,z)$ up to the axis.

\medskip

\subsubsection*{Horizon rod}

For a nondegenerate horizon generated by
$\xi_a=k+\Omega_a^im_i$, with surface gravity $\kappa_a>0$,
we assume that the spacetime metric admits a smooth vacuum extension across the future and past horizons and their bifurcation surface.
The standard metric form~\cite[Sec.~2.2.2, Eq.~(32)]{Lucietti:2020ltw} is obtained from \eqref{eq:rod-smooth-gram} in the basis $(m_1,m_2,\xi_a)$ through
\begin{align}
 (h_{\mu\nu},h,w_\mu)\longmapsto
 (\gamma_{ij},\gamma,\omega_i)\,,\qquad
 \gamma=\det(\gamma_{ij})>0\,.
 \label{eq:rod-horizon-smooth-parameters}
\end{align}
In this ordered basis, the Killing matrix takes the form
\begin{align}
 \widetilde G&=
 \begin{pmatrix}
 \gamma_{ij}-\rho^2\gamma^{-1}\omega_i\omega_j
     &\rho^2\gamma^{-1}\omega_i\\
 \rho^2\gamma^{-1}\omega_j&-\rho^2\gamma^{-1}
 \end{pmatrix}\,,\qquad i,j=1,2\,.
 \label{eq:rod-horizon-smooth-gram}
\end{align}
The block $(\gamma_{ij})$ is positive definite, and
$\det\widetilde G=-\rho^2$.
The regularity conditions of Ref.~\cite{Lucietti:2020ltw} require
$\gamma_{ij}$ and $\omega_i$ to be smooth functions of $(\rho^2,z)$ up to the interior of the horizon rod.

\medskip

In the exterior region, the corotating coordinates
$\tau=t$ and $\varphi^i=\phi^i-\Omega_a^it$
satisfy
$\partial_\tau=\xi_a$ and
$\partial_{\varphi^i}=m_i$.
The functions $\omega_i(\rho,z)$ are metric coefficients and should not be confused with the constant horizon angular velocities $\Omega_a^i$.
In these coordinates, the five-dimensional metric is
\begin{align}
 ds_5^2&=\gamma_{ij}\,\dd\varphi^i\dd\varphi^j
 -\frac{\rho^2}{\gamma}
   \bigl(\dd\tau-\omega_i\dd\varphi^i\bigr)^2
 +e^{2\hat\nu}(\dd\rho^2+\dd z^2)\,.
 \label{eq:rod-horizon-spacetime-metric}
\end{align}

\medskip

The smooth dependence of invariant scalar fields on $(\rho^2,z)$ can be established using regular Kruskal coordinates.
Suppressing the corotating angular coordinates, the horizon generator takes the form
\begin{align}
 \xi_a&=\kappa_a(V\partial_V-U\partial_U)\,,
\end{align}
and the exterior region is characterized by
\begin{align}
 U<0\,,\qquad V>0\,,\qquad s:=-UV>0\,.
\end{align}
The generator vanishes on the bifurcation surface $U=V=0$, although it is nonzero at a generic point of either horizon.

\medskip

Let $\Phi(U,V,z)$ be a smooth scalar invariant under the flow generated by $\xi_a$. Since the orbits of $\xi_a$ are the boost orbits $UV=\mathrm{const.}$, $\Phi$ depends on $U$ and $V$ only through the boost-invariant combination $s=-UV$. More explicitly, for a sufficiently small fixed $\delta>0$ such that the relevant region remains within the regular coordinate chart, boost invariance gives
\begin{align}
 \Phi(U,V,z)
 &=\widehat\Phi(s,z)\,,\qquad
 \widehat\Phi(s,z)
 :=\Phi(-\delta,s/\delta,z)\,,
 \qquad
 0<s<\delta^2\,.
 \label{eq:rod-horizon-smooth-scalar}
\end{align}
Because the right-hand side is the restriction of a smooth function to a smooth curve crossing $s=0$, $\widehat\Phi(s,z)$ extends smoothly to $s=0$. For $s>0$, boost invariance also gives
\begin{align}
 \widehat\Phi(s,z)
 =\Phi(-\sqrt{s},\sqrt{s},z)\,,
\end{align}
so continuity identifies $\widehat\Phi(0,z)$ with the value of $\Phi$ on the bifurcation surface.

\medskip

At an interior point of the horizon rod, the determinant condition relates $s$ to the Weyl--Papapetrou coordinate $\rho$ by
\begin{align}
 \rho^2=s\,q_H(s,z)\,,\qquad
 q_H(0,z)>0\,,
\end{align}
where $q_H$ is smooth.
The positivity and nonvanishing of $q_H(0,z)$ follow from the nondegeneracy of the regular metric and the positive definiteness of the axial Gram block.
The inverse function theorem therefore allows $s$ to be expressed locally as a smooth function of $(\rho^2,z)$ on the exterior side.
Consequently, every smooth $\xi_a$-invariant scalar is a smooth function of $(\rho^2,z)$ near the interior of the horizon rod.

\medskip

We now apply this result to the dual potentials $\chi_2$ and $\chi_3$.
Their defining one-forms are smooth, closed, and invariant under the commuting Killing fields in the assumed vacuum extension. They therefore admit smooth local potentials, which agree with the exterior potentials up to additive constants.
For any such Killing field $K$, invariance of the defining one-form implies
\begin{align}
 \dd(\mathcal L_K\chi_J)=0\,,
\end{align}
so that $\mathcal L_K\chi_J$ is locally constant.
This constant vanishes by matching to the invariant exterior potentials.
In particular,
\begin{align}
 \mathcal L_{\xi_a}\chi_J=0\,.
\end{align}
Equivalently, this also follows by evaluating the constant
$\mathcal L_{\xi_a}\chi_J$ on the bifurcation surface, where
$\xi_a=0$.
The argument leading to
\eqref{eq:rod-horizon-smooth-scalar} therefore applies to
$\chi_2$ and $\chi_3$, proving that they are smooth functions of
$(\rho^2,z)$ on the exterior side of the horizon rod.

\medskip

\subsubsection*{Consequences for the coset matrix}

For the two types of rods considered above, the preceding arguments establish smooth dependence on $(\rho^2,z)$ for
\begin{align}
 F&\in
 \begin{cases}
 \bigl\{h_{00},h_{01},h_{11},w_0,w_1,\chi_2,\chi_3\bigr\},
     &\text{axis rod},\\
 \bigl\{\gamma_{11},\gamma_{12},\gamma_{22},
        \omega_1,\omega_2,\chi_2,\chi_3\bigr\},
     &\text{horizon rod}.
 \end{cases}
\end{align}
Consequently, each such function satisfies
\begin{align}
 F(\rho,z)
 &=F(0,z)+\cO(\rho^2)\,,\qquad
 \partial_\rho F(\rho,z)=\cO(\rho)\,.
 \label{eq:rod-axis-even-taylor-estimates}
\end{align}
For a horizon rod, the limits $\rho\to0$ are understood to be taken from the exterior region.

\medskip

The components of $\widetilde g$ are constant linear combinations of the components of the Killing Gram matrix and are therefore smooth functions of $(\rho^2,z)$ in both cases. Since $\chi_2$ and $\chi_3$ have the same regularity, the expression
\eqref{eq:review-killing-block-coset} gives
\begin{align*}
 H(\rho,z)
 &=\frac{Q(\rho,z)Q(\rho,z)^T}
 {\Delta_{\rm KK}(\rho,z)}
 -\begin{pmatrix}
 0&0\\
 0&\widetilde g(\rho,z)
 \end{pmatrix}\,,\qquad
 Q=
 \begin{pmatrix}
 1\\
 \chi_2\\
 \chi_3
 \end{pmatrix}.
\end{align*}
Hence, on any open rod interval where $\Delta_{\rm KK}(0,z)\ne0$, every entry of $H$ is smooth in $(\rho^2,z)$. It follows that \eqref{eq:rod-even-coset-expansion} holds independently of the sign of $\Delta_{\rm KK}$. This is precisely the regularity property used in Section~\ref{subsec:bmrod-derivation} to obtain the limiting BM connection and the corresponding solutions in the interior of each rod.

\medskip

At a rod endpoint, however, a second Killing direction degenerates, and the estimates obtained on compact subintervals of an individual rod do not control the joint limit $(\rho,z)\to(0,z_i)$. The endpoint analysis in
Appendix~\ref{subsec:rod-endpoint-fields} therefore uses local coordinates adapted simultaneously to the two adjacent rod directions.

\subsection{Fields near rod endpoints}
\label{subsec:rod-endpoint-fields}

We now examine the behavior of the metric components $\widetilde g_{AB}$ and the dual potentials $\chi_2,\chi_3$ in a neighborhood of a rod endpoint $(0,z_i)$ at which two adjacent rods meet.
We derive the uniform estimate \eqref{eq:rod-endpoint-uniform-estimate} along shrinking real semicircles centered at the endpoint and determine the rank and kernel of the limiting Killing matrix.
The endpoints considered here are either axis--axis corners or endpoints at which an axis rod meets a nondegenerate horizon rod.
The analysis relies only on the local assumptions on the Killing matrix stated below.
In particular, it does not require either the absence of conical singularities or the lattice condition \eqref{app-a:axis-lattice-condition}.
Nor do we assume that the full spacetime metric admits a smooth extension across the endpoint.
The additional conditions required for a regular gravitational solution are discussed separately in Appendices~\ref{subsec:rod-conical-corner} and~\ref{subsec:rod-horizons}.

\subsubsection*{Coordinates and Killing fields}

For both axis--axis and axis--horizon endpoints, we introduce nonnegative local coordinates $u,v$ in a neighborhood of $(0,z_i)$ by
\begin{align}
 \rho&=uv\,,\qquad
 z-z_i=\frac{v^2-u^2}{2}\,,\qquad
 u^2+v^2=2\sqrt{\rho^2+(z-z_i)^2}\,.
 \label{eq:rod-endpoint-corner-coordinates}
\end{align}
In these coordinates, the right rod corresponds to $u=0$, while the left rod corresponds to $v=0$.
The time and angular coordinates introduced below are used only locally in the region $u,v>0$; their global periodic identifications play no role in the local analysis.

\medskip

The adapted Killing fields and local coordinates are chosen according to the type of endpoint as follows:
\begin{itemize}

\item \textit{Axis--axis endpoint: }\\
Let the rod vectors on the right and left axis rods be
\begin{align}
 v_{i+1}
 &=v_{i+1}^1m_1+v_{i+1}^2m_2\,,\qquad
 v_i=v_i^1m_1+v_i^2m_2\,,
\end{align}
respectively.
We introduce local angular coordinates $\theta_R$ and $\theta_L$ adapted to these rod directions by
\begin{align}
 \phi^1
 &=v_{i+1}^1\theta_R+v_i^1\theta_L\,,\qquad
 \phi^2
 =v_{i+1}^2\theta_R+v_i^2\theta_L\,.
\end{align}
Since the two rod vectors are linearly independent, this change of coordinates is locally invertible. For the local analysis below, only the nonvanishing of its determinant is required; the determinant need not be $\pm1$. Keeping the time coordinate unchanged, we define
\begin{align}
 (D_1,D_2,E)
 &=(v_{i+1},v_i,k)
 =(\partial_{\theta_R},\partial_{\theta_L},\partial_t)\,,\qquad
 (\zeta^1,\zeta^2,\zeta^3)
 =(\theta_R,\theta_L,t)\,.
\end{align}

\item \textit{Axis--horizon endpoint:}\\
Suppose first that the right rod is an axis rod and the left rod is a horizon rod. Their generators are
\begin{align}
 v_a
 &=v_a^1m_1+v_a^2m_2\,,\qquad
 \xi_H=k+\Omega_H^1m_1+\Omega_H^2m_2\,.
\end{align}
Let
\begin{align}
 u_a=u_a^1m_1+u_a^2m_2
\end{align}
be the complementary axial Killing field introduced in Section~\ref{subsec:rod-conf}. We choose local coordinates $(\tau,\theta,\psi)$ such that
\begin{align}
 t&=\tau\,,\qquad
 \phi^1=\Omega_H^1\tau+v_a^1\theta+u_a^1\psi\,,\qquad
 \phi^2=\Omega_H^2\tau+v_a^2\theta+u_a^2\psi\,.
\end{align}
The corresponding adapted Killing fields and coordinates are then
\begin{align}
 (D_1,D_2,E)
 &=(v_a,\xi_H,u_a)
 =(\partial_\theta,\partial_\tau,\partial_\psi)\,,\qquad
 (\zeta^1,\zeta^2,\zeta^3)
 =(\theta,\tau,\psi)\,.
\end{align}
If instead the right rod is the horizon rod and the left rod is the axis rod, we interchange the first two adapted directions:
\begin{align}
 (D_1,D_2,E)
 &=(\xi_H,v_a,u_a)
 =(\partial_\tau,\partial_\theta,\partial_\psi)\,,\qquad
 (\zeta^1,\zeta^2,\zeta^3)
 =(\tau,\theta,\psi)\,.
\end{align}

\end{itemize}

With these conventions, $D_1$ is always the Killing field that degenerates on the right rod $u=0$, whereas $D_2$ is the Killing field that degenerates on the left rod $v=0$. All the changes of Killing basis introduced above are constant and locally invertible.

\subsubsection*{Local form of the Killing matrix}

For $u,v>0$, the metric takes the form
\begin{align}
 g&=(G_D)_{ab}\,\dd\zeta^a\dd\zeta^b
 +f(u,v)(\dd u^2+\dd v^2)\,,\qquad
 f=(u^2+v^2)e^{2\hat\nu}>0\,.
 \label{eq:rod-endpoint-metric-smoothness}
\end{align}
Here $G_D$ denotes the Gram matrix of the adapted Killing fields with respect to the spacetime metric $g$:
\begin{align}
 (G_D)_{ab}
 &=g(X_a,X_b)\,,\qquad
 (X_1,X_2,X_3)=(D_1,D_2,E)\,.
 \label{eq:rod-endpoint-gram-definition}
\end{align}
We introduce the squared variables
\begin{align}
 x&=u^2\,,\qquad y=v^2\,,
\end{align}
and regard the entries of the Killing matrix as functions of $x$ and $y$:
\begin{align}
 \mathcal G_{ab}(x,y)
 &=(G_D)_{ab}(\sqrt{x},\sqrt{y})\,.
 \label{eq:rod-endpoint-squared-gram-variables}
\end{align}
We assume that the functions $\mathcal G_{ab}$ extend smoothly to a closed rectangle
$0\leq x,y\leq\delta$ and that the rod generators lie in the corresponding boundary kernels:
\begin{align}
 \mathcal G_{1b}(0,y)&=0\,,\qquad
 \mathcal G_{2b}(x,0)=0\,,\qquad
 b=1,2,3\,.
 \label{eq:rod-endpoint-gram-boundary-zeros}
\end{align}
Smoothness in $(x,y)$ together with the boundary conditions
\eqref{eq:rod-endpoint-gram-boundary-zeros} then implies that the Killing matrix can be written in the form
\begin{align}
 G_D(u,v)
 &=
 \begin{pmatrix}
 s_1u^2A_1&u^2v^2B&u^2C_1\\
 u^2v^2B&s_2v^2A_2&v^2C_2\\
 u^2C_1&v^2C_2&D
 \end{pmatrix},
 \label{eq:rod-endpoint-gram-normal-form}
\end{align}
where the six coefficient functions
$A_1,A_2,B,C_1,C_2,D$ are smooth functions of $(x,y)$ up to the boundary. Here
$s_j=+1$ when $D_j$ is an axis generator and
$s_j=-1$ when $D_j$ is a horizon generator.

\medskip

We further assume that the leading coefficients of the two degenerating diagonal components are nonzero and have the prescribed signs:
\begin{align}
 A_j(0,0)&=a_j>0\,,\qquad j=1,2\,.
 \label{eq:rod-endpoint-coefficient-hypothesis}
\end{align}
This is a local nondegeneracy assumption on the leading quadratic behavior of the Killing matrix at the endpoint. It does not impose the normalization required for the absence of a conical singularity.

\medskip

Let $P_D$ be the constant invertible matrix defined by
\begin{align}
 (D_1,D_2,E)&=(k,m_1,m_2)P_D\,.
\end{align}
The Gram matrices in the two Killing bases are then related by
\begin{align}
 G_D(u,v)
 &=P_D^T
 G(\rho,z)P_D\,.
\end{align}
Since $\rho=uv$, the canonical determinant condition
$\det G=-\rho^2$ gives
\begin{align}
 \det G_D
 &=(\det P_D)^2\det G
 =-c_D^2u^2v^2\,,
 \qquad
 c_D:=|\det P_D|>0\,.
 \label{eq:rod-endpoint-adapted-determinant}
\end{align}
The change of Killing basis is required only to be invertible and need not be unimodular; consequently, $c_D$ need not equal unity.

\medskip

Dividing \eqref{eq:rod-endpoint-adapted-determinant} by
$xy=u^2v^2$ and taking $(x,y)\to(0,0)$ yields
\begin{align}
 s_1s_2a_1a_2D(0,0)
 &=-c_D^2\,.
\end{align}
It follows that
\begin{align}
 D(0,0)&=\sigma c_*\,,\qquad
 c_*=\frac{c_D^2}{a_1a_2}>0\,,\qquad
 \sigma=-s_1s_2\,.
\end{align}
The possible sign assignments are
\begin{align}
 (s_1,s_2,\sigma)
 &=
 \begin{cases}
 (1,1,-1),
 &\text{right axis, left axis}\,,\\
 (1,-1,1),
 &\text{right axis, left horizon}\,,\\
 (-1,1,1),
 &\text{right horizon, left axis}\,.
 \end{cases}
\end{align}
In particular, $D(0,0)\neq0$. Thus the Killing direction $E$, which is complementary to the two rod generators, remains nondegenerate at the endpoint.

\subsubsection*{Behavior of the metric components and dual potentials}

The entries of $G_D$ differ from their endpoint values by $\cO(x+y)$. Since the change of Killing basis is constant, the same estimate holds for the components of $\widetilde g$. For the dual potentials $\chi_2$ and $\chi_3$, we instead derive the existence and behavior of their endpoint limits directly from their defining one-forms, without assuming a priori that the potentials extend continuously to the endpoint.

\medskip

The determinant relation \eqref{eq:rod-endpoint-adapted-determinant} gives the volume form
\begin{align}
 \operatorname{vol}_5
 &=\eta_Dc_Duvf\,
 \dd\zeta^1\wedge\dd\zeta^2\wedge\dd\zeta^3
 \wedge\dd u\wedge\dd v\,,
\end{align}
where $\eta_D=\pm1$ is fixed by the spacetime orientation. The corresponding Hodge duals are
\begin{align}
\begin{split}
 \star_5(\dd\zeta^1\wedge\dd\zeta^2\wedge\dd\zeta^3\wedge\dd u)
 &=-\frac{\eta_D}{c_Duv}\dd v\,,\\
 \star_5(\dd\zeta^1\wedge\dd\zeta^2\wedge\dd\zeta^3\wedge\dd v)
 &=\frac{\eta_D}{c_Duv}\dd u\,.
\end{split}
 \label{eq:rod-endpoint-corner-hodge}
\end{align}
Here the factor $f$ cancels between the volume form and the inverse metric entering the Hodge dual.

\medskip

We next estimate the derivatives of $\chi_2$ and $\chi_3$ from the factors of $u$ and $v$ appearing in the four-forms in \eqref{eq:main-hopf-coset-twists}. In the adapted coordinates, these four-forms can be written as
\begin{align}
 k^\flat\wedge m_+^\flat\wedge\dd m_+^\flat
 &=-\dd\zeta^1\wedge\dd\zeta^2\wedge\dd\zeta^3
 \wedge(T_{2,u}\dd u+T_{2,v}\dd v)\,,\nonumber\\
 k^\flat\wedge m_+^\flat\wedge\dd k^\flat
 &=-\dd\zeta^1\wedge\dd\zeta^2\wedge\dd\zeta^3
 \wedge(T_{3,u}\dd u+T_{3,v}\dd v)\,.
 \label{eq:rod-endpoint-twist-numerators}
\end{align}
The coefficients $T_{J,u}$ and $T_{J,v}$ are determinants formed from two undifferentiated rows of the Killing matrix and one row differentiated with respect to $u$ or $v$, respectively. By the normal form
\eqref{eq:rod-endpoint-gram-normal-form}, the first and second degenerating directions carry factors of $x=u^2$ and $y=v^2$, respectively, while the remaining coefficients are smooth functions of $(x,y)$. Differentiation with respect to $u$ produces an overall factor of $u$ and leaves the factor $y$ associated with the second degenerating direction. Hence $T_{J,u}$ contains the factor $uy=uv^2$. Similarly, differentiation with respect to $v$ gives the factor $vx=u^2v$. We may therefore write
\begin{align}
 T_{J,u}
 &=uv^2P_J(x,y)\,,\qquad
 T_{J,v}=u^2vS_J(x,y)\,,\qquad
 J=2,3\,,
 \label{eq:rod-endpoint-twist-numerator-bounds}
\end{align}
where $P_J$ and $S_J$ are smooth functions of $(x,y)$ up to the boundary.

\medskip

Combining \eqref{eq:main-hopf-coset-twists} with
\eqref{eq:rod-endpoint-corner-hodge}, we obtain
\begin{align}
 \dd\chi_J
 &=\frac{\eta_D}{c_Duv}
 \left(T_{J,u}\dd v-T_{J,v}\dd u\right),
 \qquad J=2,3\,.
\end{align}
Using \eqref{eq:rod-endpoint-twist-numerator-bounds}, it follows that
\begin{align}
 |\partial_u\chi_J|
 &\leq C_Ju\,,\qquad
 |\partial_v\chi_J|
 \leq C_Jv\,,\qquad
 J=2,3\,,
 \label{eq:rod-endpoint-twist-derivative-bounds}
\end{align}
for all sufficiently small $u,v>0$, where the constants $C_J>0$ are independent of $u$ and $v$.

\medskip

The vacuum field equations imply that the defining one-forms are closed in the region $u,v>0$. Each potential is therefore defined there up to an additive constant, which we fix once and for all. Integrating the derivative bounds along two sides of a rectangle gives
\begin{align}
 |\chi_J(u,v)-\chi_J(u',v')|
 &\leq\frac{C_J}{2}
 \left(
 |u^2-u'^2|+|v^2-v'^2|
 \right).
\end{align}
It follows that each potential admits a unique continuous extension to the endpoint, with value $\chi_{J,i}$. In particular, the limits obtained by approaching the endpoint along the two adjacent rods coincide. Together with the corresponding behavior of the metric components, we obtain
\begin{align}
 \widetilde g_{AB}(u,v)
 &=\widetilde g_{AB}(0,0)
 +\cO(u^2+v^2)\,,
 \qquad A,B=1,2\,,\nonumber\\
 \chi_J(u,v)
 &=\chi_{J,i}
 +\cO(u^2+v^2)\,,
 \qquad J=2,3\,.
 \label{eq:rod-endpoint-invariant-estimate}
\end{align}
Moreover, \eqref{eq:rod-endpoint-twist-numerator-bounds} gives
\begin{align}
 \partial_x\chi_J
 &=-\frac{\eta_D}{2c_D}S_J(x,y)\,,\qquad
 \partial_y\chi_J
 =\frac{\eta_D}{2c_D}P_J(x,y)\,.
\end{align}
Since $P_J$ and $S_J$ extend smoothly to the boundary, the extended potentials are in fact smooth functions of $(x,y)$.

\medskip

Consider now the real semicircle
\begin{align}
 \rho&=\varepsilon\sin\theta\,,\qquad
 z-z_i=\varepsilon\cos\theta\,,\qquad
 0\leq\theta\leq\pi\,.
\end{align}
The endpoint coordinates satisfy
\begin{align}
 u^2&=\varepsilon(1-\cos\theta)\,,\qquad
 v^2=\varepsilon(1+\cos\theta)\,,\qquad
 u^2+v^2=2\varepsilon\,.
\end{align}
Equation~\eqref{eq:rod-endpoint-invariant-estimate} therefore yields the uniform estimates
\begin{align}
 \bigl|
 \widetilde g_{AB}(\rho,z)-(\widetilde g_i)_{AB}
 \bigr|
 &\leq C_{AB}\varepsilon\,,
 \qquad A,B=1,2\,,\nonumber\\
 \bigl|
 \chi_J(\rho,z)-\chi_{J,i}
 \bigr|
 &\leq C_J'\varepsilon\,,
 \qquad J=2,3\,.
 \label{eq:rod-endpoint-uniform-estimate}
\end{align}
The constants are independent of $\theta$, so the estimates remain uniform up to the two ends of the semicircle on the adjacent rods. The signs $s_j$ do not enter the estimates; consequently, the same conclusion holds for an axis--axis endpoint and for either ordering of an axis and a nondegenerate horizon.

\medskip

In particular, the uniform estimate
\eqref{eq:rod-endpoint-uniform-estimate} requires neither the absence of conical singularities nor the lattice condition on adjacent axis rods. It follows solely from the local coefficient assumptions stated above, the boundary-kernel conditions, and the determinant relation. These are precisely the local endpoint conditions used in the transport analysis of Section~\ref{subsec:bmrod-derivation}; additional conditions are required for the corresponding gravitational solution to be regular.

\subsubsection*{Rank of $\widetilde g_i$}

Using the local form of $G_D$ in \eqref{eq:rod-endpoint-gram-normal-form}, we now show that the endpoint matrix $\widetilde g_i$ defined in \eqref{endpoint_gchi} has rank one whenever at least one of the adjacent coefficients $\omega_i$ and $\omega_{i+1}$ is nonzero. We first determine the rank and kernel of $G_i^H$, the endpoint limit of the full Killing Gram matrix in the Hopf basis $(m_+,k,m_-)$, and then restrict it to the two-dimensional subspace $\operatorname{span}(m_+,k)$.

\medskip

The smoothness of the coefficient functions in \eqref{eq:rod-endpoint-gram-normal-form} ensures that $G_D$ has the well-defined endpoint limit
\begin{align}
 G_{D,i}
 &=\operatorname{diag}\bigl(0,0,D(0,0)\bigr)\,,
 \qquad D(0,0)\ne0\,.
\end{align}
Hence $G_{D,i}$ has rank one, and its kernel is the two-dimensional subspace spanned by the first two adapted Killing directions. Since the change from the adapted Killing basis to the Hopf basis $(m_+,k,m_-)$ is constant and invertible, both the rank and the dimension of the kernel are preserved. Using \eqref{eq:rod-expansion} to express the two adjacent rod vectors in the Hopf basis, we therefore obtain
\begin{align}
 \operatorname{rank}G_i^H&=1\,,\qquad
 \ker G_i^H
 =\operatorname{span}
 \left\{
 \begin{pmatrix}\mathbf r_i\\\omega_i\end{pmatrix},
 \begin{pmatrix}\mathbf r_{i+1}\\\omega_{i+1}\end{pmatrix}
 \right\}.
 \label{eq:rod-endpoint-full-gram-rank}
\end{align}

\medskip

Since $G_i^H$ is a real symmetric matrix of rank one, it can be written as
\begin{align}
 G_i^H
 &=\sigma_iq_iq_i^T\,,\qquad
 q_i=
 \begin{pmatrix}
 \mathbf q_i\\
 q_i^-
 \end{pmatrix}
 \ne0\,,
 \qquad
 \sigma_i\ne0\,.
\end{align}
The upper-left $2\times2$ block of $G_i^H$ is precisely the restriction to
$\operatorname{span}(m_+,k)$. By the block decomposition
\eqref{eq:bmrod-kk-block}, this block is $\widetilde g_i$, and hence
\begin{align}
 \widetilde g_i
 =\sigma_i\mathbf q_i\mathbf q_i^T\,.
 \label{eq:rod-endpoint-restricted-gram}
\end{align}

\medskip

Suppose that $\mathbf q_i=0$. Then $q_i$ is proportional to the $m_-$ direction, and therefore
\begin{align}
 \ker G_i^H=\operatorname{span}(m_+,k)\,.
\end{align}
Both adjacent rod vectors belong to this kernel. In the decomposition
\eqref{eq:rod-expansion}, this means that their $m_-$ components must vanish, so that
\begin{align}
 \omega_i=\omega_{i+1}=0\,.
\end{align}
The contrapositive shows that, if at least one of $\omega_i$ and
$\omega_{i+1}$ is nonzero, then $\mathbf q_i\ne0$. Equation~\eqref{eq:rod-endpoint-restricted-gram} then immediately gives
\begin{align}
 \operatorname{rank}\widetilde g_i=1\,.
\end{align}
In particular, this condition is automatically satisfied in the endpoint-transport construction of Section~\ref{subsec:bmrod-derivation}, where the stronger assumption $\omega_i\omega_{i+1}\ne0$ is imposed.

\subsection{Conical regularity and an axis--axis corner}
\label{subsec:rod-conical-corner}

For an axis rod, the conditions associated with a regular coordinate chart can be expressed in terms of the angular periods, rod directions, and metric coefficients. The standard conical and endpoint regularity conditions are given in Ref.~\cite[Sec.~2.2.1]{Lucietti:2020ltw}. The axial generator $v_a$ is primitive, and its associated angular coordinate $\varphi_a$ has period $2\pi$. Defining $h^a(z)=h(0,z)$ and $\mathring\nu(z)=\hat\nu(0,z)$, the axis equations give~\cite[Eqs.~(25)--(26)]{Lucietti:2020ltw}
\begin{align}
 \partial_z\mathring\nu=-\frac{(h^a)'}{2h^a}\,,\qquad
 e^{2\mathring\nu}=-\frac{\mathfrak c_a^2}{h^a}\,,\qquad
 \mathfrak c_a>0\,.
 \label{app-a:conical-integration}
\end{align}
Here $\mathfrak c_a$ is the constant denoted by $c_a$ in Ref.~\cite{Lucietti:2020ltw}; it should not be confused with the basis coefficient $c_a$ defined in \eqref{eq:bmrod-axis-expansion}. For a small orbit of the axial Killing field near an interior point of $I_a$, let $L_a$ denote its circumference and $R_{\rm p}$ its proper radius. Then
\begin{align}
 \lim_{\rho\to0}\frac{L_a}{R_{\rm p}}
 =\frac{2\pi}{\mathfrak c_a}\,.
 \label{eq:rod-transverse-conical-metric}
\end{align}
The absence of a conical singularity therefore requires~\cite[Eqs.~(21), (28)]{Lucietti:2020ltw}
\begin{align}
 \lim_{\rho\to0}\frac{\rho^2e^{2\hat\nu}}{|v_a|^2}
 =\mathfrak c_a^2=1\,.
 \label{eq:rod-conical-regularity}
\end{align}

\medskip

At an axis--axis corner, the two neighboring primitive rod vectors must also form an integral basis of the axial lattice~\cite[Sec.~2.1, Eq.~(9)]{Lucietti:2020ltw}:
\begin{align}
 \det
 \begin{pmatrix}
 v_a^1&v_a^2\\
 v_{a+1}^1&v_{a+1}^2
 \end{pmatrix}
 =\pm1\,.
 \label{app-a:axis-lattice-condition}
\end{align}
This condition excludes an orbifold singularity~\cite[Sec.~3, Proposition~1]{Hollands:2007aj} and is independent of the conical regularity condition imposed on each individual axis rod.
Let $z_*$ be an endpoint shared by $I_a$ and an adjacent axis rod. By \eqref{app-a:axis-lattice-condition}, the primitive generator of the neighboring rod can be chosen as the complementary axial field $u_a$. Regularity of its shrinking $2\pi$-periodic orbit with respect to the metric induced on $I_a$ then gives~\cite[Sec.~2.2.1, Eqs.~(29)--(30)]{Lucietti:2020ltw}
\begin{align}
 \frac{\bigl((h^a)'(z_*)\bigr)^2}{h_{00}^a(z_*)}
 =-4\mathfrak c_a^2\,.
 \label{eq:rod-axis-endpoint-regularity}
\end{align}
Here $h_{00}^a(z_*)=g(k,k)|_{z_*}$. This endpoint regularity condition does not by itself require $\mathfrak c_a=1$; the latter is the separate condition that removes the conical singularity transverse to $I_a$.

\subsection{Non-degenerate horizons and their endpoints}
\label{subsec:rod-horizons}

The regularity conditions for a nondegenerate horizon are formulated using the metric and smoothness assumptions of Appendix~\ref{subsec:rod-smoothness}, together with the endpoint coordinates introduced in Appendix~\ref{subsec:rod-endpoint-fields}. The normalization of the horizon generator is fixed by its surface gravity $\kappa_a$. The standard relations are~\cite[Sec.~2.2.2, Eqs.~(33), (36)--(37)]{Lucietti:2020ltw}
\begin{align}
 \lim_{\rho\to0}\frac{\rho^2e^{2\hat\nu}}{|\xi_a|^2}
 &=-\kappa_a^{-2}\,,\qquad
 e^{2\mathring\nu}=\frac{1}{\kappa_a^2\gamma}\,.
\end{align}
In corotating angular coordinates, the metric induced on a spatial cross-section of the horizon is~\cite[Eq.~(38)]{Lucietti:2020ltw}
\begin{align}
 ds_H^2
 =\frac{\dd z^2}{\kappa_a^2\gamma(z)}
 +\gamma_{ij}(z)\dd\phi^i\dd\phi^j\,.
 \label{app-a:horizon-cross-section}
\end{align}

\medskip

Let $v_{a-1}$ and $v_{a+1}$ denote the primitive axis generators adjacent to the two endpoints of the horizon rod $I_a=(z_{a-1},z_a)$. Regularity at the corresponding endpoints of the spatial horizon cross-section requires~\cite[Eq.~(40)]{Lucietti:2020ltw}
\begin{align}
 \kappa_a^2
 =\frac{4}
 {\gamma'(z_{a-1})
  \gamma'_{ij}(z_{a-1})v_{a-1}^iv_{a-1}^j}
 =\frac{4}
 {\gamma'(z_a)
  \gamma'_{ij}(z_a)v_{a+1}^iv_{a+1}^j}\,.
 \label{eq:rod-horizon-endpoint-regularity}
\end{align}
The angular coordinates associated with these primitive generators have period $2\pi$. Finally, the horizon area is related to the rod length by~\cite[Eq.~(41), $D=5$]{Lucietti:2020ltw}
\begin{align}
 \mathcal A_a
 &=\frac{(2\pi)^2}{\kappa_a}(z_a-z_{a-1})\,,\qquad
 \kappa_a\mathcal A_a=(2\pi)^2l_a\,.
 \label{eq:rod-horizon-area}
\end{align}

\subsection{The first zero and sign of the reduction determinant}
\label{subsec:rod-reduction-determinant}

At a rod endpoint, $\Delta_{\rm KK}=-\det\widetilde g$ vanishes, and the coset matrix $H$ may diverge even when the spacetime metric itself remains smooth. We therefore work directly with the metric block $\widetilde g$ and the twist potentials $\boldsymbol\chi$.
The sign of $\Delta_{\rm KK}$ on the adjacent axis and horizon rods can be determined directly. On an axis rod, \eqref{eq:bmrod-axis-expansion} and the vanishing of $v_a$ give
\begin{align}
 \Delta_{\rm KK}|_{I_a}
 &=-\frac{\omega_a^2}{4\ell^2}\det(h_{\mu\nu})>0
 \qquad(\omega_a\ne0)\,.
 \label{eq:rod-axis-delta-sign}
\end{align}
On a horizon rod, the generator
$\xi=k+\Omega_jm_j$ is null and orthogonal to the rotational Killing fields:
\begin{align}
 g(\xi,\xi)=0\,,\qquad
 g(\xi,m_j)=0\,.
 \label{eq:rod-horizon-generator-orthogonality}
\end{align}
Thus, in the inner products defining $\widetilde g_H$, $k$ may be replaced by $-\Omega_jm_j$. It follows that
\begin{align}
 \widetilde g_H
 &=B_H^T(\gamma_{ij})B_H\,,
 \qquad
 B_H=
 \begin{pmatrix}
 1/(2\ell)&-\Omega_1\\
 1/(2\ell)&-\Omega_2
 \end{pmatrix},
 \label{eq:rod-horizon-reduction-metric}\\
 \Delta_{\rm KK}|_H
 &=-\frac{(\Omega_2-\Omega_1)^2}{4\ell^2}\gamma<0
 \qquad(\Omega_2\ne\Omega_1)\,,
 \label{eq:rod-horizon-delta-sign}
\end{align}
where $\gamma=\det(\gamma_{ij})>0$ on the open horizon rod.

\medskip

If $\omega_a\ne0$ on the axis rod $I_a$ and
$\Omega_1\ne\Omega_2$ on the adjacent horizon rod, the reduction plane is Lorentzian on the open axis rod and positive definite on the open horizon rod. By continuity, every real contour in a sufficiently small neighborhood of the endpoint that joins the two rods through $\rho>0$ must pass through a point at which $\Delta_{\rm KK}=0$. At such a point, $\widetilde g^{-1}$ does not exist, although the full Killing Gram matrix remains nondegenerate:
\begin{align}
 \det G=-\rho^2\ne0\,.
\end{align}
Thus, the chosen dimensional reduction can become singular even when the spacetime itself is smooth. Consequently, the shrinking-contour argument used at an axis--axis corner cannot be applied directly to an axis--horizon endpoint.
If $\Omega_1=\Omega_2$, the strict inequality on the horizon is replaced by
$\Delta_{\rm KK}|_H=0$. In this case, the chosen reduction is already degenerate along the entire horizon rod, and the construction of Section~\ref{subsec:bmrod-derivation}, which assumes nonzero coefficients on the adjacent rods, does not apply directly.

\medskip

The opposite signs on the axis and horizon establish the existence of a zero of $\Delta_{\rm KK}$ on every real contour joining the two rods. The endpoint-transport argument in Appendix~\ref{sec:bmrod-endpoint-transport-proof}, however, requires more quantitative information in order to control the inverse metric block as the contour shrinks. We therefore determine the leading behavior of $\Delta_{\rm KK}$ near the endpoint. This expansion provides a uniform lower bound on real semicircles at axis--axis corners and the leading term used to construct complex detours at axis--horizon corners.

\medskip

To determine the leading behavior of $\Delta_{\rm KK}$ near a rod endpoint, it is convenient to use the Gram matrix $G_D$ of the Killing fields in the adapted basis $(D_1,D_2,E)$, in which the degenerating and nondegenerating directions are manifest. In the squared coordinates
$x=u^2$ and $y=v^2$, this matrix takes the form
\begin{align}
 G_D(x,y)
 &=
 \begin{pmatrix}
 s_1x A_1&xy B&x C_1\\
 xy B&s_2y A_2&y C_2\\
 x C_1&y C_2&D
 \end{pmatrix}.
 \label{eq:rod-endpoint-squared-gram-form}
\end{align}
The coefficient functions, their endpoint values, and the sign conventions are those introduced in Appendix~\ref{subsec:rod-endpoint-fields}.
As shown in \eqref{eq:bmrod-kk-block}, $\widetilde g$ is the upper-left $2\times2$ block of the Killing matrix $G^H$ in the fixed basis $(m_+,k,m_-)$. Its determinant may therefore be computed in any constant basis of the two-dimensional subspace $\operatorname{span}(m_+,k)$. To make use of the adapted Killing matrix $G_D$ in \eqref{eq:rod-endpoint-squared-gram-form}, we construct such a basis from constant linear combinations of $(D_1,D_2,E)$.
We expand the adapted Killing fields in the fixed Hopf basis:
\begin{align}
 D_j&=d_j^+m_++d_j^0k+\widehat\omega_jm_-\,,
 \qquad j=1,2\,,\\
 E&=d_E^+m_++d_E^0k+\omega_E m_-\,,
\end{align}
where all coefficients are constant. Assuming
$\widehat\omega_1\widehat\omega_2\ne0$, as required in
Section~\ref{subsec:bmrod-derivation}, we introduce
\begin{align}
 e_\parallel
 &=\widehat\omega_2D_1-\widehat\omega_1D_2\,,\qquad
 p=E-\frac{\omega_E}{\widehat\omega_1}D_1\,.
\end{align}
Both vector fields have vanishing $m_-$ components and hence belong to
$\operatorname{span}(m_+,k)$. They are linearly independent because
$e_\parallel$ lies in $\operatorname{span}(D_1,D_2)$, whereas $p$ has a nonzero $E$ component. Thus $(e_\parallel,p)$ forms a constant basis of the same two-dimensional subspace as $(m_+,k)$. This choice also makes the endpoint behavior transparent: $e_\parallel$ lies in the span of the two degenerating directions, whereas $p$ remains nondegenerate at the endpoint.

\medskip

Using \eqref{eq:rod-endpoint-gram-definition} and the local form
\eqref{eq:rod-endpoint-squared-gram-form}, we obtain
\begin{align}
\begin{split}
 g(e_\parallel,e_\parallel)
 &=s_1a_1\widehat\omega_2^2x
   +s_2a_2\widehat\omega_1^2y
   +\cO((x+y)^2)\,,\\
 g(e_\parallel,p)&=\cO(x+y)\,,\qquad
 g(p,p)=\sigma c_*+\cO(x+y)\,.
\end{split}
\end{align}
The bases $(m_+,k)$ and $(e_\parallel,p)$ are related by a constant invertible transformation, so the determinants of their Gram matrices differ only by a positive constant factor. Since
$\Delta_{\rm KK}=-\det\widetilde g$ and
$g(e_\parallel,p)^2$ contributes only at second order, we obtain, for some constant $K>0$,
\begin{align}
 \Delta_{\rm KK}
 &=-K\sigma
 \left(
 s_1a_1\widehat\omega_2^2x
 +s_2a_2\widehat\omega_1^2y
 \right)
 +\cO((x+y)^2)\nonumber\\
 &=
 \begin{cases}
 \alpha_i x+\beta_i y+\cO((x+y)^2),
 &\text{axis--axis},\\
 s_1(\beta_i y-\alpha_i x)+\cO((x+y)^2),
 &\text{axis--horizon},
 \end{cases}
 \label{eq:rod-endpoint-determinant-leading}
\end{align}
where $\alpha_i,\beta_i>0$. On an axis--axis semicircle,
$x+y=2\varepsilon$, and hence
\begin{align}
 \Delta_{\rm KK}\geq c_0\varepsilon
 \label{delta-lower}
\end{align}
for all sufficiently small $\varepsilon$, with some constant $c_0>0$ independent of the position on the semicircle.

\medskip

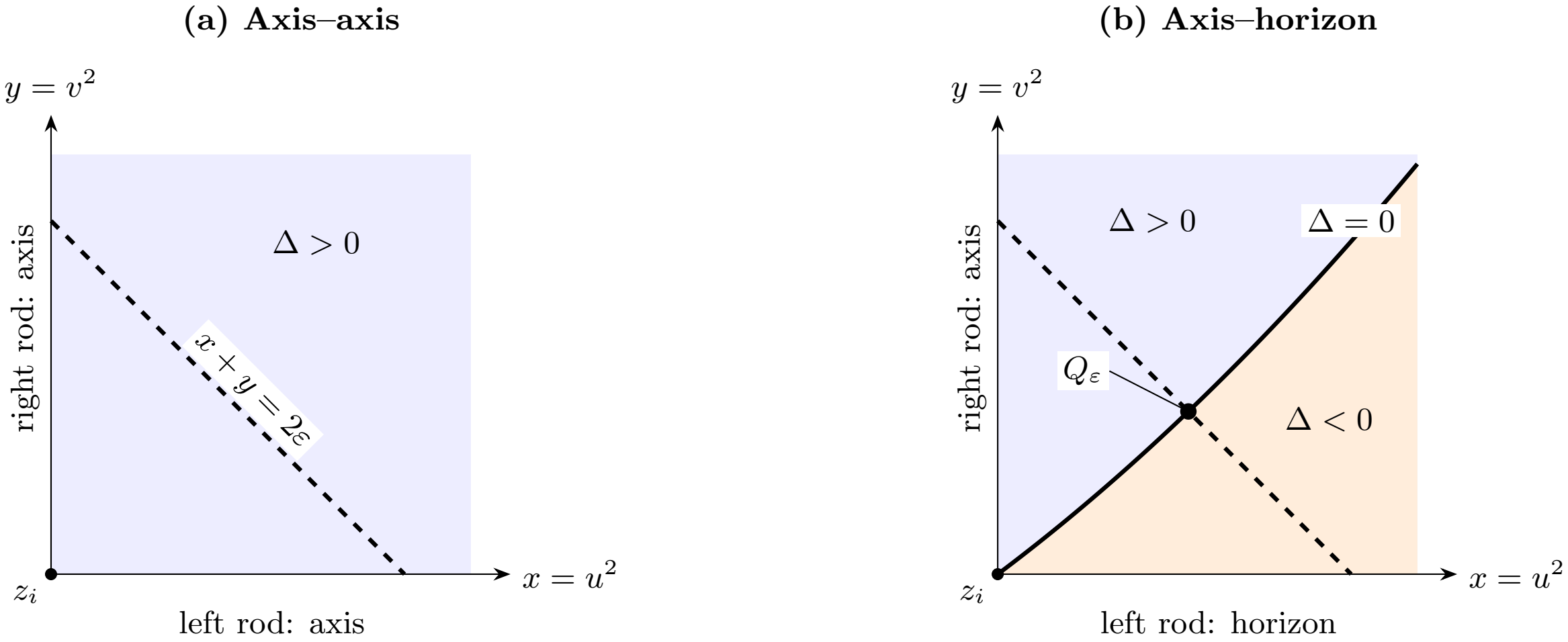
\begin{figure}[htbp]
\centering
\begin{minipage}[t]{0.48\textwidth}
\centering
\textbf{(a) Axis--axis}\par\smallskip
\begin{tikzpicture}[x=1.45cm,y=1.45cm,>=Stealth,font=\small]
 \fill[blue!7] (0,0) rectangle (2.85,2.85);
 \draw[->] (0,0)--(3.12,0) node[right] {$x=u^2$};
 \draw[->] (0,0)--(0,3.12) node[above] {$y=v^2$};
 \draw[very thick,dashed] (0,2.4)--(2.4,0);
 \node[rotate=-45,fill=white,inner sep=1.5pt]
   at (1.37,1.25) {$x+y=2\varepsilon$};
 \node at (1.8,2.25) {$\Delta>0$};
 \fill (0,0) circle (1.7pt);
 \node[below left] at (0,0) {$z_i$};
 \node[below=7pt] at (1.5,0) {left rod: axis};
 \node[rotate=90,above=7pt] at (0,1.5) {right rod: axis};
 \path[use as bounding box] (-0.67,-0.48) rectangle (3.8,3.55);
\end{tikzpicture}
\end{minipage}\hfill
\begin{minipage}[t]{0.48\textwidth}
\centering
\textbf{(b) Axis--horizon}\par\smallskip
\begin{tikzpicture}[x=1.45cm,y=1.45cm,>=Stealth,font=\small]
 \fill[blue!7] (0,0) rectangle (2.85,2.85);
 \fill[orange!14] (0,0)
   --plot[domain=0:2.85,samples=55]
     (\x,{0.75*\x+0.08*\x*\x})
   --(2.85,0)--cycle;
 \draw[->] (0,0)--(3.12,0) node[right] {$x=u^2$};
 \draw[->] (0,0)--(0,3.12) node[above] {$y=v^2$};
 \draw[very thick,dashed] (0,2.4)--(2.4,0);
 \draw[very thick] plot[domain=0:2.85,samples=55]
   (\x,{0.75*\x+0.08*\x*\x});
 \node[fill=white,inner sep=1.5pt]
   at (2.40,2.40) {$\Delta=0$};
 \node at (1.05,2.40) {$\Delta>0$};
 \node at (2.25,1.05) {$\Delta<0$};
 \pgfmathsetmacro{\qroot}
   {(-1.75+sqrt(1.75*1.75+4*0.08*2.4))/(2*0.08)}
 \coordinate (qeps) at (\qroot,{2.4-\qroot});
 \fill (qeps) circle (2.3pt);
 \node[fill=white,inner sep=1.5pt]
   (qname) at (0.58,1.38) {$Q_\varepsilon$};
 \draw[thin] (qname.east)--(qeps);
 \fill (0,0) circle (1.7pt);
 \node[below left] at (0,0) {$z_i$};
 \node[below=7pt] at (1.5,0) {left rod: horizon};
 \node[rotate=90,above=7pt] at (0,1.5) {right rod: axis};
 \path[use as bounding box] (-0.67,-0.48) rectangle (3.8,3.55);
\end{tikzpicture}
\end{minipage}
\caption{Local signs of the reduction determinant in the squared-radius coordinates $x=u^2$, $y=v^2$. The dashed segment $x+y=2\varepsilon$ is the image of the real Weyl--Papapetrou semicircle $r_i=\varepsilon$. In (a), $\Delta_{\rm KK}\ge c_0\varepsilon>0$ on this segment for sufficiently small $\varepsilon$. In (b), the right rod is the axis and the left rod is the horizon, with $\Delta_{\rm KK}=\beta_i y-\alpha_i x+\cO((x+y)^2)$. The solid zero curve is tangent to $\beta_i y=\alpha_i x$ at the endpoint and meets the segment at $Q_\varepsilon$, where $\widetilde g^{-1}$ is undefined. Its curvature is schematic and represents higher-order terms; no particular solution or numerical parameter values are depicted.}
\label{fig:rod-determinant-zero}
\end{figure}

The axis--horizon expansion also determines the local zero set of
$\Delta_{\rm KK}$. Consider first the ordering in which $D_1$ is the axis generator and $D_2$ is the horizon generator. The right rod $x=0$ is then the axis and the left rod $y=0$ is the horizon, so that $s_1=1$ and
\begin{align}
 \Delta_{\rm KK}(x,y)
 &=\beta_i y-\alpha_i x+\cO((x+y)^2)\,,\qquad
 \partial_y\Delta_{\rm KK}(0,0)=\beta_i>0\,.
\end{align}
The implicit function theorem therefore gives a smooth function
$y=f_i(x)$ describing the zero set near the endpoint:
\begin{align}
 \Delta_{\rm KK}(x,f_i(x))
 &=0\,,\qquad
 f_i(x)=\frac{\alpha_i}{\beta_i}x+\cO(x^2)\,.
\end{align}
Since
$f_i'(0)=\alpha_i/\beta_i>0$, the zero curve enters the physical quadrant
$x>0$, $y>0$.
The image of the real Weyl--Papapetrou semicircle
$r_i=\varepsilon$ is the line segment
$x+y=2\varepsilon$. Its intersection with the zero curve is determined by
\begin{align}
 x+f_i(x)=2\varepsilon\,.
\end{align}
The function on the left vanishes at the origin and has derivative
$1+\alpha_i/\beta_i>0$ there. Hence, for sufficiently small
$\varepsilon>0$, the segment intersects the zero curve exactly once. Denoting the intersection by
$Q_\varepsilon=(x_\varepsilon,y_\varepsilon)$, we find
\begin{align}
 x_\varepsilon
 &=\frac{2\beta_i}{\alpha_i+\beta_i}\varepsilon
 +\cO(\varepsilon^2)\,,\qquad
 y_\varepsilon
 =\frac{2\alpha_i}{\alpha_i+\beta_i}\varepsilon
 +\cO(\varepsilon^2)\,.
\end{align}
Both coordinates are positive for sufficiently small $\varepsilon$. Thus the zero occurs at
$\rho=\sqrt{x_\varepsilon y_\varepsilon}>0$, in the interior of the semicircle. Reversing the order of the axis and horizon exchanges the corresponding rod labels and signs. Figure~\ref{fig:rod-determinant-zero} compares this crossing with the axis--axis case.

\medskip

At an axis--axis corner, the local expansion therefore provides the inverse-matrix bound required on a real shrinking semicircle. At an axis--horizon corner, obtaining an analogous bound along a complex detour requires an additional extension hypothesis. Appendix~\ref{subsec:bmrod-endpoint-contours} states this hypothesis and uses \eqref{eq:rod-endpoint-determinant-leading} to construct the required contour and establish the corresponding quantitative bound. Smoothness of the real spacetime fields alone does not provide the necessary complex extension.


\section{Potential identities and scalar gauge fixing}
\label{sec:red-5d}

The axis and horizon data are expressed in terms of the Ernst potentials $b_\mu^{L,R}$ and the twist potentials $s_i$, whereas the BM linear system is formulated in terms of the dual scalars $\chi_2$ and $\chi_3$.
The potentials $b_\mu^L$ and $b_\mu^R$ are defined in \eqref{bl-def} and \eqref{br-def}, respectively, while $s_i$ are defined in \eqref{eq:horizon-generator-potential}.
The first three subsections derive the geometric relations among these potentials and the identities that determine their changes along axis and horizon rods.
The final subsection uses the symmetry of the monodromy matrix, as discussed in Section~\ref{subsec:bmrod-derivation}, to fix the common additive freedom in $\chi_2$ and $\chi_3$ consistently across all rods and thereby determine their values at the rod endpoints.

\medskip

Throughout this appendix, we use the mutually commuting Killing vector fields
$k=\partial_t$ and $m_i=\partial_{\phi^i}$, $i=1,2$, with the orientation fixed by \eqref{eq:five-dimensional-orientation}.
For any vector field $V$, we denote its metric-dual one-form by $V^\flat$.
In coordinates,
\begin{align}
 V^\flat&=V_a\,\dd x^a\,,\qquad
 V_a=g_{ab}V^b\,,\qquad
 (\dd V^\flat)_{ab}
 =\partial_aV_b-\partial_bV_a\,.
\end{align}
The Hodge operator $\star_5$ is defined with respect to the five-dimensional metric and the chosen orientation. For any two $p$-forms $\alpha$ and $\beta$, we adopt the convention
\begin{align}
 \alpha\wedge\star_5\beta
 &=\frac{1}{p!}
 \alpha_{a_1\ldots a_p}
 \beta^{a_1\ldots a_p}
 \operatorname{vol}_5\,,
\end{align}
where $\operatorname{vol}_5$ denotes the corresponding five-dimensional volume form.

\subsection{From three-dimensional duality to five-dimensional twists}

We first show that the three-dimensional duality relations \eqref{dual-scalar0} for $\chi_2$ and $\chi_3$ can be written in the five-dimensional form
\begin{align}
 \dd\chi_2
 &=\star_5(k^\flat\wedge m_+^\flat\wedge\dd m_+^\flat)\,,\qquad
 \dd\chi_3
 =\star_5(k^\flat\wedge m_+^\flat\wedge\dd k^\flat)\,.
 \label{app-b:hopf-twist-goal}
\end{align}
The Ernst potentials $b_\mu^{L,R}$ and the twist potentials $s_i$ are defined by analogous five-dimensional forms. 
The identities \eqref{app-b:hopf-twist-goal} therefore provide the five-dimensional expressions needed to relate $\chi_2$ and $\chi_3$ to these potentials on the axis and horizon rods in the following subsections.

\medskip

To establish \eqref{app-b:hopf-twist-goal}, we first rewrite the duality relations \eqref{dual-scalar0} in a convenient form. The reduction ansatz \eqref{KK-ansatz} introduced in Section~\ref{sec:sigma-model} can be written as
\begin{align}
 ds_5^2
 &=E\,ds_3^2-Z\vartheta_0^2+X\vartheta_1^2\,,
 \label{vartheta-def}
\end{align}
where
\begin{align}
 E&=e^{a+\phi_2}\,,\qquad
 X=e^{-2a}\,,\qquad
 Z=e^{a-\phi_2}\,,\qquad
 a=\frac{\phi_1}{\sqrt3}\,,\qquad
 EXZ=1\,,
\end{align}
and
\begin{align}
 \vartheta_0
 &=\dd t+A_{(1)}^2\,,\qquad
 \vartheta_1
 =\dd\phi_++\chi_1\dd t+A_{(1)}^1\,.
 \label{app-b:reduction-abbreviations}
\end{align}
The three-dimensional base metric $ds_3^2$ is expressed in the coordinates $(\phi_-,\rho,z)$, and $A_{(1)}^1$ and $A_{(1)}^2$ are one-forms on this base. In terms of the above variables, the duality relations \eqref{dual-scalar0} become
\begin{align}
 \dd\chi_2
 &=X^2Z\,\star_3\mathcal F_{(2)}^1\,,\qquad
 \dd\chi_3-\chi_1\dd\chi_2
 =-XZ^2\,\star_3\mathcal F_{(2)}^2\,,
 \label{app-b:three-dimensional-dualities}
\end{align}
where the field strengths $\mathcal F_{(2)}^1$ and $\mathcal F_{(2)}^2$ are defined in \eqref{f-def-KK}.

\medskip

To relate the three- and five-dimensional Hodge operators, we choose the orientation of the base volume form $\operatorname{vol}_3$ so that
\begin{align}
 \vartheta_0\wedge\vartheta_1\wedge\operatorname{vol}_3
\end{align}
has the five-dimensional orientation fixed in \eqref{eq:five-dimensional-orientation}. Let $\bar e^1,\bar e^2,\bar e^3$ be an oriented orthonormal coframe for $ds_3^2$. An orthonormal coframe for the five-dimensional metric is then
\begin{align}
 e^0&=\sqrt Z\,\vartheta_0\,,\qquad
 e^1=\sqrt X\,\vartheta_1\,,\qquad
 e^{A+1}=\sqrt E\,\bar e^A\,,\qquad A=1,2,3\,.
\end{align}
Since $e^0$ is timelike, the four-form
\begin{align}
 \alpha=e^0\wedge e^1\wedge e^2\wedge e^3
\end{align}
has norm squared $-1$. With the Hodge-star convention stated above and the chosen orientation, this gives
\begin{align}
 \star_5\alpha=-e^4\,.
\end{align}
For the base two-form $\beta=\bar e^1\wedge\bar e^2$, we therefore obtain
\begin{align}
 \star_5(\vartheta_0\wedge\vartheta_1\wedge\beta)
 &=\frac{-e^4}{\sqrt{XZ}\,E}
 =-\frac{\bar e^3}{\sqrt{EXZ}}\,.
\end{align}
Since $\star_3\beta=\bar e^3$, this relation becomes
\begin{align}
 \star_5(\vartheta_0\wedge\vartheta_1\wedge\beta)
 &=-\frac{1}{\sqrt{EXZ}}\star_3\beta
 =-\star_3\beta\,,
 \label{eq:hopf-hodge-reduction}
\end{align}
where the last equality follows from $EXZ=1$. By linearity, \eqref{eq:hopf-hodge-reduction} holds for any two-form $\beta$ on the three-dimensional base.

\medskip

The metric duals of the Killing fields are
\begin{align}
 m_+^\flat
 &=X\vartheta_1\,,\qquad
 k^\flat
 =-Z\vartheta_0+X\chi_1\vartheta_1\,.
 \label{mp_k_form}
\end{align}
Differentiating the reduction one-forms gives
\begin{align}
 \dd\vartheta_0
 &=\mathcal F_{(2)}^2\,,\qquad
 \dd\vartheta_1
 =\dd\chi_1\wedge\vartheta_0+\mathcal F_{(2)}^1\,.
 \label{theta-ex}
\end{align}
Using \eqref{mp_k_form} and \eqref{theta-ex}, we find
\begin{align}
 k^\flat\wedge m_+^\flat\wedge\dd m_+^\flat
 &=-X^2Z\,
 \vartheta_0\wedge\vartheta_1\wedge\mathcal F_{(2)}^1\,,\\
 k^\flat\wedge m_+^\flat\wedge\dd k^\flat
 &=XZ^2\,
 \vartheta_0\wedge\vartheta_1\wedge\mathcal F_{(2)}^2
 -X^2Z\chi_1\,
 \vartheta_0\wedge\vartheta_1\wedge\mathcal F_{(2)}^1\,.
\end{align}
Applying $\star_5$ and using \eqref{eq:hopf-hodge-reduction} together with \eqref{app-b:three-dimensional-dualities}, we obtain
\begin{align}
 \star_5(k^\flat\wedge m_+^\flat\wedge\dd m_+^\flat)
 &=X^2Z\star_3\mathcal F_{(2)}^1
 =\dd\chi_2\,,
 \label{eq:correct-hopf-twist-chi2}\\
 \star_5(k^\flat\wedge m_+^\flat\wedge\dd k^\flat)
 &=-XZ^2\star_3\mathcal F_{(2)}^2
 +\chi_1X^2Z\star_3\mathcal F_{(2)}^1
 =\dd\chi_3\,.
 \label{eq:correct-hopf-twist-identities}
\end{align}
In the second line, the final equality follows from both relations in \eqref{app-b:three-dimensional-dualities}. This proves the five-dimensional twist identities \eqref{app-b:hopf-twist-goal}.

\subsection{Taking an axis limit before integrating the potentials}

We evaluate the Ernst potentials on the leftmost axis rod $I_L$ and derive their relation to the dual scalars $\chi_2$ and $\chi_3$. On this rod, $m_2$ degenerates, and the adapted Killing basis is $(k,m_1,m_2)$. The Ernst potentials $b_0^L$ and $b_1^L$ are defined by
\begin{align}
 \dd b_0^L
 &=\star_5(k^\flat\wedge m_1^\flat\wedge\dd k^\flat)\,,\qquad
 \dd b_1^L
 =\star_5(k^\flat\wedge m_1^\flat\wedge\dd m_1^\flat)\,.
 \label{bl-def}
\end{align}
Using \eqref{eq:review-hopf-killing-directions} and \eqref{bl-def}, we rewrite the five-dimensional twist identities
\eqref{app-b:hopf-twist-goal} as
\begin{align}
 \dd\chi_2
 &=\frac1{4\ell^2}\star_5\bigl[
 k^\flat\wedge(m_1^\flat+m_2^\flat)
 \wedge(\dd m_1^\flat+\dd m_2^\flat)\bigr]\nonumber\\
 &=\frac{\dd b_1^L}{4\ell^2}
 +\frac1{4\ell^2}\star_5\bigl[
 k^\flat\wedge m_1^\flat\wedge\dd m_2^\flat\bigr]
 +\frac1{4\ell^2}\star_5\bigl[
 k^\flat\wedge m_2^\flat
 \wedge(\dd m_1^\flat+\dd m_2^\flat)\bigr]\,,\\
 \dd\chi_3
 &=\frac1{2\ell}\star_5\bigl[
 k^\flat\wedge(m_1^\flat+m_2^\flat)
 \wedge\dd k^\flat\bigr]\nonumber\\
 &=\frac{\dd b_0^L}{2\ell}
 +\frac1{2\ell}\star_5\bigl[
 k^\flat\wedge m_2^\flat\wedge\dd k^\flat\bigr]\,.
\end{align}
We now take the axis limit of these one-forms before integrating the potentials. As shown below, the term
$\star_5(k^\flat\wedge m_1^\flat\wedge\dd m_2^\flat)$
has a finite, nonzero $\dd z$ component on $I_L$, whereas the terms containing an undifferentiated $m_2^\flat$ vanish in the limit $\rho\to0$.

\medskip

To determine these limits, we use the regular axis coefficients
$h_{\mu\nu}$ and $w_\mu$ introduced in
\eqref{eq:rod-smooth-gram}. Here
$(x^0,x^1)=(t,\phi^1)$ and
$h=\det(h_{\mu\nu})<0$ on the open axis rod.
Since $h_{\mu\nu}$ and $w_\mu$ are smooth functions of $(\rho^2,z)$, the metric dual of the degenerating Killing field and its exterior derivative have the expansions
\begin{align}
\begin{split}
 m_2^\flat
 &=-\frac{\rho^2}{h}
 \bigl(\dd\phi^2-w_\mu\dd x^\mu\bigr)\,,\\
 \dd m_2^\flat
 &=-\frac{2\rho}{h}\dd\rho\wedge
 \bigl(\dd\phi^2-w_\mu\dd x^\mu\bigr)
 +\cO(\rho^2)\,,\\
 k^\flat\wedge m_1^\flat
 &=h\,\dd t\wedge\dd\phi^1+\cO(\rho^2)\,.
\end{split}
 \label{app-b:left-axis-leading-forms}
\end{align}
In the leading wedge product, the terms proportional to
$w_\mu\dd x^\mu$ vanish because they contain a repeated factor
$\dd t$ or $\dd\phi^1$. The leading nonvanishing term is therefore
\begin{align}
 k^\flat\wedge m_1^\flat\wedge\dd m_2^\flat
 &=2\rho\,
 \dd t\wedge\dd\phi^1\wedge\dd\phi^2\wedge\dd\rho
 +\cO(\rho^2)\,,
\end{align}
where only terms relevant to the limiting $\dd z$ component have been displayed.
For the Weyl--Papapetrou metric,
$\det G=-\rho^2$ and
\begin{align}
 \operatorname{vol}_5
 =\rho e^{2\hat\nu}
 \dd t\wedge\dd\phi^1\wedge\dd\phi^2
 \wedge\dd\rho\wedge\dd z\,.
\end{align}
The squared norm of
$\dd t\wedge\dd\phi^1\wedge\dd\phi^2\wedge\dd\rho$
is
$-\rho^{-2}e^{-2\hat\nu}$.
With the orientation and Hodge-star convention fixed above, it follows that
\begin{align}
 \star_5
 \bigl(
 \dd t\wedge\dd\phi^1\wedge\dd\phi^2\wedge\dd\rho
 \bigr)
 =-\rho^{-1}\dd z\,.
 \label{app-b:weyl-hodge-factor}
\end{align}
The factor of $\rho$ in the leading term of
$k^\flat\wedge m_1^\flat\wedge\dd m_2^\flat$
therefore cancels the $\rho^{-1}$ factor generated by the Hodge dual, yielding the finite boundary value
\begin{align}
 \left.
 \star_5(k^\flat\wedge m_1^\flat\wedge\dd m_2^\flat)
 \right|_{I_L}
 =-2\dd z\,.
 \label{eq:degenerate-axis-contribution}
\end{align}

\medskip
By contrast, the terms containing an undifferentiated $m_2^\flat$ have vanishing pullback to the axis. Their possible $\dd z$ components also vanish in the limit: $m_2^\flat$ contributes a factor $\rho^2$, the relevant radial derivative contributes at most a factor $\rho$, and the Hodge dual contributes a factor $\rho^{-1}$, leaving a term that tends to zero as $\rho\to0$. Consequently, the only surviving contributions are the Ernst-potential terms and the finite contribution
\eqref{eq:degenerate-axis-contribution}. We therefore obtain
\begin{align}
 \left.\dd\chi_2\right|_{I_L}
 &=\frac{\left.\dd b_1^L\right|_{I_L}-2\dd z}
 {4\ell^2}\,,\qquad
 \left.\dd\chi_3\right|_{I_L}
 =\frac{\left.\dd b_0^L\right|_{I_L}}
 {2\ell}\,.
 \label{eq:correct-left-axis-dual-scalars}
\end{align}
Integrating these relations along the connected axis rod gives
\begin{align}
 \left.\chi_2\right|_{I_L}
 &=\frac{\left.b_1^L\right|_{I_L}-2z}{4\ell^2}+C_2\,,\qquad
 \left.\chi_3\right|_{I_L}
 =\frac{\left.b_0^L\right|_{I_L}}{2\ell}+C_3\,.
 \label{eq:correct-integrated-left-axis-scalars}
\end{align}
The Ernst potentials may be assigned their own exterior reference gauge, for example by requiring them to vanish at spatial infinity. The constants $C_2$ and $C_3$ then specify the common additive gauge of the Hopf dual scalars. If the same physical fields $\chi_2$ and $\chi_3$ are kept fixed while the Ernst-potential convention is changed according to
$b_\mu^L\mapsto b_\mu^L+\delta b_\mu$, the constants must transform as
\begin{align}
 C_2&\mapsto C_2-\frac{\delta b_1}{4\ell^2}\,,\qquad
 C_3\mapsto C_3-\frac{\delta b_0}{2\ell}\,.
\end{align}
This distinguishes a change of reference values from a change in the physical potential differences. Once the reference values of $\chi_2$ and $\chi_3$ have been fixed through
\eqref{eq:correct-integrated-left-axis-scalars}, the same constants
$C_2$ and $C_3$ must be used throughout the rod structure. Independent additive shifts on successive rods would violate the matching of the scalar potentials at their common endpoints.

\subsection{Ernst and twist identities on a horizon rod}
\label{subsec:ernst-horizon-identities}

Let $H=(z_{a-1},z_a)$ denote a connected nondegenerate horizon rod of length $l_a=z_a-z_{a-1}$, generated by 
$
 \xi=k+\Omega_1m_1+\Omega_2m_2\,.
$
The angular velocities $\Omega_i$ are constant on this horizon component. We assume the regular local extension across the horizon described in Appendix~\ref{sec:rod}. The axial twist potentials $s_i$ and the potential $\zeta$ associated with the horizon generator are defined by
\begin{align}
\begin{split}
 \dd s_i
 &=\star_5(m_1^\flat\wedge m_2^\flat\wedge\dd m_i^\flat)\,,
 \qquad i=1,2\,,\\
 \dd\zeta
 &=\star_5(m_1^\flat\wedge m_2^\flat\wedge\dd\xi^\flat)\,.
\end{split}
 \label{eq:horizon-generator-potential}
\end{align}
For later comparison, we also record the convention used on the right exterior axis, where the ordered Killing basis is $(k,m_2,m_1)$. Interchanging the two axial fields reverses the orientation of the adapted basis. The corresponding Hodge operator is therefore $-\star_5$, and the right-axis Ernst potentials satisfy
\begin{align}
 \dd b_0^R
 &=-\star_5(k^\flat\wedge m_2^\flat\wedge\dd k^\flat)\,,\qquad
 \dd b_1^R
 =-\star_5(k^\flat\wedge m_2^\flat\wedge\dd m_2^\flat)\,.
 \label{br-def}
\end{align}

\medskip

Introduce corotating coordinates by
$
 t=t_H\,,\ 
 \phi^i=\bar\phi^i+\Omega_i t_H\,,
$
so that $\xi=\partial_{t_H}$. This transformation preserves the orientation. Let $\gamma_{ij}$ denote the positive-definite rotational block, with $\gamma=\det(\gamma_{ij})>0$ on the open horizon rod.
The regular horizon form of the metric gives
\begin{align}
\begin{split}
 \xi^\flat
 &=-\frac{\rho^2}{\gamma}
 \bigl(\dd t_H-\varpi_i\dd\bar\phi^i\bigr)\,,\\
 m_1^\flat\wedge m_2^\flat
 &=\gamma\,\dd\bar\phi^1\wedge\dd\bar\phi^2
 +\cO(\rho^2)\,.
\end{split}
\end{align}
Here the functions $\varpi_i$ describe the local metric cross terms and should not be confused with the constant horizon angular velocities $\Omega_i$. Differentiating $\xi^\flat$ before taking the horizon limit and wedging with $m_1^\flat\wedge m_2^\flat$, the terms containing repeated angular one-forms vanish. The leading nonzero contribution is
\begin{align}
 m_1^\flat\wedge m_2^\flat\wedge\dd\xi^\flat
 &\simeq
 -2\rho\,\dd\bar\phi^1\wedge\dd\bar\phi^2
 \wedge\dd\rho\wedge\dd t_H\nonumber\\
 &=2\rho\,\dd t_H\wedge\dd\bar\phi^1
 \wedge\dd\bar\phi^2\wedge\dd\rho\,.
\end{align}
Using the same coordinate Hodge factor as in \eqref{app-b:weyl-hodge-factor}, we obtain the finite horizon limit
\begin{align}
 \left.\dd\zeta\right|_H
 &=-2\dd z\,,\qquad
 \zeta(z_a)-\zeta(z_{a-1})=-2l_a\,.
 \label{eq:horizon-generator-jump}
\end{align}
Thus, although the pullback of $\xi^\flat$ to the horizon rod vanishes, differentiating $\xi^\flat$ before taking the limit leaves a finite contribution.

\medskip
By contrast, terms containing an undifferentiated $\xi^\flat$ have vanishing boundary limits. More precisely, for any fixed Killing combination $V$ appearing below, the $\dd z$ component of
\begin{align}
 \star_5(\xi^\flat\wedge m_i^\flat\wedge\dd V^\flat)
\end{align}
is of order $\cO(\rho^2)\cO(\rho)\rho^{-1}=\cO(\rho^2)$ and therefore vanishes as
$\rho\to0$.
Using
$
 k=\xi-\Omega_1m_1-\Omega_2m_2\,,
$
we find
\begin{align}
 k^\flat\wedge m_1^\flat
 &=\xi^\flat\wedge m_1^\flat
 +\Omega_2m_1^\flat\wedge m_2^\flat\,,\nonumber\\
 k^\flat\wedge m_2^\flat
 &=\xi^\flat\wedge m_2^\flat
 -\Omega_1m_1^\flat\wedge m_2^\flat\,,\nonumber\\
 \star_5(m_1^\flat\wedge m_2^\flat\wedge\dd k^\flat)
 &=\dd\zeta-\Omega_1\dd s_1-\Omega_2\dd s_2\,.
 \label{app-b:horizon-killing-decompositions}
\end{align}
Substituting these identities into the Ernst definitions and taking the horizon limit after discarding the vanishing terms described above gives
\begin{align}
 \left.\dd\mathbf b^L\right|_H
 &=
 \begin{pmatrix}
 \Omega_2(\dd\zeta-\Omega_1\dd s_1-\Omega_2\dd s_2)\\
 \Omega_2\dd s_1
 \end{pmatrix},
 \label{eq:ernst-horizon-left}\\
 \left.\dd\mathbf b^R\right|_H
 &=
 \begin{pmatrix}
 \Omega_1(\dd\zeta-\Omega_1\dd s_1-\Omega_2\dd s_2)\\
 \Omega_1\dd s_2
 \end{pmatrix}.
 \label{eq:ernst-horizon-right}
\end{align}
Here $\mathbf b^L=(b_0^L,b_1^L)^T$, and analogously for $\mathbf b^R$. The signs in the right-axis formula result from two sign reversals: one from the reversed adapted orientation and the other from the second identity in \eqref{app-b:horizon-killing-decompositions}.

\medskip

The same calculation also gives the changes of the Hopf dual scalars directly.
Defining
$
 \omega_H=\Omega_2-\Omega_1\,,
$
we have
\begin{align}
 k^\flat\wedge m_+^\flat
 =\xi^\flat\wedge m_+^\flat
 +\frac{\omega_H}{2\ell}
 m_1^\flat\wedge m_2^\flat\,.
\end{align}
The term containing the undifferentiated $\xi^\flat$ gives no contribution in the horizon limit of the twist identities. Hence
\begin{align}
 \left.\dd\chi_2\right|_H
 &=\frac{\omega_H}{4\ell^2}
 (\dd s_1+\dd s_2)\,,\qquad
 \left.\dd\chi_3\right|_H
 =\frac{\omega_H}{2\ell}
 (\dd\zeta-\Omega_1\dd s_1-\Omega_2\dd s_2)\,.
\end{align}
Using \eqref{eq:horizon-generator-jump} and defining
$
 \Delta f=f(z_a)-f(z_{a-1})\,,
$
integration along the horizon rod gives
\begin{align}
 \Delta\chi_2
 &=\frac{\omega_H}{4\ell^2}
 (\Delta s_1+\Delta s_2)\,,\qquad
 \Delta\chi_3
 =-\frac{\omega_H}{2\ell}
 \left(
 \Omega_1\Delta s_1+\Omega_2\Delta s_2+2l_a
 \right).
 \label{app-b:horizon-hopf-differences}
\end{align}
All differences are taken in the direction of increasing $z$. With the stated angular periods and $G_5=1$, the Komar normalization gives
$
 \Delta s_i=4J_i^a/\pi\,.
$
Thus \eqref{app-b:horizon-hopf-differences} expresses the required endpoint increments of the Hopf dual scalars directly in terms of the horizon angular momenta, angular velocities, and rod length. The term $2l_a$ originates from the finite contribution of the differentiated horizon generator in \eqref{eq:horizon-generator-jump}. It would be missed if one set $\xi^\flat=0$ on the horizon before taking its exterior derivative and applying the Hodge dual.

\subsection{Fixing the common scalar gauge}
\label{subsec:bmrod-common-gauge-derivation}

The preceding subsections established the relations among the potentials and their changes along the rods. The common additive constants introduced in \eqref{eq:bmrod-common-gauge}, however, remain undetermined. We now use the symmetry conditions \eqref{eq:bmrod-gauge-constraints} in Section~\ref{subsec:bmrod-derivation} to fix these constants and obtain the values of $\chi_2$ and $\chi_3$ at $z=z_1$ given in \eqref{eq:bmrod-direct-initial-twist}.

\medskip

Before these constants are introduced, the relation \eqref{eq:rod-left-hopf-scalars} on the left axis, together with the changes along the finite rods, gives
\begin{align}
 \bar{\boldsymbol\chi}_1
 &=
 \begin{pmatrix}
 \dfrac{b_1^L(z_1)-2z_1}{4\ell^2}\\[1mm]
 \dfrac{b_0^L(z_1)}{2\ell}
 \end{pmatrix}\,,\qquad
 \bar{\boldsymbol\chi}_i
 =\bar{\boldsymbol\chi}_1+
 \sum_{a=2}^{i}\omega_a\mathbf d_a\,.
 \label{eq:bmrod-initial-twist}
\end{align}
We first assume $\omega_a\ne0$ on every rod. The exterior values of $\boldsymbol a$ imply $\sum_{i=1}^N\Delta a_i^+=2\ell$ and $\sum_{i=1}^N\Delta a_i^t=0$. Substituting \eqref{eq:bmrod-common-gauge} into \eqref{eq:bmrod-gauge-constraints} therefore determines the constants as
\begin{align}
\begin{split}
 C_2&=-\frac{1}{4\ell}\sum_{i=1}^N
 \left(2\bar\chi_{2,i}\Delta a_i^+
       +\bar\chi_{3,i}\Delta a_i^t\right)\,,\\
 C_3&=-\frac{1}{2\ell}\sum_{i=1}^N
 \bar\chi_{3,i}\Delta a_i^+\,.
\end{split}
 \label{eq:bmrod-gauge-from-endpoints}
\end{align}
Using
$\bar{\boldsymbol\chi}_a-\bar{\boldsymbol\chi}_{a-1}
=\omega_a\mathbf d_a$ and
$\boldsymbol a_a=-\mathbf r_a/\omega_a$, summation by parts gives
\begin{align}
\begin{split}
 C_2&=-\frac{\bar\chi_{2,1}+\bar\chi_{2,N}}{2}
 -\frac{1}{4\ell}\sum_{a=2}^N
 \left(2r_a^+d_{2,a}+r_a^t d_{3,a}\right)\,,\\
 C_3&=-\frac{\bar\chi_{3,1}+\bar\chi_{3,N}}{2}
 -\frac{1}{2\ell}\sum_{a=2}^N r_a^+d_{3,a}\,.
\end{split}
 \label{eq:bmrod-regular-gauge}
\end{align}
Since $\bar{\boldsymbol\chi}_N=\bar{\boldsymbol\chi}_1+\sum_{a=2}^N\omega_a\mathbf d_a$, these constants can be rewritten as
\begin{align}
\begin{split}
 C_2&=-\bar\chi_{2,1}
 -\frac12\sum_{a=2}^N\omega_a d_{2,a}
 -\frac{1}{4\ell}\sum_{a=2}^N
 \left(2r_a^+d_{2,a}+r_a^t d_{3,a}\right)\,,\\
 C_3&=-\bar\chi_{3,1}
 -\frac12\sum_{a=2}^N\omega_a d_{3,a}
 -\frac{1}{2\ell}\sum_{a=2}^N r_a^+d_{3,a}\,.
\end{split}
\end{align}
Substituting these expressions into $\boldsymbol\chi_1=\bar{\boldsymbol\chi}_1+(C_2,C_3)^T$ explicitly cancels the dependence on $\bar{\boldsymbol\chi}_1$. Using $r_a^+=\ell(v_a^1+v_a^2)$, $r_a^t=v_a^0$, and $\omega_a=v_a^2-v_a^1$ then gives precisely \eqref{eq:bmrod-direct-initial-twist}. The remaining endpoint values follow from \eqref{eq:bmrod-endpoint-recursion}.

\medskip

The values of the Ernst potentials at the first endpoint determine $C_2$ and $C_3$, whose numerical values depend on the choice of additive constants for the Ernst potentials. This gauge dependence cancels from the resulting expressions for $\chi_2$ and $\chi_3$ at the rod endpoints. The expressions \eqref{eq:bmrod-regular-gauge} and \eqref{eq:bmrod-direct-initial-twist} contain no inverse powers of $\omega_a$ and remain algebraically well defined when $\omega_a=0$. The remaining symmetry conditions impose algebraic constraints on the rod parameters, as described in Step~5.

\section{Endpoint transport for the BM linear system}
\label{sec:bmrod-endpoint-transport-proof}

In this appendix, we analyze the transport matrix $\mathsf U_{i,\varepsilon}(s;w)$ defined in \eqref{eq:bmrod-contour-transport}. Under the local assumptions stated below, we show that its value at $s=1$ converges, as $\varepsilon\to0$, to the matrix $\mathsf U_i(w)$ defined in \eqref{eq:app-d-leading-final}:
\begin{align}
 \lim_{\varepsilon\to0}\mathsf U_{i,\varepsilon}(1;w)
 &=\mathsf U_0(1;w)
 =\mathsf U_i(w)
 =\mathbf1_3+\frac{\mathsf N_i}{w-z_i}\,,
 \label{eq:app-d-target}
\end{align}
uniformly for $w\in K_w$.
We first establish this convergence by comparing the full transport equation with the leading-order evolution introduced in
\eqref{eq:app-d-leading-solution}:
\begin{align}
 \mathsf U_0(s;w)
 &=\mathbf1_3+\int_0^s\mathsf A_0(t;w)\,\dd t\nonumber\\
 &=\mathbf1_3+\frac{\ell}{w-z_i}
 \mathsf X_i\bigl(
 \boldsymbol a(\gamma_{i,\varepsilon}(s))-\boldsymbol a_i
 \bigr)\,,
\end{align}
where
\begin{align}
 \mathsf A_0(s;w)
 &=\frac{\ell}{w-z_i}\mathsf X_i(\dot{\boldsymbol a}(s))\,,
 \qquad
 \dot{\boldsymbol a}(s)
 =\frac{\dd}{\dd s}
 \boldsymbol a(\gamma_{i,\varepsilon}(s))\,.
\end{align}
We then evaluate the leading-order solution at $s=1$. Since $\boldsymbol a$ takes the values $\boldsymbol a_i$ and $\boldsymbol a_{i+1}$ at the initial and final endpoints of the contour, respectively, we obtain
\begin{align}
 \mathsf U_0(1;w)
 &=\mathsf U_i(w)
 =\mathbf1_3+\frac{\mathsf N_i}{w-z_i}\,,\no
\end{align}
where $\mathsf N_i=\ell\mathsf X_i(\boldsymbol a_{i+1}-\boldsymbol a_i)$ is the nilpotent matrix defined in \eqref{eq:bmrod-endpoint-matrices}.

\subsection{A matrix evolution estimate and the required smallness condition}
\label{subsec:bmrod-correction-estimates}

For this estimate, we temporarily suppress $i$, $\varepsilon$, and $w$ in the notation. We write the pullback of the full connection to the contour as the matrix-valued one-form $\mathsf A(s)\,\dd s$ and define the correction by $\delta\mathsf A=\mathsf A-\mathsf A_0$. The full and leading-order evolution matrices satisfy
\begin{align}
 \dot{\mathsf U}=(\mathsf A_0+\delta\mathsf A)\mathsf U\,,\qquad
 \dot{\mathsf U}_0=\mathsf A_0\mathsf U_0\,,\qquad
 \mathsf U(0)=\mathsf U_0(0)=\mathbf1_3\,.
 \label{eq:bmrod-full-leading-evolution}
\end{align}
Here and below, a dot denotes differentiation with respect to the parameter $s$.
We factor out the leading-order evolution by writing
\begin{align}
    \mathsf U=\mathsf U_0\mathsf Z\,.
    \label{U_U0Z}
\end{align}
Differentiating \eqref{U_U0Z} and using the two evolution equations in \eqref{eq:bmrod-full-leading-evolution}, we obtain
\begin{align}
\dot{\mathsf Z}=\mathsf K\mathsf Z\,,\qquad  \mathsf K=\mathsf U_0^{-1}\delta\mathsf A\mathsf U_0\,,
 \qquad \mathsf Z(0)=\mathbf1_3\,.
 \label{eq:bmrod-correction-evolution}
\end{align}
Thus, it remains to estimate the size of $\mathsf Z-\mathbf1_3$.

\medskip

To measure the size of a $3\times3$ matrix, we use the sum of the absolute values of its nine entries. We denote this nonnegative quantity by
\begin{align}
 \mathcal S(M)&=\sum_{A,B=1}^3|M_{AB}|\,,
 \qquad |M_{AB}|\leq\mathcal S(M)\,.
\end{align}
Thus, a bound on $\mathcal S(M)$ also gives a bound on each matrix component. Expanding a matrix product gives
\begin{align}
 \mathcal S(XY)
 &=\sum_{A,B=1}^3\left|\sum_{C=1}^3X_{AC}Y_{CB}\right|\nonumber\\
 &\leq\sum_{A,B,C=1}^3|X_{AC}|\,|Y_{CB}|
 \leq\mathcal S(X)\mathcal S(Y)\,.
\end{align}
We apply this estimate to the correction term and define its integrated size by
\begin{align}
 \delta_{i,\varepsilon}(w)=\int_0^1\mathcal S\bigl(\mathsf K(s;w)\bigr)\,\dd s\,.
 \label{eq:app-d-weighted-smallness}
\end{align}
To see why convergence of this quantity to zero is sufficient, we integrate the evolution equation for $\mathsf Z$:
\begin{align}
 \mathsf Z(s)=\mathbf1_3+\int_0^s\mathsf K(s')\mathsf Z(s')\,\dd s'\,.
 \label{eq:bmrod-correction-integral}
\end{align}
Repeated substitution of this integral equation into its right-hand side yields
\begin{align}
 \mathsf Z(1)=\mathbf1_3
 &+\int_0^1\mathsf K(s_1)\,\dd s_1
 +\int_0^1\!\dd s_1\int_0^{s_1}\!\dd s_2\,
 \mathsf K(s_1)\mathsf K(s_2)+\cdots\,.
 \label{eq:bmrod-correction-dyson-series}
\end{align}
The ordering of the matrices in this series must be preserved. Their component sums $\mathcal S(\mathsf K(s))$, however, are ordinary nonnegative scalar functions. The sum of the absolute values of the entries in the term containing two matrices is therefore bounded by
\begin{align}
 \int_{0<s_2<s_1<1}\mathcal S\bigl(\mathsf K(s_1)\bigr)
 \mathcal S\bigl(\mathsf K(s_2)\bigr)\,\dd s_1\dd s_2
 =\frac12\left(\int_0^1\mathcal S\bigl(\mathsf K(s)\bigr)\,\dd s\right)^2\,.
\end{align}
The factor $1/2$ arises because the scalar integrand is symmetric under interchange of $s_1$ and $s_2$, while the ordered triangular region occupies one half of the unit square. At order $n$, the same argument gives the bound $\delta_{i,\varepsilon}^n/n!$. The series is therefore absolutely bounded by the corresponding exponential series, and
\begin{align}
 \mathcal S\bigl(\mathsf Z(1)-\mathbf1_3\bigr)
 \leq e^{\delta_{i,\varepsilon}(w)}-1\,.
 \label{eq:bmrod-correction-series-bound}
\end{align}
It follows that every component of $\mathsf Z(1)-\mathbf1_3$ is bounded in absolute value by the same right-hand side. Therefore, it is sufficient to prove
\begin{align}
    \delta_{i,\varepsilon}(w)=\int_0^1\mathcal S\bigl(\mathsf K(s;w)\bigr)\,\dd s\to0\,.\label{delta-limit}
\end{align}

\subsection{Which geometric assumptions provide a suitable contour?}
\label{subsec:bmrod-endpoint-contours}

To prove \eqref{delta-limit}, we shall establish the bounds
\begin{align}
    \mathsf U_0^{\pm1}=O(1)\,,
\qquad
\delta\mathsf A=O(\varepsilon)\,,
\end{align}
uniformly along the shrinking contours and for \(w\in K_w\). Indeed, since
$\mathsf K=\mathsf U_0^{-1}\delta\mathsf A\,\mathsf U_0$, these bounds, together with the submultiplicativity of $\mathcal S$, imply $\mathcal S(\mathsf K)=O(\varepsilon)$ and hence \eqref{delta-limit}.
The estimates for both the leading-order evolution and its correction involve the inverse quantities \(\widetilde g^{-1}\) and \(\Delta_{\rm KK}^{-1}\), where \(\Delta_{\rm KK}=-\det\widetilde g\). The condition \(\Delta_{\rm KK}\ne0\) on each contour alone is therefore not sufficient to control these quantities uniformly as the contour shrinks. What is needed is a quantitative lower bound on \(|\Delta_{\rm KK}|\). In this subsection, we specify the local assumptions under which suitable shrinking contours can be chosen so that
\begin{align}
    |\Delta_{\rm KK}|\ge c_i\varepsilon\,,
\end{align}
with $c_i>0$ independent of $\varepsilon$, and establish the field and derivative bounds required below. The next two subsections use these estimates to prove the uniform boundedness of $\mathsf U_0^{\pm1}$ and the $O(\varepsilon)$ bound on $\delta\mathsf A$, respectively.

\subsubsection*{axis--axis case}

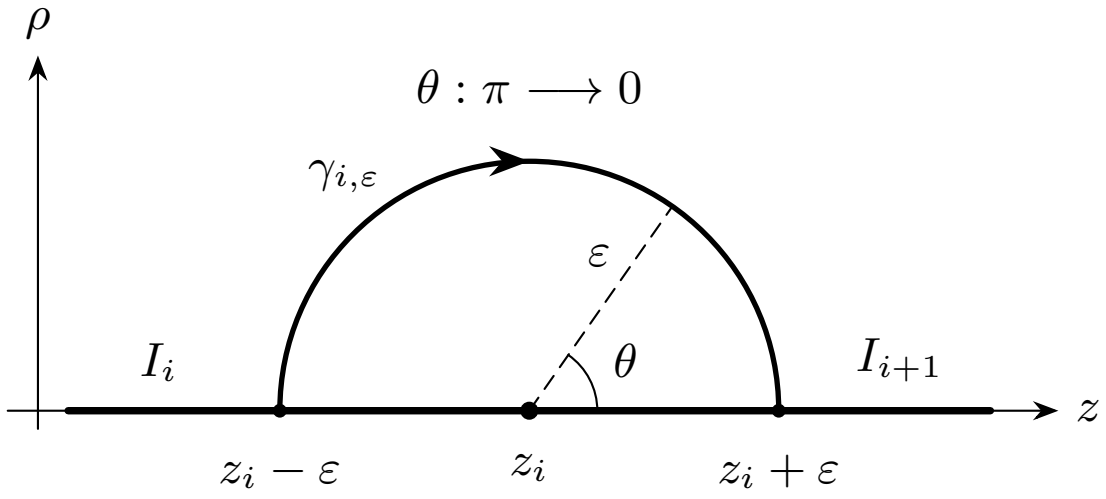
\begin{figure}[tbp]
\centering
\begin{tikzpicture}[
    x=1cm, y=1cm,
    >=Stealth,
    font=\small,
    line cap=round,
    gamma contour/.style={
        line width=1pt,
        postaction={decorate},
        decoration={markings,
            mark=at position 0.5 with {\arrow{Stealth}}}
    }
]
\def\R{1.65}

\draw[->, thin] (-3.45,0) -- (3.5,0)
    node[right] {$z$};
\draw[->, thin] (-3.25,-0.12) -- (-3.25,2.35)
    node[above] {$\rho$};

\draw[line width=1.4pt] (-3.05,0) -- (0,0);
\draw[line width=1.4pt] (0,0) -- (3.05,0);
\node[above] at (-2.45,0.08) {$I_i$};
\node[above] at ( 2.45,0.08) {$I_{i+1}$};

\draw[gamma contour] (-\R,0)
    arc[start angle=180, end angle=0, radius=\R];
\node at (-1.22,1.55) {$\gamma_{i,\varepsilon}$};
\node[above] at (0,1.92) {$\theta:\pi\longrightarrow 0$};

\draw[densely dashed, thin] (0,0) -- (55:\R)
    node[pos=0.65, above left, inner sep=2pt] {$\varepsilon$};
\draw[thin] (0.45,0)
    arc[start angle=0, end angle=55, radius=0.45];
\node at (27.5:0.72) {$\theta$};

\fill (0,0) circle[radius=1.7pt];
\fill (-\R,0) circle[radius=1.3pt];
\fill ( \R,0) circle[radius=1.3pt];
\node[below=5pt] at (0,0) {$z_i$};
\node[below=5pt] at (-\R,0) {$z_i-\varepsilon$};
\node[below=5pt] at ( \R,0) {$z_i+\varepsilon$};


\end{tikzpicture}
\caption{The real shrinking semicircle at an axis--axis endpoint oriented from $I_i$ to $I_{i+1}$. At an axis--horizon endpoint this picture specifies the orientation only. Instead, the contour takes a path in the complex plane, as described below.}
\label{fig:bmrod-endpoint-semicircle}
\end{figure}

At an endpoint $z_i$ where two axis rods meet, we choose the upper semicircle in the $(z,\rho)$-plane shown in
Fig.~\ref{fig:bmrod-endpoint-semicircle}:
\begin{align}
\begin{split}
 \rho_\varepsilon(s)&=\varepsilon\sin\theta(s)\,,\qquad
 z_\varepsilon(s)-z_i=\varepsilon\cos\theta(s)\,,\\
 \theta(s)&=\pi(1-s),\qquad 0\leq s\leq1\,.
\end{split}
 \label{eq:bmrod-endpoint-semicircle}
\end{align}
The contour is oriented from $(\rho,z)=(0,z_i-\varepsilon)\in I_i$ to $(\rho,z)=(0,z_i+\varepsilon)\in I_{i+1}$. We choose $\varepsilon$ to be smaller than the distance from $z_i$ to any other rod endpoint and sufficiently small compared with $\operatorname{dist}(K_w,z_i)$. The initial and final points then lie in the interiors of the two adjacent regular rods.

\medskip

\medskip

To estimate $\Delta_{\rm KK}$ along this contour, we use the squared corner coordinates introduced in Appendix~\ref{subsec:rod-endpoint-fields}:
\begin{align}
 r_i&=\sqrt{\rho^2+(z-z_i)^2}\,,\qquad
 x=u^2=r_i-(z-z_i)\,,\qquad
 y=v^2=r_i+(z-z_i)\,.
 \label{eq:bmrod-corner-squared-coordinates}
\end{align}
Near an axis--axis corner, the reduction determinant has the expansion
\begin{align}
 \Delta_{\rm KK}=\alpha_i x+\beta_i y+\cO((x+y)^2)\,,
 \qquad \alpha_i,\beta_i>0\,.
\end{align}
Along the semicircle, $r_i=\varepsilon$, so
$x=\varepsilon(1-\cos\theta)$ and
$y=\varepsilon(1+\cos\theta)$. Hence $x,y\geq0$ and
$x+y=2\varepsilon$.
The linear term is therefore bounded below by
$2\min(\alpha_i,\beta_i)\varepsilon$, while the remainder is uniformly
$\cO(\varepsilon^2)$.
Thus, for sufficiently small $\varepsilon$,
\begin{align}
    \Delta_{\rm KK}\geq c_i\varepsilon\no
\end{align}
for some constant $c_i>0$ independent of both $s$ and $\varepsilon$.

\subsubsection*{axis--horizon case}

At an axis--horizon corner, the leading behavior of the reduction determinant instead takes the form
\begin{align}
 \Delta_{\rm KK}=\tau_i(\alpha_i x-\beta_i y)+\cO((x+y)^2)\,,
 \qquad \tau_i\in\{1,-1\}\,.
 \label{eq:bmrod-axis-horizon-leading}
\end{align}
The reduction plane is Lorentzian on the axis, where $\Delta_{\rm KK}>0$, and positive definite on the open horizon when $\omega_{\rm H}\ne0$, where $\Delta_{\rm KK}<0$. Consequently, any continuous real path joining the two sides must cross the locus $\Delta_{\rm KK}=0$. The five-dimensional spacetime metric may remain smooth at such a point; it is the chosen dimensional reduction that becomes singular.
For the axis--horizon case, we make the additional assumption that every component $F$ of $G^H$ and $\boldsymbol\chi$ admits a convergent power-series expansion
\begin{align}
 F(x,y)&=\sum_{p,q\geq0}F_{pq}x^py^q,
 \qquad |x|<r_0,\quad |y|<r_0,\quad r_0>0,\nonumber
\end{align}
with a common fixed $r_0$ for all sufficiently small contours, and that this expansion agrees with the physical field for real $x,y\geq0$. We refer to this as the holomorphic extension assumption. A convergent expansion of the physical fields in these corner variables is sufficient for this assumption. The finite-order expansions that follow from smoothness in Appendix~\ref{subsec:rod-endpoint-fields} do not, by themselves, imply convergence of such a power series.
We parametrize the contour by a complex angle $\theta_i(s)$ running from $\pi$ to $0$. The coefficient of the leading term in the reduction determinant is
\begin{align}
 d_i(\theta)=\tau_i\bigl[\alpha_i(1-\cos\theta)-\beta_i(1+\cos\theta)\bigr]\,.
 \label{eq:bmrod-corner-angular-determinant}
\end{align}
Its zero on the real interval lies strictly between $0$ and $\pi$. For example, the choice
\begin{align}
 \theta_i(s)=\pi(1-s)+ih\sin(\pi s)\,,\qquad h>0\ \text{fixed}\,,
\end{align}
avoids this zero. For $0<s<1$, the real part of $\theta_i(s)$ lies in $(0,\pi)$ and its imaginary part is positive, so $\operatorname{Im}\cos\theta_i(s)\ne0$. At the two endpoints, $d_i$ is also nonzero. Since $d_i(\theta_i(s))$ is continuous and nowhere vanishing on the closed interval $0\leq s\leq1$, its absolute value has a strictly positive lower bound on that interval.

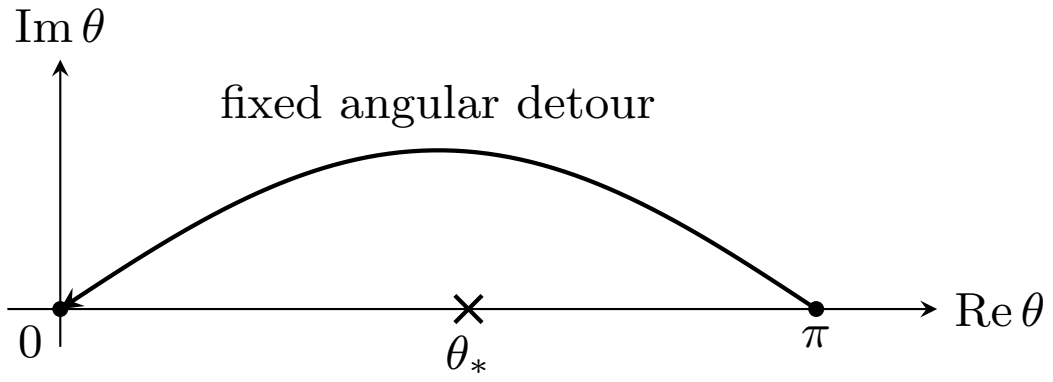
\begin{figure}[htbp]
\centering
\begin{tikzpicture}[x=1cm,y=1cm,>=stealth]
 \draw[->] (-0.35,0)--(5.8,0) node[right] {$\operatorname{Re}\theta$};
 \draw[->] (0,-0.25)--(0,1.65) node[above] {$\operatorname{Im}\theta$};
 \draw[thick,->] plot[domain=0:180,samples=70]
 ({5*(1-\x/180)},{1.05*sin(\x)});
 \fill (0,0) circle (1.5pt);
 \fill (5,0) circle (1.5pt);
 \node[below left] at (0,0) {$0$};
 \node[below] at (5,0) {$\pi$};
 \draw[thick] (2.61,-0.09)--(2.79,0.09);
 \draw[thick] (2.61,0.09)--(2.79,-0.09);
 \node[below] at (2.7,-0.06) {$\theta_*$};
 \node[above] at (2.5,1.09) {fixed angular detour};
\end{tikzpicture}
\caption{Schematic path in the complex angular plane, oriented from $\pi$ to $0$. The cross denotes the real zero $\theta_*$ of $d_i$. The angular detour is kept fixed as the physical scale $\varepsilon$ decreases. Thus the scaled determinant stays separated from zero. This is the $\theta$-plane, not the spectral $w$-plane.}
\label{fig:app-d-angular-detour}
\end{figure}

The corresponding scaled contours are
\begin{align}
 \rho_\varepsilon(s)&=\varepsilon\sin\theta_i(s)\,,\quad 
 z_\varepsilon(s)-z_i=\varepsilon\cos\theta_i(s)\,,\nonumber\\
 x_\varepsilon(s)&=\varepsilon(1-\cos\theta_i(s))\,,\quad 
 y_\varepsilon(s)=\varepsilon(1+\cos\theta_i(s))\,.
 \label{eq:bmrod-scaled-complex-contour}
\end{align}
We choose the branch of $r_i$ for which $r_i=\varepsilon$. The endpoints of the contour lie on the physical rods, and the contour has length $\cO(\varepsilon)$. Since the angular path is fixed as $\varepsilon\to0$, we have
\begin{align}
 \Delta_{\rm KK}=\varepsilon d_i(\theta_i(s))+\cO(\varepsilon^2)\,,
 \qquad |\Delta_{\rm KK}|\geq c_i\varepsilon\,.
\end{align}
This quantitative lower bound is stronger than simply requiring the contour to avoid the zero set. It provides the control needed for the inverse matrices.
For sufficiently small $\varepsilon$, the discriminant $(w-z)^2+\rho^2$ remains uniformly bounded away from zero along these contours for $w\in K_w$. Hence the chosen large-sheet branch of $\mu$ remains well defined. The holomorphic extension assumption also provides uniform bounds on $F$, $\partial_xF$, and $\partial_yF$ on a fixed smaller polydisc containing all sufficiently small contours, for each component $F$ of $G^H$ or $\boldsymbol\chi$.
Both contour constructions yield the following estimates for every component $F$ of $G^H$ or $\boldsymbol\chi$:
\begin{align}
 |\Delta_{\rm KK}|&\geq c_i\varepsilon\,,\qquad
 |\dot\rho_\varepsilon|+|\dot z_\varepsilon|=\cO(\varepsilon)\,,\nonumber\\
 F-F_i&=\cO(\varepsilon)\,,\qquad \dot F=\cO(\varepsilon)\,,\nonumber\\
 \partial_\rho F\,,\ \partial_zF&=\cO(1)\,.
 \label{eq:bmrod-quantitative-corner-bounds}
\end{align}
For completeness, the coordinate derivatives are
\begin{align}
 \partial_\rho x=\partial_\rho y=\frac{2\rho}{x+y}\,,\qquad
 \partial_zx=-\frac{2x}{x+y}\,,\qquad
 \partial_zy=\frac{2y}{x+y}\,.
 \label{eq:bmrod-corner-coordinate-derivatives}
\end{align}
Along the chosen branch, $x+y=2\varepsilon$ and
$x,y,\rho=\cO(\varepsilon)$, so all these ratios remain uniformly bounded. The chain rule then gives the coordinate and path-derivative estimates in \eqref{eq:bmrod-quantitative-corner-bounds}. All the above estimates are uniform along the contour and for $w\in K_w$.

\subsection{Inverse matrices and the bounded leading evolution}

To estimate $\mathcal S(\mathsf K(s;w))$, we first establish uniform bounds on $\mathcal S(\mathsf U_0(s;w))$ and $\mathcal S(\mathsf U_0(s;w)^{-1})$.
In view of \eqref{eq:app-d-leading-solution}, it is sufficient to show that $\boldsymbol a$ and its derivative along the contour remain uniformly bounded as the contour shrinks.

\medskip

The block decomposition \eqref{eq:bmrod-kk-block} of $G^H$ gives
\begin{align}
 \boldsymbol a
 =\widetilde g^{-1}
 \begin{pmatrix}
  G^H_{13}\\ G^H_{23}
 \end{pmatrix}\,.
\end{align}
Since the entries of $\widetilde g$ are bounded, the determinant lower bound in
\eqref{eq:bmrod-quantitative-corner-bounds} implies
\begin{align}
 \widetilde g^{-1}
 &=\frac{1}{\det\widetilde g}
 \begin{pmatrix}
  \widetilde g_{22}&-\widetilde g_{12}\\
  -\widetilde g_{21}&\widetilde g_{11}
 \end{pmatrix}
 =\cO(\varepsilon^{-1})\,,
 \qquad
 \Delta^{-1}=\cO(\varepsilon^{-1})\,.
 \label{eq:bmrod-corner-inverse-bounds}
\end{align}
A direct estimate based only on these bounds would give
$\boldsymbol a=\cO(\varepsilon^{-1})$.
To obtain the sharper bound required below, we introduce
\begin{align}
 \boldsymbol n
 :=
 \begin{pmatrix}
  \widetilde g_{22}G^H_{13}
  -\widetilde g_{12}G^H_{23}\\
  \widetilde g_{11}G^H_{23}
  -\widetilde g_{21}G^H_{13}
 \end{pmatrix}
 =(\det\widetilde g)\boldsymbol a\,.
\end{align}
As shown in Appendix~\ref{subsec:rod-endpoint-fields}, the endpoint matrix
$G_i^H$ has rank one.
This rank-one condition implies that both components of $\boldsymbol n$ vanish at the endpoint:
\begin{align}
 \boldsymbol n_i=0\,.
\end{align}
Since $\boldsymbol n$ is polynomial in the entries of the smooth full Gram matrix, the estimates \eqref{eq:bmrod-quantitative-corner-bounds} give
\begin{align}
 \boldsymbol n=\cO(\varepsilon)\,,\qquad
 \dot{\boldsymbol n}=\cO(\varepsilon)\,,\qquad
 \frac{\dd}{\dd s}\det\widetilde g=\cO(\varepsilon)\,.
\end{align}
Together with the lower bound on $|\det\widetilde g|$, these estimates show that both $\boldsymbol a$ and its derivative along the contour remain uniformly bounded as the contour shrinks:
\begin{align}
 \boldsymbol a=\frac{\boldsymbol n}{\det\widetilde g}=\cO(1)\,,\qquad
 \dot{\boldsymbol a}
 =\frac{\dot{\boldsymbol n}}{\det\widetilde g}
 -\frac{\boldsymbol n\,\frac{\dd}{\dd s}\det\widetilde g}
 { (\det\widetilde g)^2}=\cO(1)\,.
 \label{eq:bmrod-corner-kk-bounds}
\end{align}
In particular, the endpoint rank condition gives $\boldsymbol n_i=0$, while the estimates above imply $\boldsymbol n=\cO(\varepsilon)$. Combined with $|\det\widetilde g|\geq c_i\varepsilon$, this yields the required bound $\boldsymbol a=\cO(1)$.

Applying this result to \eqref{eq:app-d-leading-solution} and to the corresponding expression for $\mathsf U_0^{-1}$ gives
\begin{align}
 \mathcal S\bigl(\mathsf U_0(s;w)\bigr)+
 \mathcal S\bigl(\mathsf U_0(s;w)^{-1}\bigr)\leq C\,.
 \label{eq:bmrod-leading-uniform-bound}
\end{align}
This bound holds for every $0\leq s\leq1$ and $w\in K_w$, with a constant $C$ independent of $s$, $w$, and sufficiently small $\varepsilon$.
Thus neither the leading evolution nor its inverse develops an unbounded component anywhere along the shrinking contour.
A uniform bound along the entire contour is essential because the correction term can contribute at any value of $s$.

\medskip

Indeed, the correction coefficient is
$\mathsf K=\mathsf U_0^{-1}\delta\mathsf A\,\mathsf U_0$.
By the submultiplicativity of $\mathcal S$ and the uniform bounds established above,
\begin{align}
 \mathcal S\bigl(\mathsf K(s;w)\bigr)
 &\leq
 \mathcal S\bigl(\mathsf U_0(s;w)^{-1}\bigr)\,
 \mathcal S\bigl(\delta\mathsf A(s;w)\bigr)\,
 \mathcal S\bigl(\mathsf U_0(s;w)\bigr)\no\\
 &\leq C^2\,\mathcal S\bigl(\delta\mathsf A(s;w)\bigr)\,.
\end{align}
Thus conjugation by the leading evolution can amplify the correction by at most a fixed factor, uniformly along the contour and for $w\in K_w$ as $\varepsilon\to0$.

\subsection{The full connection and the size of its correction}
\label{subsec:bmrod-full-connection-estimates}

We now estimate the correction $\delta\mathsf A(s;w)$ introduced in Appendix~\ref{subsec:bmrod-correction-estimates}. Writing the pullback of the full connection \eqref{eq:bmrod-symmetric-connection} as $\gamma_{i,\varepsilon}^*\cA_{(\infty)}=\mathsf A(s;w)\,\dd s$, we subtract the leading coefficient \eqref{eq:app-d-leading-coefficient}:
\begin{align}
 \delta\mathsf A(s;w)
 &=\mathsf A(s;w)-\mathsf A_0(s;w)\no\\
 &=\mathsf A(s;w)-\frac{\ell}{w-z_i}
 \mathsf X_i(\dot{\boldsymbol a}(s))\,.
 \label{eq:bmrod-correction-definition}
\end{align}
We show that, for sufficiently small $\varepsilon$,
\begin{align}
 \sup_{\substack{0\leq s\leq1\\w\in K_w}}
 \mathcal S\bigl(\delta\mathsf A(s;w)\bigr)
 \leq C_{i,K_w}\varepsilon\,,
 \label{eq:bmrod-correction-pointwise-bound}
\end{align}
where $C_{i,K_w}$ is independent of $\varepsilon$. Together with the uniform bound \eqref{eq:bmrod-leading-uniform-bound}, this estimate controls the conjugated correction in \eqref{eq:bmrod-correction-evolution} and its integrated size \eqref{eq:app-d-weighted-smallness}. All estimates below are uniform along the chosen contours and for $w\in K_w$.

\medskip

To obtain this estimate, we first isolate the part of the current responsible for the leading transport. The coset matrix \eqref{eq:review-killing-block-coset} admits the factorization
\begin{align}
 H=T_\chi\begin{pmatrix}\Delta_{\rm KK}^{-1}&0\\0&-\widetilde g\end{pmatrix}T_\chi^T\,,
 \qquad
 T_\chi=\begin{pmatrix}1&0\\\boldsymbol\chi&\mathbf1_2\end{pmatrix}\,.
\end{align}
Differentiating this expression gives the current defined in \eqref{eq:bmrod-symmetric-wavefunction}:
\begin{align}
 \mathsf J=\dd H\,H^{-1}
 =T_\chi\begin{pmatrix}
 -\Delta_{\rm KK}^{-1}\dd\Delta_{\rm KK}&-\Delta_{\rm KK}^{-1}\dd\boldsymbol\chi^T\widetilde g^{-1}\\
 \dd\boldsymbol\chi&\dd\widetilde g\,\widetilde g^{-1}
 \end{pmatrix}T_\chi^{-1}\,.
 \label{eq:app-d-current-blocks}
\end{align}
To express the upper-right block in terms of $\boldsymbol a$, we use the Hopf Killing fields of \eqref{eq:review-hopf-killing-directions} and write
\begin{align}
 \Theta^A&=\dd y^A+a^A\dd\phi_-,\qquad
 (y^1,y^2)=(\phi_+,t),\nonumber\\
 Y_1&=m_+,\qquad Y_2=k,\qquad
 Y_A^\flat=\widetilde g_{AB}\Theta^B\,.
 \label{eq:app-d-KK-one-forms}
\end{align}
Repeated indices $A,B$ run from $1$ to $2$. Combining the Killing block \eqref{eq:bmrod-kk-block} with the Weyl metric \eqref{eq:main-weyl-conventions} gives
\begin{align}
 ds_5^2=\widetilde g_{AB}\Theta^A\Theta^B
 +\frac{\rho^2}{4\ell^2\Delta_{\rm KK}}\dd\phi_-^2
 +e^{2\hat\nu}(\dd\rho^2+\dd z^2)\,.
 \label{eq:app-d-orthogonal-KK-form}
\end{align}
We initially work at $\rho>0$ in a regular timelike-reduction patch. Under the transformation \eqref{eq:minkowski-hopf-coordinates}, the orientation \eqref{eq:five-dimensional-orientation} becomes $(t,\phi_+,\phi_-,\rho,z)$.

\medskip

Since $\det\widetilde g=-\Delta_{\rm KK}$ by \eqref{eq:bmrod-kk-block}, the wedge product of the two Killing one-forms is $k^\flat\wedge m_+^\flat=\Delta_{\rm KK}\,\Theta^1\wedge\Theta^2$. In $\dd Y_A^\flat$, the terms $\dd\widetilde g_{AB}\wedge\Theta^B$ vanish when wedged with $\Theta^1\wedge\Theta^2$. Hence
\begin{align}
 k^\flat\wedge m_+^\flat\wedge\dd Y_A^\flat
 =\Delta\widetilde g_{AB}
 \Theta^1\wedge\Theta^2\wedge\dd a^B\wedge\dd\phi_-\,.
 \label{eq:app-d-KK-twist-wedge}
\end{align}
The metric \eqref{eq:app-d-orthogonal-KK-form} has volume density $\sqrt{|g_5|}=\rho e^{2\hat\nu}/(2\ell)$. Using this density and the inverse metric, together with the Lorentzian Hodge convention of Appendix~\ref{sec:red-5d}, gives
\begin{align}
 \star_5(\Theta^1\wedge\Theta^2\wedge\dd\rho\wedge\dd\phi_-)
 &=-\frac{2\ell}{\rho}\dd z\,,\qquad 
 \star_5(\Theta^1\wedge\Theta^2\wedge\dd z\wedge\dd\phi_-)
 =\frac{2\ell}{\rho}\dd\rho\,.
\end{align}
Thus, for any orbit-space one-form $\beta$,
\begin{align}
 \star_5(\Theta^1\wedge\Theta^2\wedge\beta\wedge\dd\phi_-)
 =-\frac{2\ell}{\rho}\star_2\beta\,.\label{th-th-phim}
\end{align}
The conformal factors cancel. Combining \eqref{th-th-phim}, \eqref{eq:main-hopf-coset-twists}, and \eqref{eq:app-d-KK-twist-wedge} gives
\begin{align}
 \dd\boldsymbol\chi=-\frac{2\ell\Delta_{\rm KK}}{\rho}
 \widetilde g\,\star_2\dd\boldsymbol a\,.
 \label{eq:app-d-duality}
\end{align}
This identity extends along the admissible contours of Appendix~\ref{subsec:bmrod-endpoint-contours}. Taking its transpose and using $\star_2^2=-1$ gives
\begin{align}
 \rho\star_2\bigl(-\Delta_{\rm KK}^{-1}\dd\boldsymbol\chi^T\widetilde g^{-1}\bigr)
 =-2\ell\,\dd\boldsymbol a^T\,.
\end{align}
Using $\mathsf X_\chi$ defined in \eqref{Xchi-def}, we define the remainder by setting the upper-right block in \eqref{eq:app-d-current-blocks} to zero:
\begin{align}
 \mathsf R&=T_\chi\begin{pmatrix}
 -\Delta_{\rm KK}^{-1}\dd\Delta_{\rm KK}&0\\
 \dd\boldsymbol\chi&\dd\widetilde g\,\widetilde g^{-1}
 \end{pmatrix}T_\chi^{-1}\,,\nonumber\\
 \rho\star_2\mathsf J
 &=-2\ell\mathsf X_\chi(\dd\boldsymbol a)+\rho\star_2\mathsf R\,.
 \label{eq:app-d-current-separation}
\end{align}
We use the convention $\star_2\dd\rho=\dd z$, $\star_2\dd z=-\dd\rho$ of \eqref{eq:bmrod-symmetric-connection}.

\medskip

Substituting \eqref{eq:app-d-current-separation} into the exact BM connection \eqref{eq:bmrod-symmetric-connection} gives the exact decomposition \eqref{ainf-dec}
\begin{align}
 \cA_{(\infty)}
 &=\frac{\rho^2}{\mu^2+\rho^2}\mathsf J
 +\frac{2\ell\mu}{\mu^2+\rho^2}\mathsf X_\chi(\dd\boldsymbol a)
 -\frac{\mu\rho}{\mu^2+\rho^2}\star_2\mathsf R\,.
 \label{eq:bmrod-exact-endpoint-decomposition}
\end{align}
The large-sheet expansion gives $\mu=2(w-z_i)+\cO(\varepsilon)$ uniformly for $w\in K_w$. Since $K_w$ is compact and does not contain $z_i$, $|\mu^2+\rho^2|\geq c_{i,K_w}>0$ for sufficiently small $\varepsilon$.
Applying the field and inverse bounds \eqref{eq:bmrod-quantitative-corner-bounds} and \eqref{eq:bmrod-corner-inverse-bounds} to \eqref{eq:app-d-current-blocks} and \eqref{eq:app-d-current-separation} gives
\begin{align}
 \mathsf J_\rho,\mathsf J_z&=\cO(\varepsilon^{-2})\,,
 \qquad
 \mathsf R_\rho,\mathsf R_z=\cO(\varepsilon^{-1})\,.
 \label{eq:bmrod-corner-current-bounds}
\end{align}
Indeed, $T_\chi$ and its inverse are uniformly bounded. The upper-right block of \eqref{eq:app-d-current-blocks} contains both $\Delta_{\rm KK}^{-1}$ and $\widetilde g^{-1}$, whereas each of the remaining blocks contains at most one of these inverse factors.

\medskip

Since $\rho=\cO(\varepsilon)$ and the contour velocity is $\cO(\varepsilon)$ by \eqref{eq:bmrod-quantitative-corner-bounds}, these component estimates imply $\gamma_{i,\varepsilon}^*(\rho^2\mathsf J)=\cO(\varepsilon)\,\dd s$ and $\gamma_{i,\varepsilon}^*(\rho\star_2\mathsf R)=\cO(\varepsilon)\,\dd s$. Thus, the first and third terms in \eqref{ainf-dec} each contribute $\cO(\varepsilon)\,\dd s$ along the contour. For the second term, \eqref{eq:bmrod-leading-coefficient-errors}, together with $\mathsf X_i(\dot{\boldsymbol a})=\cO(1)$, shows that its pullback differs from $\mathsf A_0(s;w)\,\dd s$ by $\cO(\varepsilon)\,\dd s$. This proves \eqref{eq:bmrod-correction-pointwise-bound}, uniformly along the contours and for $w\in K_w$.

\medskip

The uniform bound \eqref{eq:bmrod-leading-uniform-bound} therefore gives $\mathsf K=\cO(\varepsilon)$ and
\begin{align}
 \delta_{i,\varepsilon}(w)=\cO(\varepsilon),
 \label{eq:bmrod-weighted-transport-rate}
\end{align}
uniformly for $w\in K_w$.

\subsection{The endpoint limit and its scope}
\label{subsec:bmrod-transport-convergence}

Combining \eqref{eq:bmrod-correction-series-bound} with the fixed final value \eqref{eq:app-d-leading-final}, we obtain
\begin{align}
 \mathsf U_{i,\varepsilon}(1;w)-\mathsf U_0(1;w)
 &=\left(\mathbf1_3+\frac{\mathsf N_i}{w-z_i}\right)
 (\mathsf Z(1;w)-\mathbf1_3)\longrightarrow0\,.
 \label{eq:bmrod-full-leading-difference}
\end{align}
This proves \eqref{eq:app-d-target}, uniformly for $w\in K_w$.
Let $C_i(w)$ and $C_{i+1}(w)$ denote the constant values of
$\widehat\Psi_{(\infty)}$ on the two neighboring open rods, as in
\eqref{eq:bmrod-interior-solutions}. With the contour oriented from left to right, the limiting transport gives
\begin{align}
\begin{split}
 C_{i+1}(w)&=\left(\mathbf1_3+\frac{\mathsf N_i}{w-z_i}\right)C_i(w)\,,\\
 C_i(w)&=\left(\mathbf1_3-\frac{\mathsf N_i}{w-z_i}\right)C_{i+1}(w)\,.
\end{split}
 \label{eq:app-d-transition-and-inverse}
\end{align}
The second relation follows from $\mathsf N_i^2=0$. The inverse transport matrix is precisely the endpoint factor appearing in the ordered BM product. Consequently, the factors associated with successive endpoints occur in the same order in which the contour crosses those endpoints.

\medskip

The proof is local and does not rely on asymptotic flatness. At a smooth regular axis--axis corner, the geometric estimates derived above provide the bounds required to control the correction. At an axis--horizon corner, the same conclusion has been established under the convergent-series assumption stated above. More generally, for any continuation on which the fields and the BM linear system are well defined, the evolution argument proves the same endpoint limit whenever the integrated smallness condition \eqref{eq:app-d-weighted-smallness} tends to zero. In such a setting, however, this smallness condition must be imposed or established separately. The present argument does not establish the existence of a suitable complex continuation for an arbitrary smooth rotating horizon, nor does it cover the case in which one of the adjacent coefficients $\omega_a$ vanishes.

\section{Monodromy matrices for the examples via the substitution rule}
\label{sec:example-metric-checks}

In this appendix, we explicitly verify the monodromy matrices for the doubly rotating Myers--Perry black hole and the singly rotating black ring by applying the left-axis substitution rule~\eqref{eq:coset-substitution-rule} directly to the corresponding metrics given in Section~\ref{sec:examples}.

\subsection{Doubly rotating Myers--Perry black hole}\label{sec:mp-comp}

We first compute the coset matrix directly from the metric \eqref{eq:main-mp-spacetime-metric} of the doubly rotating Myers--Perry black hole.
The dual scalar fields $\chi_2$ and $\chi_3$ are obtained by integrating the duality relations~\eqref{eq:main-hopf-coset-twists} and are given by
\begin{align}
\begin{split}
 \chi_2
 &=
 \frac{r^2+a_1^2\sin^2\theta+a_2^2\cos^2\theta-m}{4\ell^2}
 -\frac{m\left[a_1a_2+(a_1-a_2)^2
                   \sin^2\theta\cos^2\theta\right]}
        {2\ell^2\Sigma_{\rm MP}}\,,\\
 \chi_3
 &=
 \frac{m(a_1\cos^2\theta+a_2\sin^2\theta)}
      {\ell\Sigma_{\rm MP}}\,.
\end{split}
 \label{eq:appendix-mp-dual-scalars}
\end{align}
The integration constants are fixed by requiring the coset matrix to approach the asymptotic value $Y$ specified in~\eqref{eq:minkowski-asymptotic-Y} at spatial infinity. To express the coset matrix compactly, we set $s=\sin\theta$ and $c=\cos\theta$ and define
\begin{align}
 \Lambda_{\rm MP}
 &=D_{\rm MP}
 -(a_1-a_2)^2\left[2m-(a_1+a_2)^2\right]s^2c^2\,.
\end{align}
The restriction of the metric to the Killing directions $(m_+,k)$ and the determinant $\Delta_{\rm KK}=-\det\widetilde g$ are given by
\begin{align}
\begin{split}
 \widetilde g
 &=
 \begin{pmatrix}
  \dfrac{r^2+a_1^2s^2+a_2^2c^2
         +2m(a_1s^2+a_2c^2)^2/\Sigma_{\rm MP}}{4\ell^2}
  &-\dfrac{m(a_1s^2+a_2c^2)}{\ell\Sigma_{\rm MP}}\\[2mm]
  -\dfrac{m(a_1s^2+a_2c^2)}{\ell\Sigma_{\rm MP}}
  &-1+\dfrac{2m}{\Sigma_{\rm MP}}
 \end{pmatrix}\,,\\
 \Delta_{\rm KK}
 &=\frac{\Lambda_{\rm MP}}{4\ell^2\Sigma_{\rm MP}}\,.
\end{split}
 \label{killing-mp}
\end{align}
Substituting the dual scalar fields \eqref{eq:appendix-mp-dual-scalars} and the Killing block \eqref{killing-mp} into \eqref{eq:review-killing-block-coset} gives
\begin{align}
\begin{split}
 H_{\rm MP}
 &=
 \frac{1}{\Lambda_{\rm MP}}
 \begin{pmatrix}
  4\ell^2\Sigma_{\rm MP}
  & N_{\rm MP}
  &4\ell m(a_1c^2+a_2s^2)\\[2mm]
  N_{\rm MP}
  &\dfrac{m P_{\rm MP}}{4\ell^2}
  &\dfrac{mR_{\rm MP}}{\ell}\\[2mm]
  4\ell m(a_1c^2+a_2s^2)
  &\dfrac{mR_{\rm MP}}{\ell}
  &\Lambda_{\rm MP}+2m\bigl(2m-r^2-a_1^2s^2-a_2^2c^2\bigr)
 \end{pmatrix}\,,\\
 M_{\rm MP}&=\eta H_{\rm MP}\,,
\end{split}
 \label{eq:appendix-mp-full-coset}
\end{align}
where
\begin{align}
\begin{split}
 N_{\rm MP}
 &=\Sigma_{\rm MP}(r^2+a_1^2s^2+a_2^2c^2-m)
 -2m(a_1s^2+a_2c^2)(a_1c^2+a_2s^2)\,,\\
P_{\rm MP}
 &=m\left[\Sigma_{\rm MP}
          +4(a_1+a_2)(a_1s^2+a_2c^2)\right]
          -2(a_1+a_2)^2(r^2+a_1^2s^2+a_2^2c^2)\,,\\
 R_{\rm MP}
 &=(a_1+a_2)(r^2+a_1^2s^2+a_2^2c^2)
 -m\left[2(a_1s^2+a_2c^2)
                +(a_1c^2+a_2s^2)\right]\,.
\end{split}
\end{align}

\medskip

To apply the left-axis substitution rule~\eqref{eq:coset-substitution-rule}, we evaluate the Killing block and its determinant~\eqref{killing-mp}, together with the dual scalar fields~\eqref{eq:appendix-mp-dual-scalars}, on the leftmost axis rod $(\theta=\pi/2)$. Taking $\rho\to0$ at fixed $z<-\alpha$, we obtain
\begin{align}
 \widetilde g_L(z)
 &=
 \begin{pmatrix}
  \dfrac{2(m-\beta-z)+ma_1^2/(\beta-z)}{4\ell^2}
  &-\dfrac{ma_1}{2\ell(\beta-z)}\\[2mm]
  -\dfrac{ma_1}{2\ell(\beta-z)}
  &-1+\dfrac{m}{\beta-z}
 \end{pmatrix}\,,\qquad
 \Delta_{{\rm KK},L}
 =\frac{z^2-\alpha^2}{2\ell^2(\beta-z)}\,,
 \label{eq:appendix-mp-axis-killing-block}
\end{align}
and
\begin{align}
\begin{split}
 \chi_{2,L}(z)
 &=\frac{ma_1a_2}{4\ell^2(z-\beta)}
  -\frac{z}{2\ell^2}+\frac{a_1^2-a_2^2}{8\ell^2}\,,\\
\chi_{3,L}(z)
 &=-\frac{ma_2}{2\ell(z-\beta)}\,,
\end{split}
 \label{eq:appendix-mp-axis-dual-scalars}
\end{align}
where
\begin{align}
    \beta=\dfrac{2m-a_1^2+a_2^2}{4}\,.
\end{align}
For $w<-R$ with $R>\alpha$, the left-axis substitution rule~\eqref{eq:coset-substitution-rule} gives
\begin{align}
 \cH_{\rm MP}^{\rm sub}(w)
 &=\frac{Q_L(w)Q_L(w)^T}{\Delta_{{\rm KK},L}(w)}
   -\begin{pmatrix}0&0\\0&\widetilde g_L(w)\end{pmatrix}\,,\qquad
 \cM_{\rm MP}^{\rm sub}=\eta\cH_{\rm MP}^{\rm sub}\,,
 \label{eq:appendix-mp-substitution-matrix}
\end{align}
where 
$
 Q_L(w)=\bigl(1,\chi_{2,L}(w),\chi_{3,L}(w)\bigr)^T.
$
Substituting the axis data \eqref{eq:appendix-mp-axis-killing-block} and \eqref{eq:appendix-mp-axis-dual-scalars} gives
\begin{align}
 \cH_{\rm MP}^{\rm sub}(w)
 =\frac{1}{w^2-\alpha^2}
 \begin{pmatrix}
  2\ell^2(\beta-w)
  &w^2-\beta^2+\dfrac{m}{2}(\beta-w-a_1a_2)
  &\ell ma_2\\[2mm]
  w^2-\beta^2+\dfrac{m}{2}(\beta-w-a_1a_2)
  &\dfrac{m\mathcal P_{\rm MP}(w)}{16\ell^2}
  &\dfrac{m\mathcal R_{\rm MP}(w)}{4\ell}\\[2mm]
  \ell ma_2
  &\dfrac{m\mathcal R_{\rm MP}(w)}{4\ell}
  &w^2-\alpha^2+m(w+\beta)
 \end{pmatrix}\,,
 \label{eq:appendix-mp-explicit-substitution}
\end{align}
where
\begin{align}
\begin{split}
\mathcal P_{\rm MP}(w)
 &=2m(\beta-w)
   +4(a_1+a_2)\bigl[(a_1+a_2)(w+\beta)-ma_2\bigr]\,,\\
\mathcal R_{\rm MP}(w)
 &=ma_2-2(a_1+a_2)(w+\beta)\,.
\end{split}
\end{align}
For generic nonzero rotation parameters, the apparent pole at $w=\beta$ in the individual axis quantities cancels in the complete expression \eqref{eq:appendix-mp-substitution-matrix}. The resulting monodromy matrix has simple poles only at $w=\pm\alpha$ and approaches $H_\infty$ as $w\to\infty$.

\medskip

Direct comparison of~\eqref{eq:appendix-mp-explicit-substitution} with~\eqref{eq:main-mp-monodromy} gives
\begin{align}
 \cH_{\rm MP}^{\rm sub}(w)
 &=\mathsf T_1(w)\mathsf T_2(w)H_\infty
 =\cH_{\rm MP}(w)\,,\qquad
 \cM_{\rm MP}^{\rm sub}(w)=\cM_{\rm MP}(w)\,.
 \label{eq:appendix-mp-substitution-rod-equality}
\end{align}
Thus, the monodromy matrix obtained directly from the Myers--Perry metric through the left-axis substitution rule agrees exactly with that constructed from the extended rod data. This provides an independent verification of the product formula~\eqref{eq:bmrod-main-product} for the doubly rotating Myers--Perry black hole.

\subsection{Singly rotating black ring}

We compute the monodromy matrix directly from the spacetime metric~\eqref{eq:main-ring-explicit-metric} and compare it with the result obtained from the extended rod data in~\eqref{eq:main-ring-monodromy}. Throughout this comparison, we treat $\nu_{\rm r}$ and $\lambda_{\rm r}$ as independent parameters in the range $0<\nu_{\rm r}<\lambda_{\rm r}<1$. We then discuss the additional balance condition required for regularity of the finite axis.

\subsubsection{Substitution on the left exterior axis}
\label{subsec:ring-left-substitution}

We first compute the coset matrix required for the left-axis substitution rule~\eqref{eq:coset-substitution-rule}. The dual scalar fields $\chi_2$ and $\chi_3$, obtained by integrating the duality relations~\eqref{eq:main-hopf-coset-twists}, are
\begin{align}
\begin{split}
 \chi_2
 &=\frac{R^2\sigma_{\rm ER}^2}{4\ell^2}
 \bigg[
 \frac{1-\nu_{\rm r}}{1-\lambda_{\rm r}}
 -\frac{2u(1+\nu_{\rm r}v)}{u-v}
 -\frac{(\lambda_{\rm r}-\nu_{\rm r})(1-u^2)}
 {(u-v)F(u)}
 -\frac{C_{\rm ER}^2(1+u)}{\lambda_{\rm r}F(u)}
 \bigg]\,,\\
 \chi_3
 &=\frac{C_{\rm ER}R\sigma_{\rm ER}(1+u)}
 {2\ell F(u)}\,.
\end{split}
 \label{eq:app-ring-dual-scalars}
\end{align}
In terms of the metric functions
\begin{align}
\begin{split}
 f&=\frac{F(v)}{F(u)}\,,\qquad
 \omega=\frac{C_{\rm ER}R\sigma_{\rm ER}(1+v)}{F(v)}\,,\qquad  S=\frac{R^2\sigma_{\rm ER}^2}{(u-v)^2}
 \left[G(u)-\frac{F(u)G(v)}{F(v)}\right]\,,
\end{split}
\end{align}
the Killing metric $\tilde g$ in the ordered directions $(m_+,k)$ is
\begin{align}
 \widetilde g
 &=
 \begin{pmatrix}
  \dfrac{S-f\omega^2}{4\ell^2}
  &\dfrac{f\omega}{2\ell}\\[2mm]
  \dfrac{f\omega}{2\ell}
  &-f
 \end{pmatrix}\,,\qquad
 \Delta_{\rm KK}=\frac{fS}{4\ell^2}\,.
 \label{eq:app-ring-killing-block}
\end{align}
Substituting the Killing metric $\tilde g$ and the dual scalar fields $\chi_2,\chi_3$ into~\eqref{eq:review-killing-block-coset} gives
\begin{align}
 H_{\rm ER}
 &=
 \begin{pmatrix}
  \Delta_{\rm KK}^{-1}
  &\dfrac{\chi_2}{\Delta_{\rm KK}}
  &\dfrac{\chi_3}{\Delta_{\rm KK}}\\[2mm]
  \dfrac{\chi_2}{\Delta_{\rm KK}}
  &\dfrac{\chi_2^2}{\Delta_{\rm KK}}
   -\dfrac{S-f\omega^2}{4\ell^2}
  &\dfrac{\chi_2\chi_3}{\Delta_{\rm KK}}
   -\dfrac{f\omega}{2\ell}\\[2mm]
  \dfrac{\chi_3}{\Delta_{\rm KK}}
  &\dfrac{\chi_2\chi_3}{\Delta_{\rm KK}}
   -\dfrac{f\omega}{2\ell}
  &\dfrac{\chi_3^2}{\Delta_{\rm KK}}+f
 \end{pmatrix}\,,\qquad
 M_{\rm ER}=\eta H_{\rm ER}\,.
 \label{eq:app-ring-full-coset}
\end{align}

\medskip

The Weyl--Papapetrou coordinates are given by
\begin{align}
 \rho&=\frac{R^2\sigma_{\rm ER}^2\sqrt{-G(u)G(v)}}{(u-v)^2}\,,
 \qquad
 z=\frac{R^2\sigma_{\rm ER}^2(1-uv)
 [2+\nu_{\rm r}(u+v)]}{2(u-v)^2}\,.
 \label{eq:app-ring-weyl-coordinates}
\end{align}
To evaluate the fields on the leftmost axis rod $(u=-1)$, we take the limit $\rho\to0$ at fixed $z<-\alpha$. In this limit, the coordinate $v$ is related to the Weyl--Papapetrou coordinate $z$ by
\begin{align}
 v=-1+\frac{2(\delta-\alpha)}{z-\alpha}\,.
 \label{eq:app-ring-left-coordinate}
\end{align}
The Killing block~\eqref{eq:app-ring-killing-block} and the dual scalar fields~\eqref{eq:app-ring-dual-scalars} reduce to
\begin{align}
 \widetilde g_L(z)
 &=
 \begin{pmatrix}
  -\dfrac{z^2-(\delta+\gamma)z
       +\gamma(\delta+\gamma)-\alpha^2}{2\ell^2(z-\alpha)}
  &\dfrac{ma}{2\ell(z-\alpha)}\\[2mm]
  \dfrac{ma}{2\ell(z-\alpha)}
  &-\dfrac{z+\gamma}{z-\alpha}
 \end{pmatrix}\,,\qquad
 \Delta_{{\rm KK},L}(z)
 =-\frac{(z+\alpha)(z-\delta)}{2\ell^2(z-\alpha)}\,,
 \label{eq:app-ring-left-hopf-block}
\end{align}
and
\begin{align}
 \chi_2^L(z)
 &=\frac{2\delta+\gamma-3\alpha-2z}{4\ell^2}\,,
 \qquad
 \chi_3^L(z)=0\,.
 \label{eq:app-ring-left-dual-scalars}
\end{align}
In this gauge, the coset matrix satisfies $H_L(z)\to H_\infty$ as $z\to-\infty$, and the vector $Q_L(z)=(1,\chi_2^L(z),0)^T$ satisfies $Q_L(-\alpha)=Q_1$, where $Q_1$ is given in~\eqref{eq:main-ring-physical-endpoints}.

\medskip

We apply the left-axis substitution rule~\eqref{eq:coset-substitution-rule} at $z=w$ for sufficiently negative real $w$ and obtain
\begin{align}
\begin{split}
 \mathcal H_{\rm sub}^{\rm ER}(w)
 &=H_\infty+\frac{A_1}{w+\alpha}+\frac{A_2}{w-\alpha}
 +\frac{A_3}{w-\delta}\,,\\
\mathcal M_{\rm sub}^{\rm ER}(w)
 &=\eta\mathcal H_{\rm sub}^{\rm ER}(w)\,.
\end{split}
 \label{eq:app-ring-substitution-matrix}
\end{align}
where the residue matrices are
\begin{align}
 A_1
 &=-\frac{\alpha}{\alpha+\delta}
 \begin{pmatrix}
  4\ell^2
  &2\delta+\gamma-\alpha
  &0\\[1mm]
  2\delta+\gamma-\alpha
  &\dfrac{(2\delta+\gamma-\alpha)^2}{4\ell^2}
  &0\\[2mm]
  0&0&0
 \end{pmatrix}\,,\\[2mm]
 A_2
 &=
 \begin{pmatrix}
  0&0&0\\[1mm]
  0
  &\dfrac{ma^2}{4\ell^2}
  &-\dfrac{ma}{2\ell}\\[2mm]
  0&-\dfrac{ma}{2\ell}&m
 \end{pmatrix}\,,\\[2mm]
 A_3
 &=-\frac{\delta-\alpha}{2(\delta+\alpha)}
 \begin{pmatrix}
  4\ell^2
  &\gamma-3\alpha
  &0\\[1mm]
  \gamma-3\alpha
  &\dfrac{(\gamma-3\alpha)^2}{4\ell^2}
  &0\\[2mm]
  0&0&0
 \end{pmatrix}\,.
\end{align}
From \eqref{eq:main-ring-rod-q-values}, the dual scalar field $\chi_2$ satisfies
\begin{align}
 \chi_2^L(-\alpha)
 &=\frac{2\delta+\gamma-\alpha}{4\ell^2}=q_-\,,\qquad
 \chi_2^L(\delta)
 =\frac{\gamma-3\alpha}{4\ell^2}=q_\delta\,.
\end{align}
The residue matrices in \eqref{eq:app-ring-substitution-matrix} can therefore be written as
\begin{align}
A_1=-\frac{4\ell^2\alpha}{\alpha+\delta}
   \mathbf u_-\mathbf u_-^T\,,\qquad
A_2=m\,\mathbf v_H\mathbf v_H^T\,,\qquad
A_3=-\frac{2\ell^2(\delta-\alpha)}{\alpha+\delta}
   \mathbf u_\delta\mathbf u_\delta^T\,.
 \label{eq:app-ring-substitution-residues}
\end{align}
The expression for the second residue follows from $(\gamma-\alpha)(\delta+\gamma)=ma^2/2$ and $\alpha+\gamma=m$.

\medskip

The matrix $\mathcal H_{\rm sub}^{\rm ER}(w)$ in~\eqref{eq:app-ring-substitution-matrix} and the matrix $\mathcal H(w)$ in~\eqref{eq:main-ring-monodromy} have the same simple poles and residues, and both approach $H_\infty$ as $w\to\infty$. They therefore satisfy
\begin{align}
\mathcal H_{\rm sub}^{\rm ER}(w)
 =\mathsf T_1(w)\mathsf T_2(w)\mathsf T_3(w)H_\infty
 =\mathcal H(w)\,,\qquad
 \mathcal M_{\rm sub}^{\rm ER}(w)=\mathcal M(w)\,.
 \label{eq:app-ring-substitution-rod-equality}
\end{align}
Thus, the monodromy matrix obtained directly from the black-ring metric through the left-axis substitution rule agrees exactly with that constructed from the extended rod data. This equality holds without imposing the balance condition.

\subsubsection{Finite-axis regularity and balance}
\label{subsec:ring-balance-from-rods}

We now impose the additional regularity condition on the finite axis and derive the balance condition. Specifically, we apply the endpoint regularity condition~\eqref{eq:rod-axis-endpoint-regularity} to the reconstructed metric on the finite axis rod. The relations~\eqref{eq:main-ring-moduli} obtained from the symmetry conditions for the monodromy matrix can be written as
\begin{align}
 m=S/2\,,\qquad \gamma=m-\alpha\,,\qquad x=2m\Omega^2\,,\qquad
 m-2\alpha=x(\delta+\gamma)\,.
 \label{eq:ring-x-moduli-relation}
\end{align}
On the rotating branch, $m>2\alpha>0$ and $\delta>\alpha$, and these relations imply $0<x<1$. On the finite axis rod $I_D=(\alpha,\delta)$, we restrict the metric to the ordered Killing directions $(k,m_1)$. Setting $Z_D=P_1P_2$ and $L_D=\mathbf1_3$ in~\eqref{eq:general-other-rod-data} gives
\begin{align}
 h_D(z)=\frac{1}{z+\alpha}
 \begin{pmatrix}
 -[z-\alpha-(\delta-\alpha)x]&2m\Omega(z-\delta)\\
 2m\Omega(z-\delta)&-2(z-\delta)(z+\gamma)
 \end{pmatrix}\,.
 \label{eq:ring-finite-axis-killing-block}
\end{align}
Using~\eqref{eq:ring-x-moduli-relation}, we obtain the determinant $d_D(z)$,
\begin{align}
 d_D(z):=\det h_D(z)&=\frac{2(z-\alpha)(z-\delta)}{z+\alpha}\,,
\end{align}
and the quantities required for the regularity condition at $z=\delta$,
\begin{align}
     (h_D)_{00}(\delta)&=-\frac{(\delta-\alpha)(1-x)}{\delta+\alpha}\,,\qquad
 d_D'(\delta)=\frac{2(\delta-\alpha)}{\delta+\alpha}\,.
  \label{eq:ring-finite-axis-determinant}
\end{align}
For $\alpha<z<\delta$, the component $(h_D)_{11}$ is positive and $d_D(z)<0$. Thus, $m_1$ is spacelike and $h_D$ has Lorentzian signature. At $z=\delta$, the finite axis meets the right exterior axis. Their respective generators, $m_2$ and $m_1$, form an integral basis with determinant $-1$ in this order.

\medskip

The right exterior axis is regular with the chosen angular normalization. We determine the conical constant $c_D$ on the finite axis $I_D$ by applying the endpoint condition~\eqref{eq:rod-axis-endpoint-regularity} at $z=\delta$. Using the values in~\eqref{eq:ring-finite-axis-determinant}, we find
\begin{align}
 \frac{[d_D'(\delta)]^2}{(h_D)_{00}(\delta)}
 =-\frac{4(\delta-\alpha)}{(\delta+\alpha)(1-x)}
 =-4c_D^2\,.
 \label{eq:ring-corner-regularity}
\end{align}
Regularity of the finite axis requires $c_D=1$, which yields the balance condition
\begin{align}
 x(\delta+\alpha)=2\alpha\,.
 \label{eq:ring-balance-alpha-delta}
\end{align}
Combining this condition with~\eqref{eq:ring-x-moduli-relation} gives the balanced rod data in~\eqref{eq:main-ring-balanced-data}.

Using the parameter map~\eqref{eq:main-ring-metric-parameter-map}, the conical constant can be expressed in terms of the parameters of the explicit metric as
\begin{align}
 c_D^2=\frac{(1-\nu_{\rm r})^2(1+\lambda_{\rm r})}
 {(1+\nu_{\rm r})^2(1-\lambda_{\rm r})}\,.
\end{align}
Setting $c_D=1$ then reproduces the standard balance condition for the singly rotating black ring~\cite{Emparan:2001wn},
\begin{align}
\lambda_{\rm r}=\frac{2\nu_{\rm r}}{1+\nu_{\rm r}^2}\,.
\end{align}

\end{document}